\documentclass[11pt]{article}
\usepackage[letterpaper,hmargin=0.65in,vmargin=0.9in]{geometry}
\usepackage{microtype}
\usepackage[round,authoryear]{natbib}
\usepackage{xurl}
\usepackage[hidelinks]{hyperref}
\usepackage{placeins}
\usepackage{amsmath,amssymb,amsthm,mathtools}
\usepackage{graphicx}
\usepackage{booktabs}
\usepackage[shortlabels]{enumitem}
\usepackage{aliascnt}
\usepackage{needspace}
\usepackage[capitalize,noabbrev]{cleveref}

\numberwithin{equation}{section}
\newtheorem{theorem}{Theorem}[section]
\newcommand{\sharedtheorem}[3]{%
    \newaliascnt{#1}{theorem}%
    \newtheorem{#1}[#1]{#2}%
    \aliascntresetthe{#1}%
    \crefname{#1}{#2}{#3}}
\sharedtheorem{proposition}{Proposition}{Propositions}
\sharedtheorem{corollary}{Corollary}{Corollaries}
\sharedtheorem{lemma}{Lemma}{Lemmas}
\AddToHook{env/lemma/before}{\Needspace{4\baselineskip}}
\theoremstyle{definition}
\sharedtheorem{definition}{Definition}{Definitions}
\AddToHook{env/definition/before}{\Needspace{4\baselineskip}}
\sharedtheorem{assumption}{Assumption}{Assumptions}
\AddToHook{env/assumption/before}{\Needspace{4\baselineskip}}
\sharedtheorem{example}{Example}{Examples}
\AddToHook{env/example/before}{\Needspace{4\baselineskip}}
\theoremstyle{remark}
\sharedtheorem{remark}{Remark}{Remarks}

\newcommand{\abs}[1]{\lvert#1\rvert}
\newcommand{\bbe}[1]{\mathbb{E}\left[#1\right]}
\newcommand{\bbp}[1]{\mathbb{P}\left(#1\right)}
\newcommand{\Var}{\mathrm{Var}}
\newcommand{\Cov}{\mathrm{Cov}}

\newcommand{\mcC}{\mathcal{C}}

\newcommand{\mcS}{\mathcal{S}}

\DeclareMathOperator{\range}{range}

\newcommand{\R}{\mathbb{R}}
\newcommand{\Z}{\mathbb{Z}}

\newcommand{\nrm}[1]{\lVert#1\rVert}
\newcommand{\one}{\mathbf{1}}
\newcommand{\prm}{\mathfrak{p}}
\newcommand{\Poi}{\mathrm{Poi}}
\newcommand{\lgn}{\log n}

\providecommand{\Sym}{\mathrm{Sym}}
\providecommand{\Dp}{D_{+}}

\providecommand{\lean}{\begingroup\urlstyle{tt}\Url}
\usepackage{array}
\makeatletter\g@addto@macro\UrlBreaks{\do\_\do\.}\makeatother

\title{Information-Theoretic Limits of Exact Community Recovery from Aggregated Relational Data}
\author{Andrew Davison\\Independent Researcher
  \and Owen G. Ward\\Department of Statistics and Actuarial Science\\Simon Fraser University}
\date{}
\begin{document}
\maketitle
\begin{abstract}\looseness=-1
Aggregated relational data record how many of each respondent's
contacts belong to each of several query sets. We study exact
community recovery in degree-corrected stochastic block models at
logarithmic degree when only these counts are observed and the number
of communities is known. For fixed numbers of communities
and questions, we characterize when an estimator chosen for a
specified class of models can recover the community partition up
to relabeling with probability tending to one under every model in
the class. We prove that this is possible if and only if (i) the
projected Chernoff--Hellinger divergence $D_H$ is at least one
throughout the class and (ii) the counts allow consistent estimation
of the communities' mean response sets up to permutation over the
class. When the degree law has interval support, condition (i) alone
suffices, with error probability $O((\log n)^{-1/2})$ uniformly
over admissible assignments for each fixed model. For $D_H<1$,
no estimator has success probability greater than $O(n^{-(1-D_H)/4}\log n)$
under a uniform prior on assignments with the given cell counts. We also
establish impossibility results for growing numbers of communities
or questions.
\end{abstract}

\section{Introduction}\label{sec:intro}

Surveys frequently collect information about a social network by asking
respondents how many of their contacts belong to specified groups.
For example, respondents might report how many women they know, how
many teachers they know and how many of these teachers are women.
Such aggregated relational data (ARD) originated in the network
scale-up method \citep{killworth_estimation_1998} and are now used
to fit models of the network itself \citep{breza_using_2020}.

We study when the community partition can be recovered from the
counts reported by all $n$ members of the network, assuming exact
reports of these counts, and a known number $K$ of communities. Neither the graph
nor membership in the groups named in the questions (the \emph{query
sets}) are observed separately.

In ARD, each community's mean responses depend on connection rates and
the community composition of the query sets. Overlapping queries can
count the same edge in several answers, and two respondents can both
count the edge between them. For the fully observed stochastic block
model, \citet{abbe_general_2015} locate the exact-recovery threshold at
Chernoff--Hellinger divergence one between community profiles. Prior ARD
work gives conditions for consistent community estimation
\citep{breza_consistently_2023,hayes_spectral_ard_2026,davison_community_2026},
and \citet{tseng_network_2026} gives lower bounds for estimating edge
probabilities in a dense model with known cells that partition the network.
We establish the exact-recovery threshold for the community partition from ARD.

For a fully observed stochastic block model at logarithmic degree,
\citet{abbe_general_2015} locate the exact-recovery threshold at
Chernoff--Hellinger divergence one between community profiles.
In ARD, contacts with the same pattern of query memberships contribute
to the same set of answers. The observed response is therefore a
linear projection of the contact counts over disjoint membership
patterns. The projected divergence $D_H$ in \eqref{eq:DH} measures
the minimum exponential cost of a common response under two distinct
communities, allowing the degree parameter to vary independently
in each.

Even when $D_H\geq1$, different models can assign the same typical
responses to different communities. To describe this ambiguity, we
associate with each community the set of its normalized mean responses
as the degree parameter varies over its support. Condition~(J)
characterizes when these sets can be estimated consistently from the
counts, up to permutation, over a specified class of models.

For fixed numbers of communities and questions,
\Cref{thm:latent-degrees} establishes that there exists an estimator
based on the counts and $K$ that achieves exact recovery for every
model in the class if and only if $D_H\geq1$ throughout the class and
(J) holds. For each choice of $e_n(\tau)$ satisfying (J), the estimator
we construct under these conditions has error probability
$O(e_n(\tau)+(\lgn)^{-1/2})$ for each fixed model $\tau$, uniformly
over admissible assignments and connectivity perturbations.
When every degree law has interval support, $D_H\geq1$ implies (J)
and we obtain the rate $O((\lgn)^{-1/2})$ using only the counts and $K$.

The inclusion of $D_H=1$ relies on a bound for the overlap of two
projected Poisson laws, which approximate the response distributions
at fixed community labels and degree values. For profiles with
projected divergence $D>0$ the overlap is $O(n^{-D}/\sqrt{\lgn})$,
so at $D=1$ the sum over all $n$ respondents is $O((\lgn)^{-1/2})$.
Since the degree law is unknown, each response must be compared with
all rival degree values consistent with the estimated moments. We
show that the resulting likelihood contribution to the error retains
this order.

For $D_H<1$, responses common to two communities occur often enough
to permit exchanges of respondents without changing the counts. We
use such exchanges to bound the success probability of every estimator
by $O(n^{-(1-D_H)/4}\lgn)$ under the uniform prior on assignments
with given cell counts. \Cref{subsec:results-growing} extends the
impossibility analysis to growing numbers of communities or questions.

\section{Related work}\label{sec:related}

Network scale-up uses ARD to estimate the sizes of hard-to-reach
populations \citep{killworth_estimation_1998,killworth_social_1998,laga_thirty_2021}.
Methods include likelihood-based models
\citep{zheng_how_2006,mccormick_how_2010,mccormick_latent_2015},
design-based estimators \citep{feehan_generalizing_2016} and Bayesian
and simulation-based procedures \citep{maltiel_estimating_2015,seymour_neural_2026}.
ARD have also been used to fit network models and estimate network summaries
\citep{breza_using_2020,jones_scalable_2021}, to estimate expected adjacency matrices
\citep{alidaee_recovering_2020} and to assess model fit \citep{lubold_spectral_2025}.

For community recovery, \citet{breza_consistently_2023},
\citet{hayes_spectral_ard_2026} and \citet{davison_community_2026}
derive sufficient conditions for consistency of particular estimators.
Our results characterize when the counts permit exact recovery of
the partition over a specified class of models.

The closest count-based lower bound is due to \citet{tseng_network_2026},
who derives minimax rates for edge probability estimation from counts
in known, equal-sized cells partitioning a dense graph with two balanced
communities, known signal and additive node activities. We study exact
partition recovery up to relabeling at logarithmic degree, allowing more
than two communities, unequal community sizes, unknown connection rates
and latent multiplicative degree parameters. Our unobserved query sets
can differ in size, overlap and leave respondents uncovered. Their
community composition and the connection rates jointly shape the mean
responses. Related work studies the graph law given the counts and
tests for association conditional on degree
\citep{tseng_count_2026,tseng_activity-conditioned_2026}.

For fully observed block models the exact-recovery threshold is known
for two balanced communities \citep{abbe_exact_2016,mossel_consistency_2016}
and for fixed $K$ at logarithmic degree
\citep{abbe_general_2015,abbe_general_arxiv_2015}.
Methods attaining the threshold in their respective models include
semidefinite programming, spectral methods and degree profiling
\citep{hajek_achieving_2016,abbe_entrywise_2020,abbe_recovering_2015}.

Work on degree correction includes spectral guarantees
\citep{lei_consistency_2015}, minimax misclassification rates
\citep{gao_community_2016}, impossibility of reconstruction at constant degree
\citep{gulikers_impossibility_2018} and sufficient conditions for exact
recovery in a Poisson model \citep{arts_threshold_2026}.
For growing $K$, misclassification rates and exact-recovery thresholds
are known in several regimes for planted and balanced partitions
\citep{zhang_minimax_2016,gao_achieving_2017,chen_statistical_2016,guo_tightness_2026}.

Exact recovery has also been studied when the edges carry labels or are
censored \citep{yun_optimal_2016,ariu_revisiting_2025,dhara_spectral_2022,abbe_decoding_2014},
when each node carries side information
\citep{saad_community_2018,gaudio_exact_2025,dreveton_exact_2023,asadi_exact_2026},
when two correlated graphs are observed
\citep{gaudio_exact_2022,racz_harnessing_2024,racz_correlated_2021},
when an algorithm may query whether specified pairs share a community
\citep{mazumdar_clustering_2017,basu_query-limited_2026}, and for samples
from independent mixtures \citep{chen_cutoff_2021,ndaoud_sharp_2022,dreveton_universal_2024}.

Hypergraph block models
\citep{kim_stochastic_2018,zhang_exact_2021,gaudio_community_2022},
graphs coarsened over groups of nodes \citep{ghoroghchian_graph_2021},
bipartite block models \citep{florescu_bipartite_2015,ndaoud_improved_2022}
and compressed or randomized spectral methods
\citep{tremblay_compressive_2016,zhang_randomized_2022} all study how the
information about the communities depends on the form in which the graph
is represented. In ARD, the aggregation acts on only one side of the
adjacency matrix. Each respondent keeps a separate report, and only the
identities of their contacts are replaced by counts over the query sets.

\section{Setting and notation}\label{sec:setup}

\subsection{The network and the survey}\label{subsec:setup-model}

We write $[n]=\{1,\dots,n\}$, $\log$ for the natural logarithm and
$u^x:=\prod_lu_l^{x_l}$ for vectors $u,x$.  Each respondent $i\in[n]$ belongs to a community
$z_i\in[K]$ and has a degree parameter $\vartheta_i>0$, which scales the
probability of every edge at $i$.  Neither the communities nor the degree parameters are
observed.

\begin{definition}[Degree-corrected block model]
    \label[definition]{def:sbm}
    Let $B\in(0,\infty)^{K\times K}$ be symmetric, and let $F$ be a law
    on $(0,\infty)$ whose support $T_F$ is bounded away from zero and
    from infinity: there are constants
    $0<\vartheta_-\leq\vartheta_+<\infty$, not depending on $n$, with
    $T_F\subseteq[\vartheta_-,\vartheta_+]$ and
    $\vartheta_+^2\max_{a,b}B_{ab}\leq1$. The degree parameters
    $\vartheta_1,\dots,\vartheta_n$ are independent draws from $F$. Given
    $z\in[K]^n$ and $\vartheta$, the adjacency matrix $A$ is symmetric
    with zero diagonal and independent entries
    $A_{ij}\sim\mathrm{Bernoulli}(\vartheta_i\vartheta_jB_{z_iz_j})$,
    $i<j$. We write $\mathbb P_{z,\vartheta}$ for its law. When $F$ is a
    point mass the model is a stochastic block model.
\end{definition}

We allow discrete, continuous and mixed degree laws with compact
support. The interval case of \Cref{thm:latent-degrees} additionally
requires that $T_F$ be connected, a condition satisfied by $[1,2]$
and by any singleton, but not by $\{1,2\}$.

The survey asks each respondent about $L$ groups of people, the
\emph{query sets} $G_1,\dots,G_L\subseteq[n]$. Question $l$ asks how many
of the respondent's contacts belong to $G_l$, so the response of $i$ is
$x_i\in\Z^L_{\geq0}$ with $x_{li}:=\sum_{j\in G_l,\,j\neq i}A_{ij}$.
We suppress the dependence of the query sets, their sizes and their
intersections on $n$.

\begin{definition}[Patterns and pattern sets]
    \label[definition]{def:patterns}
    Each respondent $i$ has a \emph{membership pattern}
    $(\one\{i\in G_l\})_{l\in[L]}\in\{0,1\}^L$. Let $d$ be the number of
    distinct nonzero membership patterns realized among the respondents,
    so that $d\leq\min\{n,2^L-1\}$. Enumerate these patterns as
$s^1,\dots,s^d$ and let $S:=[s^1,\dots,s^d]\in\{0,1\}^{L\times d}$ be the \emph{pattern matrix}. The
    \emph{design} $g:[n]\to\{0,\dots,d\}$ sets $g(i)=j$ if $i$ has pattern
    $s^j$ and $g(i)=0$ if $i$ is in no query set. The \emph{pattern sets}
    are $H_j:=g^{-1}(j)$, and $y_{ji}:=\sum_{k\in H_j,\,k\neq i}A_{ik}$,
    $j\in[d]$, counts the contacts of $i$ in $H_j$. Write
    $y_i=(y_{1i},\dots,y_{di})^\top\in\Z^d_{\geq0}$.
\end{definition}

The pattern sets partition the respondents, and $H_0$, the set of
respondents in no query set, may be empty. A contact in $H_j$ adds one to
each question $l$ with $s^j_l=1$, and a contact in $H_0$ adds nothing, so
\begin{equation}
    \label{eq:x-Sy}
    x_i=S\,y_i .
\end{equation}
Given the communities, the design and the degree parameters, the
entries of $y_i$ are independent, since they count edges to disjoint
sets of respondents. The response $x_i$ need not determine $y_i$. For instance,
if two query sets intersect and neither contains the other, then $L=2$
and $d=3$, with membership patterns $(1,0)$, $(0,1)$ and $(1,1)$.
In this case the columns of $S$ are linearly dependent.

An \emph{assignment} is a pair $(g,z)$. A \emph{cell} is a pattern set
together with a community, and its \emph{cell count} is
$n_{j,a}:=\abs{\{i\in H_j:z_i=a\}}$, $j\in\{0,\dots,d\}$, $a\in[K]$.
The empirical joint distribution $(n_{j,a}/n)_{j,a}$ determines
the sizes of the pattern sets, query sets and their intersections.
In particular, $|H_j|=\sum_a n_{j,a}$ and
$|G_l|=\sum_{j:s_l^j=1}\sum_a n_{j,a}$.
Restricting the latter sum to patterns with $s_m^j=1$ gives
$|G_l\cap G_m|$. We denote the smallest community size by $s_*$
and the smallest positive cell count by $N_*$, including the cells in $H_0$.

The observed data consist of the ARD, that is, the matrix of exact counts
\[
    X=(x_{li})_{l\in[L],\,i\in[n]}\in\{0,\dots,n-1\}^{L\times n}.
\]
We assume that $K$ is known, as estimating the number of communities
is a separate problem even for observed networks
\citep{wang_likelihood_2017,le_estimating_2022}. The graph, query
memberships and sizes, pattern matrix $S$, community labels $z$,
degree parameters, $F$ and $B$ are not supplied as additional inputs.
If $G_l=[n]$, for example, row $l$ of $X$ gives the realized degrees, while the
degree parameters $\vartheta_i$ remain unobserved.

A \emph{partition estimator} is a map $\hat z=\psi_n(X,\omega)\in[K]^n$,
where $\omega$ denotes independent randomization. The choice of
$\psi_n$ may depend on $K$, $L$ and the specified class of models,
but not on which model in the class generated $X$. Since relabeling
the communities and permuting the rows and columns of $B$ accordingly
preserves the law of $X$, we evaluate recovery up to a permutation.

\begin{definition}[Exact recovery up to relabeling]
    \label[definition]{def:recovery}
    An estimate $\hat z$ recovers the community partition on the event
    \[
        \mcS(\hat z,z):=\{\sigma\circ\hat z=z
        \text{ for some permutation }\sigma\text{ of }[K]\}.
    \]
\end{definition}

For a fixed assignment $(g,z)$, connectivity matrix $B$ and degree law $F$,
write $\mathbb P_{g,z}$ for the joint law obtained by drawing the degree
parameters independently from $F$, generating the graph according to
$\mathbb P_{z,\vartheta}$, and drawing any independent estimator randomization.
Write $\mathbb E_{g,z}$ for expectation under this law. We suppress the
dependence on $B$ and $F$ in this notation.

\begin{definition}[Compatible prior]
    \label[definition]{def:settings}
    At a given population size $n$, fix the pattern matrix $S$, the cell
    counts $(n_{j,a})$, $B$ and the law $F$ as in
    \Cref{def:sbm}. Under the \emph{compatible prior}, $(g,z)$ is
    uniform on the assignments with these cell counts. Given $(g,z)$,
    the degree parameters $\vartheta_1,\dots,\vartheta_n$ are
    independent with law $F$, and given $(g,z,\vartheta)$,
    $A\sim\mathbb P_{z,\vartheta}$. We denote the resulting joint law,
    including any independent estimator randomization, by
    $\mathbb P_{\mathrm{prior}}$. Its dependence on $S$, $B$, $F$ and
    the prescribed cell counts is implicit.
\end{definition}

Let $\mathcal A$ denote the set of assignments with the prescribed cell
counts. By conditioning on the assignment,
\[
    \mathbb P_{\mathrm{prior}}(\mcS(\hat z,z))
    =\frac{1}{|\mathcal A|}\sum_{(g,z)\in\mathcal A}
    \mathbb P_{g,z}(\mcS(\hat z,z)).
\]
Our impossibility results bound the left-hand side. Consequently,
for every estimator,
\[
    \sup_{(g,z)\in\mathcal A}\mathbb P_{g,z}(\mcS(\hat z,z)^c)
    \geq 1-\mathbb P_{\mathrm{prior}}(\mcS(\hat z,z)).
\]
The impossibility bounds hold even for estimators given $S$, $B$, $F$
and the cell counts. For recovery, we bound
$\mathbb P_{g,z}(\mcS(\hat z,z)^c)$ uniformly over admissible fixed
assignments.

\subsection{The projected divergence}\label{subsec:setup-divergence}

\begin{definition}[Base profiles]
    \label[definition]{def:profiles}
    Let $\mu_F:=\int\vartheta\,dF(\vartheta)$. The \emph{base profile} of
    community $a$ is $\lambda^\circ_a\in\R^d_{>0}$ with entries
    $\lambda^\circ_{ja}:=\mu_F\sum_{c\in[K]}n_{j,c}B_{ca}$, $j\in[d]$.
    For $\phi\in\R^d_{>0}$, let $Y=(Y_1,\dots,Y_d)^\top\in\Z^d_{\geq0}$
    be a vector of independent Poisson random variables with
    $Y_j\sim\mathrm{Poisson}(\phi_j)$. We write $P_\phi$ for the law
    of the projected vector $SY\in\Z^L_{\geq0}$.
\end{definition}

A respondent of community $a$ with degree parameter $s$ has, in
expectation, approximately $s\lambda^\circ_{ja}$ contacts in $H_j$. In a
sparse graph these contact counts are close to independent Poisson
variables, and the response is close in law to $P_{s\lambda^\circ_a}$. The
response $x$ can arise from any vector of contact counts $u$ with $Su=x$, so
a common response for two communities corresponds to a pair of contact
vectors $u,u'$ with $Su=Su'$. We price each contact vector by the Poisson
rate function
\[
    I_\phi(u):=\sum_j\big(\phi_j-u_j+u_j\log(u_j/\phi_j)\big),
\]
for $\phi\in\R^d_{>0}$ and $u\in\R^d_{\geq0}$, with $0\log0:=0$. For
integer $k$, $e^{-I_\phi(k)}$ is the exponential factor of $\bbp{Y=k}$
when $Y_j\sim\mathrm{Poisson}(\phi_j)$.

\begin{definition}[Projected divergence]
    \label[definition]{def:projected}
    For $\phi,\psi\in\R^d_{>0}$, the \emph{projected divergence} is
    \[
        D^S(\phi,\psi):=\min_{\substack{u,u'\in\R^d_{\geq0}\\ Su=Su'}}
        \max\{I_\phi(u),I_\psi(u')\}.
    \]
\end{definition}

The projected divergence is positively homogeneous,
$D^S(c\phi,c\psi)=cD^S(\phi,\psi)$ for $c>0$, and $D^S(\phi,\psi)=0$
exactly when $S\phi=S\psi$. It can also be written in terms of the
responses alone. With the projected rate
\[
    I^S_\phi(w):=\min\{I_\phi(u):u\geq0,\,Su=w\},
\]
which is the
large-deviation rate of $SY/\lgn$ when
$Y_j\sim\mathrm{Poisson}(\phi_j\lgn)$, we have
$D^S(\phi,\psi)=\min_w\max\{I^S_\phi(w),I^S_\psi(w)\}$. When $S$ is the
identity, so that the questions ask about disjoint sets, $D^S$ is the
Chernoff--Hellinger divergence $\Dp$ of \citet{abbe_general_2015}. For
a general $S$, the constraint $Su=Su'$ is weaker than $u=u'$, and hence
$D^S\leq\Dp$.

For fixed $K,L$, we assume that the cell proportions $n_{j,a}/n$
converge to limits $\pi_{j,a}$, which determine the limiting sizes of
the query sets and their intersections relative to the population
(\Cref{subsec:setup-asymptotic-example}).

\begin{assumption}[Fixed tuple]
    \label[assumption]{ass:latent-degrees}
    The tuple $\prm_F:=(K,S,Q,\pi,c_0,F)$ does not depend on $n$:
    $K\geq2$, $Q\in\R^{K\times K}$ is symmetric with positive entries,
    $c_0\geq0$, the limiting joint cell proportions
    $\pi_{j,a}\geq0$, $j\in\{0,\dots,d\}$, $a\in[K]$, sum to one and give
    positive mass to every nonzero membership pattern represented in $S$
    and every community. The columns of $S$ enumerate, in a fixed order,
    precisely the nonzero membership patterns with positive limiting mass.
    The degree law $F$ is as in \Cref{def:sbm}. With
    $\varepsilon_n:=c_0\sqrt{\lgn/n}$,
    \begin{enumerate}[label=\textup{(L\arabic*)},leftmargin=2.4em,itemsep=0pt,topsep=2pt]
        \item\label{L1} The joint empirical distribution is supported on
        cells of positive limiting mass, and its cell counts satisfy
        $\abs{n_{j,a}-n\pi_{j,a}}\leq n\varepsilon_n$ for all $j,a$.
        Moreover, $B=Q_n\lgn/n$, with $Q_n$ symmetric, nonnegative and
        $\max_{a,b}\abs{(Q_n)_{ab}-Q_{ab}}\leq\varepsilon_n$.
        \item\label{L2} Given $(g,z)$, $\vartheta_1,\dots,\vartheta_n$ are
        independent with law $F$, and given $(g,z,\vartheta)$ the graph
        has the law $\mathbb P_{z,\vartheta}$ of \Cref{def:sbm}. The data
        are the counts $X$.
    \end{enumerate}
\end{assumption}

By \ref{L1}, the occupied cells are eventually precisely those with
positive limiting mass, so $d$ and $S$ stabilize even when individual
memberships vary with $n$. The assignments may be deterministic.
\Cref{thm:asymptotic-population} gives a model that satisfies the
assumption with high probability by sampling membership vectors and
community labels jointly and independently across respondents.

Under the assumption, $\lambda^\circ_a/\lgn\to\theta^\circ_a$, where the
\emph{limiting base profile} of community $a$ is
$\theta^\circ_a\in\R^d_{>0}$ with
$\theta^\circ_{ja}:=\mu_F\sum_c\pi_{j,c}Q_{ca}$. The threshold is
\begin{equation}
    \label{eq:DH}
    D_H:=\min\big\{D^S(s\theta^\circ_a,t\theta^\circ_c):a\neq c,\ s,t\in T_F\big\},
\end{equation}
where the two degree values range independently. A respondent of community
$a$ with degree parameter $s$ can be mistaken for a member of community $c$
with any degree parameter $t$ that occurs in $c$, since the degree
parameters are unobserved. Apart from its mean, which
enters through $\theta^\circ$, the degree law affects $D_H$ only through
its support.

\subsection{Mean response sets}\label{subsec:setup-separation}

The threshold $D_H$ measures how often a single respondent can be confused
with a member of another community in a known model. When the model is
unknown, the estimator must also learn from the population as a whole which
responses are typical of each community. Under
\Cref{ass:latent-degrees}, a respondent of community $a$ with degree
parameter $s$ has mean response $(s/\mu_F)\,m_a\lgn$ to first order,
where $m_a:=\mu_F S\theta^\circ_a\in\R^L_{\geq0}$ has entries
\begin{equation}
    \label{eq:mean-response}
    m_{la}=\mu_F^2\sum_{c\in[K]}\gamma_{l,c}\,Q_{ca},\qquad
    \gamma_{l,c}:=\sum_{j:\,s^j_l=1}\pi_{j,c}.
\end{equation}
Thus the mean response to question $l$ depends on the composition of
$G_l$ through $\gamma_{l,c}$, the limiting fraction of the population
belonging both to $G_l$ and to community $c$.

The \emph{mean response set} of community $a$ is
\[
    V_a:=\{(s/\mu_F)\,m_a:s\in T_F\},
\]
the compact set near which the normalized responses $x_i/\lgn$ of its members
concentrate. If $D_H>0$, the sets $V_1,\dots,V_K$ are pairwise disjoint,
because $D^S(\phi,\psi)=0$ exactly when $S\phi=S\psi$.

\subsection{An example of the asymptotic model}\label{subsec:setup-asymptotic-example}

Let $M_{il}=\one\{i\in G_l\}$. Draw the pairs $(M_i,z_i)$ independently
across respondents with $\mathbb P(z_i=a)=r_a>0$ and
$M_i\mid z_i=a\sim P_a$. We allow any distribution $P_a$ on
$\{0,1\}^L$ with marginal probabilities
\begin{equation}\label{eq:conditional-query-prob}
    q_{la}:=q_l+C_{la}/r_a\in[0,1],\qquad \sum_a C_{la}=0.
\end{equation}
Thus $C_{la}>0$ means that community $a$ is overrepresented in $G_l$.

Fix $K,L,Q,F$ as in \Cref{ass:latent-degrees} and generate the degree
parameters and graph as in \ref{L2} with $Q_n=Q$. Let $S$ list the
$d$ nonzero patterns of positive probability and put
$\pi_{j,a}=r_aP_a(M_i=s^j)$, including $s^0=0$.

\begin{theorem}\label{thm:asymptotic-population}
    Under this construction,
    \begin{enumerate}[label=\textup{(\roman*)},leftmargin=2.4em,itemsep=0pt,topsep=2pt]
        \item $\mathbb P(M_{il}=1)=q_l$ and
        $\operatorname{Cov}(M_{il},\one\{z_i=a\})=C_{la}$.
        \item For fixed $c_0>0$ and all sufficiently large $n$,
        \Cref{ass:latent-degrees} holds with probability at least
        $1-2K(d+1)n^{-2c_0^2}$ over the assignments.
        \item The joint proportions are $\gamma_{l,a}=q_lr_a+C_{la}$,
        so $(m_1,\dots,m_K)=\mu_F^2(qr^\top+C)Q$.
        \item Conditional on the cell counts, the joint law is the
        compatible prior of \Cref{def:settings} for the realized patterns.
    \end{enumerate}
\end{theorem}
See \Cref{subsec:proof-asymptotic-example} for the proof and a Gaussian
construction of $P_a$.

\section{Main results}\label{sec:results}

\subsection{Fixed numbers of communities and questions}\label{subsec:results-latent}

Let $\mcC$ be a nonempty class of tuples $\tau=(K,S,Q,\pi,c_0,F)$
satisfying \Cref{ass:latent-degrees} with common $K\geq2$ and $L\geq1$.
For each $\tau\in\mcC$, we require $d\geq1$ and the existence of assignments
satisfying \ref{L1} for infinitely many $n$. We write $D_H(\tau)$ for
\eqref{eq:DH} and $V(\tau)=(V_1,\dots,V_K)$ for the mean response sets.

We call $\mcC$ \emph{recoverable} if there exists a sequence of partition
estimators $(\psi_n)_{n\geq1}$ chosen for $\mcC$ such that, for every
fixed $\tau\in\mcC$, the estimates $\hat z=\psi_n(X,\omega)$ satisfy
\[
    \sup_{(g,z),Q_n:\,\text{\ref{L1} holds}}
    \mathbb P_{g,z}(\mcS(\hat z,z)^c)\longrightarrow0,
\]
where the probabilities are evaluated with $B=Q_n\lgn/n$ and the
degree law $F$ of the tuple $\tau$. We take the supremum over an empty
set to be zero.

Besides $D_H(\tau)\geq1$, recovery requires that the mean response sets can be
estimated consistently from the counts. We compare $K$-tuples of nonempty compact sets
without regard to order through
\[
    \Delta(V,W):=\min\Big\{1,\,\min_\sigma\max_{a\in[K]}
    \operatorname{dist}_{\rm H}(V_a,W_{\sigma(a)})\Big\},
\]
where $\sigma$ ranges over the permutations of $[K]$ and
$\operatorname{dist}_{\rm H}$ is the Hausdorff distance in the maximum norm.

A \emph{state} $\alpha$ at $n$ consists of a tuple $\tau_\alpha\in\mcC$,
an assignment and a matrix $Q_n$ satisfying \ref{L1}. For any finitely
supported prior on these states, let $X$ have the induced mixture law
and, conditional on $X$, draw $\alpha$ and $\beta$ independently from
the posterior.

The class satisfies \emph{condition~(J)} if there exist numbers
$e_n(\tau)\geq0$ tending to zero for each fixed $\tau\in\mcC$ such
that, for every $n$ and every such prior,
\[
    \bbe{\Delta\big(V(\tau_\alpha),V(\tau_\beta)\big)}
    \leq\bbe{e_n(\tau_\alpha)}.
\]
Both expectations include the draw of $X$, and the same $e_n$ must
satisfy the inequality for all priors, including those that assign
mass to states from different tuples.

By \Cref{prop:cl-likelihood}, this form of \eqref{eq:J} with normalized
weights is equivalent to the existence of a sequence of fits
$\widehat V_n(X)$ for $\mcC$ such that, for every fixed $\tau\in\mcC$,
$\Delta(\widehat V_n(X),V(\tau))$ converges to zero in probability
uniformly over the states with tuple $\tau$.

\begin{theorem}[Exact partition recovery from counts]
    \label{thm:latent-degrees}
    Let $\mcC$ be a class of tuples as above. Then
    \[
        \mcC\text{ is recoverable}\iff
        \left\{\begin{array}{@{}l@{}}
            D_H(\tau)\geq1\ \text{ for every }\tau\in\mcC,\\
            \mcC\text{ satisfies condition (J)}.
        \end{array}\right.
    \]
    The following bounds hold.
    \begin{enumerate}[label=\textup{(\alph*)},leftmargin=1.8em,itemsep=1pt,topsep=2pt]
    \item For each fixed tuple $\prm_F$ satisfying \Cref{ass:latent-degrees}, if
    $D_H<1$, there are $C$ and $n_0$, depending only on
    $\prm_F$, such that every estimator based on the ARD data and $K$
    satisfies, under the compatible prior,
    \[
        \mathbb P_{\mathrm{prior}}(\mcS(\hat z,z))\leq C\,n^{-(1-D_H)/4}\lgn\qquad(n\geq n_0),
    \]
    uniformly over admissible cell counts, connectivity perturbations and
    randomized estimators for the fixed tuple. In particular
    $\mathbb P_{\mathrm{prior}}(\mcS(\hat z,z))\to0$.
    \item If $D_H(\tau)\geq1$ for every $\tau\in\mcC$ and $\mcC$ satisfies
    condition~(J), there exists an estimator for $\mcC$ based on the ARD data and
    $K$ such that, for each fixed $\tau\in\mcC$ and every admissible
    fixed assignment $(g,z)$,
    \[
        \mathbb P_{g,z}(\mcS(\hat z,z)^c)\leq\epsilon^{\rm cal}_n+\epsilon^{\rm loc}_n
        +\frac C{\lgn}+\frac Cn\quad(n\geq n_0),
    \]
    uniformly over assignments and connectivity perturbations satisfying
    \ref{L1}, where $C$ and $n_0$ depend only on $\tau$ and
    for each fixed $\tau$,
    \[
        \epsilon^{\rm loc}_n=O((\lgn)^{-1/2}),\qquad
        \epsilon^{\rm cal}_n=O(e_n(\tau)+n^{-c})
    \]
    for some tuple-dependent constant $c>0$. The terms
    $\epsilon^{\rm cal}_n$ and $\epsilon^{\rm loc}_n$, defined in
    \eqref{eq:cl-cal} and \eqref{eq:cl-loc}, respectively bound the probability
    of inaccurate calibration and the contribution of rival degree values
    near divergence one.
    \end{enumerate}
    If the support of every degree law in $\mcC$ is a compact interval, which
    may be a single point, then $\mcC$ is recoverable if and only if
    $D_H(\tau)\geq1$ for every $\tau\in\mcC$. There exists an estimator, computed
    from $X$ and $K$ alone, that attains the bound in part~(b) for every such
    tuple with $D_H(\tau)\geq1$, with
    \[
        \epsilon^{\rm cal}_n=O\big((\lgn)^{L+2}e^{-c\sqrt{\lgn}}\big).
    \]
    Consequently,
    \[
        \mathbb P_{g,z}(\mcS(\hat z,z)^c)=O((\lgn)^{-1/2})
    \]
    uniformly over admissible assignments and connectivity perturbations.
\end{theorem}

The proof in \Cref{app:class} relates recovery to estimation of
the mean response sets in both directions. Given the correct
partition, we can estimate each set from the normalized counts
within the corresponding community. Conversely, sufficiently accurate
estimates of the sets yield an initial partition for the likelihood
procedure in \Cref{subsec:counts-overview}.

For a singleton class, (J) holds trivially. The interval case includes
point masses and allows recovery even with a single question in some
models (\Cref{ex:one-question}).

As a benchmark, take the balanced
$K$-community, or planted partition, model, with $F$ the point mass at
$1$, equal limiting community proportions, $Q_{kk}=a$ and $Q_{kk'}=b$ for
$k\neq k'$, so that $p=a\log n/n$ is the within-community edge
probability and $q=b\log n/n$ the between-community edge probability,
$a>b>0$. For the full graph, exact recovery is possible
if and only if $(\sqrt a-\sqrt b)^2\geq K$
\citep[Theorem~1]{abbe_general_arxiv_2015}.

\begin{example}[A planted-partition survey with mixed query sets]
\label{ex:planted-partition}
Let $L=K$, and let the hidden query sets $G_1,\dots,G_K$ partition
$[n]$, with $G_k$ of limiting size $1/K$, containing a fraction $1-\eta$
from community $k$ and $\eta/(K-1)$ from each other community,
$0\leq\eta\leq(K-1)/K$. Every respondent is asked about all $K$ sets,
but the correspondence between questions and communities is unknown.
Under \Cref{ass:latent-degrees}, as shown in
\Cref{subsec:surveys-planted},
\[
    D_H=(\sqrt A-\sqrt B)^2,
\]
where $A=\{b+(a-b)(1-\eta)\}/K$ and $B=\{b+(a-b)\eta/(K-1)\}/K$. At
$\eta=0$ this is $(\sqrt a-\sqrt b)^2/K$, giving the full-graph
threshold.
As $\eta$ increases, $A-B$ decreases and $D_H$ tends to zero.
For $K=2$ and $b=1$, exact recovery is possible if and only if
$\eta<1/2$ and
\[
    a\geq a_{\rm crit}(\eta):=
    \left(\frac{1+\sqrt{1+(1-2\eta)^2}}{1-2\eta}\right)^2.
\]
\end{example}

\begin{example}[Information loss from overlapping query sets]
\label{ex:overlapping-surveys}
Consider a stochastic block model with two communities, $Q_n=Q$,
within-community rate $30$ and between-community rate $6$. For $n$ a
multiple of $48$, divide the population into three equally sized groups
$R_1,R_2,R_3$ in which the respective proportions of members belonging
to community~1 are $13/16$, $3/4$ and $1/4$. The resulting normalized
mean contact counts across the three groups are
\[
    \phi_1=(8.5,8,4),\qquad \phi_2=(3.5,4,8).
\]

One survey asks about $R_1\cup R_2$ and $R_3$.
The normalized mean responses in the two communities are respectively
$(16.5,4)$ and $(7.5,8)$. Combining $R_1$ and $R_2$ reinforces the
difference between communities, since both groups have a majority of
members from community~1. The resulting divergence is $D_H\geq1.2188$.

If the questions instead refer to $R_1\cup R_3$ and $R_2\cup R_3$,
the second query set is balanced between communities and the first
is nearly so. The normalized mean responses are now $(12.5,12)$ and
$(11.5,12)$, which are distinct and hence give $D_H>0$.

Since a contact in $R_3$ contributes to both answers, the normalized
contact vectors $(8,8,4)$ and $(4,4,8)$ both project to $(12,12)$.
Evaluating the respective rates at these vectors gives $D_H<0.035$
by \Cref{def:projected}.

Thus, although the surveys cover the same population with the same
number of questions, \Cref{thm:latent-degrees} gives exact recovery
uniformly over admissible assignments for the disjoint survey and
vanishing success probability under the compatible prior for every
estimator in the overlapping survey.

Here the combination of groups with opposing community compositions
gives $D^S(\phi_1,\phi_2)<\Dp(\phi_1,\phi_2)$, although overlap can
also preserve divergence (\Cref{subsec:sim-distinct}). Asking about
all three groups separately gives $D_H\geq1.2319$
(\Cref{subsec:surveys-overlap}).
\end{example}

\subsection{Estimators that use only the counts}\label{subsec:counts-overview}

The estimator in \Cref{thm:latent-degrees}(b) starts from a consistent
fit of the mean response sets, whose existence under (J) follows from
\Cref{prop:cl-likelihood}. For interval supports and $D_H>0$, the
sets are disjoint segments or points. In this case we can use $X$ and
$K$ alone to fit $K$ nonempty compact connected sets whose union
approximates the centers of densely populated cubes of normalized
responses in Hausdorff distance.

Writing $b=\lgn$ and breaking ties by fixed rules, we proceed as follows.
\begin{enumerate}[label=Step~\arabic*.,leftmargin=0pt,itemindent=3.2em,itemsep=3pt,topsep=3pt]
\item Estimate the sets $V_a$ and assign each $x_i/b$ to its nearest
fitted set. Denote the initial groups by $C_a$.
\item Choose a group $C_{a_0}$ by a fixed rule. Within that group,
use the question with the largest sample mean to estimate the moments
of $\vartheta/\mu_F$ from factorial moments of the counts.
\item Combine these estimates with mixed moments within each $C_a$ to
estimate the occupied patterns $\widehat S$ and their intensities
$\widehat q_a$, where $q_a=\mu_F\theta^\circ_a$ and $m_a=Sq_a$.
\item Form the union $U_X$ of normalized degree supports compatible with the
estimated moments under \ref{F1} and satisfying, for every $s,t$ in the
same candidate support and every $a\ne c$,
\[
 D^{\widehat S}(s\widehat q_a,t\widehat q_c)\geq 1-1/b .
\]
\item Maximize the projected Poisson likelihood over communities and
feasible normalized degrees,
\[
    \widehat z_i\in\arg\max_{a\in[K]}\sup_{t\in U_X}
    P^{\widehat S}_{bt\widehat q_a}(x_i).
\]
Here $P^{\widehat S}_\phi$ is the mass function of $\widehat SY$ for independent
$Y_j\sim\Poi(\phi_j)$. Return the partition induced by $\widehat z$.
\end{enumerate}

By \Cref{prop:cl-upgrade}, if $\Delta(\widehat V_n(X),V(\tau))$
converges to zero in probability uniformly over the states of each
fixed tuple $\tau$, the resulting estimator recovers the partition
for every $\tau$ with $D_H(\tau)\geq1$. We give the full specification
in \Cref{subsec:counts-estimator} without claiming computational
efficiency.

\subsection{Degree supports with gaps}\label{subsec:results-examples}

The following examples illustrate how the grouping of typical
responses affects recovery when each community has two possible
degree values.

\begin{example}[Identical reports above divergence one]\label{ex:obstruction}
Give every respondent three independent fair bits $\xi_i,J_i,T_i$, ask one
question about the respondents with $\xi_i=0$, and put
$W_i:=16^{\xi_i}2^{J_i}4^{T_i}$. One model has communities $(\xi_i,J_i)$
and degree factors $4^{T_i}$, the other communities $(\xi_i,T_i)$ and degree
factors $2^{J_i}$. Their edge probabilities are respectively
\[
    C\frac{\lgn}nW_iW_j\qquad\text{and}\qquad C\frac{\lgn}nW_iW_j4^{\xi_i\xi_j}.
\]
Take $c_0=1$ in \ref{L1}. For a sufficiently large fixed $C$, both have
$D_H>1$. Before imposing \ref{L1}, coupling the edges makes the counts of the two models identical.
Conditioning each model separately on \ref{L1} changes its law by $o(1)$ in
total variation, and with probability tending to one the two target
partitions differ even after relabeling. Hence no estimator based on the
counts achieves exact recovery in both models, whereas the full graph
admits an estimator that does (\Cref{app:ident-obstruction}).
\end{example}

The two factorizations of $W_i$ into community and degree effects
therefore give a class that violates (J) despite $D_H>1$ in both models
(\Cref{thm:latent-degrees}).

\begin{example}[Two communities on one ray]\label{ex:shared-ray}
Let $K=3$, with two disjoint query sets of equal positive limiting size,
one inside community one and the other inside community two. Let $F$ be
uniform on $\{1,2\}$ and $Q$ proportional to the symmetric matrix with
rows $(1,3,1)$, $(3,9,2)$ and $(1,2,1)$.

In common units the conditional mean responses at the two degree
values are $(1,3),(2,6)$ for community one, $(3,9),(6,18)$ for community
two and $(1,2),(2,4)$ for community three.

Since only the third community contributes points to its ray, the
ratio of their lengths identifies the degree ratio and thus determines
a unique pairing of the remaining four points. As shown in
\Cref{app:ident-shared-ray}, knowledge of the number of degree levels
suffices here to estimate the response sets consistently and hence
to recover the partition when $D_H\geq1$.
\end{example}

\begin{figure*}[t]
\centering
\includegraphics[width=\linewidth]{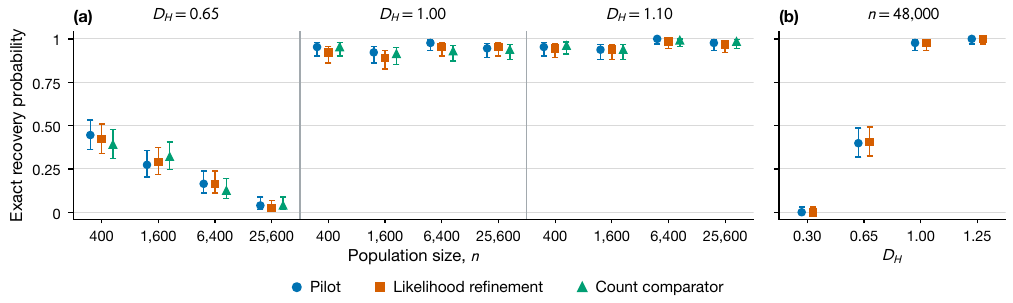}
\caption{Exact recovery from counts and $K$ over 128 graphs per setting,
with pointwise 95\% Wilson intervals. Panel (a) compares the direction
pilot, fitted mixture and coordinate comparator as $n$ varies at each
of three values of $D_H$. Panel (b) compares the two-level pilot and
its Poisson likelihood refinement at fixed $n$ for four unequally spaced
values of $D_H$. Symbols are offset for legibility.}
\label{fig:short-simulations}
\end{figure*}

\subsection{Growing numbers of communities or questions}\label{subsec:growing-overview}

The impossibility results in \Cref{subsec:results-growing} allow
$K=n^{o(1)}$, including $K=\lceil\log n\rceil$, under the additional
assumptions of \Cref{ass:growth}. The separate restriction
$d\log(2+U)=o(\lgn)$ relates the number of occupied nonzero membership
patterns to the largest expected contact count per pattern. For fixed
$L$ and $U=O(\lgn)$, it follows from $d\leq2^L-1$.

If the effective cost of a common integer response, accounting for
the mass of nearby degree values, is at most $(1-\varepsilon)\lgn$
for some fixed $\varepsilon>0$ and all sufficiently large $n$, then
$\mathbb P_{\mathrm{prior}}(\mcS(\hat z,z))\to0$ for every randomized
estimator based on the counts and $K$. The prior is uniform over
assignments with the prescribed cell counts at each $n$. We do not
establish a matching recovery result.

\FloatBarrier
\section{Partition recovery from simulated counts}
\label{sec:short-simulations}

We compare numerical procedures for exact recovery at finite sample
sizes in two designs for which projection preserves the minimum
divergence defining $D_H$. The procedures, detailed in
\Cref{app:sim-details}, do not implement the estimator of
\Cref{thm:latent-degrees}(b).

The first design has two equally sized communities and two query
sets, each with a majority from a different community. The degree
parameters follow a two-point law unknown to the procedures, and the
mean responses have distinct directions. We compare a direction pilot,
a fitted mixture and a coordinate comparator informed by the design.

At $D_H=0.65$, exact recovery declined with $n$ for each procedure, from
50--57 of 128 graphs at $n=400$ to 3--5 at $n=25{,}600$
(\Cref{fig:short-simulations}(a)). The decline is consistent with
\Cref{thm:latent-degrees}(a), although the bound is uninformative at these
sample sizes. For $D_H=1$ and $1.10$, the corresponding counts ranged
from 114 to 125 and from 120 to 128, respectively, with no clear trend
in $n$. These comparisons provide
little evidence of an improvement over the direction pilot.

In the second design, two of the three communities have proportional
mean responses. The two query sets each contain half the members of
one of these communities, with a different community represented in
each set. The pilot fits centers by $K$-means and uses the assumption
of two degree levels to pair the centers by least squares.

At $n=48{,}000$, likelihood refinement recovered the
partition in 0, 52, 125 and 128 of 128 graphs for $D_H=0.30,0.65,1$ and
$1.25$, respectively, compared
with 0, 51, 125 and 128 for the pilot alone (panel (b)). Since $n$ is fixed
in this design, the comparison gives no indication of how the
recovery probabilities vary with sample size.

\FloatBarrier
\section{Conclusion}\label{sec:discussion}

For fixed $K$ and $L$, a class of models is recoverable if and only
if $D_H\geq1$ throughout the class and the mean response sets can be
estimated consistently up to permutation over the class. When degree
supports have gaps, it remains to characterize condition~(J) directly
in terms of $(S,Q,\pi,c_0,F)$. For connected supports, a separate
question is whether a computationally efficient procedure such as
spectral clustering of the counts can attain the threshold, including
equality.

\bibliographystyle{plainnat}
\bibliography{refs}

\clearpage
\appendix
\section{Proof of the general recovery theorem}\label{app:class}

This appendix proves \Cref{thm:latent-degrees}. The proof passes through
functions of $X$ that estimate the mean response sets, which we call
\emph{fits}, and establishes the following implications for a class $\mcC$.
\begin{enumerate}[label=\textup{\arabic*.},leftmargin=1.8em,itemsep=1pt,topsep=2pt]
\item A fit that is consistent over $\mcC$ exists if and only if $\mcC$
satisfies condition~(J). This holds without any bound on $D_H$
(\Cref{prop:cl-likelihood}).
\item If $\mcC$ is recoverable, then $D_H(\tau)\geq1$ for every $\tau\in\mcC$ by
the lower bound in part~(a). The responses in each group of a correct partition
then determine a consistent fit, and condition~(J) follows from the first
implication (\Cref{subsec:cl-necessity}).
\item If $D_H(\tau)\geq1$ for every $\tau\in\mcC$ and condition~(J) holds, the
first implication supplies a consistent fit. The estimator of
\Cref{subsec:counts-estimator} with this fit satisfies the bound in part~(b)
and recovers the partition (\Cref{prop:cl-upgrade}).
\item If every degree law has interval support, the estimation procedure in
\Cref{subsec:counts-overview} using compact connected sets is consistent
whenever the mean response sets are pairwise disjoint. The threshold alone
then decides recovery (\Cref{cor:connected}).
\end{enumerate}
The second and third implications give the characterization of recoverable
classes. The lower bound in part~(a) is proved
in \Cref{subsec:lat-lower}, and \Cref{prop:recovery-bound} bounds the error of
the estimator for an arbitrary fit. Their proofs use no result of this appendix.
\Cref{subsec:cl-pairs} gives a way to examine condition~(J) by comparing mixtures
of response laws.

We put $b:=\lgn$ and $b_0:=\max\{1,b\}$. The normalized degree parameter
$s_i:=\vartheta_i/\mu_F$ has law $\bar F$ with support $\bar T:=T_F/\mu_F$, so
that $V_a=\{sm_a:s\in\bar T\}$, and $m_a=Sq_a$ with $q_a:=\mu_F\theta^\circ_a$.
Distances in $\R^L$ use the maximum norm.

\subsection{States and randomization}\label{subsec:cl-statement}

For a state $\alpha$ at $n$, let $p_\alpha(x)$ be the probability that the matrix
$X$ of counts equals $x$, where the probability is over the degree parameters and
the graph. The matrix $X$ takes values in the finite set $\mathcal X_n$ of
$L\times n$ matrices with entries in $\{0,\dots,n-1\}$. If the edge
probabilities $\vartheta_i\vartheta_jB_{z_iz_j}$ of a state do not all lie in
$[0,1]$ almost surely, the state has no graph law, and we let $p_\alpha$ be the
point mass at the zero matrix. For a fixed tuple this occurs for at most
finitely many $n$, and \Cref{lem:cl-finite} shows that the choice made for these
$n$ does not affect the results. We write $\mathbb P_\alpha$ and
$\mathbb E_\alpha$ for probabilities and expectations when $X$ has law
$p_\alpha$, including the estimator's independent randomization where
applicable. For a state $\alpha$ with a valid graph law, these coincide
with $\mathbb P_{g,z}$ and $\mathbb E_{g,z}$ on events and random
variables determined by $X$ and the estimator randomization, using
the assignment, connectivity matrix and degree law of $\alpha$.
In a probability $\mathbb P_\alpha(\mcS(\hat z,z)^c)$, the vector $z$
is the community assignment of $\alpha$. With this notation, an estimator
recovers the partition for every tuple in $\mcC$ if
\[
    \sup_{\alpha:\,\tau_\alpha=\tau}
    \mathbb P_\alpha\big(\mcS(\hat z,z)^c\big)\longrightarrow0
    \qquad\text{for each fixed }\tau\in\mcC ,
\]
where the supremum is over the states at $n$ with tuple $\tau$ and a supremum
over an empty set is zero.

A randomized estimator is a sequence of probability kernels $\kappa_n$ from
$\mathcal X_n$ to $[K]^n$, and it draws $\hat z$ from $\kappa_n(\cdot\mid x)$ when
$X=x$. Randomization does not enlarge the collection of recoverable classes.

\begin{lemma}[Deterministic estimators suffice]\label[lemma]{lem:cl-random}
For every estimator there is a deterministic estimator whose error probability
$\mathbb P_\alpha(\mcS(\hat z,z)^c)$ is at most twice as large in every state
$\alpha$.
\end{lemma}

\begin{proof}
Group the vectors in $[K]^n$ that agree up to a permutation of $[K]$. Given
$X=x$, let the deterministic estimator return a fixed representative of a
group with the largest probability under $\kappa_n(\cdot\mid x)$, with ties
broken by a fixed rule. If this group does not contain $z$, the group of $z$
has probability at most $\tfrac12$, since a different group is at least as
likely. The original estimator then errs with conditional probability at least
$\tfrac12$. The error indicator of the deterministic estimator is therefore at
most twice the conditional error probability of the original one at every $x$.
Averaging over $p_\alpha$ proves the claim.
\end{proof}

\subsection{Condition (J) and consistent fits}\label{subsec:cl-likelihood}

The function $\Delta$ is symmetric. It satisfies the triangle inequality, because
permutations can be composed and $\operatorname{dist}_{\rm H}$ is a metric. If
$\Delta(V,W)\leq e$ for some $e<1$, there is a permutation $\sigma$ with
$\operatorname{dist}_{\rm H}(V_a,W_{\sigma(a)})\leq e$ for all $a$. We write
$\Delta_{\alpha\beta}:=\Delta(V(\tau_\alpha),V(\tau_\beta))$ for two states
$\alpha$ and $\beta$.

For the proofs we write condition~(J) with unnormalized weights in place of a
prior. It requires that, for every $n$, every finite family $\mathcal J$ of
states at $n$ and all weights $\lambda_\alpha\geq0$, $\alpha\in\mathcal J$,
\begin{equation}\label{eq:J}
    \sum_{x\in\mathcal X_n}
    \frac{\sum_{\alpha,\beta\in\mathcal J}
    \lambda_\alpha p_\alpha(x)\,\lambda_\beta p_\beta(x)\,
    \Delta_{\alpha\beta}}
    {\sum_{\alpha\in\mathcal J}\lambda_\alpha p_\alpha(x)}
    \ \leq\ \sum_{\alpha\in\mathcal J}\lambda_\alpha\,e_n(\tau_\alpha),
\end{equation}
where terms with zero denominator are zero. When the weights sum to one, they
form a prior on $\mathcal J$, and the left side is the expected value of $\Delta$
between the mean response sets of two independent draws from the posterior given
$X$. This is the condition stated in \Cref{subsec:results-latent}. Both sides of
\eqref{eq:J} are multiplied by the same factor when all weights are, and both
vanish when all weights are zero, so the two forms are equivalent with the same
numbers $e_n(\tau)$. Condition~(J) therefore says that, under every finite prior,
the counts leave little uncertainty about the mean response sets. Uncertainty
about the assignment, or about parameters that do not change these sets, does not
enter.

\begin{definition}[Consistent estimation of the mean response sets]
\label[definition]{def:cl-estimable}
A fit $\widehat V=\widehat V(X)$ is a deterministic function of $X$, one for each
$n$, whose values are $K$-tuples of nonempty compact subsets of $\R^L$. It is
\emph{consistent over} $\mcC$ if, for each fixed $\tau\in\mcC$,
\begin{equation}\label{eq:cl-risk}
    r_n(\tau):=\sup_{\alpha:\,\tau_\alpha=\tau}
    \mathbb E_\alpha\,\Delta\big(\widehat V,V(\tau)\big)\longrightarrow0 .
\end{equation}
The mean response sets are \emph{consistently estimable} over $\mcC$ if such a
fit exists.
\end{definition}

Since $0\leq\Delta\leq1$, every state $\alpha$ with tuple $\tau$ and every
$\epsilon>0$ satisfy
\[
    \epsilon\,\mathbb P_\alpha\big(\Delta(\widehat V,V(\tau))>\epsilon\big)
    \leq\mathbb E_\alpha\,\Delta(\widehat V,V(\tau))
    \leq\epsilon+\mathbb P_\alpha\big(\Delta(\widehat V,V(\tau))>\epsilon\big).
\]
Hence $r_n(\tau)\to0$ if and only if, for every $\epsilon>0$, the probability
that $\Delta(\widehat V,V(\tau))$ exceeds $\epsilon$ tends to zero uniformly
over the states with tuple $\tau$.

\begin{proposition}[Condition (J) and consistent estimation]
\label[proposition]{prop:cl-likelihood}
The mean response sets are consistently estimable over $\mcC$ if and only if
$\mcC$ satisfies condition~(J). No bound on $D_H$ is required. More precisely,
the following statements hold.
\begin{enumerate}[label=\textup{(\roman*)},leftmargin=2em,itemsep=1pt,topsep=2pt]
\item If a fit $\widehat V$ has the risks $r_n(\tau)$ in \eqref{eq:cl-risk}, then
\eqref{eq:J} holds with $e_n(\tau)=2r_n(\tau)$.
\item If \eqref{eq:J} holds with the numbers $e_n(\tau)$, there is a fit
$\widehat V$ with $r_n(\tau)\leq2e_n(\tau)+1/(n+1)$ for all $n$ and all
$\tau\in\mcC$.
\end{enumerate}
\end{proposition}

The equivalence follows from (i) and (ii), since $2r_n(\tau)\to0$ in (i) and
$2e_n(\tau)+1/(n+1)\to0$ in (ii) for each fixed $\tau$. The proof uses only that
$X$ takes finitely many values for each $n$. Fix $n$, and let $\mathcal I_n$ be
the set of all states at $n$, which may be infinite. A \emph{radius function} is a
map $f:\mathcal X_n\times\mathcal I_n\to[0,1]$ such that
\begin{equation}\label{eq:cl-radius}
    f(x,\alpha)+f(x,\beta)\geq\Delta_{\alpha\beta}
    \qquad\text{for all }x\in\mathcal X_n,\ \alpha,\beta\in\mathcal I_n .
\end{equation}
We think of $f(x,\alpha)$ as the error in state $\alpha$ when $x$ is observed,
and put $R_\alpha(f):=\sum_xp_\alpha(x)f(x,\alpha)$. A fit gives a radius
function, which proves (i). For (ii) we construct a radius function from
\eqref{eq:J} and turn it into a fit.

\begin{proof}[Proof of \Cref{prop:cl-likelihood}\textup{(i)}]
Let $f(x,\alpha):=\Delta(\widehat V(x),V(\tau_\alpha))$. The triangle
inequality for $\Delta$ gives \eqref{eq:cl-radius}, and
$R_\alpha(f)\leq r_n(\tau_\alpha)$. Let $\mathcal J$ be a finite family of
states with weights $\lambda_\alpha\geq0$. Fix $x$, and put
$a_\alpha:=\lambda_\alpha p_\alpha(x)$ and
$\mathsf A:=\sum_{\alpha\in\mathcal J}a_\alpha$. By \eqref{eq:cl-radius},
\[
    \sum_{\alpha,\beta\in\mathcal J}a_\alpha a_\beta\Delta_{\alpha\beta}
    \leq\sum_{\alpha,\beta\in\mathcal J}a_\alpha a_\beta
    \big(f(x,\alpha)+f(x,\beta)\big)
    =2\mathsf A\sum_{\alpha\in\mathcal J}a_\alpha f(x,\alpha).
\]
We divide by $\mathsf A$ when $\mathsf A>0$ and sum over $x$. The left side of
\eqref{eq:J} is then at most
$2\sum_{\alpha\in\mathcal J}\lambda_\alpha R_\alpha(f)
\leq\sum_{\alpha\in\mathcal J}\lambda_\alpha\,2r_n(\tau_\alpha)$.
\end{proof}

\begin{proof}[Proof of \Cref{prop:cl-likelihood}\textup{(ii)}]
Write $e_\alpha:=e_n(\tau_\alpha)$. If $\mathcal I_n$ is empty, any
$\widehat V$ serves. Otherwise we find one radius function $f$ with
$R_\alpha(f)\leq e_\alpha$ for all $\alpha\in\mathcal I_n$, first for a
weighted average of finitely many states, then for finitely many states at
once, and then for all of them.

Let $\mathcal J\subseteq\mathcal I_n$ be finite and nonempty, and let
$\lambda_\alpha\geq0$ for $\alpha\in\mathcal J$. With
$a_\beta=\lambda_\beta p_\beta(x)$ and
$\mathsf A=\sum_{\beta\in\mathcal J}a_\beta$, which depend on $x$, define for
every $\alpha\in\mathcal I_n$
\[
    f(x,\alpha):=\frac1{\mathsf A}\sum_{\beta\in\mathcal J}
    a_\beta\Delta_{\alpha\beta}\quad\text{if }\mathsf A>0,
    \qquad f(x,\alpha):=1\quad\text{if }\mathsf A=0 .
\]
The values of $f$ lie in $[0,1]$. If $\mathsf A>0$, the triangle inequality
gives
\[
    f(x,\alpha)+f(x,\beta)=\frac1{\mathsf A}\sum_{\gamma\in\mathcal J}
    a_\gamma(\Delta_{\alpha\gamma}+\Delta_{\gamma\beta})
    \geq\Delta_{\alpha\beta},
\]
and if $\mathsf A=0$ the sum is two. Hence $f$ is a radius function. Since
$\sum_{\alpha\in\mathcal J}a_\alpha f(x,\alpha)$ is the summand of
\eqref{eq:J} at $x$, condition~(J) gives
\begin{equation}\label{eq:cl-weighted}
    \sum_{\alpha\in\mathcal J}\lambda_\alpha\big(R_\alpha(f)-e_\alpha\big)\leq0 .
\end{equation}

We now remove the weights. Let $\mathcal F$ be the set of radius functions,
with the product topology of $[0,1]^{\mathcal X_n\times\mathcal I_n}$. It is
convex. It is closed, because each constraint in \eqref{eq:cl-radius} involves
at most two coordinates, and it is therefore compact by Tychonoff's theorem.
Each $R_\alpha$ is a finite sum of coordinates with fixed coefficients, so it
is continuous and affine on $\mathcal F$. For a finite nonempty
$\mathcal J\subseteq\mathcal I_n$, the set
\[
    \mathcal K:=\big\{(R_\alpha(f)-e_\alpha)_{\alpha\in\mathcal J}+u:\
    f\in\mathcal F,\ u\in[0,\infty)^{\mathcal J}\big\}
\]
is the sum of a compact convex set and a closed convex set, so it is closed
and convex. Suppose that $0\notin\mathcal K$. By strict separation there are
$\lambda\in\R^{\mathcal J}$ and $c>0$ with
$\sum_{\alpha\in\mathcal J}\lambda_\alpha t_\alpha\geq c$ for all
$t\in\mathcal K$. Every $\lambda_\alpha$ is nonnegative, because the
coordinates of $u$ can be arbitrarily large. With $u=0$ we obtain
$\sum_{\alpha\in\mathcal J}\lambda_\alpha(R_\alpha(f)-e_\alpha)\geq c>0$ for
every $f\in\mathcal F$. This contradicts \eqref{eq:cl-weighted} for the radius
function constructed above from these weights. Hence $0\in\mathcal K$, and some
$f\in\mathcal F$ has $R_\alpha(f)\leq e_\alpha$ for all $\alpha\in\mathcal J$.

The sets $\{f\in\mathcal F:R_\alpha(f)\leq e_\alpha\}$,
$\alpha\in\mathcal I_n$, are closed subsets of the compact set $\mathcal F$,
and we have shown that any finitely many of them have a common point. All of
them therefore have a common point, which is a radius function $f$ with
$R_\alpha(f)\leq e_\alpha$ for every $\alpha\in\mathcal I_n$.

It remains to define the estimator. For each $x$ choose a state $\alpha(x)$
with $f(x,\alpha(x))\leq\inf_{\beta\in\mathcal I_n}f(x,\beta)+1/(n+1)$, and let
$\widehat V(x):=V(\tau_{\alpha(x)})$. The choice uses only $x$ and the fixed
function $f$. For every state $\alpha$, \eqref{eq:cl-radius} yields
\[
    \Delta\big(\widehat V(x),V(\tau_\alpha)\big)
    \leq f(x,\alpha(x))+f(x,\alpha)\leq2f(x,\alpha)+\frac1{n+1}.
\]
Taking the expectation in state $\alpha$ gives
$\mathbb E_\alpha\Delta(\widehat V,V(\tau_\alpha))
\leq2R_\alpha(f)+1/(n+1)\leq2e_n(\tau_\alpha)+1/(n+1)$. The bound depends on
$\alpha$ only through $\tau_\alpha$, so it holds for $r_n(\tau_\alpha)$.
\end{proof}

The proof shows why condition~(J) is stated for mixtures. A bound for pairs of
states controls one rival at a time. An estimator must choose among all states at
once, and different values of $X$ may leave different rivals in play. The
separating vector $\lambda$ can be any nonnegative weights on any finite set of
states, and \eqref{eq:J} supplies the bound needed for each of them. This applies
even when $\mcC$ contains two tuples, because each tuple comes with many
assignments and the estimator is told none of them.

The states at small $n$ depend on conventions, namely on how states without a
graph law are treated and on whether \ref{L1} requires $Q_n$ to be nonnegative.
The numbers $n$ concerned differ between tuples, so they need not be bounded
over $\mcC$. The next lemma shows that this does not matter.

\begin{lemma}[Finitely many exceptions for each tuple]
\label[lemma]{lem:cl-finite}
Suppose that, for each $\tau\in\mcC$, the states with tuple $\tau$ and their
laws on $\mathcal X_n$ are changed for finitely many $n$, where states may be
added or removed. Then recoverability of $\mcC$, consistent estimability of the
mean response sets and condition~(J) each hold after the change if and only if
they hold before it. In particular, the following changes are of this kind.
\begin{enumerate}[label=\textup{(\roman*)},leftmargin=2em,itemsep=1pt,topsep=2pt]
\item States without a graph law are removed, or are given other laws on
$\mathcal X_n$.
\item The matrices $Q_n$ in \ref{L1} may be any symmetric matrices with
$\max_{a,b}\abs{(Q_n)_{ab}-Q_{ab}}\leq\varepsilon_n$, with some law on
$\mathcal X_n$ assigned to each state without a graph law.
\end{enumerate}
\end{lemma}

\begin{proof}
For each fixed $\tau$, the suprema over the states
with tuple $\tau$ in the definition of recoverability and in
\eqref{eq:cl-risk} are unchanged for all large $n$. The same estimators and the
same functions $\widehat V$ therefore satisfy these definitions before and after
the change. The proof of
\Cref{prop:cl-likelihood} uses only that the states have laws on the finite set
$\mathcal X_n$, so condition~(J) is equivalent to consistent estimability in
both cases, and it is unaffected as well. For (i) and (ii), fix $\tau$. The
entries of $Q$ are positive, $\varepsilon_n\to0$ and $F$ has bounded support.
Hence there is $n_0(\tau)$ such that, for $n\geq n_0(\tau)$, every symmetric
matrix within $\varepsilon_n$ of $Q$ has positive entries and all edge
probabilities lie in $[0,1]$. The states with tuple $\tau$ and their laws then
agree under all these conventions.
\end{proof}

The numbers $e_n(\tau)$ in \eqref{eq:J} may differ between conventions, but
their existence does not. The assumption that \ref{L1} can be satisfied for
infinitely many $n$ is also unaffected. It is needed for the lower bound, since
a tuple without states for large $n$ would satisfy the definition of recovery
trivially, whatever its value of $D_H$.

\subsection{Necessity of the two conditions}\label{subsec:cl-necessity}

Suppose that $\mcC$ is recoverable. We show first that $D_H(\tau)\geq1$ for every
$\tau\in\mcC$, and then that $\mcC$ satisfies condition~(J).

\paragraph{The threshold.}
Suppose that $D_H(\tau)<1$ for some $\tau\in\mcC$. By
\Cref{thm:latent-degrees}(a),
\[
    \mathbb P_{\mathrm{prior}}(\mcS(\hat z,z))
    \leq Cn^{-(1-D_H(\tau))/4}\lgn
    \qquad(n\geq n_0),
\]
uniformly over the cell counts and matrices $Q_n$ allowed by \ref{L1}.
Condition \ref{L1} restricts the assignment only through its cell counts,
so every assignment in the support of this prior belongs to a state with
tuple $\tau$. Averaging over these assignments gives
\[
    \sup_{\alpha:\,\tau_\alpha=\tau}
    \mathbb P_\alpha(\mcS(\hat z,z)^c)
    \geq 1-\mathbb P_{\mathrm{prior}}(\mcS(\hat z,z))
    \geq 1-Cn^{-(1-D_H(\tau))/4}\lgn.
\]
Since \ref{L1} can be satisfied for infinitely many $n$, the supremum
on the left does not tend to zero. This contradicts recoverability. By
\Cref{prop:finite-converse}, the argument also applies to estimators that are
given $S$, $B$, $F$ and the cell counts.

\paragraph{Condition (J).}
We now have $D_H(\tau)\geq1$ for every $\tau\in\mcC$, so the sets
$V_1,\dots,V_K$ of each tuple are pairwise disjoint. By \Cref{prop:cl-likelihood}
it suffices to construct a consistent fit, and we do so from a correct partition.
Fix $\tau\in\mcC$. All limits below are uniform over the states with tuple
$\tau$. Let $h_V>0$ be the smallest distance between points of two different sets
$V_a$ and $V_c$.

The retained centers of \Cref{subsec:counts-estimator} are the centers of the
cubes of side $\varrho_n=b_0^{-1/4}$ that contain at least
$\tau_n=\lceil n/b_0^{L+2}\rceil$ of the points $x_i/b$. We apply the same rule
within each group of a partition. For a label vector $\zeta\in[K]^n$, let
$E_a(X,\zeta)$ be the set of centers of the cubes that contain $x_i/b$ for at
least $\tau_n$ respondents with $\zeta_i=a$, and let $E_a(X,\zeta):=\{0\}$ if
there is no such cube or if $n=1$.

Let $\hat z$ be an estimator that recovers the partition for every tuple in
$\mcC$. By \Cref{lem:cl-random} we may take it deterministic. Put
$\widehat V_a:=E_a(X,\hat z(X))$, which is one function of $X$ for the whole
class. On the event $\mcS(\hat z,z)$ some permutation $\sigma$ satisfies
$\sigma\circ\hat z(X)=z$. By \Cref{lem:ad-cloud}(ii), which applies because
$h_V>0$ and covers all correct label vectors at once, each $\widehat V_a$ is then
close to $V_{\sigma(a)}$. Hence, for $0<\gamma<1$ and every state $\alpha$
with tuple $\tau$,
\[
    \mathbb P_\alpha\big(\Delta(\widehat V,V(\tau))>\gamma\big)
    \leq\mathbb P_\alpha\big(\mcS(\hat z,z)^c\big)+o(1)\longrightarrow0
\]
uniformly. The fit $\widehat V$ is therefore consistent over $\mcC$, and
condition~(J) holds by \Cref{prop:cl-likelihood}. The labels and the cubes are
computed from the same counts. No independence is needed, because the event in the
lemma does not depend on the label vector.

\subsection{Sufficiency and the error bound}\label{subsec:cl-sufficiency}

With a given fit, the output $\hat z$ of the estimator of
\Cref{subsec:counts-estimator} is a function of $X$, and it is the same function
for all $\tau\in\mcC$. We define the two error terms in
\Cref{thm:latent-degrees}(b) for an arbitrary fit. For each $\tau\in\mcC$ let
$\mathcal G_n$ be the calibration event of \Cref{subsec:ad-calibration} for this
fit, with the constants \eqref{eq:ad-constants} of the tuple $\tau$. Let $E_n$ be
the mesh of rival scales in \eqref{eq:ad-packing}, which depends on the fit, on
$\tau$ and on $n$, and is the same for all states with tuple $\tau$. With
$H_n:=1-2/b$, $D_{ac}(s,t):=D^S(sq_a,tq_c)$ and the constant $C_1$ of
\Cref{prop:recovery-bound}, put
\begin{align}
    \epsilon^{\rm cal}_n(\tau)&:=\sup_{\alpha:\,\tau_\alpha=\tau}
    \mathbb P_\alpha(\mathcal G_n^c),\label{eq:cl-cal}\\
    \epsilon^{\rm loc}_n(\tau)&:=\frac{Ke^{2d+2}C_1}{\sqrt b}
    \sum_{a\neq c}\sum_{t\in E_n}
    \int e^{-b(D_{ac}(s,t)-H_n)_+}\,d\bar F(s).\label{eq:cl-loc}
\end{align}
The first term is the largest probability that the quantities fitted by the
estimator are inaccurate. The second bounds the contribution of rival degree
values at which the divergence is close to one.

\begin{proposition}[Recovery from a consistent fit]
\label[proposition]{prop:cl-upgrade}
Let $D_H(\tau)\geq1$ for every $\tau\in\mcC$, where equality is allowed.
\begin{enumerate}[label=\textup{(\roman*)},leftmargin=2em,itemsep=1pt,topsep=2pt]
\item For every fit, consistent or not, and each $\tau\in\mcC$, the estimator
satisfies the bound displayed in \Cref{thm:latent-degrees}(b) with the terms
\eqref{eq:cl-cal} and \eqref{eq:cl-loc}, uniformly over the states with tuple
$\tau$. The constants $C$ and $n_0$ depend only on $\tau$ and are common to all
fits. Moreover $\epsilon^{\rm loc}_n(\tau)=O((\lgn)^{-1/2})$, uniformly over all fits.
\item If the fit is consistent over $\mcC$, then
$\epsilon^{\rm cal}_n(\tau)\to0$ for each $\tau\in\mcC$. Consequently $\hat z$
recovers the partition for every tuple in $\mcC$.
\end{enumerate}
\end{proposition}

\begin{proof}
Apply \Cref{prop:recovery-bound} to each $\tau\in\mcC$. The summed
inequality \eqref{eq:ad-summed} from its proof holds for every fit. Its last term
is $\epsilon^{\rm loc}_n(\tau)$, and
$\mathbb P_\alpha(\mathcal G_n^c)\leq\epsilon^{\rm cal}_n(\tau)$ for every state
$\alpha$ with tuple $\tau$. This gives the bound in (i) with
\[
    C:=\max\Big\{\frac{64\,e^{2d+2}C_1C_FK^2(K-1)}{c^2},\ 2K(d+1)+K\Big\},
\]
where $c$ is the constant of \Cref{lem:adaptive-penalty} and $C_F$ that of
\eqref{eq:ad-packing}. All these constants, and $n_0$, are determined by $\tau$
and by \eqref{eq:ad-constants}, which depends only on $\tau$. The proposition also
gives $\epsilon^{\rm loc}_n(\tau)=O((\lgn)^{-1/2})$ uniformly over all fits.

For (ii), \eqref{eq:cl-risk} implies that, for every $\mathsf e\in(0,1)$, the
probability that $\Delta(\widehat V,V(\tau))\leq\mathsf e$ tends to one uniformly
over the states with tuple $\tau$. On this event some permutation $\sigma$ has
$\operatorname{dist}_{\rm H}(\widehat V_a,V_{\sigma(a)})\leq\mathsf e$ for all
$a$. The fit is therefore consistent for the tuple $\tau$ in the sense of
\eqref{eq:ad-fit}, and \Cref{lem:adaptive-calibration} gives
$\epsilon^{\rm cal}_n(\tau)\to0$. All terms of the bound then tend to zero.
\end{proof}

Consistency without a rate is sufficient, although the later steps of the
estimator need errors that are polynomially small in $n$. The fitted sets are
used only to choose between mean response sets at distance at least $h_V>0$ from
each other. Once their error is below a fixed constant, a respondent can be
misplaced only if its response deviates from its mean by order $\lgn$, which has
polynomially small probability (\Cref{lem:ad-pilot}).

Suppose now that $D_H(\tau)\geq1$ for every $\tau\in\mcC$ and that $\mcC$
satisfies condition~(J). \Cref{prop:cl-likelihood} supplies a fit that is
consistent over $\mcC$, and \Cref{prop:cl-upgrade} applies to it. This proves
\Cref{thm:latent-degrees}(b) and shows that $\mcC$ is recoverable. Together with
\Cref{subsec:cl-necessity}, it proves the characterization of recoverable
classes. It also shows that, when $D_H(\tau)\geq1$ for every $\tau\in\mcC$,
the class is recoverable if and only if its mean response sets are consistently
estimable.

\subsection{Degree laws with connected support}\label{subsec:cl-connected}

It remains to prove the statement of \Cref{thm:latent-degrees} for degree laws
whose supports are intervals.

\begin{corollary}[Connected degree support]\label[corollary]{cor:connected}
Let the support of every degree law in $\mcC$ be a compact interval, which may be
a single point.
\begin{enumerate}[label=\textup{(\roman*)},leftmargin=2em,itemsep=1pt,topsep=2pt]
\item If the sets $V_1,\dots,V_K$ are pairwise disjoint for every
$\tau\in\mcC$, the estimates of these sets by compact connected sets in
\Cref{subsec:counts-estimator} are consistent over $\mcC$, and condition~(J) holds.
\item If $D_H(\tau)\geq1$ for every $\tau\in\mcC$, the resulting partition
estimator satisfies the bound in \Cref{thm:latent-degrees}(b) with
$\epsilon^{\rm cal}_n(\tau)=O((\lgn)^{L+2}e^{-c\sqrt{\lgn}})$
for some tuple-dependent $c>0$, and has recovery error
$O((\lgn)^{-1/2})$ uniformly over the states with each fixed tuple.
\end{enumerate}
\end{corollary}

The interval may differ between tuples and is unknown to the estimator. The
estimator in (ii) uses only $X$ and $K$ and does not depend on $\mcC$. We may
therefore take $\mcC$ to be the class of all tuples with given $K$ and $L$, with
interval degree support and with $D_H\geq1$. Thus, there exists an estimator
that recovers the partition throughout this class. The corollary places no condition on the directions of the vectors $m_a$,
and it includes the case $L=1$ of a single question.

\begin{proof}
To prove (i), fix $\tau\in\mcC$ and put $\mathcal V:=\bigcup_aV_a$. The sets $V_a$
are compact and disjoint, so $h_V>0$. By \Cref{lem:ad-cloud}, which uses no bound
on $D_H$, the set $\widehat{\mathcal C}$ of retained centers satisfies
$\operatorname{dist}_{\rm H}(\widehat{\mathcal C},\mathcal V)\to0$ in probability,
uniformly over the states with tuple $\tau$. Since $\bar T$ is an interval, each
$V_a=\{sm_a:s\in\bar T\}$ is a segment or a point, so $(V_1,\dots,V_K)$ is one of
the tuples of connected sets over which $\widehat V$ is chosen.
The triangle inequality gives
\[
    \operatorname{dist}_{\rm H}\Big(\bigcup_a\widehat V_a,\mathcal V\Big)
    \leq2\operatorname{dist}_{\rm H}\big(\widehat{\mathcal C},\mathcal V\big)
    +\frac1{n+1}.
\]
Let $0<r\leq h_V/2$ with $r<1$. With probability tending to one the left side
is less than $r$, and we suppose that this holds.

Let $U_c$ be the set of points at distance less than $r$ from $V_c$. The sets
$U_1,\dots,U_K$ are open, and they are pairwise disjoint because $2r\leq h_V$.
They cover $\bigcup_a\widehat V_a$. Each $\widehat V_a$ is connected and
nonempty, so it lies in exactly one of them, which we call $U_{\sigma(a)}$. Now
let $v\in V_c$. Some $\widehat V_a$ contains a point at distance less than $r$
from $v$. This point lies in $U_c$, so $\sigma(a)=c$. Hence $\sigma$ is
surjective, and it is therefore a permutation of $[K]$. Since no other fitted
set lies in $U_{\sigma(a)}$, every point of $V_{\sigma(a)}$ is within $r$ of
$\widehat V_a$. Conversely, every point of $\widehat V_a$ is within $r$ of
$V_{\sigma(a)}$. We obtain $\Delta(\widehat V,V(\tau))\leq r$ with probability
tending to one. Since $r$ can be arbitrarily small, $\widehat V$ is
consistent over $\mcC$, and condition~(J) holds by \Cref{prop:cl-likelihood}.

For (ii), $D_H(\tau)\geq1$ implies that the sets $V_a$ are pairwise disjoint. The
estimates $\widehat V$ are then consistent over $\mcC$ by (i).
Apply \Cref{prop:cl-upgrade} and the calibration bound established in
\Cref{subsec:cl-calibration-rates}.
\end{proof}

For interval supports, the condition $D_H(\tau)\geq1$ for every $\tau\in\mcC$ is
necessary by \Cref{subsec:cl-necessity} and sufficient by
\Cref{cor:connected}(ii). This completes the proof of \Cref{thm:latent-degrees}.

Connectedness is used to show that no fitted set is divided between two
communities. If $\bar T$ has gaps, the pieces of $\mathcal V$ may be grouped
into $K$ sets in more than one way, and the counts may leave the grouping
undetermined. In \Cref{ex:obstruction} the degree law of each of the two models
is supported on two points, so \Cref{cor:connected} does not apply.

\begin{example}[One question and proportional mean responses]
\label[example]{ex:one-question}
Let $K=2$ and $L=d=1$, let $\bar T=[\tfrac12,\tfrac32]$, and suppose that
$m_2=4m_1$. The numbers $m_1$ and $m_2$ are the coefficients of $\lgn$ in the
mean responses of the two communities at normalized degree one. Then
\[
    V_1=[\tfrac12m_1,\tfrac32m_1],\qquad V_2=[2m_1,6m_1].
\]
Let $x\in V_1$ and $y\in V_2$. Since $S=1$, the minimum defining $D^S(x,y)$ is
over a single $u\geq0$, and the maximum of the two rates is at least their
average. The average is minimized at $u=\sqrt{xy}$, which gives
\[
    D^S(x,y)\geq\tfrac12\big(x+y-2\sqrt{xy}\,\big).
\]
Expanding $(8\sqrt x-7\sqrt y)^2\geq0$ and using $x\leq\tfrac32m_1$ and
$y\geq2m_1$, we obtain
\[
    56\big(x+y-2\sqrt{xy}\,\big)\geq-8x+7y\geq2m_1 .
\]
Hence $D_H\geq m_1/56$. By \Cref{cor:connected}, $m_1\geq56$ is sufficient for
exact recovery from this one question, although the mean responses of the two
communities lie on the same ray. There exists an estimator that recovers
the partition for all tuples of this form with $D_H\geq1$, and in particular all those with
$m_1\geq56$. We do not claim that the constant $56$ is the smallest
possible.
\end{example}

\subsection{Quantitative calibration bounds}\label{subsec:cl-calibration-rates}

Fix a tuple with $D_H(\tau)\geq1$. All constants below may depend on the tuple.
Choose the fixed accuracy $\mathsf e\in(0,1)$ used in the proof of
\Cref{lem:adaptive-calibration}. Once $\Delta(\widehat V,V(\tau))\leq\mathsf e$,
the remaining exceptional probabilities in \Cref{lem:ad-pilot} are
$O(n^{-40\delta}+n^{-1})$. The union bounds in Steps~1 and~4 of the
proof of \Cref{lem:ad-true} contribute $O(b^2n^{-1/2}+n^{-1})$.
All subsequent implications establishing $\mathcal G_n$ are deterministic.
Consequently, for any fit with risk $r_n(\tau)$ as in \eqref{eq:cl-risk},
Markov's inequality gives
\[
    \epsilon^{\rm cal}_n(\tau)
    \leq \frac{r_n(\tau)}{\mathsf e}
    +O(n^{-40\delta}+b^2n^{-1/2}+n^{-1}).
\]
By \Cref{prop:cl-likelihood}(ii), under condition~(J) we may choose
a fit with $r_n(\tau)\leq2e_n(\tau)+1/(n+1)$. Thus
\[
    \epsilon^{\rm cal}_n(\tau)=O(e_n(\tau)+n^{-c})
\]
for some tuple-dependent $c>0$.

Suppose $F$ has interval support and choose $\widehat V$ as in
\Cref{cor:connected}. Write $\mathcal V=\bigcup_a V_a$.
Steps~2 and~3 of the proof of \Cref{lem:ad-cloud} give
\[
    \mathbb P_{g,z}\big(
    \operatorname{dist}_{\rm H}(\widehat{\mathcal C},\mathcal V)
    \geq\rho\big)
    =O\big(b^{L+2}e^{-c_V\sqrt b}+n^{-1}\big).
\]
Indeed, the probability of too many responses far from their
proxies is bounded by $2Lb^{L+2}e^{-c_V\sqrt b}$ on
$\mathcal E_\vartheta$, the complement of which has probability
at most $2K(d+1)/n$. For fixed $\rho$, the finite collection of
balls in Step~3 each has positive proxy probability, so the
probability of inadequate coverage is exponentially small in $n$.
The deterministic argument in the proof of \Cref{cor:connected}
then gives the same order for the probability that
$\Delta(\widehat V,V(\tau))$ exceeds any fixed positive accuracy.

Choose the accuracy $\mathsf e$ used in the proof of
\Cref{lem:adaptive-calibration}. Once the fitted sets satisfy
\ref{P1} at this accuracy, the remaining exceptional probabilities
in \Cref{lem:ad-pilot} are $O(n^{-40\delta}+n^{-1})$.
The union bounds in Steps~1 and~4 of the proof of
\Cref{lem:ad-true} contribute $O(b^2n^{-1/2}+n^{-1})$.
All subsequent implications establishing $\mathcal G_n$ are
deterministic. Consequently, uniformly over admissible states,
\[
    \epsilon^{\rm cal}_n
    =O\big(b^{L+2}e^{-c_V\sqrt b}
    +n^{-40\delta}+b^2n^{-1/2}+n^{-1}\big)
    =O\big(b^{L+2}e^{-c\sqrt b}\big)
\]
for some $c>0$.

\subsection{Examining condition (J)}\label{subsec:cl-pairs}

Condition~(J) is stated through the joint law of the counts, and we do not give a
closed form in terms of $S$, $Q$, $\pi$, $c_0$ and $F$. It holds trivially when
all tuples in $\mcC$ have the same mean response sets up to order, since the left
side of \eqref{eq:J} is then zero. It also passes to every subclass, because the
states of a subclass are states of $\mcC$. Prior knowledge therefore enters the
criterion only through the choice of $\mcC$. The constant $c_0$ is part of the
tuple because it determines which assignments and matrices $Q_n$ are allowed by
\ref{L1}, and so which states an estimator must handle. The fit obtained from
condition~(J) in \Cref{prop:cl-likelihood} is an existence result, and we make no
claim about its computation.

For classes that \Cref{cor:connected} does not cover, condition~(J) can be
examined by comparing mixtures of response laws. Fix $n$, let $\mathcal J$ and
$\mathcal J'$ be disjoint finite sets of states at $n$, and give each state
$\alpha\in\mathcal J\cup\mathcal J'$ a weight $\lambda_\alpha\geq0$. The weights
need not sum to one in either group. Put
\[
    P(x):=\sum_{\alpha\in\mathcal J}\lambda_\alpha p_\alpha(x),\qquad
    P'(x):=\sum_{\alpha\in\mathcal J'}\lambda_\alpha p_\alpha(x),\qquad
    \Omega:=\sum_{x\in\mathcal X_n}\min\{P(x),P'(x)\}.
\]
The overlap $\Omega$ measures how much of the two weighted mixtures cannot be
separated by the counts. Let $\Lambda$ be the left side of \eqref{eq:J} for the
family $\mathcal J\cup\mathcal J'$ with these weights.

\begin{proposition}[Mixtures over two groups]\label[proposition]{prop:cl-pairs}
Let $\delta_0\geq0$.
\begin{enumerate}[label=\textup{(\roman*)},leftmargin=2em,itemsep=1pt,topsep=2pt]
\item If $\Delta(V(\tau_\alpha),V(\tau_\beta))\geq\delta_0$ for all
$\alpha\in\mathcal J$ and $\beta\in\mathcal J'$, then
$\Lambda\geq\delta_0\Omega$.
\item If $\Delta(V(\tau_\alpha),V(\tau_\beta))$ equals $\delta_0$ for all
$\alpha\in\mathcal J$ and $\beta\in\mathcal J'$ and equals zero for two states
in the same group, then
\[
    \Lambda=\delta_0\sum_{x\in\mathcal X_n}\frac{2P(x)P'(x)}{P(x)+P'(x)}
    \qquad\text{and}\qquad
    \delta_0\Omega\leq\Lambda\leq2\delta_0\Omega,
\]
where terms with zero denominator are zero.
\end{enumerate}
\end{proposition}

\begin{proof}
The denominator in \eqref{eq:J} at $x$ is $P(x)+P'(x)$. In the numerator, the
pairs with one state in each group occur in both orders. Under the assumption
in (i) they contribute at least $2\delta_0P(x)P'(x)$, and the pairs within a
group contribute a nonnegative amount. Under the assumption in (ii) the
numerator equals $2\delta_0P(x)P'(x)$. If $u,v\geq0$ are not both zero, then
\[
    \min\{u,v\}\leq\frac{2uv}{u+v}
    =\min\{u,v\}\,\frac{2\max\{u,v\}}{u+v}\leq2\min\{u,v\},
\]
because $\max\{u,v\}\leq u+v\leq2\max\{u,v\}$. The bounds follow with $u=P(x)$
and $v=P'(x)$ after summing over $x$.
\end{proof}

Part~(i) gives a way to show that condition~(J) fails. Suppose that $\mcC$
contains tuples $\tau$ and $\tau'$ with
$\delta_0:=\Delta(V(\tau),V(\tau'))>0$. Let $\mathcal J$ and $\mathcal J'$
consist of states with tuples $\tau$ and $\tau'$, and let the weights sum to one
in each group. Then condition~(J) requires
$\delta_0\Omega\leq e_n(\tau)+e_n(\tau')\to0$. If such mixtures can be chosen
with $\Omega$ bounded away from zero for infinitely many $n$, condition~(J)
fails, and by \Cref{thm:latent-degrees} the class $\mcC$ is not recoverable.

Part~(ii) gives an equivalent form of condition~(J) for a class
$\{\tau,\tau'\}$ with two elements. Again let
$\delta_0:=\Delta(V(\tau),V(\tau'))$. Every finite family of states divides into
a group $\mathcal J$ with tuple $\tau$ and a group $\mathcal J'$ with tuple
$\tau'$, and the assumption in (ii) holds. Hence condition~(J) is equivalent to
the existence of nonnegative numbers $e_n(\tau)$ and $e_n(\tau')$ that tend to
zero and satisfy
\begin{equation}\label{eq:cl-two}
    \delta_0\Omega\leq e_n(\tau)\sum_{\alpha\in\mathcal J}\lambda_\alpha
    +e_n(\tau')\sum_{\alpha\in\mathcal J'}\lambda_\alpha
\end{equation}
for every $n$, all such finite groups and all nonnegative weights.
Condition~(J) implies \eqref{eq:cl-two} with the same numbers, and
\eqref{eq:cl-two} implies condition~(J) with twice these numbers.

It suffices to verify \eqref{eq:cl-two} when the weights sum to one in each
group. Suppose that $\delta_0\Omega\leq\eta_n$ for all such weights, where
$\eta_n\geq0$. If the weights instead have totals $\omega,\omega'>0$, the
inequality $\min\{\omega u,\omega'v\}\leq\max\{\omega,\omega'\}\min\{u,v\}$ for
$u,v\geq0$ gives
$\delta_0\Omega\leq\max\{\omega,\omega'\}\,\eta_n\leq(\omega+\omega')\,\eta_n$,
and if one total is zero then $\Omega=0$. Hence \eqref{eq:cl-two} holds with
$e_n(\tau)=e_n(\tau')=\eta_n$, and condition~(J) holds when $\eta_n\to0$. For
two tuples it is therefore enough to bound the overlap of their normalized
mixtures uniformly over finite groups and weights. For classes with more than
two tuples, part~(i) still gives a necessary condition.

\section{Shared lemmas}\label{app:shared}

The lemmas used by more than one proof are collected here in dependency
order.

Unless a prior is named, the assignment $(g,z)$ and the degree
parameters $\vartheta\in[\vartheta_-,\vartheta_+]^n$ are fixed and
probabilities are over the graph, that is, conditional on
$(g,z,\vartheta)$; no estimator uses $\vartheta$. We write
$p_{iv}:=\vartheta_i\vartheta_vB_{z_iz_v}\leq p_*$ for the edge
probabilities, also for $v=i$, and
$w_{ja}:=\sum_{v\in H_j}\vartheta_vB_{z_va}$. The \emph{conditional
profile} of respondent $i$ is $\lambda_i\in\R^d_{>0}$ with
$\lambda_{ji}:=\sum_{v\in H_j}p_{iv}=\vartheta_iw_{jz_i}$, the expected
number of contacts of $i$ in $H_j$, counting $i$ itself; for a point mass
at one, $\lambda_i=\lambda_{z_i}$. We write
$\abs k:=\sum_jk_j$ for $k\in\Z^d_{\geq0}$ and $e_j$ for the unit
vectors of $\R^d$. Members of $H_0$ enter no count. For $\mu>0$ and an
integer $k\geq0$, $\Poi(\mu;k):=e^{-\mu}\mu^k/k!$, and for $\phi\in\R^d_{>0}$ and
$k\in\Z^d_{\geq0}$,
\[
    \Pi_\phi(k):=\prod_{j=1}^d\Poi(\phi_j;k_j),\qquad
    P_\phi(y)=\sum_{k\in\Z^d_{\geq0}:\,Sk=y}\Pi_\phi(k),
\]
so that $P_\phi(y)=0$ when no count vector $k$ has $Sk=y$. For a scalar
$\mu>0$ and $x\geq0$ we write $I_\mu(x)=\mu-x+x\log(x/\mu)$, the case
$d=1$ of the rate function, so that $I_\phi(u)=\sum_jI_{\phi_j}(u_j)$.
For a respondent $i$ and $D\subseteq[n]\setminus\{i\}$, the \emph{deleted
counts} are $y^{(D)}_{ji}:=\sum_{v\in H_j\setminus(D\cup\{i\})}A_{iv}$,
$j\in[d]$, and $x^{(D)}_i:=Sy^{(D)}_i$, so that $y^{(\emptyset)}_i=y_i$ and
$x^{(\emptyset)}_i=x_i$. If $d=0$, every
response is zero, every $P_\phi$ is the unit mass at $0$ and every cost
vanishes; the statements below then hold trivially, and their proofs
assume $d\geq1$.

\subsection{Respondent counts and outside edges}\label{subsec:shared-counts}

For every integer $k\geq1$, Stirling's formula in the form of
\citet[displays (1) and (2)]{robbins_remark_1955} gives
\begin{equation}
    \label{eq:stirling}
    \sqrt{2\pi k}\,(k/e)^k\leq k!\leq\sqrt{2\pi k}\,(k/e)^ke^{1/(12k)}\leq3\sqrt k\,(k/e)^k,
\end{equation}
the last inequality because $\sqrt{2\pi}\,e^{1/12}<3$.

\begin{lemma}[Poisson point masses]
    \label[lemma]{lem:poisson}
    Let $\phi\in\R^d_{>0}$, $\mu>0$ and $k\in\Z^d_{\geq0}$.
    \begin{enumerate}[label=\textup{(\alph*)}]
        \item $e^{-I_\phi(k)-d-\sum_j\log(1+k_j)}\leq\Pi_\phi(k)\leq e^{-I_\phi(k)}$,
        and $\Poi(\mu;l)\geq e^{-I_\mu(l)}/(3\sqrt l)$ for every integer $l\geq1$.
        \item $I_\phi(k)\geq\abs k-(e-1)\sum_j\phi_j$.
    \end{enumerate}
\end{lemma}

\begin{proof}
    (a) Let $l\geq1$ be an integer. Since
    $e^{-I_\mu(l)}=e^{-\mu}e^{l}(\mu/l)^l$,
    \[
        \Poi(\mu;l)=\frac{e^{-\mu}\mu^l}{l!}=e^{-I_\mu(l)}\,\frac{(l/e)^l}{l!}.
    \]
    By \eqref{eq:stirling}, $(l/e)^l\leq l!\leq3\sqrt l\,(l/e)^l$, and
    $3\sqrt l\leq\tfrac32(1+l)\leq e(1+l)$ because $2\sqrt l\leq1+l$.
    Hence
    \[
        e^{-I_\mu(l)-1-\log(1+l)}\leq\frac{e^{-I_\mu(l)}}{3\sqrt l}
        \leq\Poi(\mu;l)\leq e^{-I_\mu(l)} .
    \]
    The middle inequality is the second claim of (a). For $l=0$ we have
    $\Poi(\mu;0)=e^{-\mu}=e^{-I_\mu(0)}$, so the outer inequalities hold
    for every integer $l\geq0$. Applying them with $(\mu,l)=(\phi_j,k_j)$
    and multiplying over $j\in[d]$ gives the bounds on $\Pi_\phi(k)$,
    because $I_\phi(k)=\sum_jI_{\phi_j}(k_j)$.

    (b) For $a>0$ and $x>0$, the inequality $\log(a/x)\leq a/x-1$ gives
    $I_a(x)=a-x-x\log(a/x)\geq0$, and $I_a(0)=a>0$. For $x\geq0$ a direct
    computation gives
    \[
        I_{\phi_j}(x)-I_{e\phi_j}(x)=\phi_j-e\phi_j+x\log\frac{e\phi_j}{\phi_j}
        =x-(e-1)\phi_j ,
    \]
    so $I_{\phi_j}(x)\geq x-(e-1)\phi_j$ because $I_{e\phi_j}(x)\geq0$.
    Taking $x=k_j$ and summing over $j$ gives (b).
\end{proof}

\begin{lemma}[Poisson--binomial point masses]
    \label[lemma]{lem:pb-point}
    Let $X=\sum_{r=1}^N\xi_r$ with independent $\xi_r\sim\mathrm{Bernoulli}(p_r)$,
    $p_r\in[0,\tfrac12]$, $\lambda:=\sum_rp_r>0$ and $p_\circ:=\max_rp_r$.
    For every integer $k\geq0$,
    \begin{enumerate}[label=\textup{(\alph*)}]
        \item $\bbp{X=k}\leq\Poi(\lambda;k)\,(1-p_\circ)^{-k}$;
        \item $\bbp{X=k}\geq\Poi(\lambda;k)\,e^{-\lambda p_\circ}\big(1-k(k-1)p_\circ/(2\lambda)\big)$.
    \end{enumerate}
\end{lemma}

\begin{proof}
    We write the point mass through an elementary symmetric polynomial,
    bound that polynomial from both sides by powers of the sum of its
    arguments, and bound the product $\prod_r(1-p_r)$ by exponentials.

    \emph{Step 1: the point mass.} For $u\in\R^N$ and an integer
    $k\geq0$ let
    $e_k(u):=\sum_{H\subseteq[N],\,\abs H=k}\prod_{r\in H}u_r$ be the
    $k$-th elementary symmetric polynomial, with $e_0:=1$. The event that
    $\xi_r=1$ exactly for $r\in H$ has probability
    $\prod_{r\in H}p_r\prod_{r\notin H}(1-p_r)=\prod_r(1-p_r)\prod_{r\in H}\varpi_r$,
    where $\varpi_r:=p_r/(1-p_r)$. Summing over the sets $H$ of size $k$,
    \begin{equation}
        \label{eq:pb-identity}
        \bbp{X=k}=\prod_{r=1}^N(1-p_r)\;e_k(\varpi).
    \end{equation}

    \emph{Step 2: two bounds on $e_k$.} Let $u\in\R^N_{\geq0}$,
    $\bar u:=\sum_ru_r$ and $u_\circ:=\max_ru_r$. We show that, for every
    integer $k\geq1$,
    \begin{equation}
        \label{eq:ek-bounds}
        \bar u^k-\tbinom k2u_\circ\bar u^{k-1}\leq k!\,e_k(u)\leq\bar u^k ,
    \end{equation}
    and $e_0(u)=1$. For $r\in[N]$ let $u^{(r)}\in\R^{N-1}_{\geq0}$ be $u$
    with its $r$-th coordinate removed. Splitting the sets $H$ of size
    $k$ according to whether they contain $r$, and counting the pairs
    $(H,r)$ with $r\in H$ in two ways, we obtain for $k\geq1$
    \begin{equation}
        \label{eq:ek-recursion}
        e_k(u)=e_k(u^{(r)})+u_r\,e_{k-1}(u^{(r)}),\qquad
        k\,e_k(u)=\sum_{r=1}^Nu_r\,e_{k-1}(u^{(r)}).
    \end{equation}
    Every term of $e_{k-1}(u^{(r)})$ is a term of $e_{k-1}(u)$ and all
    terms are nonnegative, so $e_{k-1}(u^{(r)})\leq e_{k-1}(u)$. The second
    identity in \eqref{eq:ek-recursion} then gives
    $k\,e_k(u)\leq\bar u\,e_{k-1}(u)$, and the upper bound in
    \eqref{eq:ek-bounds} follows by induction on $k$.

    For the lower bound, the case $k=1$ is $e_1(u)=\bar u$. Let $k\geq2$.
    The first identity in \eqref{eq:ek-recursion}, applied to $k-1$,
    gives
    $e_{k-1}(u^{(r)})=e_{k-1}(u)-u_r\,e_{k-2}(u^{(r)})\geq e_{k-1}(u)-u_\circ\,e_{k-2}(u)$.
    Multiplying by $u_r\geq0$, summing over $r$ and using the second
    identity,
    \[
        k\,e_k(u)\geq\bar u\,e_{k-1}(u)-u_\circ\,\bar u\,e_{k-2}(u).
    \]
    We multiply by $(k-1)!$ and apply the lower bound of
    \eqref{eq:ek-bounds} to $e_{k-1}$, which holds by induction (for
    $k-1=1$ it is the case just proved), and the upper bound to
    $e_{k-2}$ (for $k=2$, $e_0=1$):
    \[
        k!\,e_k(u)\geq\bar u\Big[\bar u^{k-1}-\tbinom{k-1}2u_\circ\bar u^{k-2}\Big]
        -(k-1)\,u_\circ\,\bar u\cdot\bar u^{k-2}
        =\bar u^k-\tbinom k2u_\circ\bar u^{k-1},
    \]
    because $\binom{k-1}2+(k-1)=\binom k2$.

    \emph{Step 3: the product.} For $p\in[0,\tfrac12]$,
    \[
        -p-p^2\leq\log(1-p)\leq-p ,
    \]
    the lower bound because
    $-\log(1-p)=\sum_{i\geq1}p^i/i\leq p+\tfrac12p^2\sum_{i\geq0}p^i=p+\tfrac12p^2/(1-p)\leq p+p^2$.
    Summing over $r$ and using $\sum_rp_r^2\leq p_\circ\lambda$,
    \begin{equation}
        \label{eq:prod-bounds}
        e^{-\lambda-\lambda p_\circ}\leq\prod_{r=1}^N(1-p_r)\leq e^{-\lambda}.
    \end{equation}

    \emph{Step 4: the two bounds.} (a) Since
    $\varpi_r\leq p_r/(1-p_\circ)$, we have
    $\sum_r\varpi_r\leq\lambda/(1-p_\circ)$, and the upper bound in
    \eqref{eq:ek-bounds} gives
    $e_k(\varpi)\leq\lambda^k/\big(k!\,(1-p_\circ)^k\big)$, also for $k=0$.
    With \eqref{eq:pb-identity} and the upper bound in
    \eqref{eq:prod-bounds},
    $\bbp{X=k}\leq e^{-\lambda}\lambda^k/\big(k!\,(1-p_\circ)^k\big)$, which
    is (a).

    (b) If $1-k(k-1)p_\circ/(2\lambda)\leq0$, the right side of (b) is
    nonpositive and there is nothing to prove. Otherwise, $e_k$ is
    nondecreasing in each coordinate on $\R^N_{\geq0}$ and
    $\varpi_r\geq p_r$, so the lower bound in \eqref{eq:ek-bounds},
    applied to $u=p$ with $\bar u=\lambda$ and $u_\circ=p_\circ$, gives
    \[
        e_k(\varpi)\geq e_k(p)\geq\frac{\lambda^k}{k!}\Big(1-\frac{k(k-1)p_\circ}{2\lambda}\Big)>0 ,
    \]
    which for $k=0$ reads $e_0=1$. Multiplying by the lower bound in
    \eqref{eq:prod-bounds} and using \eqref{eq:pb-identity} gives (b).
\end{proof}

\begin{lemma}[Counts of one respondent]
    \label[lemma]{lem:means}
    Let $i\in[n]$ and let $D\subseteq[n]\setminus\{i\}$ with
    $\abs D\leq1$. The edges $A_{iv}$, $v\neq i$, are independent
    $\mathrm{Bernoulli}(p_{iv})$ variables, the coordinates of
    $y^{(D)}_i$ are independent, and
    $\mu_j:=\bbe{y^{(D)}_{ji}}=\lambda_{ji}-\rho_j$ with $\rho_j\geq0$
    and $\sum_j\rho_j\leq(1+\abs D)p_*$.
\end{lemma}

\begin{proof}
    By \Cref{def:sbm}, given $(z,\vartheta)$ the entries $A_{uv}$,
    $u<v$, are independent $\mathrm{Bernoulli}(p_{uv})$ variables and $A$
    is symmetric. The variables $A_{iv}$, $v\neq i$, are distinct entries
    of the upper triangle, so they are independent
    $\mathrm{Bernoulli}(p_{iv})$ variables. The coordinate
    $y^{(D)}_{ji}$ is the sum of $A_{iv}$ over
    $v\in H_j\setminus(D\cup\{i\})$. These index sets are disjoint for
    distinct $j$, so the coordinates are functions of disjoint groups of
    independent variables and are independent.

    For the means,
    \[
        \mu_j=\sum_{v\in H_j\setminus(D\cup\{i\})}p_{iv}=\lambda_{ji}-\rho_j,
        \qquad\rho_j:=\sum_{v\in H_j\cap(D\cup\{i\})}p_{iv}\geq0 ,
    \]
    because $\lambda_{ji}$ sums $p_{iv}$ over all $v\in H_j$, the
    respondent $i$ included. The pattern sets are disjoint and
    $p_{iv}\leq p_*$, so
    $\sum_j\rho_j\leq\sum_{v\in D\cup\{i\}}p_{iv}\leq(1+\abs D)p_*$.
\end{proof}

\begin{lemma}[Count tails and short count vectors]
    \label[lemma]{lem:int-truncation}
    \begin{enumerate}[label=\textup{(\alph*)}]
        \item For every respondent $i$ and every real $\ell\geq0$,
        $\bbp{\abs{y_i}>\ell}\leq\exp\{(e-1)\bbe{\abs{y_i}}-\ell\}\leq\exp\{(e-1)\sum_j\lambda_{ji}-\ell\}$.
        \item If $J\geq0$, $k\in\Z^d_{\geq0}$ and $\abs k\leq J$, then
        $d+\sum_j\log(1+k_j)\leq d[1+\log(1+J/d)]$.
    \end{enumerate}
\end{lemma}

\begin{proof}
    (a) By \Cref{lem:means} with $D=\emptyset$, the total count
    $\abs{y_i}$ is a sum of independent variables
    $A_{iv}\sim\mathrm{Bernoulli}(p_{iv})$ whose means sum to
    $\bbe{\abs{y_i}}=\sum_j\mu_j\leq\sum_j\lambda_{ji}$. For
    $\xi\sim\mathrm{Bernoulli}(p)$,
    $\bbe{e^{\xi}}=1+(e-1)p\leq e^{(e-1)p}$, so by independence
    $\bbe{e^{\abs{y_i}}}\leq\exp\{(e-1)\bbe{\abs{y_i}}\}$. Markov's
    inequality applied to $e^{\abs{y_i}}$ gives
    \[
        \bbp{\abs{y_i}>\ell}\leq e^{-\ell}\,\bbe{e^{\abs{y_i}}}
        \leq\exp\{(e-1)\bbe{\abs{y_i}}-\ell\}.
    \]

    (b) The logarithm is concave and increasing, so
    $\tfrac1d\sum_j\log(1+k_j)\leq\log(1+\abs k/d)\leq\log(1+J/d)$.
\end{proof}

For a set $W\subseteq[n]$ that does not depend on the graph, the
\emph{outside counts} of $i\in W$ are
$y^{\rm out}_{ji}:=\sum_{v\in H_j\setminus W}A_{iv}$, $j\in[d]$.

\begin{lemma}[Outside counts and internal edges]
    \label[lemma]{lem:outside}
    Suppose $p_*\leq\tfrac12$, and let $W\subseteq[n]$ be nonempty and not
    depend on the graph.
    \begin{enumerate}[label=\textup{(\alph*)}]
        \item The vectors $y^{\rm out}_i$, $i\in W$, are independent.
        \item Let $\mathcal F$ be generated by the edges $A_{iv}$ with $i\in W$,
        $v\notin W$, let $\mathcal L\subseteq W$ be $\mathcal F$-measurable, and
        call $i\in\mathcal L$ \emph{spoiled} if $A_{ii'}=1$ for some $i'\in W$.
        Then $\bbp{\#\{i\in\mathcal L\text{ spoiled}\}>\tfrac12\abs{\mathcal L}\mid\mathcal F}\leq2(\abs W-1)p_*$,
        and an unspoiled $i$ has $y_i=y^{\rm out}_i$.
    \end{enumerate}
\end{lemma}

\begin{proof}
    (a) The vector $y^{\rm out}_i$ is a function of the edges $A_{iv}$
    with $v\notin W$. An edge $\{i,v\}$ with $i\in W$ and $v\notin W$ has
    exactly one endpoint in $W$, so these groups of edges are disjoint
    for distinct $i\in W$. The entries of the upper triangle of $A$ are
    independent, hence so are the vectors $y^{\rm out}_i$, $i\in W$.

    (b) The edges with both endpoints in $W$ are distinct from the edges
    that generate $\mathcal F$, so they are independent of $\mathcal F$,
    and each is present with probability at most $p_*$. Since
    $\mathcal L$ is $\mathcal F$-measurable, it is a fixed subset of $W$
    given $\mathcal F$. A respondent $i\in\mathcal L$ has $\abs W-1$
    potential neighbors in $W$, so by the union bound it is spoiled with
    conditional probability at most $(\abs W-1)p_*$, and
    \[
        \bbe{\#\{i\in\mathcal L\text{ spoiled}\}\mid\mathcal F}
        \leq\abs{\mathcal L}\,(\abs W-1)\,p_* .
    \]
    If $\mathcal L=\emptyset$ the event in (b) is empty. Otherwise the
    conditional Markov inequality at level $\tfrac12\abs{\mathcal L}$
    gives the bound. If $i$ is unspoiled, then $A_{iv}=0$ for every
    $v\in W$, so
    $y_{ji}=\sum_{v\in H_j,\,v\neq i}A_{iv}=\sum_{v\in H_j\setminus W}A_{iv}=y^{\rm out}_{ji}$
    for every $j$.
\end{proof}

\subsection{The projected rate and the overlap of two projected laws}
\label{subsec:shared-rate}

A \emph{lift} of $w\in\R^L$ is a vector $u\in\R^d_{\geq0}$ with $Su=w$, so
that $I^S_\phi(w)$ is the least value of $I_\phi$ over the lifts of $w$. Let
$E:=\range(S)$, $\mcC_S:=S\R^d_{\geq0}$, and let $\mcC_S^\circ:=S\R^d_{>0}$
be the set of points with a positive lift. Since $S$ maps $\R^d$ onto $E$
and linear surjections are open, $\mcC_S^\circ$ is open in $E$. A
function finite near $w\in\mcC_S^\circ$ is \emph{differentiable relative
to $E$} at $w$, with gradient $\xi\in E$, if $f(w+\delta)=f(w)+\xi\cdot\delta+o(\nrm\delta)$
for $\delta\in E$. For $\phi\in\R^d_{>0}$ and $\xi\in\R^L$ put
$\Lambda_\phi(\xi):=\sum_j\phi_j(e^{\xi\cdot s^j}-1)$.

\begin{lemma}[The projected rate]
    \label[lemma]{lem:rate}
    Let $\phi\in\R^d_{>0}$.
    \begin{enumerate}[label=\textup{(\roman*)}]
        \item $I_\phi$ is continuous and strictly convex on $\R^d_{\geq0}$,
        with compact sublevel sets, and vanishes only at $\phi$. The
        function $I^S_\phi$ is convex on $\mcC_S$ with compact sublevel
        sets, the minimum over lifts is attained there, and
        $I^S_\phi(w)=0$ if and only if $w=S\phi$.
        \item If $u\in\R^d_{\geq0}$ has a zero coordinate and $p\in\R^d_{>0}$,
        then $I_\phi(u+\epsilon(p-u))<I_\phi(u)$ for all small $\epsilon>0$.
        \item Let $w\in\mcC_S^\circ$. The minimizing lift $u$ of $w$ is unique
        and positive, and there is a unique $\xi\in E$ with
        \begin{equation}
            \label{eq:tilt}
            u_j=\phi_je^{\xi\cdot s^j}\ (j\in[d]),\qquad
            w=\nabla\Lambda_\phi(\xi),\qquad
            I^S_\phi(w)=\xi\cdot w-\Lambda_\phi(\xi).
        \end{equation}
        On $\mcC^\circ_S$, $I^S_\phi$ is differentiable relative to $E$ with
        gradient $\xi$.
    \end{enumerate}
\end{lemma}

\begin{proof}
    (i) \emph{The rate $I_\phi$.} Fix $a>0$. The scalar rate
    $I_a(x)=a-x+x\log x-x\log a$ is continuous on $[0,\infty)$, with
    $I_a(0)=a$, and its derivative $\log(x/a)$ is strictly increasing on
    $(0,\infty)$. Hence $I_a$ is strictly convex on $[0,\infty)$, its
    minimum is $I_a(a)=0$, and $I_a(x)>0$ for $x\neq a$. Moreover, if
    $x\geq e^2a$ then $\log(x/a)\geq2$ and $I_a(x)\geq a-x+2x\geq x$.

    Since $I_\phi(u)=\sum_jI_{\phi_j}(u_j)$, the function $I_\phi$ is
    continuous and nonnegative on $\R^d_{\geq0}$ and vanishes only at
    $\phi$. It is strictly convex, because two distinct points differ in
    some coordinate. If $I_\phi(u)\leq c$, then each summand is at most
    $c$, so $u_j\leq\max\{c,e^2\phi_j\}$ for every $j$; the sublevel set
    $\{u\geq0:I_\phi(u)\leq c\}$ is therefore bounded, and it is closed by
    continuity.

    \emph{The projected rate.} Let $w\in\mcC_S$ and let $v$ be a lift of
    $w$. The lifts $u$ of $w$ with $I_\phi(u)\leq I_\phi(v)$ form a
    nonempty compact set, on which the continuous function $I_\phi$
    attains its minimum; this is the minimum over all lifts of $w$. Using
    this attainment,
    \[
        \{w\in\mcC_S:I^S_\phi(w)\leq c\}=S\,\{u\in\R^d_{\geq0}:I_\phi(u)\leq c\},
    \]
    which is the linear image of a compact set and so compact. For
    convexity, let $w,w'\in\mcC_S$ with minimizing lifts $u,u'$ and let
    $\alpha\in[0,1]$. Then $\alpha u+(1-\alpha)u'$ is a lift of
    $\alpha w+(1-\alpha)w'$, so
    \[
        I^S_\phi(\alpha w+(1-\alpha)w')\leq I_\phi(\alpha u+(1-\alpha)u')
        \leq\alpha I^S_\phi(w)+(1-\alpha)I^S_\phi(w').
    \]
    Finally, $I^S_\phi(w)=0$ holds if and only if the minimizing lift
    $u$ of $w$ has $I_\phi(u)=0$, that is, $u=\phi$ and $w=S\phi$.

    (ii) Fix a coordinate $j$ with $u_j=0$ and let $\epsilon\in(0,1]$, so
    that $u+\epsilon(p-u)=(1-\epsilon)u+\epsilon p$. For $i\neq j$,
    convexity of $I_{\phi_i}$ gives
    \[
        I_{\phi_i}\big(u_i+\epsilon(p_i-u_i)\big)-I_{\phi_i}(u_i)
        \leq\epsilon\,\big(I_{\phi_i}(p_i)-I_{\phi_i}(u_i)\big),
    \]
    also when $u_i=0$. The $j$-th coordinate of the new point is
    $\epsilon p_j$, and
    \[
        I_{\phi_j}(\epsilon p_j)-I_{\phi_j}(0)
        =\epsilon p_j\Big(\log\epsilon+\log\frac{p_j}{\phi_j}-1\Big).
    \]
    Summing over the coordinates,
    $I_\phi(u+\epsilon(p-u))-I_\phi(u)\leq\epsilon\,[C+p_j\log\epsilon]$,
    where
    $C:=\sum_{i\neq j}\big(I_{\phi_i}(p_i)-I_{\phi_i}(u_i)\big)+p_j\big(\log(p_j/\phi_j)-1\big)$
    does not depend on $\epsilon$. The bracket is negative once
    $\log\epsilon<-C/p_j$.

    (iii) Let $p$ be a positive lift of $w$ and let $u$ be a minimizing
    lift, which exists by (i).

    \emph{Positivity and uniqueness.} Suppose $u$ had a zero coordinate.
    For $\epsilon\in(0,1]$ the vector $u+\epsilon(p-u)$ is nonnegative and
    is a lift of $w$, because $S(p-u)=0$; by (ii) its rate is smaller
    than $I_\phi(u)$ for small $\epsilon$, which contradicts the
    minimality of $u$. Hence $u>0$. If $u'\neq u$ were a second
    minimizing lift, the lift $\tfrac12(u+u')$ would have a strictly
    smaller rate by strict convexity; so $u$ is unique.

    \emph{The tilt.} Let $r\in\ker S$. For $\abs\epsilon$ small,
    $u+\epsilon r$ is a positive lift of $w$, and
    $\epsilon\mapsto I_\phi(u+\epsilon r)$ is differentiable at $0$ with
    derivative $\sum_jr_j\log(u_j/\phi_j)$. This function is minimal at
    $\epsilon=0$, so the derivative vanishes. The vector
    $(\log(u_j/\phi_j))_{j\in[d]}$ is therefore orthogonal to $\ker S$,
    so it lies in the row space of $S$: there is $\xi'\in\R^L$ with
    $\log(u_j/\phi_j)=\xi'\cdot s^j$ for all $j$. Let $\xi$ be the
    orthogonal projection of $\xi'$ onto $E$. Each pattern $s^j=Se_j$
    lies in $E$, so $\xi\cdot s^j=\xi'\cdot s^j$ and
    $u_j=\phi_je^{\xi\cdot s^j}$. If $\zeta\in E$ has the same property,
    then $\xi-\zeta\in E$ is orthogonal to every pattern; the patterns
    span $E$, so $\xi=\zeta$.

    \emph{The two identities.} By the definition of $\Lambda_\phi$ and
    the tilt,
    $\nabla\Lambda_\phi(\xi)=\sum_j\phi_je^{\xi\cdot s^j}s^j=\sum_ju_js^j=Su=w$.
    Since $\log(u_j/\phi_j)=\xi\cdot s^j$,
    \[
        I^S_\phi(w)=I_\phi(u)=\sum_j\big(\phi_j-u_j+u_j\,\xi\cdot s^j\big)
        =\xi\cdot Su-\sum_j\phi_j\big(e^{\xi\cdot s^j}-1\big)
        =\xi\cdot w-\Lambda_\phi(\xi).
    \]

    \emph{The gradient: lower bound.} For every $u'\in\R^d_{\geq0}$, a
    direct computation with $\log(u'_j/u_j)=\log(u'_j/\phi_j)-\xi\cdot s^j$
    gives
    \begin{equation}
        \label{eq:rate-dual}
        I_\phi(u')=\xi\cdot Su'-\Lambda_\phi(\xi)+I_u(u'),
    \end{equation}
    where $I_u$ is the rate with profile $u$. Since $I_u\geq0$,
    minimizing over the lifts $u'$ of a point $w'\in\mcC_S$ gives
    $I^S_\phi(w')\geq\xi\cdot w'-\Lambda_\phi(\xi)$, with equality at
    $w'=w$ by \eqref{eq:tilt}. Hence, for $\delta\in E$ with
    $w+\delta\in\mcC_S$,
    \[
        I^S_\phi(w+\delta)\geq I^S_\phi(w)+\xi\cdot\delta .
    \]

    \emph{The gradient: upper bound.} The map $S:\R^d\to E$ is onto, so
    it has a linear right inverse $R:E\to\R^d$ with $SR\delta=\delta$ for
    $\delta\in E$. Since $u>0$, the vector $u+R\delta$ is a positive lift
    of $w+\delta$ for all small $\delta\in E$. The function $I_\phi$ is
    differentiable at the positive point $u$ with gradient
    $(\log(u_j/\phi_j))_j=(\xi\cdot s^j)_j$, and
    $\sum_j(\xi\cdot s^j)(R\delta)_j=\xi\cdot SR\delta=\xi\cdot\delta$.
    Therefore
    \[
        I^S_\phi(w+\delta)\leq I_\phi(u+R\delta)
        =I_\phi(u)+\xi\cdot\delta+o(\nrm{R\delta})
        =I^S_\phi(w)+\xi\cdot\delta+o(\nrm\delta).
    \]
    The two bounds show that $I^S_\phi$ is differentiable relative to
    $E$ at $w$ with gradient $\xi$. A gradient relative to $E$ is unique
    among the vectors of $E$: if $\xi,\zeta\in E$ are two gradients, then
    $(\xi-\zeta)\cdot\delta=o(\nrm\delta)$ for $\delta\in E$, and
    $\delta=t(\xi-\zeta)$ with $t\downarrow0$ gives $\xi=\zeta$.
\end{proof}

\begin{lemma}[Contact point]
    \label[lemma]{lem:contact}
    Let $\phi,\psi\in\R^d_{>0}$ and $F:=\max\{I^S_\phi,I^S_\psi\}$. The
    minimum of $F$, which is $D^S(\phi,\psi)$, is attained, and every
    minimizer $w_*$ lies in $\mcC_S^\circ$. If $D:=D^S(\phi,\psi)>0$, then
    $I^S_\phi(w_*)=I^S_\psi(w_*)=D$, and the gradients $\xi_\phi,\xi_\psi$ of
    \Cref{lem:rate}(iii) at $w_*$ are nonzero and satisfy
    $(1-t)\xi_\phi+t\xi_\psi=0$ for some $t\in(0,1)$.
\end{lemma}

\begin{proof}
    The function $F$ is defined on $\mcC_S$. The proof has four steps:
    attainment, positivity of the lifts at a minimizer, equality of the
    two rates, and the relation between the two gradients.

    \emph{Step 1: attainment.} Let $D:=\inf_{\mcC_S}F$, which is finite
    because $F(S\phi)=I^S_\psi(S\phi)\leq I_\psi(\phi)<\infty$. For
    $c>D$ the set $K_c:=\{w\in\mcC_S:F(w)\leq c\}$ is nonempty, and it is
    the intersection of the sublevel sets of $I^S_\phi$ and $I^S_\psi$ at
    level $c$, which are compact by \Cref{lem:rate}(i). The sets $K_c$
    decrease as $c$ decreases, so their intersection over $c>D$ contains
    a point $w_*$, and $F(w_*)\leq c$ for every $c>D$ gives $F(w_*)=D$.
    By the attainment in \Cref{lem:rate}(i), $F(w)$ is the least value of
    $\max\{I_\phi(u),I_\psi(u')\}$ over the pairs of lifts $u,u'$ of $w$,
    so $D$ is the projected divergence $D^S(\phi,\psi)$ of
    \Cref{def:projected}.

    \emph{Step 2: every minimizer has a positive lift.} Let $w_*$ be a
    minimizer of $F$ and let $u_\phi,u_\psi$ be lifts of $w_*$ that
    attain $I^S_\phi(w_*)$ and $I^S_\psi(w_*)$. Suppose $w_*$ had no
    positive lift. Then $u_\phi$ and $u_\psi$ each have a zero
    coordinate. By \Cref{lem:rate}(ii) with $p=\one$, for all small
    $\epsilon\in(0,1]$,
    \[
        I_\phi\big(u_\phi+\epsilon(\one-u_\phi)\big)<I_\phi(u_\phi)\leq D,\qquad
        I_\psi\big(u_\psi+\epsilon(\one-u_\psi)\big)<I_\psi(u_\psi)\leq D .
    \]
    Both vectors are nonnegative, and both are lifts of the same point
    $w_\epsilon:=w_*+\epsilon(S\one-w_*)$. Hence $F(w_\epsilon)<D$, which
    contradicts the definition of $D$.

    \emph{Step 3: equal rates.} Let $D>0$. Both rates are at most $D$ at
    $w_*$. Suppose $I^S_\psi(w_*)<D$, and let $m:=S\phi\in\mcC_S$, where
    $I^S_\phi(m)=0$ and $I^S_\psi(m)<\infty$. For $t\in(0,1]$ the point
    $w_t:=(1-t)w_*+tm$ lies in $\mcC_S$, and by the convexity in
    \Cref{lem:rate}(i),
    \[
        I^S_\phi(w_t)\leq(1-t)I^S_\phi(w_*)\leq(1-t)D<D,\qquad
        I^S_\psi(w_t)\leq I^S_\psi(w_*)+t\,I^S_\psi(m).
    \]
    The second bound is smaller than $D$ for small $t$, so
    $F(w_t)<D$, a contradiction. Hence $I^S_\psi(w_*)=D$, and
    $I^S_\phi(w_*)=D$ by the same argument with the roles of $\phi$ and
    $\psi$ exchanged.

    \emph{Step 4: the gradients.} Let $D>0$. By Step~2 and
    \Cref{lem:rate}(iii), the minimizing lifts $u_\phi,u_\psi$ of $w_*$
    are positive, with $u_{\phi,j}=\phi_je^{\xi_\phi\cdot s^j}$ and
    $u_{\psi,j}=\psi_je^{\xi_\psi\cdot s^j}$ for the gradients
    $\xi_\phi,\xi_\psi\in E$. If $\xi_\phi=0$, then $u_\phi=\phi$ and
    $I^S_\phi(w_*)=I_\phi(\phi)=0$, against Step~3; so $\xi_\phi\neq0$,
    and likewise $\xi_\psi\neq0$.

    Consider the linear functionals on $\R^d$
    \[
        \mathsf A(r):=\sum_jr_j\,\xi_\phi\cdot s^j=\xi_\phi\cdot Sr,\qquad
        \mathsf B(r):=\sum_jr_j\,\xi_\psi\cdot s^j=\xi_\psi\cdot Sr .
    \]
    Since $\log(u_{\phi,j}/\phi_j)=\xi_\phi\cdot s^j$, $\mathsf A(r)$ is
    the derivative at $\epsilon=0$ of
    $\epsilon\mapsto I_\phi(u_\phi+\epsilon r)$, and $\mathsf B(r)$ is
    the derivative of $\epsilon\mapsto I_\psi(u_\psi+\epsilon r)$.

    \emph{No common descent direction.} There is no $r\in\R^d$ with
    $\mathsf A(r)<0$ and $\mathsf B(r)<0$. Otherwise, for small
    $\epsilon>0$ the vectors $u_\phi+\epsilon r$ and $u_\psi+\epsilon r$
    are positive, they are lifts of the common point
    $w_*+\epsilon Sr$, and their rates are smaller than
    $I_\phi(u_\phi)=D$ and $I_\psi(u_\psi)=D$. Then
    $F(w_*+\epsilon Sr)<D$, which is impossible.

    \emph{Linear dependence.} Since $0\neq\xi_\phi\in E=S\R^d$, there is
    $p\in\R^d$ with $Sp=-\xi_\phi$, so that
    $\mathsf A(p)=-\nrm{\xi_\phi}^2<0$; then $\mathsf B(p)\geq0$, because
    $p$ is not a common descent direction. Let
    $z\in\R^d$ with $\mathsf A(z)=0$. If $\mathsf B(z)\neq0$, put
    $c:=-(1+\mathsf B(p))/\mathsf B(z)$; then
    $\mathsf A(p+cz)=\mathsf A(p)<0$ and $\mathsf B(p+cz)=-1<0$, which
    was excluded. Hence $\mathsf B$ vanishes on the kernel of
    $\mathsf A$. For $r\in\R^d$ the vector
    $z:=\mathsf A(p)\,r-\mathsf A(r)\,p$ has $\mathsf A(z)=0$, so
    $\mathsf A(p)\mathsf B(r)=\mathsf A(r)\mathsf B(p)$. With
    $a:=\mathsf B(p)\geq0$ and $b:=-\mathsf A(p)>0$ this reads
    \[
        a\,\mathsf A(r)+b\,\mathsf B(r)=0\qquad(r\in\R^d).
    \]
    Taking $r=e_j$ shows that $a\xi_\phi+b\xi_\psi\in E$ is orthogonal to
    every pattern $s^j$; the patterns span $E$, so
    $a\xi_\phi+b\xi_\psi=0$. Since $\xi_\psi\neq0$ and $b>0$, also
    $a>0$. Dividing by $a+b$ gives $(1-t)\xi_\phi+t\xi_\psi=0$ with
    $t:=b/(a+b)\in(0,1)$.
\end{proof}

\begin{lemma}[A common response]
    \label[lemma]{lem:common}
    Let $\phi,\psi\in\R^d_{>0}$ and $w\in\mcC_S^\circ$, let $u_\phi$ be the
    minimizing lift of $w$ for $\phi$, and put $y_n:=S\lfloor u_\phi\lgn\rfloor$.
    Then $w\lgn-S\one\leq y_n\leq w\lgn$, and there are $c>0$ and
    $n_0$, depending only on $(S,\phi,\psi,w)$, such that for $n\geq n_0$
    and $\phi'\in\{\phi,\psi\}$,
    \[
        P_{\phi'\lgn}(y_n)\geq c\,(\lgn)^{-d/2}\,n^{-I^S_{\phi'}(w)}.
    \]
\end{lemma}

\begin{proof}
    For each $\phi'$ we find a count vector with response $y_n$ within
    bounded distance of $u_{\phi'}\lgn$ and bound its Poisson mass from
    below.

    \emph{Step 1: two count vectors with response $y_n$.} Since
    $u_\phi\lgn-\one<\lfloor u_\phi\lgn\rfloor\leq u_\phi\lgn$
    coordinatewise, $S$ has nonnegative entries and $Su_\phi=w$, we have
    $w\lgn-S\one\leq y_n\leq w\lgn$. Let $u_\psi$ be the minimizing lift
    of $w$ for $\psi$; both $u_\phi$ and $u_\psi$ are positive by
    \Cref{lem:rate}(iii). Put $\nu_\phi:=\lfloor u_\phi\lgn\rfloor$.

    Both $u_\phi$ and $u_\psi$ are lifts of $w$, so
    $(u_\psi-u_\phi)\lgn\in\ker S$. The matrix $S$ has integer entries,
    so $\ker S$ has a basis $b_1,\dots,b_r\in\Z^d$: Gaussian elimination
    over $\mathbb Q$ gives a rational basis of the rational kernel, which
    has the dimension of the real kernel and therefore spans it, and we
    clear denominators. Write $(u_\psi-u_\phi)\lgn=\sum_lc_lb_l$, let
    $\bar c_l$ be an integer nearest to $c_l$, and put
    \[
        \kappa:=\sum_{l=1}^r\bar c_lb_l\in\ker S\cap\Z^d,\qquad
        \nrm{\kappa-(u_\psi-u_\phi)\lgn}_\infty\leq\tfrac12\sum_{l=1}^r\nrm{b_l}_\infty .
    \]
    Then $\nu_\psi:=\nu_\phi+\kappa\in\Z^d$ satisfies
    $S\nu_\psi=S\nu_\phi=y_n$, and for both $\phi'$ and every $j$,
    \[
        \abs{\nu_{\phi',j}-u_{\phi',j}\lgn}\leq C_1:=1+\tfrac12\sum_{l=1}^r\nrm{b_l}_\infty .
    \]
    Let $n_0\geq3$ be such that $u_{\phi',j}\lgn\geq2C_1$ for both
    $\phi'$, every $j$ and all $n\geq n_0$. For such $n$,
    \begin{equation}
        \label{eq:common-window}
        1\leq C_1\leq\nu_{\phi',j}\leq2u_{\phi',j}\lgn ,
    \end{equation}
    so that $\nu_\phi$ and $\nu_\psi$ are count vectors with positive
    entries.

    \emph{Step 2: the point mass.} Fix $\phi'$ and $n\geq n_0$, and write
    $u:=u_{\phi'}$ and $\nu:=\nu_{\phi'}$. Fix $j$ and put
    $\mu:=\phi'_j\lgn$, $\bar u:=u_j\lgn\geq1$ and $l:=\nu_j$, so that
    $\abs{l-\bar u}\leq C_1$. Since
    $\log(l/\mu)=\log(l/\bar u)+\log(u_j/\phi'_j)$ and
    $\log x\leq x-1$,
    \[
        l\log\frac l\mu\leq l\,\frac{l-\bar u}{\bar u}+l\log\frac{u_j}{\phi'_j}
        =(l-\bar u)+\frac{(l-\bar u)^2}{\bar u}+l\log\frac{u_j}{\phi'_j} .
    \]
    Hence
    \begin{align*}
        I_\mu(l)=\mu-l+l\log\frac l\mu
        &\leq\mu-\bar u+\bar u\log\frac{u_j}{\phi'_j}
        +(l-\bar u)\log\frac{u_j}{\phi'_j}+\frac{(l-\bar u)^2}{\bar u}\\
        &\leq\lgn\,I_{\phi'_j}(u_j)+C_1\Big\lvert\log\frac{u_j}{\phi'_j}\Big\rvert+C_1^2 .
    \end{align*}
    By \Cref{lem:poisson}(a) and $l\leq2u_j\lgn$ from
    \eqref{eq:common-window},
    \[
        \Poi(\phi'_j\lgn;\nu_j)\geq\frac{e^{-I_\mu(l)}}{3\sqrt l}
        \geq\frac{\exp\{-C_1\abs{\log(u_j/\phi'_j)}-C_1^2\}}{3\sqrt{2u_j}}\,
        (\lgn)^{-1/2}\,n^{-I_{\phi'_j}(u_j)} .
    \]
    Multiplying over $j$ and using
    $\sum_jI_{\phi'_j}(u_j)=I_{\phi'}(u)=I^S_{\phi'}(w)$,
    \[
        P_{\phi'\lgn}(y_n)\geq\Pi_{\phi'\lgn}(\nu)
        \geq c_{\phi'}\,(\lgn)^{-d/2}\,n^{-I^S_{\phi'}(w)},\qquad
        c_{\phi'}:=\prod_{j=1}^d\frac{\exp\{-C_1\abs{\log(u_j/\phi'_j)}-C_1^2\}}{3\sqrt{2u_j}} ,
    \]
    the first inequality because $S\nu=y_n$. We take
    $c:=\min\{c_\phi,c_\psi\}$.
\end{proof}

The next lemmas give the factor $D^{-1/2}$ that yields recovery at
equality, for all profiles at once. The mechanism, tilting both laws to a
common point, is that of
\citet[Lemma 11 of the full version]{abbe_general_arxiv_2015} for product
Poisson laws; for the projected laws we split the responses at the
hyperplane orthogonal to the opposite gradients of \Cref{lem:contact},
and bound a unit window of the tilted score through all coordinates at
once, so that the constant depends only on a bound on the log tilts.

\begin{lemma}[Unit intervals under a bounded tilt]
    \label[lemma]{lem:unit-interval}
    Let $X_1,\dots,X_d$ be independent with $X_j\sim\mathrm{Poisson}(u_j)$,
    and let $\gamma\in\R^d$ with $\max_j\abs{\gamma_j}\leq \Phi$ and
    $V_\gamma:=\sum_ju_j\gamma_j^2>0$. Then
    $Z:=\sum_j\gamma_jX_j$ satisfies, for every $z_0\in\R$,
    \begin{equation}
        \label{eq:ramp}
        \bbp{\abs{Z-z_0}\leq\tfrac12}\leq\frac{1+2\Phi}{\sqrt{V_\gamma}}.
    \end{equation}
\end{lemma}

\begin{proof}
    The proof combines an identity for Poisson variables with a test
    function that increases with slope one across the interval.

    \emph{Step 1: the shift identity.} Write $X=(X_1,\dots,X_d)$. For
    every integer $k\geq1$, $k\,\Poi(u_j;k)=u_j\Poi(u_j;k-1)$. Reindexing
    the sum over the $j$-th coordinate therefore gives, for every bounded
    function $f$ on $\Z^d_{\geq0}$,
    \[
        \bbe{X_jf(X)}=u_j\,\bbe{f(X+e_j)} .
    \]
    Let $g:\R\to\R$ be bounded and take $f(X)=g(Z)$, for which
    $f(X+e_j)=g(Z+\gamma_j)$. Multiplying by $\gamma_j$, summing over $j$
    and subtracting $\mu\,\bbe{g(Z)}$, where
    $\mu:=\bbe Z=\sum_ju_j\gamma_j$, we obtain
    \begin{equation}
        \label{eq:poisson-shift}
        \bbe{(Z-\mu)\,g(Z)}=\sum_{j=1}^du_j\gamma_j\,\bbe{g(Z+\gamma_j)-g(Z)} .
    \end{equation}
    Moreover $\Var(Z)=\sum_j\gamma_j^2\Var(X_j)=V_\gamma$, by independence
    and because a Poisson variable has variance equal to its mean.

    \emph{Step 2: the test function.} Let $b:=\Phi+\tfrac12$ and
    \[
        g(x):=\min\big\{2b,\max\{0,\,x-z_0+b\}\big\},
    \]
    which is nondecreasing, takes values in $[0,2b]$, and equals
    $x-z_0+b$ on $[z_0-b,z_0+b]$. For every $x\in\R$ and every $j$,
    monotonicity gives $\gamma_j\big(g(x+\gamma_j)-g(x)\big)\geq0$. If
    $\abs{x-z_0}\leq\tfrac12$, then
    $\abs{x+\gamma_j-z_0}\leq\tfrac12+\Phi=b$, so $x$ and $x+\gamma_j$
    both lie in the interval on which $g$ has slope one, and
    $\gamma_j\big(g(x+\gamma_j)-g(x)\big)=\gamma_j^2$. Hence, for every
    $x$,
    \[
        \sum_{j=1}^du_j\gamma_j\big(g(x+\gamma_j)-g(x)\big)
        \geq V_\gamma\,\one\{\abs{x-z_0}\leq\tfrac12\}.
    \]
    Taking $x=Z$ and expectations, the right side of
    \eqref{eq:poisson-shift} is at least
    $V_\gamma\,\bbp{\abs{Z-z_0}\leq\tfrac12}$. Since $0\leq g\leq2b$, the
    Cauchy--Schwarz inequality bounds the left side by
    $2b\,\bbe{\abs{Z-\mu}}\leq2b\sqrt{V_\gamma}$. Dividing by $V_\gamma$
    gives \eqref{eq:ramp}, because $2b=1+2\Phi$.
\end{proof}

\begin{lemma}[One tilted half-space]
    \label[lemma]{lem:halfspace}
    Let $\phi\in\R^d_{>0}$ and $\xi\in\R^L$, and put
    $\gamma_j:=\xi\cdot s^j$, $u_j:=\phi_je^{\gamma_j}$, $w:=Su$,
    $D:=I_\phi(u)$ and $V_\gamma:=\sum_ju_j\gamma_j^2$. Let $\mathbb P'$
    make the $Y_j$ independent $\mathrm{Poisson}(u_j)$, and for a count
    vector $\nu$ let $X(\nu):=\sum_j\gamma_j(\nu_j-u_j)=\xi\cdot(S\nu-w)$.
    Then
    \begin{equation}
        \label{eq:tilt-identity}
        \Pi_\phi(\nu)=e^{-D}\,e^{-X(\nu)}\,\mathbb P'(Y=\nu)\qquad(\nu\in\Z^d_{\geq0}),
    \end{equation}
    and if $\max_j\abs{\gamma_j}\leq\Phi$ and $V_\gamma>0$, then
    $D\leq e^{\Phi}V_\gamma$ and
    \[
        P_\phi\big(\{y:\xi\cdot(y-w)\geq0\}\big)\leq\frac{1+2\Phi}{1-e^{-1}}\,\frac{e^{-D}}{\sqrt{V_\gamma}}
        \leq\frac{(1+2\Phi)e^{\Phi/2}}{1-e^{-1}}\,\frac{e^{-D}}{\sqrt D}.
    \]
\end{lemma}

\begin{proof}
    \emph{Step 1: the change of measure.} Since
    $\phi_j=u_je^{-\gamma_j}$, for every integer $l\geq0$,
    \[
        \frac{\Poi(\phi_j;l)}{\Poi(u_j;l)}=e^{u_j-\phi_j}\Big(\frac{\phi_j}{u_j}\Big)^l
        =\exp\{u_j-\phi_j-\gamma_jl\}.
    \]
    Since $\log(u_j/\phi_j)=\gamma_j$, we have
    $D=\sum_j(\phi_j-u_j+u_j\gamma_j)$, so that
    $\sum_j(u_j-\phi_j)=-D+\sum_ju_j\gamma_j$. Multiplying the ratios over
    $j$ with $l=\nu_j$,
    \[
        \frac{\Pi_\phi(\nu)}{\mathbb P'(Y=\nu)}
        =\exp\Big\{-D-\sum_j\gamma_j(\nu_j-u_j)\Big\}=e^{-D}e^{-X(\nu)},
    \]
    which is \eqref{eq:tilt-identity}. The second expression for
    $X(\nu)$ holds because
    $\sum_j\gamma_j(\nu_j-u_j)=\xi\cdot S(\nu-u)$.

    \emph{Step 2: the rate and the variance.} Suppose
    $\max_j\abs{\gamma_j}\leq\Phi$ and $V_\gamma>0$. By Taylor's theorem,
    for $\abs x\leq\Phi$ there is $\theta\in(0,1)$ with
    $e^x-1-x=\tfrac12e^{\theta x}x^2\leq e^{\Phi}x^2$. With
    $x=-\gamma_j$,
    \[
        D=\sum_ju_j\big(e^{-\gamma_j}-1+\gamma_j\big)\leq e^{\Phi}\sum_ju_j\gamma_j^2
        =e^{\Phi}V_\gamma .
    \]
    Moreover $D>0$: some $\gamma_j$ is nonzero because $V_\gamma>0$, and
    $e^x-1-x>0$ for $x\neq0$.

    \emph{Step 3: the half-space.} The law $P_\phi$ is that of $SY$ when
    $Y$ has law $\Pi_\phi$, and $\xi\cdot(S\nu-w)=X(\nu)$. By
    \eqref{eq:tilt-identity}, and because $e^{-X}\leq e^{-r}$ on
    $\{r\leq X<r+1\}$,
    \[
        P_\phi\big(\{y:\xi\cdot(y-w)\geq0\}\big)
        =e^{-D}\sum_{\nu:\,X(\nu)\geq0}e^{-X(\nu)}\,\mathbb P'(Y=\nu)
        \leq e^{-D}\sum_{r=0}^\infty e^{-r}\,\mathbb P'\big(r\leq X(Y)<r+1\big).
    \]
    Let $Z:=\sum_j\gamma_jY_j=X(Y)+\sum_j\gamma_ju_j$. The event
    $\{r\leq X(Y)<r+1\}$ is contained in
    $\{\abs{Z-z_r}\leq\tfrac12\}$ with
    $z_r:=\sum_j\gamma_ju_j+r+\tfrac12$. Under $\mathbb P'$ the $Y_j$ are
    independent $\mathrm{Poisson}(u_j)$ variables, so \eqref{eq:ramp}
    bounds the probability of each of these events by
    $(1+2\Phi)/\sqrt{V_\gamma}$. Since
    $\sum_{r\geq0}e^{-r}=(1-e^{-1})^{-1}$, this gives the first bound of
    the lemma. The second follows from
    $V_\gamma^{-1/2}\leq e^{\Phi/2}D^{-1/2}$, which is Step~2.
\end{proof}

\subsection{Exchanging respondents with a common response}
\label{subsec:shared-exchange}

The converses rest on one observation: exchanging two respondents that
give the same response, together with their hidden patterns, labels,
degree parameters and edges, preserves the data and the probability of
the state. One finite bound, proved by counting such exchanges, serves
the fixed and the growing regimes; its terms keep $K$, the smallest
community size and the number of exchangeable pairs explicit. We write
$R:=X^{\top}$ for the transpose of the matrix $X$ of counts, the
$n\times L$ array whose row $i$ is the response $x_i$ of respondent $i$, and
call it the response matrix in this subsection.

\begin{lemma}[Exchange bound]
    \label[lemma]{lem:exchange}
    Fix the cell counts, $B$ and $F$, and let $(g,z)$,
    $\vartheta$ and the graph follow the compatible prior of
    \Cref{def:settings}. Let $\hat z=\psi(R,\omega)$ be an estimator of
    the response matrix $R$, with $\omega$ independent of the assignment,
    the degree parameters and the graph. Let $U_0\subseteq[n]$ be an
    auxiliary random set that contains each respondent independently
    with probability $\tfrac12$, independently of the assignment, the
    degree parameters and the graph; it is not part of the data. Let $T'$
    be the number of pairs $\{i,v\}$ of respondents outside $U_0$ with
    $z_i\neq z_v$, $x_i=x_v$. Then, for every integer $m\geq1$,
    \[
        \mathbb P_{\mathrm{prior}}(\mcS(\hat z,z))\leq K2^{-s_*}+\mathbb P_{\mathrm{prior}}(T'<m)+\frac1m .
    \]
\end{lemma}

\begin{proof}
    The set $U_0$ enters only the analysis. For a fixed set
    $U\subseteq[n]$ we call a pair $\{i,v\}$ of respondents outside $U$
    with $z_i\neq z_v$ and $x_i=x_v$ an \emph{exchangeable pair}. Step~1
    shows that relabeling the respondents preserves the joint law of the
    assignment and the graph. Step~2 deduces that exchanging the two
    members of an exchangeable pair changes neither the probability of
    the state, nor the response matrix, nor the labels on $U$. Step~3
    counts exchanges, and Step~4 uses the labels on $U$, which the
    estimator does not see, to fix the relabeling of the communities in
    the analysis and then averages over $U_0$.

    \emph{Step 1: relabeling the respondents.} For
    $\tau\in\Sym([n])$, an assignment $\kappa=(g,z)$, degree parameters
    $\vartheta$ and a graph $A$, put
    \[
        \kappa^\tau:=(g\circ\tau^{-1},z\circ\tau^{-1}),\qquad
        \vartheta^\tau:=\vartheta\circ\tau^{-1},\qquad
        A^\tau_{\tau(i)\tau(v)}:=A_{iv} .
    \]
    Thus respondent $\tau(i)$ has, under
    $(\kappa^\tau,\vartheta^\tau,A^\tau)$, the pattern, the community,
    the degree parameter and the neighbors that $i$ has under
    $(\kappa,\vartheta,A)$, the neighbors being relabeled by $\tau$. We
    record four consequences.
    \begin{enumerate}[label=\textup{(\roman*)}]
        \item The map $\tau$ carries each cell of $\kappa$ onto the cell
        of $\kappa^\tau$ with the same pattern and community, so
        $\kappa^\tau$ has the cell counts of $\kappa$ and the same
        probability under the uniform prior.
        \item Under $(z\circ\tau^{-1},\vartheta^\tau)$ the edge
        $\{\tau(i),\tau(v)\}$ has probability
        $\vartheta_i\vartheta_vB_{z_iz_v}=p_{iv}$. The law of the graph
        is a product over the unordered pairs of respondents, which
        $\tau$ permutes, so for every graph $A_0$,
        \[
            \mathbb P_{z\circ\tau^{-1},\vartheta^\tau}(A=A_0^\tau)=\mathbb P_{z,\vartheta}(A=A_0).
        \]
        \item Let
        $\bar{\mathbb P}_\kappa:=\int\mathbb P_{z,\vartheta}\,dF^{\otimes n}(\vartheta)$
        be the law of the graph given the assignment. The product law
        $F^{\otimes n}$ is invariant under
        $\vartheta\mapsto\vartheta^\tau$, so integrating (ii) gives
        $\bar{\mathbb P}_{\kappa^\tau}(A=A_0^\tau)=\bar{\mathbb P}_\kappa(A=A_0)$.
        The degree parameters move with their respondents; none is
        redrawn.
        \item The pattern sets of $\kappa^\tau$ are the sets $\tau(H_j)$.
        Hence the count vector, and with it the response, of $\tau(i)$
        computed from $(\kappa^\tau,A^\tau)$ equals that of $i$ computed
        from $(\kappa,A)$:
        $\sum_{v'\in\tau(H_j),\,v'\neq\tau(i)}A^\tau_{\tau(i)v'}=\sum_{v\in H_j,\,v\neq i}A_{iv}$.
    \end{enumerate}

    \emph{Step 2: states and single exchanges.} A \emph{state}
    $q=(\kappa,A)$ is an assignment with the given cell counts together
    with a graph. Let $\mathsf J(q)$ be the probability of $q$ under the
    uniform prior and $\bar{\mathbb P}_\kappa$, the degree parameters
    being integrated out, so that $\sum_q\mathsf J(q)=1$. Write $z(q)$
    for the labeling of $q$ and $R(q)$ for its response matrix. For a
    labeling $a\in[K]^n$ let $\mathsf p(q,a)$ be the probability, over
    $\omega$, that the estimator returns $a$ from $R(q)$. Thus
    $\mathsf p(q,a)$ depends on $q$ only through $R(q)$, and
    $\sum_a\mathsf p(q,a)=1$. We say that $a$ \emph{succeeds at} $q$ if
    $\sigma\circ a=z(q)$ for some permutation $\sigma$ of $[K]$. Since
    $\omega$ is independent of the state,
    \begin{equation}
        \label{eq:exchange-success}
        \mathbb P_{\mathrm{prior}}(\mcS(\hat z,z))
        =\sum_q\mathsf J(q)\sum_{a\text{ succeeds at }q}\mathsf p(q,a).
    \end{equation}

    Fix a set $U\subseteq[n]$, and let $\{i,v\}$ be an exchangeable pair
    of $q$, that is, $i,v\notin U$, $z_i(q)\neq z_v(q)$ and the rows $i$
    and $v$ of $R(q)$ are equal. Let $q^{iv}:=(\kappa^\tau,A^\tau)$ for
    the transposition $\tau=(i\,v)$. Then:
    \begin{enumerate}[label=\textup{(\alph*)}]
        \item $\mathsf J(q^{iv})=\mathsf J(q)$, by Step~1(i) and (iii);
        \item $R(q^{iv})=R(q)$, so $\mathsf p(q^{iv},a)=\mathsf p(q,a)$
        for every $a$. Indeed, by Step~1(iv) the matrix $R(q^{iv})$ is
        $R(q)$ with rows $i$ and $v$ exchanged, and these rows are equal;
        \item $(q^{iv})^{iv}=q$, and $z(q^{iv})=z(q)\circ\tau$ differs
        from $z(q)$ exactly at $i$ and $v$, because $z_i(q)\neq z_v(q)$.
        In particular $z(q^{iv})$ and $z(q)$ agree on $U$.
    \end{enumerate}

    \emph{Step 3: counting exchanges.} Fix a labeling $a$. Let
    $q\mapsto\bar a(q)\in[K]^n$ be a map that depends on $q$ only through
    the labels $z(q)|_U$, and let $\mathcal G$ be a set of states each of
    which has $\bar a(q)=z(q)$ and at least $m$ exchangeable pairs. We
    claim that
    \begin{equation}
        \label{eq:swap-count}
        m\sum_{q\in\mathcal G}\mathsf J(q)\,\mathsf p(q,a)\leq\sum_q\mathsf J(q)\,\mathsf p(q,a).
    \end{equation}
    Choose $m$ exchangeable pairs for each $q\in\mathcal G$. The map
    $(q,\{i,v\})\mapsto q^{iv}$ is injective on the chosen pairs. Indeed,
    let $q':=q^{iv}$. By (c) the labels on $U$ are unchanged, so
    $\bar a(q')=\bar a(q)=z(q)$, and $z(q')$ differs from $z(q)$ exactly
    at $i$ and $v$. Hence $\{i,v\}$ is the set of respondents at which
    $z(q')$ and $\bar a(q')$ differ, which is determined by $q'$, and
    then $q=(q')^{iv}$ by (c). By (a) and (b),
    $\mathsf J(q)\,\mathsf p(q,a)=\mathsf J(q^{iv})\,\mathsf p(q^{iv},a)$
    for each chosen pair. The left side of \eqref{eq:swap-count} is
    therefore a sum of $\mathsf J(q')\,\mathsf p(q',a)$ over distinct
    states $q'$, and all terms are nonnegative.

    \emph{Step 4: alignment through the labels on $U$.} Call a state
    $q$ \emph{good for $U$} if $U$ meets every community of $z(q)$ and
    $q$ has at least $m$ exchangeable pairs. For a labeling $a$ define
    $\bar a(q)$ as follows. If some permutation $\sigma$ of $[K]$ has
    $\sigma(a_i)=z_i(q)$ for all $i\in U$, let $\bar a(q):=\sigma\circ a$
    for one such $\sigma$, chosen as a function of $a$ and $z(q)|_U$;
    otherwise let $\bar a(q):=a$. This map depends on $q$ only through
    $z(q)|_U$. It is a device of the proof: the estimator receives
    neither $U$ nor these labels.

    If $q$ is good for $U$ and $a$ succeeds at $q$, then
    $\bar a(q)=z(q)$. To see this, let $\sigma_0\circ a=z(q)$. Then
    $\sigma_0$ matches the labels on $U$, so a permutation $\sigma$ is
    chosen, and $\sigma(a_i)=z_i(q)=\sigma_0(a_i)$ for $i\in U$. Let
    $k\in[n]$. Since $U$ meets every community, there is $i\in U$ with
    $z_i(q)=z_k(q)$; then $\sigma_0(a_i)=\sigma_0(a_k)$, so $a_i=a_k$ and
    $\sigma(a_k)=\sigma(a_i)=z_k(q)$.

    We apply \eqref{eq:swap-count} to the set $\mathcal G_a$ of states
    that are good for $U$ and at which $a$ succeeds, and sum over $a$:
    \[
        m\sum_a\sum_{q\in\mathcal G_a}\mathsf J(q)\,\mathsf p(q,a)
        \leq\sum_q\mathsf J(q)\sum_a\mathsf p(q,a)=1 .
    \]
    In \eqref{eq:exchange-success} we bound the inner sum by one for the
    states that are not good for $U$ and use the last display for the
    others. For every $U\subseteq[n]$,
    \[
        \mathbb P_{\mathrm{prior}}(\mcS(\hat z,z))\leq\sum_{q\text{ not good for }U}\mathsf J(q)+\frac1m .
    \]
    Finally we average this bound over $U=U_0$, which is independent of
    the state; the left side does not depend on $U$. The state fails to
    be good for $U_0$ only if $U_0$ misses a community or $T'<m$. A
    community has at least $s_*$ members, each of which belongs to $U_0$
    independently with probability $\tfrac12$, so $U_0$ misses it with
    probability at most $2^{-s_*}$, and the union bound over the $K$
    communities gives the term $K2^{-s_*}$.
\end{proof}

The bound holds at every $n$, for every number of communities and every
randomized estimator of the response matrix, with no factor counting the
relabelings: the labels on the auxiliary set $U_0$, which appear only in
the proof, fix the relabeling at the price $K2^{-s_*}$. The proofs
of \Cref{thm:latent-degrees} and \Cref{thm:growing} both use it, and
differ only in how they bound the number $T'$ of exchangeable pairs from
below.

The lower bound on $T'$ is also common to the two regimes, up to the
probability $q_0$ that one selected respondent gives the witness
response; only $q_0$ is estimated differently.

\begin{lemma}[Respondents outside $U_0$ with a common response]
    \label[lemma]{lem:hits}
    Fix an assignment and let $U_0$ be as in \Cref{lem:exchange}. Let
    $C$ be an occupied cell, $\mathcal W\subseteq[\vartheta_-,\vartheta_+]$
    a measurable set, $y\in\Z^L$, $t\geq1$ an integer, $q_0>0$, and
    $\mathcal E$ an event determined by $\vartheta$. Suppose
    $p_*\leq\tfrac12$ and that, for every $\vartheta\in\mathcal E$ and
    every set $W\subseteq C$ of $t$ respondents with
    $\vartheta_i\in\mathcal W$, each $i\in W$ has
    $\mathbb P_{g,z}(Sy^{\rm out}_i=y\mid\vartheta)\geq q_0$, the outside counts
    being taken with respect to $W$. Then, for every integer
    $m\leq tq_0/4$, the number $N_C$ of members of $C$ outside $U_0$ with
    response $y$ satisfies
    \[
        \mathbb P_{g,z}(N_C<m)\leq\mathbb P_{g,z}(\mathcal E^c)+\frac4{\abs C}
        +\exp\Big\{t\log2-\frac{\abs C\,F(\mathcal W)}8\Big\}+\frac4{tq_0}+2tp_* ,
    \]
    where $\mathbb P_{g,z}$ is extended to include $U_0$. Suppose that,
    for every assignment with the given cell
    counts, $C$ and $C'$ are two such cells with different communities,
    with the same $y$ and the same $m\geq1$, and the right side of this
    bound is at most $\mathsf H$ for $C$ and at most $\mathsf H'$ for
    $C'$. Then, under the compatible prior, every randomized estimator
    satisfies
    \begin{equation}
        \label{eq:finite-converse}
        \mathbb P_{\mathrm{prior}}(\mcS(\hat z,z))\leq K2^{-s_*}+\mathsf H+\mathsf H'+\frac1m .
    \end{equation}
\end{lemma}

\begin{proof}
    For the first bound the assignment is fixed. We show that enough
    members of $C$ are outside $U_0$ and have a degree parameter in
    $\mathcal W$, select $t$ of them, and bound from below the number of
    selected respondents with response $y$.

    \emph{Step 1: supply.} The set $U_0$ is independent of the degree
    parameters and the graph. The number $M:=\abs{C\setminus U_0}$ is
    binomial with mean $\abs C/2$ and variance $\abs C/4$, so Chebyshev's
    inequality gives
    \[
        \bbp{M<\tfrac14\abs C}\leq\frac{\abs C/4}{(\abs C/4)^2}=\frac4{\abs C} .
    \]
    Let $N$ be the number of $i\in C\setminus U_0$ with
    $\vartheta_i\in\mathcal W$. The degree parameters are independent
    with law $F$ and independent of $U_0$, so on
    $\{M\geq\tfrac14\abs C\}$,
    \[
        \bbe{2^{-N}\mid U_0}=\big(1-\tfrac12F(\mathcal W)\big)^M
        \leq\exp\{-\tfrac18\abs C\,F(\mathcal W)\},
    \]
    and Markov's inequality applied to $2^{-N}$ gives
    \[
        \bbp{N\leq t\mid U_0}=\bbp{2^{-N}\geq2^{-t}\mid U_0}
        \leq\exp\Big\{t\log2-\frac{\abs C\,F(\mathcal W)}8\Big\}.
    \]

    \emph{Step 2: the selected respondents.} On the event
    $\{\vartheta\in\mathcal E,\ N>t\}$ let $W\subseteq C\setminus U_0$
    consist of $t$ respondents with $\vartheta_i\in\mathcal W$, chosen as
    a function of $(\vartheta,U_0)$. We condition on $(\vartheta,U_0)$;
    then $W$ is fixed and does not depend on the graph, and the graph
    has law $\mathbb P_{z,\vartheta}$. Let
    \[
        \mathcal L:=\{i\in W:Sy^{\rm out}_i=y\},
    \]
    the outside counts being taken with respect to $W$. By
    \Cref{lem:outside}(a) the indicators of the events
    $\{i\in\mathcal L\}$, $i\in W$, are independent, and by hypothesis
    each has mean at least $q_0$. Hence $\abs{\mathcal L}$ has mean
    $\bar q\geq tq_0$ and variance at most $\bar q$, and Chebyshev's
    inequality gives
    \[
        \bbp{\abs{\mathcal L}<\tfrac12tq_0\mid\vartheta,U_0}
        \leq\bbp{\abs{\mathcal L}<\tfrac12\bar q\mid\vartheta,U_0}
        \leq\frac4{\bar q}\leq\frac4{tq_0} .
    \]
    The set $\mathcal L$ is a function of the edges between $W$ and its
    complement. By \Cref{lem:outside}(b), more than half of its members
    are spoiled with conditional probability at most
    $2(t-1)p_*\leq2tp_*$. Outside these two events, at least
    $\tfrac12\abs{\mathcal L}\geq\tfrac14tq_0\geq m$ members of
    $\mathcal L$ are unspoiled. By \Cref{lem:outside}(b) an unspoiled
    $i\in\mathcal L$ has $y_i=y^{\rm out}_i$, so its response is
    $x_i=Sy_i=y$; it belongs to $C$ and lies outside $U_0$. Hence
    $N_C\geq m$.

    \emph{Step 3: the first bound.} By Steps~1 and~2, the event
    $\{N_C<m\}$ is contained in the union of
    $\{\vartheta\notin\mathcal E\}$, $\{M<\tfrac14\abs C\}$,
    $\{M\geq\tfrac14\abs C,\ N\leq t\}$ and the two exceptional events of
    Step~2. Adding the five probabilities gives the first bound.

    \emph{Step 4: the converse.} Fix an assignment with the given cell
    counts, and suppose that $N_C\geq m$ and $N_{C'}\geq m$. Since
    $m\geq1$, some member $i$ of $C$ outside $U_0$ has response $y$.
    Each of the $N_{C'}$ members $v$ of $C'$ outside $U_0$ with response
    $y$ has $z_v\neq z_i$, because the two cells have different
    communities, and $x_v=x_i$. These pairs $\{i,v\}$ are distinct and
    are counted by $T'$, so $T'\geq m$. Hence
    $\bbp{T'<m}\leq\mathsf H+\mathsf H'$ given the assignment, and
    therefore under the compatible prior. \Cref{lem:exchange} now gives
    \eqref{eq:finite-converse}. The selected sets $W$ serve only to show
    that $T'$ is large: the exchange in \Cref{lem:exchange} moves the
    degree parameters and the edges with the two respondents and redraws
    nothing after the selection.
\end{proof}

\section{Response laws for a fixed tuple and proof of the converse}\label{app:latent}

This appendix proves \Cref{thm:latent-degrees}(a).
\Cref{subsec:lat-tools} compares the law of one response, given the
degree parameters, with a projected Poisson law.
\Cref{subsec:lat-scales} studies the projected divergence as a function
of the two degree values. \Cref{subsec:lat-lower} combines these results
with the exchange bound of \Cref{lem:hits}. The lemmas of the first two
subsections are also used in the proof of part~(b) in
\Cref{app:adaptive}.

Throughout, \Cref{ass:latent-degrees} holds and $b:=\lgn$. Constants
$C,c$ and thresholds $n_0\geq3$ depend only on the tuple $\prm_F$ unless
stated otherwise, and may change between occurrences. We write
\[
    \bar q:=\max_{a,c}Q_{ac}+1,\qquad
    \bar p_\circ:=\vartheta_+^2\,\bar q\,\frac bn,\qquad
    \theta^\circ_{\min}:=\min_{j,a}\theta^\circ_{ja},\qquad
    \theta^\circ_{\max}:=\max_{j,a}\theta^\circ_{ja},
\]
and $\mathcal M_{j,a}:=\{i\in H_j:z_i=a\}$ for the cell of pattern set
$H_j$ and community $a$, so that $\abs{\mathcal M_{j,a}}=n_{j,a}$. Since
$T_F$ is the support of $F$, almost surely
$\vartheta_i\in T_F\subseteq[\vartheta_-,\vartheta_+]$ for all $i$, and we
work on this event. The degree parameters are latent: they appear below
only in the analysis and never in an estimator.

We fix $n_0$ so large that, for $n\geq n_0$, $\varepsilon_n\leq1$,
$\varepsilon_n\leq\tfrac12\pi_{j,a}$ for every positive $\pi_{j,a}$, and
$\bar p_\circ\leq\tfrac12$. For $n\geq n_0$ and all cell counts and $B$
satisfying \ref{L1}, we then have
\begin{equation}
    \label{eq:lat-standing}
    0\leq(Q_n)_{ac}\leq\bar q,\qquad
    p_{iv}=\vartheta_i\vartheta_vB_{z_iz_v}\leq\bar p_\circ\leq\tfrac12,\qquad
    n_{j,a}\geq\tfrac12\,n\,\pi_{j,a},
\end{equation}
for all communities $a,c$, respondents $i,v$ and cells $(j,a)$. The first
bound holds because $(Q_n)_{ac}\leq Q_{ac}+\varepsilon_n$, the second
because $B=Q_n\,b/n$, and the third because
$n_{j,a}\geq n(\pi_{j,a}-\varepsilon_n)$. In particular
$p_*\leq\bar p_\circ$. Moreover, by \ref{L1} a cell with $\pi_{j,a}=0$ is
empty, so for $n\geq n_0$ a cell is occupied exactly when
$\pi_{j,a}>0$. Every community and every pattern set $H_j$, $j\in[d]$,
is then nonempty, and the pairs of distinct communities over which
\eqref{eq:DH} is minimized are the pairs of communities present in the
sample. All bounds below are uniform over the assignments and the
matrices $B$ that satisfy \ref{L1}.

\subsection{The response law given the degree parameters}\label{subsec:lat-tools}

We fix the assignment $(g,z)$ and condition on $\vartheta$. The graph
then has independent edges with probabilities $p_{iv}$. Let $i$ be a
respondent and let $D\subseteq[n]\setminus\{i\}$ be any set, of any
size. The edges $A_{iv}$, $v\neq i$, are distinct entries of the upper
triangle of $A$, and the deleted count $y^{(D)}_{ji}$ sums them over
$v\in H_j\setminus(D\cup\{i\})$. These index sets are disjoint for
distinct $j$. Hence
\begin{equation}
    \label{eq:lat-deleted}
    \begin{gathered}
    \text{the coordinates }y^{(D)}_{ji},\ j\in[d],\text{ are independent, and}\\
    y^{(D)}_{ji}\text{ is a sum of independent }\mathrm{Bernoulli}(p_{iv})
    \text{ variables},\ v\in H_j\setminus(D\cup\{i\}).
    \end{gathered}
\end{equation}
This is the argument of \Cref{lem:means}, which does not use the
restriction $\abs D\leq1$ made there. The degree parameters of the other
respondents enter the means of these counts only through their sums over
the cells, which the next lemma controls.

\begin{lemma}[Weighted cell sums]
    \label[lemma]{lem:od-sums}
    Let $A_1\geq0$, and put
    \[
        \Delta_n:=(1+\vartheta_+-\vartheta_-)\sqrt n\,(A_1\lgn+1),\qquad
        \eta_n:=C_{A_1}\frac{(\lgn)^2}{\sqrt n},
    \]
    where $C_{A_1}$ is the constant, depending only on $(\prm_F,A_1)$,
    defined in \eqref{eq:od-constant} below.
    \begin{enumerate}[label=\textup{(\alph*)}]
        \item For every $n\geq1$ and every assignment, the event
        $\mathcal E_\vartheta$ that
        \[
            \Big|\sum_{v\in\mathcal M_{j,c}}(\vartheta_v-\mu_F)\Big|
            \leq\Delta_n
            \qquad\text{for all }j\in\{0,\dots,d\},\ c\in[K]
        \]
        has probability at least $1-2K(d+1)n^{-A_1}$.
        \item Let $n\geq n_0$, and let the cell counts and $B$ satisfy
        \ref{L1}. On $\mathcal E_\vartheta$, for every respondent $i$,
        every $D\subseteq[n]\setminus\{i\}$ and every $j\in[d]$, the
        conditional mean
        $\mu_j:=\bbe{y^{(D)}_{ji}\mid g,z,\vartheta}$ satisfies
        \[
            \abs{\mu_j-\vartheta_i\,\theta^\circ_{jz_i}\lgn}
            \leq\eta_n+(1+\abs D)\,\bar p_\circ .
        \]
    \end{enumerate}
\end{lemma}

\begin{proof}
    (a) Put $r:=\vartheta_+-\vartheta_-$ and $R:=(1+r)\sqrt n$, and let
    $X$ be a random variable with $\bbe X=0$ and $\abs X\leq r$. For
    real $\tau$ with $\abs\tau r\leq1$, the inequality
    $e^x\leq1+x+x^2$ for $\abs x\leq1$, applied to $x=\tau X$, gives
    \begin{equation}
        \label{eq:od-mgf}
        \bbe{e^{\tau X}}\leq1+\tau^2r^2\leq e^{\tau^2r^2}.
    \end{equation}
    Fix a cell $T:=\mathcal M_{j,c}$, a sign
    $\tau\in\{1/R,-1/R\}$ and $\alpha:=A_1\lgn+1$. The assignment is
    fixed, so the variables $\vartheta_v-\mu_F$, $v\in T$, are
    independent and centered, and they are bounded by $r$ in absolute
    value because $\vartheta_v$ and $\mu_F$ lie in
    $[\vartheta_-,\vartheta_+]$. Since $\abs\tau r\leq1$, Markov's
    inequality and \eqref{eq:od-mgf} give
    \[
        \bbp{\tau\sum_{v\in T}(\vartheta_v-\mu_F)\geq\alpha}
        \leq e^{-\alpha}\prod_{v\in T}\bbe{e^{\tau(\vartheta_v-\mu_F)}}
        \leq\exp\Big\{\abs T\frac{r^2}{R^2}-\alpha\Big\}
        \leq e^{1-\alpha}=n^{-A_1},
    \]
    where we used $\abs T\leq n$ and $r^2/R^2\leq1/n$. Because
    $R\alpha=\Delta_n$, the event
    $\{\abs{\sum_{v\in T}(\vartheta_v-\mu_F)}\geq\Delta_n\}$ is contained
    in the union of the two events just bounded, and so has probability
    at most $2n^{-A_1}$. A union bound over the $K(d+1)$ cells gives (a).

    (b) Let $a:=z_i$ and $j\in[d]$. By \eqref{eq:lat-deleted} and
    $B=Q_n\,b/n$,
    \begin{equation}
        \label{eq:od-mean}
        \mu_j=\sum_{v\in H_j\setminus(D\cup\{i\})}\vartheta_i\vartheta_vB_{az_v}
        =\frac{\vartheta_i\,b}n\Big[\sum_{v\in H_j}\vartheta_v(Q_n)_{az_v}
        -\sum_{v\in H_j\cap(D\cup\{i\})}\vartheta_v(Q_n)_{az_v}\Big].
    \end{equation}
    We group the first sum by communities and center the degree
    parameters. Since $Q_n$ is symmetric,
    \[
        \sum_{v\in H_j}\vartheta_v(Q_n)_{az_v}
        =\sum_{c}(Q_n)_{ac}\sum_{v\in\mathcal M_{j,c}}(\vartheta_v-\mu_F)
        +\mu_F\sum_{c}n_{j,c}\,(Q_n)_{ca}.
    \]
    We bound the three contributions to
    $\mu_j-\vartheta_i\theta^\circ_{ja}b$ in turn, using
    \eqref{eq:lat-standing}.

    \emph{The centered sums.} On $\mathcal E_\vartheta$ each inner sum is
    at most $\Delta_n$ in absolute value and $(Q_n)_{ac}\leq\bar q$, so
    the first term is at most $K\bar q\,\Delta_n$ in absolute value.

    \emph{The deleted respondents.} The second sum in \eqref{eq:od-mean}
    has at most $1+\abs D$ terms, each in $[0,\vartheta_+\bar q]$.

    \emph{The cell counts.} For each $c$, since $n_{j,c}/n\leq1$,
    \ref{L1} gives
    \[
        \Big|\frac{n_{j,c}}n(Q_n)_{ca}-\pi_{j,c}Q_{ca}\Big|
        \leq\abs{(Q_n)_{ca}-Q_{ca}}+\Big|\frac{n_{j,c}}n-\pi_{j,c}\Big|\,Q_{ca}
        \leq\varepsilon_n(1+Q_{ca}).
    \]
    Recall that $\theta^\circ_{ja}=\mu_F\sum_c\pi_{j,c}Q_{ca}$. Combining
    the three bounds in \eqref{eq:od-mean}, and using
    $\vartheta_i\leq\vartheta_+$ and $\mu_F\leq\vartheta_+$,
    \[
        \abs{\mu_j-\vartheta_i\theta^\circ_{ja}b}
        \leq\frac{\vartheta_+b}n\,K\bar q\,\Delta_n
        +(1+\abs D)\,\vartheta_+^2\bar q\,\frac bn
        +\vartheta_+^2\,b\,\varepsilon_n\sum_c(1+Q_{ca}).
    \]
    The middle term is $(1+\abs D)\bar p_\circ$. Since $b\geq1$ for
    $n\geq3$, we have $\Delta_n\leq(1+r)(A_1+1)\,b\sqrt n$, and
    $\varepsilon_n=c_0\sqrt{b/n}\leq c_0\,b/\sqrt n$. The first and the
    last terms together are therefore at most $\eta_n=C_{A_1}b^2/\sqrt n$
    with
    \begin{equation}
        \label{eq:od-constant}
        C_{A_1}:=\vartheta_+K\bar q\,(1+\vartheta_+-\vartheta_-)(A_1+1)
        +\vartheta_+^2c_0\max_a\sum_c(1+Q_{ca}).
    \end{equation}
    This proves (b).
\end{proof}

We next compare the probability that a sum of independent Bernoulli
variables takes a moderate value with the corresponding Poisson
probability. The comparison holds up to fixed factors when the mean of
the sum is known up to an error that is small relative to the value.

\begin{lemma}[A moderate count]
    \label[lemma]{lem:lat-atom}
    Let $X=\sum_r\xi_r$ with independent $\xi_r\sim\mathrm{Bernoulli}(p_r)$,
    $0\leq p_r\leq p_\circ\leq\tfrac12$ and $\lambda:=\sum_rp_r$. Let
    $\mu,m,\delta,J$ be reals with $0<m\leq\min\{\mu,\lambda\}$,
    $\abs{\lambda-\mu}\leq\delta$, and
    \begin{equation}
        \label{eq:lat-atom-cond}
        \delta\Big(1+\frac Jm\Big)\leq1,\qquad 2Jp_\circ\leq1,\qquad\lambda p_\circ\leq1,\qquad J^2p_\circ\leq m.
    \end{equation}
    Then, for every integer $0\leq k\leq J$,
    \[
        \tfrac12e^{-2}\,\Poi(\mu;k)\leq\bbp{X=k}\leq e^2\,\Poi(\mu;k).
    \]
\end{lemma}

\begin{proof}
    \emph{Changing the mean.} We have
    $\Poi(\lambda;k)/\Poi(\mu;k)=e^{\mu-\lambda}(\lambda/\mu)^k$. Since
    $\lambda,\mu\geq m$ and $\abs{\lambda-\mu}\leq\delta$, both
    $\lambda/\mu$ and $\mu/\lambda$ are at most
    $1+\delta/m\leq e^{\delta/m}$. With $k\leq J$ and the first condition
    in \eqref{eq:lat-atom-cond},
    \begin{equation}
        \label{eq:lat-atom-ratio}
        e^{-1}\leq e^{-\delta(1+k/m)}\leq\frac{\Poi(\lambda;k)}{\Poi(\mu;k)}
        \leq e^{\delta(1+k/m)}\leq e.
    \end{equation}

    \emph{Upper bound.} \Cref{lem:pb-point}(a) gives
    $\bbp{X=k}\leq\Poi(\lambda;k)(1-p_\circ)^{-k}$; the lemma is stated
    with $\max_rp_r$ in place of $p_\circ$, and its right side increases
    with this quantity. Since $1-p\geq e^{-2p}$ for $p\in[0,\tfrac12]$,
    the second condition in \eqref{eq:lat-atom-cond} gives
    $(1-p_\circ)^k\geq e^{-2kp_\circ}\geq e^{-1}$. With
    \eqref{eq:lat-atom-ratio},
    $\bbp{X=k}\leq e\,\Poi(\lambda;k)\leq e^2\,\Poi(\mu;k)$.

    \emph{Lower bound.} \Cref{lem:pb-point}(b) gives
    \[
        \bbp{X=k}\geq\Poi(\lambda;k)\,e^{-\lambda p_\circ}
        \Big(1-\frac{k(k-1)p_\circ}{2\lambda}\Big),
    \]
    again with $p_\circ$ in place of $\max_rp_r$, which only decreases
    the right side. By the third condition
    $e^{-\lambda p_\circ}\geq e^{-1}$, and by the fourth, with
    $\lambda\geq m$ and $k\leq J$,
    $k(k-1)p_\circ/(2\lambda)\leq J^2p_\circ/(2m)\leq\tfrac12$. Hence
    $\bbp{X=k}\geq\tfrac12e^{-1}\Poi(\lambda;k)\geq\tfrac12e^{-2}\Poi(\mu;k)$
    by \eqref{eq:lat-atom-ratio}.
\end{proof}

The next lemma is the form in which both parts of
\Cref{thm:latent-degrees} use the two preceding ones. Given the degree
parameters, the response of a respondent with degree parameter
$\vartheta_i$ and community $z_i$ has, up to fixed factors, the projected
Poisson law with profile $\vartheta_i\theta^\circ_{z_i}\lgn$, even after
a set of respondents of size $n/(\lgn)^2$ is deleted.

\begin{lemma}[Response law given the degree parameters]
    \label[lemma]{lem:od-compare}
    Fix $A_1\geq0$ and $J\geq0$. There is $n_0$, depending only on
    $(\prm_F,A_1,J)$, such that the following holds for every
    $n\geq n_0$, every assignment and $B$ satisfying \ref{L1}, and every
    $\vartheta$ in the event $\mathcal E_\vartheta$ of
    \Cref{lem:od-sums}. For every respondent $i$, with
    $\phi:=\vartheta_i\theta^\circ_{z_i}\lgn$, every
    $D\subseteq[n]\setminus\{i\}$ with $\abs D\leq n/(\lgn)^2$, and every
    $y\in\Z^L$ with $\nrm y_1\leq J\lgn$,
    \[
        \big(\tfrac12e^{-2}\big)^dP_\phi(y)\leq\bbp{x^{(D)}_i=y\mid g,z,\vartheta}
        \leq e^{2d}P_\phi(y).
    \]
\end{lemma}

\begin{proof}
    If $d=0$, all three terms equal $\one\{y=0\}$, so let $d\geq1$. Put
    \[
        s_0:=\tfrac12\vartheta_-\theta^\circ_{\min},\qquad
        \eta_*:=\frac1{1+J/s_0}\in(0,1].
    \]

    \emph{Step 1: the choice of $n_0$.} Let $\mu_j$ be the conditional
    mean of $y^{(D)}_{ji}$. For $\abs D\leq n/b^2$ we have
    $(1+\abs D)\bar p_\circ\leq\vartheta_+^2\bar q\,(b/n+1/b)$, so
    \Cref{lem:od-sums}(b) gives
    \begin{equation}
        \label{eq:od-accuracy}
        \abs{\mu_j-\phi_j}\leq\eta_n+\vartheta_+^2\bar q\Big(\frac bn+\frac1b\Big)
        \qquad(j\in[d]),
    \end{equation}
    and the right side tends to zero. We take $n_0$ so large that, for
    $n\geq n_0$, the right side of \eqref{eq:od-accuracy} is at most
    $\eta_*$, $\eta_*\leq s_0b$, and
    \begin{equation}
        \label{eq:od-sparse}
        2Jb\,\bar p_\circ\leq1,\qquad(Jb)^2\bar p_\circ\leq s_0b,\qquad
        (\vartheta_+\theta^\circ_{\max}+1)\,b\,\bar p_\circ\leq1.
    \end{equation}
    The three conditions in \eqref{eq:od-sparse} hold for large $n$
    because $\bar p_\circ$ is a constant multiple of $b/n$ and
    $b^2/n\to0$.

    \emph{Step 2: the means.} Let $n\geq n_0$. Since
    $\vartheta_i\geq\vartheta_-$, every coordinate of $\phi$ satisfies
    $\phi_j\geq\vartheta_-\theta^\circ_{\min}b=2s_0b$ and
    $\phi_j\leq\vartheta_+\theta^\circ_{\max}b$. By
    \eqref{eq:od-accuracy} and the choice of $n_0$,
    \[
        \abs{\mu_j-\phi_j}\leq\eta_*,\qquad
        \mu_j\geq\phi_j-\eta_*\geq s_0b,\qquad
        \mu_j\leq\phi_j+\eta_*\leq(\vartheta_+\theta^\circ_{\max}+1)\,b.
    \]

    \emph{Step 3: one count vector.} Let $k\in\Z^d_{\geq0}$ with $Sk=y$.
    Every pattern $s^j$ has an entry equal to one, say the entry $l$, and
    then $k_j\leq(Sk)_l=y_l$; hence $k_j\leq\nrm y_1\leq Jb$ for all $j$.
    By \eqref{eq:lat-deleted} and \eqref{eq:lat-standing}, the count
    $y^{(D)}_{ji}$ is a sum of independent Bernoulli variables with
    parameters at most $\bar p_\circ\leq\tfrac12$ and total mean $\mu_j$.
    We apply \Cref{lem:lat-atom} to it with
    \[
        \lambda:=\mu_j,\qquad\mu:=\phi_j,\qquad m:=s_0b,\qquad
        \delta:=\eta_*,\qquad p_\circ:=\bar p_\circ,
    \]
    and with $Jb$ in the role of $J$. Its hypotheses hold: by Step~2,
    $0<m\leq\min\{\mu,\lambda\}$ and $\abs{\lambda-\mu}\leq\delta$; the
    first condition in \eqref{eq:lat-atom-cond} reads
    $\eta_*(1+Jb/(s_0b))=1$; the second and the fourth are the first two
    conditions in \eqref{eq:od-sparse}; and the third follows from the
    upper bound on $\mu_j$ and the last condition in
    \eqref{eq:od-sparse}. Since the $d$ coordinates of $y^{(D)}_i$ are
    independent, multiplying the resulting bounds over $j$ gives
    \begin{equation}
        \label{eq:od-vector}
        \big(\tfrac12e^{-2}\big)^d\,\Pi_\phi(k)\leq\bbp{y^{(D)}_i=k\mid g,z,\vartheta}\leq e^{2d}\,\Pi_\phi(k).
    \end{equation}

    \emph{Step 4: the response.} Since $x^{(D)}_i=Sy^{(D)}_i$, the
    probability in the statement is the sum of the middle term of
    \eqref{eq:od-vector} over the finitely many $k\in\Z^d_{\geq0}$ with
    $Sk=y$, and $P_\phi(y)$ is the sum of $\Pi_\phi(k)$ over the same
    set. Summing \eqref{eq:od-vector} gives the claim. If there is no
    such $k$, all three terms vanish.
\end{proof}

The factors $(\tfrac12e^{-2})^d$ and $e^{2d}$ do not tend to one. They
are constants, and this is all that the two parts of the theorem use.

\subsection{The divergence as a function of two scales}\label{subsec:lat-scales}

The threshold \eqref{eq:DH} minimizes the projected divergence over two
degree values that range independently. In this subsection $d\geq1$,
$\phi^\circ,\psi^\circ\in\R^d_{>0}$ are two fixed positive profiles, and
\[
    D(s,t):=D^S(s\phi^\circ,t\psi^\circ)\qquad(s,t>0).
\]
In the proof of the theorem, $\phi^\circ=\theta^\circ_a$ and
$\psi^\circ=\theta^\circ_c$ for two distinct communities. We use two
scaling identities, both immediate from the definitions: for
$\psi\in\R^d_{>0}$, $v\in\R^d_{\geq0}$ and $t,c>0$,
\begin{equation}
    \label{eq:lat-scaling}
    I_{t\psi}(tv)=t\,I_\psi(v),\qquad D^S(c\phi,c\psi)=c\,D^S(\phi,\psi).
\end{equation}

\begin{lemma}[The divergence in the two scales]
    \label[lemma]{lem:lat-D}
    \begin{enumerate}[label=\textup{(\roman*)}]
        \item The function $D$ is continuous on $(0,\infty)^2$. In
        particular, the minimum in \eqref{eq:DH} is attained.
        \item For fixed $s>0$, the function $t\mapsto D(s,t)$ is convex
        on $(0,\infty)$, and for every $h>0$ it takes the value $h$ at
        most twice.
        \item Let $0<l\leq U$ and $H>0$. There is $C$, depending only on
        $(S,l,U,H)$, such that for all
        $\phi,\psi\in[l,U]^d$ with $D^S(\phi,\psi)\geq H$ and all
        $n\geq2$,
        \[
            \sum_y\min\{P_{\phi\lgn}(y),P_{\psi\lgn}(y)\}
            \leq\frac C{\sqrt{\lgn}}\,n^{-D^S(\phi,\psi)}.
        \]
    \end{enumerate}
\end{lemma}

\begin{proof}
    We prove (ii) first and deduce (i) from it; part (iii) is
    independent of the other two.

    \emph{Proof of} (ii). Fix $s>0$ and write $\phi:=s\phi^\circ$,
    $\psi:=\psi^\circ$ and $f(t):=D^S(\phi,t\psi)=D(s,t)$.

    \emph{Step 1: lifts at one scale.} We claim that for every $t>0$
    there are $u,v\in\R^d_{>0}$ with
    \begin{equation}
        \label{eq:lat-endpoint}
        Su=t\,Sv,\qquad I_\phi(u)\leq f(t),\qquad t\,I_\psi(v)\leq f(t).
    \end{equation}
    By \Cref{lem:contact}, applied to the profiles $\phi$ and $t\psi$,
    the function $\max\{I^S_\phi,I^S_{t\psi}\}$ attains its minimum
    $f(t)$ at a point $w_*\in\mcC_S^\circ$. By \Cref{lem:rate}(iii) the
    minimizing lifts $u$ and $k$ of $w_*$, for $\phi$ and for $t\psi$
    respectively, are positive, and
    $I_\phi(u)=I^S_\phi(w_*)\leq f(t)$ and
    $I_{t\psi}(k)=I^S_{t\psi}(w_*)\leq f(t)$. Put $v:=k/t$. Then
    $Su=w_*=Sk=t\,Sv$, and $I_{t\psi}(k)=t\,I_\psi(v)$ by
    \eqref{eq:lat-scaling}.

    \emph{Step 2: convexity.} Let $t_1,t_2>0$ and $\alpha,\beta>0$ with
    $\alpha+\beta=1$. Take $(u_\iota,v_\iota)$ as in
    \eqref{eq:lat-endpoint} for $t=t_\iota$, $\iota\in\{1,2\}$, and put
    \[
        \bar t:=\alpha t_1+\beta t_2,\qquad\bar u:=\alpha u_1+\beta u_2,\qquad
        \bar k:=\alpha t_1v_1+\beta t_2v_2.
    \]
    Then $S\bar u=\alpha t_1Sv_1+\beta t_2Sv_2=S\bar k$, so the pair
    $(\bar u,\bar k)$ is feasible in the definition of
    $D^S(\phi,\bar t\psi)$. We bound its two rates. First, $I_\phi$ is
    convex by \Cref{lem:rate}(i), so
    \begin{equation}
        \label{eq:lat-chord-u}
        I_\phi(\bar u)\leq\alpha I_\phi(u_1)+\beta I_\phi(u_2)
        \leq\alpha f(t_1)+\beta f(t_2).
    \end{equation}
    Second, $\bar k/\bar t$ is the convex combination of $v_1$ and $v_2$
    with the positive weights $\alpha t_1/\bar t$ and
    $\beta t_2/\bar t$. By \eqref{eq:lat-scaling} and the convexity of
    $I_\psi$,
    \begin{equation}
        \label{eq:lat-chord-k}
        I_{\bar t\psi}(\bar k)=\bar t\,I_\psi(\bar k/\bar t)
        \leq\alpha t_1I_\psi(v_1)+\beta t_2I_\psi(v_2)
        \leq\alpha f(t_1)+\beta f(t_2).
    \end{equation}
    Therefore
    $f(\bar t)\leq\max\{I_\phi(\bar u),I_{\bar t\psi}(\bar k)\}
    \leq\alpha f(t_1)+\beta f(t_2)$,
    which is the convexity of $f$.

    \emph{Step 3: no three equal positive values.} Suppose that $f$
    takes a value $h>0$ at three points $x<y<z$. Apply Step~2 with
    $t_1:=x$, $t_2:=z$, $\alpha:=(z-y)/(z-x)$ and $\beta:=(y-x)/(z-x)$,
    so that $\bar t=y$ and $f(t_1)=f(t_2)=f(\bar t)=h$. Put
    $w:=S\bar u=S\bar k$. By \eqref{eq:lat-chord-u} and
    \eqref{eq:lat-chord-k},
    \[
        I^S_\phi(w)\leq I_\phi(\bar u)\leq h,\qquad
        I^S_{\bar t\psi}(w)\leq I_{\bar t\psi}(\bar k)\leq h .
    \]
    Since $h=f(\bar t)$ is the minimum of
    $\max\{I^S_\phi,I^S_{\bar t\psi}\}$, the point $w$ is a minimizer,
    and since $h>0$, \Cref{lem:contact} gives
    $I^S_\phi(w)=I^S_{\bar t\psi}(w)=h$. Every inequality in
    \eqref{eq:lat-chord-u} and \eqref{eq:lat-chord-k} is therefore an
    equality. The functions $I_\phi$ and $I_\psi$ are strictly convex by
    \Cref{lem:rate}(i) and all the weights are positive, so equality in
    the first inequality of \eqref{eq:lat-chord-u} forces $u_1=u_2$, and
    equality in the first inequality of \eqref{eq:lat-chord-k} forces
    $v_1=v_2=:v$. By \eqref{eq:lat-endpoint},
    \[
        t_1\,Sv=Su_1=Su_2=t_2\,Sv .
    \]
    The vector $v$ is positive and $S$ is a nonzero matrix with entries
    in $\{0,1\}$, so $Sv\neq0$ and $t_1=t_2$. This contradicts $x<z$ and
    proves (ii).

    \emph{Proof of} (i). A convex function on an open interval is
    continuous, so by (ii) with $s=1$ the function
    $r\mapsto D^S(\phi^\circ,r\psi^\circ)$ is continuous on $(0,\infty)$.
    By \eqref{eq:lat-scaling},
    \[
        D(s,t)=s\,D^S\big(\phi^\circ,(t/s)\,\psi^\circ\big)\qquad(s,t>0),
    \]
    which is a continuous function of $(s,t)$ on $(0,\infty)^2$. The
    set $T_F$ is a compact subset of $(0,\infty)$ and there are finitely
    many pairs of distinct communities, so the minimum in \eqref{eq:DH}
    is attained.

    \emph{Proof of} (iii). Let $\phi,\psi\in[l,U]^d$ with
    $D_*:=D^S(\phi,\psi)\geq H$. The plan is the following. At a minimizer
    of the maximum of the two projected rates, the two rates have
    opposite gradients. We show that these gradients are bounded in
    terms of $(l,U,d)$ only, bound the mass that each law gives to the
    half-space on its own side by \Cref{lem:halfspace}, and note that
    every response lies in one of the two half-spaces.

    \emph{Step 1: the contact point.} Since $D_*>0$,
    \Cref{lem:contact} gives a minimizer $w_*\in\mcC_S^\circ$ with
    $I^S_\phi(w_*)=I^S_\psi(w_*)=D_*$, and gradients
    $\xi_\phi,\xi_\psi$ of the two projected rates at $w_*$ with
    \begin{equation}
        \label{eq:lat-opposed}
        (1-\alpha)\,\xi_\phi+\alpha\,\xi_\psi=0\qquad\text{for some }\alpha\in(0,1).
    \end{equation}
    Put $\gamma_j:=\xi_\phi\cdot s^j$ and $\gamma'_j:=\xi_\psi\cdot s^j$.
    By \eqref{eq:tilt} the minimizing lifts of $w_*$ are
    \[
        u_j=\phi_je^{\gamma_j},\qquad u'_j=\psi_je^{\gamma'_j}\qquad(j\in[d]),
    \]
    so that $Su=Su'=w_*$ and $I_\phi(u)=I_\psi(u')=D_*$. By
    \eqref{eq:lat-opposed},
    $(1-\alpha)\gamma_j+\alpha\gamma'_j=0$, and hence
    $\gamma_j\gamma'_j\leq0$ for every $j$.

    \emph{Step 2: bounded tilts.} Let $A:=\log(2U/l)>0$ and
    $\Phi_0:=A+2dUA/l$. We show that, for every $j\in[d]$,
    \begin{equation}
        \label{eq:lat-tilt-bound}
        \abs{\gamma_j}\leq\Phi_0,\qquad\abs{\gamma'_j}\leq\Phi_0,
        \qquad\text{and hence}\qquad
        l\,e^{-\Phi_0}\leq u_j,\,u'_j\leq U\,e^{\Phi_0}.
    \end{equation}
    The bounds on the lifts follow from those on the tilts because
    $u_j=\phi_je^{\gamma_j}$ and $u'_j=\psi_je^{\gamma'_j}$ with
    $\phi_j,\psi_j\in[l,U]$. The constant $\Phi_0$ depends only on
    $(l,U,d)$, and not on $H$. We prove the bound for $\gamma_j$; the
    bound for $\gamma'_j$ follows by exchanging the roles of $\phi$ and
    $\psi$. Put $\tau_j:=\gamma_j(u_j-u'_j)$. Since
    $\sum_j\gamma_ju_j=\xi_\phi\cdot Su$ and
    $\sum_j\gamma_ju'_j=\xi_\phi\cdot Su'$, and $Su=Su'$,
    \begin{equation}
        \label{eq:lat-tau}
        \sum_{j=1}^d\tau_j=0 .
    \end{equation}
    We bound each $\tau_j$ from below, using $\phi_j,\psi_j\in[l,U]$ and
    the opposite signs of $\gamma_j$ and $\gamma'_j$.
    \begin{itemize}[leftmargin=1.6em,itemsep=1pt,topsep=2pt]
        \item If $\gamma_j\geq A$, then $u_j\geq le^A=2U$, and
        $\gamma'_j\leq0$ gives $u'_j\leq\psi_j\leq U$. Hence
        $u_j-u'_j\geq U\geq l/2$ and
        $\tau_j\geq\tfrac12l\,\abs{\gamma_j}$.
        \item If $\gamma_j\leq-A$, then $u_j\leq Ue^{-A}=l/2$, and
        $\gamma'_j\geq0$ gives $u'_j\geq\psi_j\geq l$. Hence
        $u'_j-u_j\geq l/2$ and again
        $\tau_j\geq\tfrac12l\,\abs{\gamma_j}$.
        \item If $0\leq\gamma_j<A$, then $\gamma'_j\leq0$ gives
        $u_j-u'_j\geq-u'_j\geq-U$, so $\tau_j\geq-UA$. If
        $-A<\gamma_j<0$, then $u_j\leq\phi_j\leq U$ gives
        $u_j-u'_j\leq U$, so again $\tau_j\geq-UA$.
    \end{itemize}
    Thus $\tau_i\geq-UA$ for every $i$. If $\abs{\gamma_j}\geq A$, the
    first two cases and \eqref{eq:lat-tau} give
    \[
        \tfrac12l\,\abs{\gamma_j}\leq\tau_j=-\sum_{i\neq j}\tau_i\leq dUA,
    \]
    that is, $\abs{\gamma_j}\leq2dUA/l$. In either case
    $\abs{\gamma_j}\leq\Phi_0$.

    \emph{Step 3: one half-space.} Let $n\geq2$, so that $\lgn>0$. We
    apply \Cref{lem:halfspace} to the profile $\phi\lgn$ and the vector
    $\xi_\phi$. In the notation of that lemma, the tilted lift is
    $u\lgn$, its image is $w_*\lgn$, its rate is
    $I_{\phi\lgn}(u\lgn)=D_*\lgn$ by \eqref{eq:lat-scaling}, and
    $V_\gamma=\lgn\sum_ju_j\gamma_j^2$. The last quantity is positive:
    since $D_*>0$ we have $u\neq\phi$, so some $\gamma_j$ is nonzero. By
    \eqref{eq:lat-tilt-bound} we may take $\Phi:=\Phi_0$. With
    $C_0:=(1+2\Phi_0)\,e^{\Phi_0/2}/((1-e^{-1})\sqrt H)$, the lemma gives
    \begin{equation}
        \label{eq:lat-halfspace}
        P_{\phi\lgn}\big(\{y:\xi_\phi\cdot(y-w_*\lgn)\geq0\}\big)
        \leq\frac{(1+2\Phi_0)e^{\Phi_0/2}}{1-e^{-1}}\,
        \frac{e^{-D_*\lgn}}{\sqrt{D_*\lgn}}
        \leq\frac{C_0}{\sqrt{\lgn}}\,n^{-D_*},
    \end{equation}
    where the last step uses $D_*\geq H$. In the same way, with $\psi$,
    $\xi_\psi$ and the lift $u'\lgn$, which has the same image
    $w_*\lgn$,
    \[
        P_{\psi\lgn}\big(\{y:\xi_\psi\cdot(y-w_*\lgn)\geq0\}\big)
        \leq\frac{C_0}{\sqrt{\lgn}}\,n^{-D_*}.
    \]

    \emph{Step 4: the overlap.} Let $y\in\Z^L$ and
    $\delta_y:=y-w_*\lgn$. By \eqref{eq:lat-opposed},
    $(1-\alpha)\,\xi_\phi\cdot\delta_y+\alpha\,\xi_\psi\cdot\delta_y=0$
    with positive weights, so $\xi_\phi\cdot\delta_y\geq0$ or
    $\xi_\psi\cdot\delta_y\geq0$. Consequently
    \[
        \min\{P_{\phi\lgn}(y),P_{\psi\lgn}(y)\}
        \leq P_{\phi\lgn}(y)\,\one\{\xi_\phi\cdot\delta_y\geq0\}
        +P_{\psi\lgn}(y)\,\one\{\xi_\psi\cdot\delta_y\geq0\}.
    \]
    Summing over $y$ and using the two half-space bounds of Step~3
    gives (iii) with $C:=2C_0$, which depends only on $(S,l,U,H)$.
\end{proof}

We next construct a finite mesh of scales. The proof of part~(b)
replaces a supremum of projected Poisson probabilities over a compact
set of scales by a maximum over such a mesh, at the price of a constant
factor. We record the construction here because it rests on the same
one-parameter structure. Let
$\mathcal T\subseteq(0,\infty)$ be a nonempty compact set of scales, let
$n\geq3$, so that $b\geq1$, and put $q_b:=b^{-1/2}\leq1$. Let
$r_-\leq r_+$ be the smallest and the largest points of the compact set
$\log\mathcal T$. For each integer $k$ with
$\lfloor r_-/q_b\rfloor\leq k\leq\lfloor r_+/q_b\rfloor$, if the cell
$[kq_b,(k+1)q_b]$ meets $\log\mathcal T$, we keep the smallest and the
largest points of $\log\mathcal T$ in this cell. Let
$\log\mathcal T_b$ be the finite set of kept points and
$\mathcal T_b\subseteq\mathcal T$ the set of their exponentials. The
mesh has two properties.
\begin{enumerate}[label=\textup{(M\arabic*)},leftmargin=2.6em,itemsep=0pt,topsep=2pt]
    \item\label{M1} For every $r\in\log\mathcal T$ there are kept points
    $r_1\leq r\leq r_2$ with $r_2-r_1\leq q_b$.
    \item\label{M2} For all real $x$ and $h\geq0$,
    $q_b\,\#(\log\mathcal T_b\cap[x,x+h])\leq6(q_b+h)$. In particular
    $q_b\,\abs{\mathcal T_b}\leq6(1+r_+-r_-)$.
\end{enumerate}
For \ref{M1}, the point $r$ lies in the cell with index
$k=\lfloor r/q_b\rfloor$, which is in the stated range; the smallest and
the largest points of $\log\mathcal T$ in this cell are kept, they
bracket $r$, and they are at distance at most $q_b$. For \ref{M2}, a
kept point in $[x,x+h]$ was kept from a cell with index $k$ satisfying
$(k+1)q_b\geq x$ and $kq_b\leq x+h$, that is,
$\lfloor x/q_b\rfloor-1\leq k\leq\lfloor(x+h)/q_b\rfloor$. There are
fewer than $h/q_b+3$ such indices and each cell contributes at most two
points, so the number of kept points in $[x,x+h]$ is less than
$2h/q_b+6$. The second claim is the case $x=r_-$, $h=r_+-r_-$, with
$q_b\leq1$.

\begin{lemma}[The supremum on a mesh]
    \label[lemma]{lem:lat-mesh}
    Let $\psi\in\R^d_{>0}$, $x\in\Z^L$ and $n\geq3$. The supremum
    $\sup_{s\in\mathcal T}P_{bs\psi}(x)$ is attained on $\mathcal T$,
    and
    \[
        \sup_{s\in\mathcal T}P_{bs\psi}(x)
        \leq\exp\Big\{\frac{(\max\mathcal T)\,\nrm\psi_1}8\Big\}\,
        \max_{t\in\mathcal T_b}P_{bt\psi}(x).
    \]
\end{lemma}

\begin{proof}
    \emph{Step 1: a finite expansion.} Let $F_x$ be the set of
    $k\in\Z^d_{\geq0}$ with $Sk=x$. It is finite, because
    $k_j\leq\nrm x_1$ for every $j$, as in Step~3 of the proof of
    \Cref{lem:od-compare}. Put $\Lambda:=b\,\nrm\psi_1$ and
    $C_k:=\prod_j(b\psi_j)^{k_j}/k_j!\geq0$. Writing the scale as $e^r$,
    the definition of $\Pi$ gives
    \begin{equation}
        \label{eq:lat-expansion}
        p(r):=P_{be^r\psi}(x)=\sum_{k\in F_x}C_k\exp\{\abs k\,r-\Lambda e^r\}\qquad(r\in\R).
    \end{equation}
    If $F_x$ is empty, $p\equiv0$ and there is nothing to prove. In
    general $p$ is continuous, so it attains its supremum over the
    compact set $\log\mathcal T$.

    \emph{Step 2: the chord of the exponential.} Let $x_1,x_2\leq\rho$
    and $\tau\in[0,1]$. The function
    $z\mapsto\tfrac12e^\rho z^2-e^z$ has second derivative
    $e^\rho-e^z\geq0$ on $(-\infty,\rho]$ and is therefore convex there.
    Writing out the convexity inequality at
    $(1-\tau)x_1+\tau x_2$ and using
    $(1-\tau)x_1^2+\tau x_2^2-((1-\tau)x_1+\tau x_2)^2=\tau(1-\tau)(x_2-x_1)^2$,
    \begin{equation}
        \label{eq:lat-chord-exp}
        (1-\tau)e^{x_1}+\tau e^{x_2}-e^{(1-\tau)x_1+\tau x_2}
        \leq\tfrac12e^\rho\,\tau(1-\tau)(x_2-x_1)^2\leq\tfrac18e^\rho(x_2-x_1)^2 .
    \end{equation}

    \emph{Step 3: interpolation.} Let $r=(1-\tau)r_1+\tau r_2$ with
    $r_1\leq r_2\leq\rho$ and $\tau\in[0,1]$, and put
    $\beta:=\tfrac18\Lambda e^\rho(r_2-r_1)^2$. For each $k$,
    \eqref{eq:lat-chord-exp} gives
    $-\Lambda e^r\leq-\Lambda[(1-\tau)e^{r_1}+\tau e^{r_2}]+\beta$, and
    then the convexity of the exponential function gives
    \begin{align*}
        e^{\abs kr-\Lambda e^r}
        &\leq e^\beta\exp\big\{(1-\tau)(\abs kr_1-\Lambda e^{r_1})+\tau(\abs kr_2-\Lambda e^{r_2})\big\}\\
        &\leq e^\beta\big[(1-\tau)\,e^{\abs kr_1-\Lambda e^{r_1}}+\tau\,e^{\abs kr_2-\Lambda e^{r_2}}\big].
    \end{align*}
    Multiplying by $C_k\geq0$ and summing over $F_x$ in
    \eqref{eq:lat-expansion},
    \[
        p(r)\leq e^\beta\big[(1-\tau)p(r_1)+\tau p(r_2)\big]\leq e^\beta\max\{p(r_1),p(r_2)\}.
    \]

    \emph{Step 4: conclusion.} Let $r\in\log\mathcal T$ attain the
    supremum of $p$, take kept points $r_1\leq r\leq r_2$ from
    \ref{M1}, and let $\rho:=\log(\max\mathcal T)$, so that
    $r_2\leq\rho$. Then $(r_2-r_1)^2\leq q_b^2=1/b$ and
    $\beta\leq\tfrac18\,b\,\nrm\psi_1(\max\mathcal T)/b=(\max\mathcal T)\nrm\psi_1/8$.
    Step~3 gives the claim, because $e^{r_1},e^{r_2}\in\mathcal T_b$.
\end{proof}

\subsection{Proof of the lower bound}\label{subsec:lat-lower}

\begin{proposition}[Finite converse bound]
    \label{prop:finite-converse}
    Suppose \Cref{ass:latent-degrees} holds and $D_H<1$, and put
    $u:=(1+D_H)/2$ and
    $\bar p_\circ:=\vartheta_+^2(1+\max_{a,c}Q_{ac})\lgn/n$.
    There are communities $a\neq c$, cells $(j,a)$ and $(j',c)$ with
    $\pi_{j,a},\pi_{j',c}>0$, closed intervals $N_a,N_c$ with
    $F(N_a),F(N_c)>0$, around the degree values at which $D_H$ is attained,
    and $n_0$, depending only on $\prm_F$, with the following property. Let
    $n\geq n_0$, let the cell counts and $B$ satisfy \ref{L1}, and let
    $m\geq1$ and $r$ be integers with $4mn^u\leq r\leq n/(\lgn)^2$. Under
    the compatible prior every estimator, including one given $S$, $B$,
    $F$ and the cell counts, satisfies
    \begin{equation}
        \label{eq:finite-converse-main}
        \mathbb P_{\mathrm{prior}}(\mcS(\hat z,z))\leq K2^{-s_*}+\frac1m+\mathsf H_{j,a}+\mathsf H_{j',c},
    \end{equation}
    where
    \[
        \mathsf H_{j,a}:=\frac{2K(d+1)}n+\frac4{n_{j,a}}+\frac{4n^u}r+2r\bar p_\circ
        +\exp\Big\{r\log2-\frac{n_{j,a}F(N_a)}8\Big\},
    \]
    and $\mathsf H_{j',c}$ is defined in the same way with $n_{j',c}$ and
    $F(N_c)$.
\end{proposition}

The term $2K(d+1)/n$ bounds the probability that some cell's sum of
degree parameters deviates from its mean by more than order
$\sqrt n\lgn$. The term $4/n_{j,a}$ bounds the probability that fewer
than a quarter of the cell lies outside the anchor set, and the
exponential bounds the probability that fewer than $r$ of the remaining
members have degree parameters in $N_a$. Among $r$ such members, each of
whom gives the response $y_n$ with probability at least $n^{-u}$, fewer
than $rn^{-u}/2$ do so with probability at most $4n^u/r$, and
$2r\bar p_\circ$ bounds the probability that edges among them spoil more
than half of these. The number of communities enters only through
$K2^{-s_*}$ and $2K(d+1)/n$; the bound does not count relabelings.

We now prove \Cref{prop:finite-converse} and deduce
\Cref{thm:latent-degrees}(a) from it. The proof
finds two communities, and a response $y_n$, such that with high
probability many respondents of each community give the response $y_n$;
the exchange bound of \Cref{lem:hits} then applies. It has five steps.
Step~1 fixes two communities and two degree values that attain $D_H$.
Step~2 finds a response whose projected Poisson probability is at least
$n^{-D_H-\eta}$, up to a power of $\lgn$, for all degree values in a
neighborhood of either of the two. Step~3 transfers this bound to the
graph by \Cref{lem:od-compare}. Step~4 applies \Cref{lem:hits} at a
fixed $n$, which gives \Cref{prop:finite-converse}. Step~5 chooses $m$
and $r$ as powers of $n$, which gives the rate in
\Cref{thm:latent-degrees}(a).

\begin{proof}[Proof of \Cref{prop:finite-converse} and of \Cref{thm:latent-degrees}(a)]
    Let $D_H<1$ and put
    \[
        u:=\frac{D_H+1}2<1,\qquad\eta:=\frac{u-D_H}2>0 .
    \]
    We use $\mathbb P_{\mathrm{prior}}$ for the compatible-prior law,
    extended to include the auxiliary set $U_0$ of \Cref{lem:exchange}.
    We use $\mathbb P_{g,z}$ when the assignment is held fixed, with the
    same extension when $U_0$ occurs. The set $U_0$
    enters only the analysis: the estimator receives neither $U_0$ nor
    the label of any respondent.

    \emph{Step 1: two cells and two scales.} If $d\geq1$, by
    \Cref{lem:lat-D}(i) there are distinct communities $a,c$ and
    $s_0,t_0\in T_F$ with
    \[
        D^S(s_0\theta^\circ_a,t_0\theta^\circ_c)=D_H .
    \]
    If $d=0$, every divergence vanishes and we take any $a\neq c$ and
    any $s_0,t_0\in T_F$. Every community has positive limiting mass, so
    there are $j,j'\in\{0,\dots,d\}$ with $\pi_{j,a}>0$ and
    $\pi_{j',c}>0$.

    \emph{Step 2: a common Poisson response on two neighborhoods.} Let
    $d\geq1$. Put
    \[
        \beta_0:=1+\max\{s_0\nrm{\theta^\circ_a}_1,\,t_0\nrm{\theta^\circ_c}_1\},\qquad
        h:=\min\Big\{\frac12,\frac\eta{2\beta_0}\Big\},
    \]
    and shrink both reference profiles by the same factor:
    \[
        \phi_-:=(1-h)\,s_0\theta^\circ_a,\qquad\psi_-:=(1-h)\,t_0\theta^\circ_c,
        \qquad D^S(\phi_-,\psi_-)=(1-h)D_H,
    \]
    the last by \eqref{eq:lat-scaling}. By \Cref{lem:contact} the
    function $\max\{I^S_{\phi_-},I^S_{\psi_-}\}$ has a minimizer
    $w_*\in\mcC_S^\circ$, at which both projected rates are at most
    $(1-h)D_H$. We apply \Cref{lem:common} to $\phi_-$, $\psi_-$ and
    $w_*$. It gives responses $y_n\in\Z^L$ with
    $0\leq y_n\leq w_*\lgn$, hence
    $\nrm{y_n}_1\leq Jb$ for $J:=\max\{1,\nrm{w_*}_1\}$, and a constant
    $c_1>0$ such that
    \begin{equation}
        \label{eq:lat-base}
        P_{\phi_-b}(y_n)\geq c_1\,b^{-d/2}\,n^{-(1-h)D_H},\qquad
        P_{\psi_-b}(y_n)\geq c_1\,b^{-d/2}\,n^{-(1-h)D_H}\qquad(n\geq n_0).
    \end{equation}

    We extend \eqref{eq:lat-base} to nearby scales by a one-sided
    comparison. Let $\phi\in\R^d_{>0}$ and
    $0<\tau\leq\tau'\leq\tau+\varsigma$. For every $k\in\Z^d_{\geq0}$
    and every $j$,
    $e^{-\tau\phi_j}\leq e^{\varsigma\phi_j}e^{-\tau'\phi_j}$ and
    $(\tau\phi_j)^{k_j}\leq(\tau'\phi_j)^{k_j}$, so
    $\Pi_{\tau\phi}(k)\leq e^{\varsigma\nrm\phi_1}\Pi_{\tau'\phi}(k)$.
    Summing over the $k$ with $Sk=y$,
    \begin{equation}
        \label{eq:lat-exposure}
        P_{\tau\phi}(y)\leq e^{\varsigma\nrm\phi_1}\,P_{\tau'\phi}(y)\qquad(y\in\Z^L).
    \end{equation}
    Let $\zeta\in[1-h,1+h]$. We apply \eqref{eq:lat-exposure} with
    $\phi:=s_0\theta^\circ_a$, $\tau:=(1-h)b$, $\tau':=\zeta b$ and
    $\varsigma:=2hb$. Since
    $2hb\,s_0\nrm{\theta^\circ_a}_1\leq2h\beta_0b\leq\eta b$ and
    $(1-h)D_H\leq D_H$, \eqref{eq:lat-base} gives
    \begin{equation}
        \label{eq:lat-window}
        P_{\zeta s_0\theta^\circ_ab}(y_n)
        \geq e^{-2hb\,s_0\nrm{\theta^\circ_a}_1}\,P_{\phi_-b}(y_n)
        \geq c_1\,b^{-d/2}\,n^{-D_H-\eta}\qquad(\zeta\in[1-h,1+h]),
    \end{equation}
    and in the same way
    $P_{\zeta t_0\theta^\circ_cb}(y_n)\geq c_1b^{-d/2}n^{-D_H-\eta}$.
    The comparison runs from the smaller scale upward, which is why we
    started from the shrunken profiles; it covers both sides of $s_0$
    and of $t_0$. Let
    \[
        N_a:=\{w\in[\vartheta_-,\vartheta_+]:w/s_0\in[1-h,1+h]\},\qquad
        N_c:=\{w\in[\vartheta_-,\vartheta_+]:w/t_0\in[1-h,1+h]\}.
    \]
    Each of these sets contains every point of
    $[\vartheta_-,\vartheta_+]$ in an open interval around a point of
    the support of $F$, so $F(N_a)>0$ and $F(N_c)>0$. No property of $F$
    beyond its support is used.

    If $d=0$, every response is zero, and we let $y_n:=0$ and
    $N_a:=N_c:=[\vartheta_-,\vartheta_+]$.

    \emph{Step 3: the same response in the graph.} Let
    $\mathcal E_\vartheta$ be the event of \Cref{lem:od-sums} with
    $A_1=1$. We claim that, for $n\geq n_0$, every assignment and $B$
    satisfying \ref{L1}, every $\vartheta\in\mathcal E_\vartheta$, every
    respondent $i$ with either $z_i=a$ and $\vartheta_i\in N_a$, or
    $z_i=c$ and $\vartheta_i\in N_c$, and every
    $D\subseteq[n]\setminus\{i\}$ with $\abs D\leq n/b^2$,
    \begin{equation}
        \label{eq:lat-graph}
        \bbp{x^{(D)}_i=y_n\mid g,z,\vartheta}\geq n^{-u}.
    \end{equation}
    For $d=0$ the probability is one. For $d\geq1$, let $z_i=a$; the
    case $z_i=c$ is the same. \Cref{lem:od-compare}, with $A_1=1$ and
    the constant $J$ of Step~2, and then \eqref{eq:lat-window} with
    $\zeta:=\vartheta_i/s_0$, give
    \[
        \bbp{x^{(D)}_i=y_n\mid g,z,\vartheta}
        \geq\big(\tfrac12e^{-2}\big)^dP_{\vartheta_i\theta^\circ_ab}(y_n)
        \geq\big(\tfrac12e^{-2}\big)^dc_1\,b^{-d/2}\,n^{-D_H-\eta}.
    \]
    Since $u=D_H+2\eta$ and $b^{d/2}n^{-\eta}\to0$, the right side is at
    least $n^{-u}$ for large $n$.

    \emph{Step 4: the finite bound.} Let $n\geq n_0$, let the cell
    counts and $B$ satisfy \ref{L1}, and let $m\geq1$ and $r$ be integers
    with
    \begin{equation}
        \label{eq:lat-range}
        4m\,n^u\leq r\leq\frac n{b^2}.
    \end{equation}
    Put $q_0:=n^{-u}$, so that $m\leq rq_0/4$. Fix an assignment with the
    given cell counts. We apply \Cref{lem:hits} to the cell
    $C:=\mathcal M_{j,a}$, with $\mathcal W:=N_a$, $y:=y_n$, $t:=r$, the
    above $q_0$ and $\mathcal E:=\mathcal E_\vartheta$. We check its
    hypotheses. First, $p_*\leq\bar p_\circ\leq\tfrac12$ by
    \eqref{eq:lat-standing}. Second, let
    $\vartheta\in\mathcal E_\vartheta$, let $W\subseteq C$ consist of
    $r$ respondents with degree parameters in $N_a$, and let $i\in W$.
    The outside counts of $i$ with respect to $W$ are its deleted counts
    for $D:=W\setminus\{i\}$, so $Sy^{\rm out}_i=x^{(D)}_i$, and
    $\abs D\leq r\leq n/b^2$. Hence \eqref{eq:lat-graph} gives
    $\bbp{Sy^{\rm out}_i=y_n\mid\vartheta}\geq q_0$. Since
    $\bbp{\mathcal E_\vartheta^c}\leq2K(d+1)/n$ by
    \Cref{lem:od-sums}(a), \Cref{lem:hits} shows that the number
    $N_{j,a}$ of members of $\mathcal M_{j,a}$ outside $U_0$ with
    response $y_n$ satisfies
    \begin{equation}
        \label{eq:lat-hits}
        \mathbb P_{g,z}(N_{j,a}<m)\leq\mathsf H_{j,a}:=\frac{2K(d+1)}n+\frac4{n_{j,a}}
        +\exp\Big\{r\log2-\frac{n_{j,a}F(N_a)}8\Big\}+\frac{4n^u}r+2r\bar p_\circ .
    \end{equation}
    The same argument for the cell $\mathcal M_{j',c}$ and the set $N_c$
    gives $\mathbb P_{g,z}(N_{j',c}<m)\leq\mathsf H_{j',c}$, with $n_{j',c}$ and
    $F(N_c)$ in place of $n_{j,a}$ and $F(N_a)$. Both bounds depend on
    the assignment only through its cell counts. The two cells belong to
    different communities and use the same response $y_n$, so
    \eqref{eq:finite-converse} gives, for every estimator,
    \begin{equation}
        \label{eq:lat-converse}
        \mathbb P_{\mathrm{prior}}(\mcS(\hat z,z))\leq K2^{-s_*}+\mathsf H_{j,a}+\mathsf H_{j',c}+\frac1m .
    \end{equation}
    This bound holds for every $n\geq n_0$ and all integers $m\geq1$ and
    $r$ in the range \eqref{eq:lat-range}, with $n_0$ depending only on
    $\prm_F$. \Cref{lem:exchange} and \Cref{lem:hits} fix the cell
    counts, $B$ and $F$, so the bound also holds for an estimator that
    is given them and the pattern matrix $S$. The number of communities
    enters only through $K2^{-s_*}$ and $2K(d+1)/n$, and no factor counts
    the relabelings. This proves \Cref{prop:finite-converse}.

    \emph{Step 5: the rate.} Put
    \[
        \gamma:=\frac{1-u}2=\frac{1-D_H}4\in\big(0,\tfrac14\big],\qquad
        m:=\Big\lfloor\frac{n^\gamma}4\Big\rfloor,\qquad
        r:=\lceil n^{1-\gamma}\rceil .
    \]
    We first check \eqref{eq:lat-range} for large $n$. We have $m\geq1$
    once $n^\gamma\geq4$. Since $u+\gamma=1-\gamma$,
    \[
        4m\,n^u\leq n^{u+\gamma}=n^{1-\gamma}\leq r\leq2n^{1-\gamma}\leq\frac n{b^2},
    \]
    where the last inequality holds for large $n$ because
    $b^2n^{-\gamma}\to0$. Hence \eqref{eq:lat-converse} applies. We bound
    its terms uniformly over the cell counts and $B$ satisfying \ref{L1}.
    The constants $C,c_*>0$ and the thresholds on $n$ below depend only on
    $\prm_F$, because $a,c,j,j',s_0,t_0$ and $h$ were chosen as functions
    of $\prm_F$.
    \begin{itemize}[leftmargin=1.6em,itemsep=1pt,topsep=2pt]
        \item Since $n^\gamma\geq4$, we have $m\geq n^\gamma/8$ and
        $1/m\leq8n^{-\gamma}$.
        \item Since $r\geq n^{1-\gamma}$ and $u-1+\gamma=-\gamma$, we have
        $4n^u/r\leq4n^{-\gamma}$.
        \item Since $r\leq2n^{1-\gamma}$ and
        $\bar p_\circ=\vartheta_+^2\bar q\,b/n$, we have
        $2r\bar p_\circ\leq4\vartheta_+^2\bar q\,n^{-\gamma}b$.
        \item By \eqref{eq:lat-standing},
        $n_{j,a}\geq\tfrac12n\pi_{j,a}$, so
        $2K(d+1)/n+4/n_{j,a}\leq C/n$.
        \item By the same bound,
        $n_{j,a}F(N_a)/8\geq n\,\pi_{j,a}F(N_a)/16$, which grows linearly
        in $n$, while $r\log2\leq2n^{1-\gamma}=o(n)$. The exponential in
        \eqref{eq:lat-hits} is therefore at most $e^{-c_*n}$ for large $n$.
        \item Every community contains a cell with positive limiting
        mass, so \eqref{eq:lat-standing} gives $s_*\geq c_*n$ and
        $K2^{-s_*}\leq K2^{-c_*n}$.
    \end{itemize}
    The same bounds hold for the terms of $\mathsf H_{j',c}$. Since
    $\gamma\leq\tfrac14$ and $b\geq1$, every term is at most a constant
    multiple of $n^{-\gamma}b$ for large $n$. Hence
    \eqref{eq:lat-converse} gives
    \[
        \mathbb P_{\mathrm{prior}}(\mcS(\hat z,z))\leq C\,n^{-(1-D_H)/4}\lgn\qquad(n\geq n_0),
    \]
    where $C$ and $n_0$ depend only on $\prm_F$. The bound holds for
    every randomized estimator based on the counts and $K$, and for all
    cell counts and $B$ satisfying \ref{L1}. Its right side tends to zero
    because $D_H<1$. This proves \Cref{thm:latent-degrees}(a).
\end{proof}

The exchange in \Cref{lem:exchange} moves the latent degree parameters
with the respondents, so it changes neither the prior nor the
likelihood. The proof uses the law $F$ only through the positivity of
$F(N_a)$ and $F(N_c)$, which holds at every point of the support. It uses
no density, continuity or atom of $F$.

\section{Error analysis of the estimator}\label{app:adaptive}

The estimator of \Cref{thm:latent-degrees} takes as input a fit of the mean
response sets. This appendix proves the two facts about it on which the
sufficiency part of the theorem rests. \Cref{prop:recovery-bound} bounds the
error probability for an arbitrary fit when $D_H\geq1$, with constants common
to all fits. \Cref{lem:adaptive-calibration} shows that the probability of
inaccurate fitted quantities tends to zero for every consistent fit. The local
term also depends on the fit, but tends to zero uniformly over all fits.
\Cref{prop:cl-upgrade} combines them over a class. Finally,
\Cref{lem:ad-cloud} shows that the cubes containing many normalized responses
locate the mean response sets, both for the pooled responses and within the
groups of a correct partition. This establishes consistency of the mean
response set estimates for interval degree supports and shows that recovery
implies estimation of the mean response sets (\Cref{subsec:cl-necessity}).

Throughout, \Cref{ass:latent-degrees} holds, $b:=\lgn$, and there is at least
one pattern, so that $d\geq1$ and $L\geq1$. The last requirement holds
whenever $D_H>0$, because for $d=0$ every response vanishes and $D_H=0$.
Constants $c,C$ and thresholds on $n$ depend only on the tuple $\prm_F$ and on
the auxiliary fixed parameters named where they occur, and may change between
occurrences. A statement holds \emph{eventually} if it holds for all $n$ above
a threshold of this kind. Every bound is uniform over assignments and
connectivity perturbations satisfying \ref{L1}.

\emph{Population quantities.} The normalized degree parameters
$s_i:=\vartheta_i/\mu_F$ are independent. Their law $\bar F$ has support
$\bar T:=T_F/\mu_F$, a compact subset of $(0,\infty)$ with smallest and
largest points $t_-\leq t_+$, and moments $M_k:=\int s^k\,d\bar F(s)$, so that
$M_0=M_1=1$ and $M_k\leq t_+^k$. Put $q_a:=\mu_F\theta^\circ_a$, so that
$m_a=Sq_a$ and $V_a=\{sm_a:s\in\bar T\}$, and let $q_{\min}$ and $q_{\max}$ be
the smallest and largest entries of the vectors $q_a$. Since
$\vartheta\theta^\circ_a=(\vartheta/\mu_F)q_a$, the threshold \eqref{eq:DH} is
\[
    D_H=\min\{D_{ac}(s,t):a\neq c,\ s,t\in\bar T\},\qquad
    D_{ac}(s,t):=D^S(sq_a,tq_c).
\]
Distances between vectors of $\R^L$ use the maximum norm $\nrm\cdot$, and
$\operatorname{dist}_{\rm H}$ is the associated Hausdorff distance between
nonempty compact subsets of $\R^L$. We write $\mathcal V:=\bigcup_aV_a$ and
$U_V:=\max_{v\in\mathcal V}\nrm v=t_+\max_a\nrm{m_a}$, and let $h_V\geq0$ be the
smallest distance between a point of $V_a$ and a point of $V_c$ over
$a\neq c$. Since the sets $V_a$ are compact, $h_V>0$ exactly when they are
pairwise disjoint. We identify a pattern with the set of questions that it
contains. The occupied patterns $s^1,\dots,s^d$ are the sets
$p_j:=\{\ell:s^j_\ell=1\}$, which are distinct and nonempty. For a nonempty
$p\subseteq[L]$ we put $q_{a,p}:=q_{a,j}$ if $p=p_j$ and $q_{a,p}:=0$ if $p$
is not occupied.

\emph{Conditional laws.} Throughout this appendix the assignment $(g,z)$
and connectivity matrix $B$ are fixed. We use $\mathbb P_{g,z}$ and
$\mathbb E_{g,z}$ for probabilities and expectations over the degree
parameters and graph, and write $\mathbb P_\vartheta$,
$\mathbb E_\vartheta$, $\Var_\vartheta$ and $\Cov_\vartheta$ for probabilities
and moments conditional on $(g,z,\vartheta)$. Under $\mathbb P_\vartheta$ the
edges are independent, with probabilities
$p_{iv}=\vartheta_i\vartheta_vB_{z_iz_v}\leq\bar p_\circ=\vartheta_+^2\bar qb/n$
for $n\geq n_0$, by \eqref{eq:lat-standing}. The degree
$\deg_i=\sum_{v\neq i}A_{iv}$ therefore satisfies
$\mathbb E_\vartheta\deg_i\leq n\bar p_\circ=B_\circ b$ with
$B_\circ:=\vartheta_+^2\bar q$. Let $\mathcal E_\vartheta$ be the event of
\Cref{lem:od-sums}(a) with $A_1=1$, which has probability at least
$1-2K(d+1)/n$.

\subsection{Technical specification of the estimator}\label{subsec:counts-estimator}\label{subsec:ad-statistic}

Once the fit is chosen for the class, the estimator takes only $X$
and $K$ as inputs. Put $b=\lgn$, let $\bar F$
denote the law of $\vartheta/\mu_F$, and write $q_a=\mu_F\theta^\circ_a$
so that $m_a=Sq_a$. Resolve ties by a fixed rule throughout.
Distances between responses use the maximum norm,
as does the induced Hausdorff distance. A \emph{fit} is a function
$\widehat V=(\widehat V_1,\dots,\widehat V_K)$ of $X$ whose values are
$K$-tuples of nonempty compact subsets of $\R^L$. The indices of the
estimated sets, groups and intensities are called \emph{fitted classes}.
\begin{enumerate}[label=Step~\arabic*.,ref=\arabic*,leftmargin=0pt,itemindent=3.2em,itemsep=4pt,topsep=4pt]
\item Estimate the mean response sets $V_1,\dots,V_K$ by nonempty compact
sets $\widehat V_1,\dots,\widehat V_K$. Obtain an initial assignment by
setting
\[
    \widehat z_i^{\,0}\in\arg\min_{a\in[K]}
    \operatorname{dist}(x_i/b,\widehat V_a).
\]
Let $C_a:=\{i:\widehat z_i^{\,0}=a\}$ and let $\widehat m_a$ be the
average of the normalized responses $x_i/b$ over $C_a$.

For interval supports put $b_0:=\max\{1,b\}$, $\varrho_n:=b_0^{-1/4}$
and $\tau_n:=\lceil n/b_0^{L+2}\rceil$. On the grid with a vertex at
the origin, retain the centers of half-open cubes of side $\varrho_n$
containing at least $\tau_n$ normalized responses. Let
$\widehat{\mathcal C}$ be their set, or $\{0\}$ if none are retained
(\Cref{lem:ad-cloud}). Choose $K$ nonempty compact connected sets
whose union has Hausdorff distance to $\widehat{\mathcal C}$ within
$1/(n+1)$ of the infimum over all such choices.

\item Estimate the moments of $\bar F$ using the responses within one group
$C_{a_0}$, chosen by a fixed rule. Choose the question $\ell_0$ with the
largest entry of $\widehat m_{a_0}$ and set $\widehat u:=\widehat m_{a_0,\ell_0}$. The
estimated moments are
\[
    \widehat M_k:=\frac{1}{|C_{a_0}|}\sum_{i\in C_{a_0}}
    \frac{(x_{\ell_0 i})_k}{(b\widehat u)^k},
    \qquad 1\leq k\leq\max\{L,\lfloor b\rfloor\},
\]
where $(x)_k=x(x-1)\cdots(x-k+1)$ is the falling factorial. Set $\widehat M_0:=1$.

\item Estimate $S$ and the intensity vectors $q_a$. For each group $C_a$
and each nonempty subset $I\subseteq[L]$, compute the mixed moment
\[
    Z_{a,I}:=\frac{1}{|C_a|}\sum_{i\in C_a}\prod_{\ell\in I}x_{\ell i}.
\]
Compute the pattern intensities by the following
recursions, in increasing order of $\abs I$ and then decreasing order
of $\abs p$,
\[
    \begin{aligned}
    r_{a,I}&:=Z_{a,I}-\sum_{\pi:\,\abs\pi\geq2}\widehat M_{\abs\pi}
    \prod_{J\in\pi}r_{a,J},\\
    \widehat q_{a,p}&:=\frac{r_{a,p}}b-\sum_{p'\supsetneq p}\widehat q_{a,p'},
    \end{aligned}
\]
the sum over $\pi$ running over the partitions of $I$ into at least two
nonempty blocks. Retain a pattern $p$ if $\widehat q_{a,p}>1/b$ for
some $a$. The retained indicator vectors form the columns of $\widehat S$ and
their estimated intensities form the vectors $\widehat q_a$.

\item
Let $\widehat h$ be the smallest distance between points of two different
sets among $\widehat V_1,\dots,\widehat V_K$, $\widehat M:=2+2\max_{a,v\in\widehat V_a}\nrm v$, and
\[
    \begin{aligned}
    \widehat r&:=\min\Big\{1,\frac{\widehat h}{16\sqrt L}\Big\},\qquad
    \widehat\delta:=\frac{\widehat r^2}{10^5(1+\widehat M)},\\
    R&:=10^5(1+\widehat M)(1+1/\widehat u),\\
    A&:=\frac{\min_{v\in\widehat V_{a_0}}\nrm v}{2\nrm{\widehat m_{a_0}}},\qquad
    B:=\frac{2\max_{v\in\widehat V_{a_0}}\nrm v}{\nrm{\widehat m_{a_0}}}.
    \end{aligned}
\]
A nonempty compact set $E\subseteq[A,B]$ is \emph{feasible} if
\begin{enumerate}[label=\textup{(F\arabic*)},leftmargin=2.4em,itemsep=1pt,topsep=2pt]
    \item\label{F1} some probability measure $W$ on $E$ has
    $\abs{\int s^k\,dW(s)-\widehat M_k}\leq n^{-\widehat\delta}R^k$ for
    $1\leq k\leq\lfloor b\rfloor$, and
    \item\label{F2} $D^{\widehat S}(s\widehat q_a,t\widehat q_c)\geq1-1/b$
    for all $s,t\in E$ and all $a\neq c$.
\end{enumerate}

In \ref{F2}, a fitted scale can be zero if the fitted set contains
the origin. A Poisson coordinate with intensity zero has rate zero at
zero and $+\infty$ elsewhere. For $n\geq3$ and $K\geq2$, taking
$s=t=0$ in \ref{F2} excludes zero from every feasible set.

Let $U_X$ be the union of all feasible sets.
\item For each respondent choose
\[
    \widehat z_i\in\arg\max_{a\in[K]}\sup_{t\in U_X}
    P^{\widehat S}_{bt\widehat q_a}(x_i),
\]
where $P^{\widehat S}_\phi$ is the mass function of $\widehat SY$ for
independent $Y_j\sim\Poi(\phi_j)$. Return the partition induced by
$\widehat z$. The estimator returns a constant assignment
if $K=1$, $L=0$, no pattern is retained, a retained intensity is not
positive, $\widehat u\leq0$, or $U_X$ is empty. Empty averages and
divisions by zero are set to zero.
\end{enumerate}

\subsection{The calibration event}\label{subsec:ad-calibration}

Suppose that $K\geq2$ and $D_H\geq1$. The sets $V_a$ are then pairwise
disjoint. Indeed, if $sm_a=tm_c$ with $a\neq c$ and $s,t\in\bar T$, then
$S(sq_a)=S(tq_c)$ and $D_{ac}(s,t)=0<D_H$. Hence $h_V>0$, and we define the
population counterparts of the constants $\widehat M$, $\widehat r$ and
$\widehat\delta$ of Step~4 by
\begin{equation}\label{eq:ad-delta}
    M:=2+2U_V,\qquad r_V:=\min\{1,h_V/(16\sqrt L)\},\qquad
    \delta:=r_V^2/[10^5(1+M)] ,
\end{equation}
so that $0<\delta\leq10^{-5}$. We also fix
\begin{equation}\label{eq:ad-constants}
    A_*:=\frac{t_-}4,\qquad B_*:=4t_+,\qquad
    R_*:=10^5(4+2U_V)\Big(1+\frac2{q_{\min}}\Big),\qquad
    \eta:=\frac\delta4 .
\end{equation}
These constants depend only on $\prm_F$, and in particular are the same for
all fits.

For a permutation $\sigma$ of $[K]$, which we read as a map from fitted
classes to communities, let $\mathcal G_n(\sigma)$ be the event that the
response matrix satisfies the following five conditions. The
\emph{calibration event} is $\mathcal G_n:=\bigcup_\sigma\mathcal G_n(\sigma)$.
\begin{enumerate}[label=\textup{(G\arabic*)},leftmargin=2.6em,itemsep=1pt,topsep=2pt]
\item\label{G1} The retained patterns are exactly $p_1,\dots,p_d$, so that
$\widehat S$ equals $S$ up to the order of its columns.
\item\label{G2} $\widehat q_{a,p_j}>0$ and
$\abs{\widehat q_{a,p_j}-q_{\sigma(a),j}}\leq n^{-\eta}$ for every
fitted class $a$ and every $j\in[d]$.
\item\label{G3} $\widehat u>0$, $\widehat\delta\geq\eta$ and
$0\leq R\leq R_*$.
\item\label{G4} $\bar T\subseteq[A,B]\subseteq[A_*,B_*]$.
\item\label{G5}
$\abs{\widehat M_k-M_k}\leq n^{-2\widehat\delta}R^k$ for
$1\leq k\leq\lfloor b\rfloor$.
\end{enumerate}
Each condition concerns statistics of the response matrix and population
constants only, so $\mathcal G_n(\sigma)$ is determined by the response matrix.
When it holds, \ref{G1} allows us to index the columns of $\widehat S$ by the
patterns and to regard $\widehat q_a=(\widehat q_{a,p_j})_{j\in[d]}$ as a
vector of $\R^d_{>0}$. Reordering the columns changes neither the set of lifts
of a response nor a product of Poisson probabilities, so
$D^{\widehat S}(s\widehat q_a,t\widehat q_c)=D^S(s\widehat q_a,t\widehat q_c)$
and $P^{\widehat S}_{bt\widehat q_a}=P_{bt\widehat q_a}$.

A fit $\widehat V$ is \emph{consistent} for the tuple $\prm_F$ if, for every
$\mathsf e>0$,
\begin{equation}\label{eq:ad-fit}
    \mathbb P_{g,z}\big(\operatorname{dist}_{\rm H}(\widehat V_a,V_{\sigma(a)})\leq\mathsf e
    \text{ for all }a\in[K]\text{ and some permutation }\sigma\text{ of }[K]\big)
    \longrightarrow1,
\end{equation}
uniformly over assignments and connectivity perturbations satisfying
\ref{L1}. No rate is required.

\begin{lemma}[Calibration for a consistent fit]\label[lemma]{lem:adaptive-calibration}
Suppose \Cref{ass:latent-degrees}, $K\ge2$ and $D_H\ge1$, and let the fit be
consistent in the sense of \eqref{eq:ad-fit}. With probability $1-o(1)$,
uniformly over assignments and connectivity perturbations satisfying \ref{L1},
there is one permutation $\sigma$ from fitted classes to communities such that
$\mathcal G_n(\sigma)$ holds and, in addition, the coefficients
$\widehat q_{a,p}$ of Step~3 differ from $q_{\sigma(a),p}$ by at most
$n^{-\eta}$ for every fitted class $a$ and every nonempty $p\subseteq[L]$. In
particular $\mathbb P_{g,z}(\mathcal G_n^c)\to0$ with the same uniformity.
\end{lemma}

\Cref{subsec:ad-tools,subsec:ad-pilot,subsec:ad-moments} prove the lemma. The
estimate of the next subsection holds for every fit, consistent or
inconsistent, and carries $\bbp{\mathcal G_n^c}$ as one of its terms.

\subsection{The error estimate for an arbitrary fit}\label{subsec:results-bounds}

Suppose $K\geq2$ and $D_H\geq1$, and let $\widehat V$ be any fit. The estimate
sums the probability of confusing two communities over a finite set of degree
values that does not depend on the data, which we now define. Let
$\mathcal D_n$ be the set of response matrices
$X\in\{0,\dots,n-1\}^{L\times n}$ for which $\mathcal G_n(\sigma)$ holds for
some $\sigma$. It is finite and does not depend on the assignment. By
\ref{Q2} of \Cref{lem:ad-fitted-pop}, eventually
$\emptyset\neq U_X\subseteq[A_*,B_*]$ for every $X\in\mathcal D_n$. We consider
such $n\geq3$. For $X\in\mathcal D_n$, a column $x_i$ and a fitted class $a$,
the score $\sup_{t\in U_X}P_{bt\widehat q_a}(x_i)$ is a supremum of numbers in
$[0,1]$ over a nonempty set, so we may fix $t(X,a,i)\in U_X$ with
\begin{equation}\label{eq:ad-representative}
    \sup_{t\in U_X}P_{bt\widehat q_a}(x_i)\leq2\,P_{b\,t(X,a,i)\,\widehat q_a}(x_i),
\end{equation}
where any point of $U_X$ serves when the supremum is zero. The \emph{rival
scales} are the elements of
\[
    \mathcal T_n:=\{t(X,a,i):X\in\mathcal D_n,\ a\in[K],\ i\in[n]\}
    \subseteq[A_*,B_*].
\]
The set $\mathcal T_n$ is finite and deterministic, and serves only the error
analysis. It depends on the fit, but every bound below uses only the inclusion
in $[A_*,B_*]$ and the laws in \Cref{lem:ad-witness}.

The overlap of two response laws is summed over a mesh of rival scales. For a
nonempty $\mathcal T_n$, let $E_n\subseteq\mathcal T_n$ be the set
$\mathcal T_b$ of \ref{M1} and \ref{M2} for $\mathcal T=\mathcal T_n$, and put
$E_n:=\emptyset$ if $\mathcal T_n$ is empty. The mesh is the same for all pairs
of communities, and we write $E^{ac}_n:=E_n$. Since
$\log\mathcal T_n\subseteq[\log A_*,\log B_*]$, \ref{M2} gives, for all
real $x$ and $h\geq0$,
\begin{equation}\label{eq:ad-packing}
    b^{-1/2}\,\#\{t\in E_n:x\leq\log t\leq x+h\}\leq6(b^{-1/2}+h),\qquad
    \abs{E_n}\leq C_F\sqrt b,
\end{equation}
with $C_F=6(1+\log(B_*/A_*))$. Finally, for an ordered pair of communities
$a\neq c$, a rival scale $t\in\mathcal T_n$ and $s>0$ put
\[
    H_n:=1-\frac2b,\qquad d_t(s):=(H_n-D_{ac}(s,t))_+ ,
\]
where the pair $(a,c)$ is fixed in each statement and is omitted from the
notation. Thus $d_t(s)$ is the amount by which a rival scale falls below
divergence $H_n$. In the following statement $c$ in $64/(c^2b)$ is the positive
constant of \Cref{lem:adaptive-penalty}, which depends only on $\prm_F$.

\begin{proposition}[Decomposition of the recovery error]
    \label{prop:recovery-bound}
    Suppose \Cref{ass:latent-degrees} holds, $K\geq2$ and $D_H\geq1$. There are
    constants $C_1>0$ and $n_0$, depending only on $\prm_F$, with the following
    property. Let $\widehat V$ be any fit, and let $\hat z$ be the estimator of
    \Cref{subsec:counts-estimator} with this fit. For $n\geq n_0$ and every
    fixed assignment $(g,z)$ and matrix $B$ satisfying \ref{L1},
    \begin{equation}
        \label{eq:recovery-decomposition}
        \mathbb P_{g,z}(\mcS(\hat z,z)^c)\leq\mathbb P_{g,z}(\mathcal G_n^c)+\frac{2K(d+1)}n+\frac K{n^2}
        +Ke^{2d}C_1\,b^{-1/2}\sum_{a\neq c}\sum_{t\in E^{ac}_n}
        n\int n^{-D_{ac}(s,t)}\,d\bar F(s).
    \end{equation}
    For every pair and every $t\in E^{ac}_n$,
    \begin{equation}
        \label{eq:recovery-penalty}
        n\int n^{-D_{ac}(s,t)}\,d\bar F(s)
        =e^2\int e^{-b(D_{ac}(s,t)-H_n)_+}\,d\bar F(s)
        +e^2\int\big(e^{bd_t(s)}-1\big)\,d\bar F(s),
        \qquad
        \int\big(e^{bd_t(s)}-1\big)\,d\bar F(s)\leq\frac{64}{c^2b}.
    \end{equation}
    Moreover, for every pair,
    $b^{-1/2}\sum_{t\in E^{ac}_n}\int e^{-b(D_{ac}(s,t)-H_n)_+}\,d\bar F(s)=O(b^{-1/2})$,
    uniformly over all fits. If the fit is consistent in the sense of
    \eqref{eq:ad-fit}, then $\mathbb P_{g,z}(\mathcal G_n^c)\to0$, and hence
    $\mathbb P_{g,z}(\mcS(\hat z,z)^c)\to0$, uniformly over assignments and connectivity
    perturbations satisfying \ref{L1}.
\end{proposition}

The summed form \eqref{eq:ad-summed}, proved for every fit, shows that the penalty
terms contribute at most $64\,e^{2d+2}C_1C_F\,K^2(K-1)/(c^2\lgn)$. The remaining terms are
$\bbp{\mathcal G_n^c}$, the explicit terms $2K(d+1)/n$ and $K/n^2$, and
the localized sum. The first tends to zero for a consistent fit, but
consistency alone gives no rate. The localized sum is $O((\lgn)^{-1/2})$
by the quantitative curvature and deficit-tail bounds in Step~5 of
the proof in \Cref{subsec:ad-proof}.
The constant $C_1$ is the product of the overlap constant of
\Cref{lem:lat-D}(iii) at $H=\tfrac12$, the factor
$e^{B_*\max_c\nrm{q_c}_1/8}$ from \Cref{lem:lat-mesh}, and the
constant $C'_J$ of \Cref{lem:ad-win}. The exponent $c$ is not available
in closed form.

The proof has three steps.
\begin{enumerate}[label=\textup{\arabic*.},leftmargin=1.8em,itemsep=1pt,topsep=2pt]
\item On $\mathcal G_n$, if a respondent has a response of length at most $Jb$,
the probability of this response under its own community is at most a constant
times its probability under the community to which the respondent is assigned,
at some rival scale (\Cref{lem:ad-win}). Every rival scale comes with a law
that matches the moments of $\bar F$ and is carried by degree values at
divergence at least $H_n$ (\Cref{lem:ad-witness}).
\item The matching moments limit the mass that $\bar F$ itself gives to degree
values at divergence below $H_n$, which bounds the penalty in
\eqref{eq:recovery-penalty} (\Cref{lem:adaptive-penalty}).
\item We compare the graph with projected Poisson laws, apply the overlap bound
of \Cref{lem:lat-D}(iii) on the mesh $E_n$, and count the mesh points near
divergence one (\Cref{subsec:ad-proof}).
\end{enumerate}
The initial partition and the final scores use the same responses. The proof
controls both through events that hold simultaneously for all respondents, and
no step conditions on the fitted quantities.

\subsection{Population witnesses for the fitted scores}\label{subsec:ad-witness}

In this subsection and the next two, $K\geq2$, $D_H\geq1$ and the fit is
arbitrary. All thresholds on $n$ depend only on $\prm_F$ and the fixed
parameters named, and hence are the same for all fits. The statements of this
subsection are deterministic. They hold eventually for every response matrix
$X$ and every permutation $\sigma$ for which $\mathcal G_n(\sigma)$ holds.

We first bound the change of the projected divergence when its two
arguments are perturbed.

\begin{lemma}[Perturbing the profiles]\label[lemma]{lem:ad-plugin}
Let $f,g,f',g'\in\R^d_{>0}$.
\begin{enumerate}[label=\textup{(\roman*)}]
\item If $f\leq f'$ and $g\leq g'$ coordinatewise, with
$\sum_j(f'_j-f_j)\leq\Delta_0$ and $\sum_j(g'_j-g_j)\leq\Delta_0$, then
$D^S(f',g')\leq D^S(f,g)+\Delta_0$.
\item Let $0<l\leq U$ and $0\leq\mathsf e<l$. If all four vectors
lie in $[l,U]^d$ and $\nrm{f'-f}_\infty\leq\mathsf e$,
$\nrm{g'-g}_\infty\leq\mathsf e$, then
$\abs{D^S(f',g')-D^S(f,g)}\leq d(1+U/l)\,\mathsf e$.
\item If $f,g\in(0,U]^d$ and $\abs h<1$, then
$D^S((1+h)f,g)\leq D^S(f,g)+2dU\abs h$.
\end{enumerate}
\end{lemma}

\begin{proof}
(i) For $u\in\R^d_{\geq0}$,
$I_{f'}(u)-I_f(u)=\sum_j[(f'_j-f_j)-u_j\log(f'_j/f_j)]\leq\sum_j(f'_j-f_j)$.
Let $u,u'$ attain $D^S(f,g)$, so that $Su=Su'$ and
$\max\{I_f(u),I_g(u')\}=D^S(f,g)$. The same pair is admissible for
$(f',g')$, and both rates increase by at most $\Delta_0$.

(ii) Put $\alpha:=1-\mathsf e/l\in(0,1]$. For every $j$,
$f'_j\geq f_j-\mathsf e\geq\alpha f_j$, and
$f'_j-\alpha f_j\leq\mathsf e+(\mathsf e/l)f_j\leq(1+U/l)\mathsf e$.
The same holds for $g$. By (i) and \eqref{eq:lat-scaling},
$D^S(f',g')\leq D^S(\alpha f,\alpha g)+d(1+U/l)\mathsf e
=\alpha D^S(f,g)+d(1+U/l)\mathsf e$,
and $\alpha D^S(f,g)\leq D^S(f,g)$. Exchanging the roles of the two
pairs gives the other inequality.

(iii) Put $\alpha:=1-\abs h\in(0,1]$. Then $\alpha f\leq(1+h)f$ and
$\alpha g\leq g$, with $(1+h)f_j-\alpha f_j\leq2\abs hU$ and
$g_j-\alpha g_j\leq\abs hU$. Apply (i) and \eqref{eq:lat-scaling} as
in (ii).
\end{proof}

\begin{lemma}[Fitted and population quantities]\label[lemma]{lem:ad-fitted-pop}
Fix $J\geq0$ and put $C_J:=B_*d+2J/q_{\min}$. Eventually, for every
$X$ and $\sigma$ with $\mathcal G_n(\sigma)$, the following hold.
\begin{enumerate}[label=\textup{(Q\arabic*)},leftmargin=2.6em,itemsep=1pt,topsep=2pt]
\item\label{Q1} For all fitted classes $a,c$ and all
$s,t\in[A_*,B_*]$,
$\abs{D^S(s\widehat q_a,t\widehat q_c)-D^S(sq_{\sigma(a)},tq_{\sigma(c)})}\leq1/b$.
\item\label{Q2} The set $\bar T$ is feasible, with $W=\bar F$ in
\ref{F1}. Hence $\bar T\subseteq U_X\subseteq[A_*,B_*]$, and the estimator
does not return the constant assignment of Step~5.
\item\label{Q3} For every fitted class $a$, every $t\in[A_*,B_*]$ and
every $y\in\Z^L$ with $\nrm y_1\leq Jb$,
\[
    e^{-C_J}P_{btq_{\sigma(a)}}(y)\leq P_{bt\widehat q_a}(y)\leq e^{C_J}P_{btq_{\sigma(a)}}(y).
\]
\end{enumerate}
\end{lemma}

\begin{proof}
\ref{Q1} For $s\in[A_*,B_*]$ the vectors $sq_a$ lie in
$[A_*q_{\min},B_*q_{\max}]^d$, and by \ref{G2}
$\nrm{s\widehat q_a-sq_{\sigma(a)}}_\infty\leq\mathsf e:=B_*n^{-\eta}$. Put
$l:=\tfrac12A_*q_{\min}$ and $U:=B_*(q_{\max}+q_{\min})$. Eventually
$\mathsf e<l$, and then all vectors $s\widehat q_a$ and $sq_a$ lie in
$[l,U]^d$. \Cref{lem:ad-plugin}(ii) bounds the difference by
$d(1+U/l)B_*n^{-\eta}\leq1/b$ eventually.

\ref{Q2} The set $\bar T$ is nonempty and compact, and
$\bar T\subseteq[A,B]$ by \ref{G4}. The law $\bar F$ is carried by
$\bar T$, and by \ref{G5}
$\abs{\int s^k\,d\bar F(s)-\widehat M_k}\leq n^{-2\widehat\delta}R^k\leq n^{-\widehat\delta}R^k$
for $1\leq k\leq\lfloor b\rfloor$, which is \ref{F1}. For
$s,t\in\bar T$ and fitted classes $a\neq c$, \ref{Q1} and the
definition of $D_H$ give
$D^S(s\widehat q_a,t\widehat q_c)\geq D^S(sq_{\sigma(a)},tq_{\sigma(c)})-1/b\geq D_H-1/b\geq1-1/b$,
which is \ref{F2}. Hence $\bar T$ is feasible. Every feasible set is
contained in $[A,B]\subseteq[A_*,B_*]$. Some pattern is retained because
$d\geq1$, the retained intensities are positive by \ref{G2},
$\widehat u>0$ by \ref{G3}, $U_X\supseteq\bar T$ is nonempty and
$L\geq1$, so none of the cases in which Step~5 returns a constant
assignment occurs.

\ref{Q3} Take $n$ so large that $bn^{-\eta}\leq1$ and
$q_{\min}b>2$. Write $f:=q_{\sigma(a)}$ and $\widehat f:=\widehat q_a$.
For $k\in\Z^d_{\geq0}$ with $Sk=y$,
\[
    \log\frac{\Pi_{bt\widehat f}(k)}{\Pi_{btf}(k)}
    =-bt\sum_j(\widehat f_j-f_j)+\sum_jk_j\log\frac{\widehat f_j}{f_j} .
\]
By \ref{G2}, $bt\abs{\widehat f_j-f_j}\leq B_*bn^{-\eta}\leq B_*$, and
$\abs{\widehat f_j/f_j-1}\leq1/(q_{\min}b)\leq\tfrac12$, so
$\abs{\log(\widehat f_j/f_j)}\leq2/(q_{\min}b)$. Every pattern has an
entry equal to one, so $\sum_jk_j\leq\nrm y_1\leq Jb$. The logarithm
is therefore at most $B_*d+2J/q_{\min}=C_J$ in absolute value. Summing
over the $k$ with $Sk=y$ gives the claim. If there is no such $k$, all
three terms vanish.
\end{proof}

\begin{lemma}[Comparison at a rival scale]\label[lemma]{lem:ad-win}
Fix $J\geq0$ and put $C'_J:=2e^{2C_J}$. Eventually, for every $X$ and
$\sigma$ with $\mathcal G_n(\sigma)$, every respondent $i$ with
$\nrm{x_i}_1\leq Jb$, every community $a$ and every $s\in\bar T$,
\begin{equation}
 P_{bsq_a}(x_i)\le C_J'\max_{t\in\mathcal T_n}P_{btq_c}(x_i),
 \qquad c:=\sigma(\widehat z_i).
 \label{eq:adaptive-win}
\end{equation}
\end{lemma}

\begin{proof}
Let $y:=x_i$, $a':=\sigma^{-1}(a)$ and $c':=\widehat z_i$, and let
$t_*:=t(X,c',i)\in\mathcal T_n$. By \ref{Q2},
$s\in\bar T\subseteq U_X$ and $s,t_*\in[A_*,B_*]$. We use, in order,
\ref{Q3} for the fitted class $a'$, the inclusion $s\in U_X$, the
fact that $c'$ maximizes the score in Step~5,
\eqref{eq:ad-representative}, and \ref{Q3} for the fitted class $c'$, and obtain
\begin{align*}
    P_{bsq_a}(y)&\leq e^{C_J}P_{bs\widehat q_{a'}}(y)
    \leq e^{C_J}\sup_{t\in U_X}P_{bt\widehat q_{a'}}(y)
    \leq e^{C_J}\sup_{t\in U_X}P_{bt\widehat q_{c'}}(y)\\
    &\leq2e^{C_J}P_{bt_*\widehat q_{c'}}(y)
    \leq2e^{2C_J}P_{bt_*q_c}(y).\qedhere
\end{align*}
\end{proof}

The comparison holds for every community $a$. We apply it with
$a=z_i$ when $\sigma(\widehat z_i)\neq z_i$. Each rival scale comes with
a law that certifies the conditions \ref{F1} and \ref{F2} at the
population profiles.

\begin{lemma}[Witness laws]\label[lemma]{lem:ad-witness}
Put $H_n:=1-2/b$. Eventually, for every $t\in\mathcal T_n$ there is a
probability law $W_t$ on $[A_*,B_*]$ such that, for every ordered pair
of communities $a\neq c$,
\[
    W_t\{s:D_{ac}(s,t)\geq H_n\}=1,
    \qquad
    \Big|\int s^k\,d(\bar F-W_t)(s)\Big|\leq n^{-\eta/2}R_*^k
    \quad(0\leq k\leq\lfloor b\rfloor).
\]
\end{lemma}

\begin{proof}
Let $t=t(X,a',i)$ with $X\in\mathcal D_n$, and let $\sigma$ be a
permutation with $\mathcal G_n(\sigma)$. Since $t\in U_X$, there are a
feasible set $E\ni t$ and a law $W$ on $E$ as in \ref{F1}, and
$E\subseteq[A_*,B_*]$ by \ref{Q2}. Put $W_t:=W$. For $s\in E$ and
communities $a\neq c$, the fitted classes
$\sigma^{-1}(a)\neq\sigma^{-1}(c)$ satisfy
$D^S(s\widehat q_{\sigma^{-1}(a)},t\widehat q_{\sigma^{-1}(c)})\geq1-1/b$
by \ref{F2}, and \ref{Q1} gives $D_{ac}(s,t)\geq1-2/b$. This holds for
all $s\in E$, hence $W_t$-almost surely. For
$1\leq k\leq\lfloor b\rfloor$, \ref{F1}, \ref{G5} and \ref{G3} give
\[
    \Big|\int s^k\,d(\bar F-W_t)(s)\Big|
    \leq\abs{M_k-\widehat M_k}+\Big|\widehat M_k-\int s^k\,dW_t(s)\Big|
    \leq(n^{-2\widehat\delta}+n^{-\widehat\delta})R^k\leq2n^{-\eta}R_*^k,
\]
and $2n^{-\eta}\leq n^{-\eta/2}$ eventually. For $k=0$ both integrals
equal one.
\end{proof}

\subsection{The boundary estimate}\label{subsec:ad-boundary}

By \Cref{lem:ad-witness} the law $W_t$ gives no mass to
$\{d_t>0\}$. The true law $\bar F$ may, because the feasible set that
contains $t$ need not contain the support of $\bar F$. In this
subsection we bound the resulting excess
$\int(e^{bd_t}-1)\,d\bar F$ by $O(1/b)$, using only that the moments of
$\bar F$ and $W_t$ agree to order $\lfloor b\rfloor$ within
$n^{-\eta/2}R_*^k$. We construct a polynomial of degree of order $b$
that is at most one in absolute value where $d_t=0$ and is
exponentially large in $b\sqrt{d_t}$ where $d_t>0$. The construction
uses a quadratic upper bound for the divergence along the first scale
(\Cref{lem:ad-parabola}), a quadratic polynomial that separates the two
regions (\Cref{lem:ad-separator}), and Chebyshev polynomials
(\Cref{lem:ad-chebyshev}).

\begin{lemma}[A quadratic upper bound along one scale]\label[lemma]{lem:ad-parabola}
Let $0<l\leq U$ and $H_0>0$. There are $\rho\in(0,\tfrac12]$ and
$C>0$, depending only on $(S,l,U,H_0)$, such that for all
$f,g\in[l,U]^d$ with $D^S(f,g)\geq H_0$ there is a real $p$ with
$\abs p\leq C$ and
\[
    D^S((1+h)f,g)\leq D^S(f,g)+ph+Ch^2\qquad(\abs h\leq\rho).
\]
\end{lemma}

\begin{proof}
\emph{Step 1: the contact lifts.} Let $D_*:=D^S(f,g)\geq H_0$. As in
Steps~1 and~2 of the proof of \Cref{lem:lat-D}(iii), there are lifts
$u_j=f_je^{\gamma_j}$ and $u'_j=g_je^{\gamma'_j}$ with $Su=Su'$,
$I_f(u)=I_g(u')=D_*$ and $\gamma_j\gamma'_j\leq0$ for all $j$, and by
\eqref{eq:lat-tilt-bound}
$\abs{\gamma_j},\abs{\gamma'_j}\leq\Phi_0$ and
$u_-\leq u_j,u'_j\leq u_+$, where $\Phi_0$ depends only on
$(l,U,d)$, $u_-:=l e^{-\Phi_0}$ and $u_+:=Ue^{\Phi_0}$.

\emph{Step 2: one tilt is bounded away from zero.} We have
$I_f(u)=\sum_jf_j\varphi(\gamma_j)$ with
$\varphi(x):=1-e^x+xe^x$, a continuous function with $\varphi(0)=0$.
Choose $\delta_0>0$, depending only on $(U,d,H_0)$, with
$\varphi(x)\leq H_0/(2dU)$ for $\abs x<\delta_0$. If all
$\abs{\gamma_j}$ were smaller than $\delta_0$, we would have
$D_*\leq H_0/2$. Hence $\abs{\gamma_i}\geq\delta_0$ for some $i$, and
since $\gamma_i\gamma'_i\leq0$,
$\abs{\gamma_i-\gamma'_i}\geq\delta_0$.

\emph{Step 3: moving both lifts in one coordinate.} Put
$\Delta:=\sum_j(f_j-u_j)$ and
$\omega:=-\Delta/(\gamma_i-\gamma'_i)$, so that
\begin{equation}\label{eq:ad-slopes}
    \Delta+\gamma_i\omega=\gamma'_i\omega,\qquad
    \abs\omega\leq V_0:=d(U+u_+)/\delta_0 .
\end{equation}
Let $\rho:=\min\{\tfrac12,u_-/(2V_0)\}$ and $\abs h\leq\rho$. The
vectors $u+h\omega e_i$ and $u'+h\omega e_i$ have coordinates at least
$u_-/2$ and the same image under $S$, so
\[
    D^S((1+h)f,g)\leq\max\{I_{(1+h)f}(u+h\omega e_i),\ I_g(u'+h\omega e_i)\}.
\]

\emph{Step 4: a scalar bound.} Let $\iota(\phi,x):=\phi-x+x\log(x/\phi)$
for $\phi,x>0$. For reals $\phi_1,x_1$ with $\phi+h\phi_1>0$ and
$x+hx_1>0$,
\begin{equation}\label{eq:ad-scalar}
    \iota(\phi+h\phi_1,x+hx_1)\leq\iota(\phi,x)
    +h\Big[\Big(1-\frac x\phi\Big)\phi_1+x_1\log\frac x\phi\Big]
    +\frac{h^2(x_1-\phi_1x/\phi)^2}{(\phi+h\phi_1)\,x/\phi}.
\end{equation}
To see this, put $x_h:=x+hx_1$ and $a_h:=(\phi+h\phi_1)x/\phi$. Then
$\log(x_h/(\phi+h\phi_1))=\log(x_h/a_h)+\log(x/\phi)\leq x_h/a_h-1+\log(x/\phi)$,
so the left side is at most
$\phi+h\phi_1-2x_h+x_h^2/a_h+x_h\log(x/\phi)$. Subtracting the first
two terms on the right of \eqref{eq:ad-scalar} leaves
$x_h^2/a_h-2x_h+a_h=(x_h-a_h)^2/a_h$, and
$x_h-a_h=h(x_1-\phi_1x/\phi)$.

\emph{Step 5: the two rates.} For the first rate apply
\eqref{eq:ad-scalar} in each coordinate with $(\phi,x)=(f_j,u_j)$,
$\phi_1=f_j$ and $x_1=\omega\one\{j=i\}$. Since
$\log(u_j/f_j)=\gamma_j$, the linear terms sum to
$h(\Delta+\gamma_i\omega)$. The quadratic term of the coordinate $j$ is
$h^2(\omega\one\{j=i\}-u_j)^2/((1+h)u_j)\leq h^2K_0$ with
$K_0:=2(V_0+u_+)^2/u_-$, because $1+h\geq\tfrac12$. For the second
rate take $(\phi,x)=(g_j,u'_j)$, $\phi_1=0$ and the same $x_1$. The
linear terms sum to $h\gamma'_i\omega$ and each quadratic term is at
most $h^2V_0^2/u_-\leq h^2K_0$. By \eqref{eq:ad-slopes} the two linear
terms coincide. With $p:=\gamma'_i\omega$, both rates are at most
$D_*+ph+dK_0h^2$, and $\abs p\leq\Phi_0V_0$. The lemma holds with
$C:=\max\{\Phi_0V_0,dK_0\}$.
\end{proof}

\begin{lemma}[A separating quadratic]\label[lemma]{lem:ad-separator}
Let $0<\Lambda_-\leq\Lambda_+$, $\varsigma_0>0$, $0<l\leq U$ and
$R_0\geq0$, and put
$\mathcal I_0:=[\Lambda_-+\varsigma_0,\Lambda_+-\varsigma_0]$. There are
$\gamma>0$ and $B_1>0$, depending only on these constants and $S$, with
the following property. Let $f\in\R^d_{>0}$ and $g\in[l,U]^d$ be
such that $sf\in[l,U]^d$ for all $s\in\mathcal I_0$, let
$H\in[\tfrac34,1]$, and put $D(x):=D^S(xf,g)$. Then there is a
polynomial $\mathfrak g(x)=\alpha_0+\alpha_1x+\alpha_2x^2$ with
$\abs{\alpha_0}+\abs{\alpha_1}R_0+\abs{\alpha_2}R_0^2\leq B_1$ such that
\begin{enumerate}[label=\textup{(\roman*)}]
\item $\abs{\mathfrak g(x)}\leq1$ for every
$x\in[\Lambda_-,\Lambda_+]$ with $D(x)\geq H$.
\item $\mathfrak g(s)\geq1+\gamma\,(H-D(s))$ for every
$s\in\mathcal I_0$ with $D(s)<H$.
\end{enumerate}
\end{lemma}

\begin{proof}
By \Cref{lem:lat-D}(i) and~(ii) and the symmetry of $D^S$ in its two
arguments, $D$ is convex and continuous on $(0,\infty)$. If $D\geq H$
on $\mathcal I_0$, take $\mathfrak g\equiv1$. Otherwise the set
$\mathcal J:=\{x\in[\Lambda_-,\Lambda_+]:D(x)<H\}$ is a nonempty
interval, relatively open in $[\Lambda_-,\Lambda_+]$. Let $\tau_-<\tau_+$ be
its endpoints, put $\kappa:=1/(1+\Lambda_+^2)$ and
\[
    \mathfrak g(x):=1+\kappa\,(x-\tau_-)(\tau_+-x),
\]
with coefficients $\alpha_0=1-\kappa \tau_-\tau_+$, $\alpha_1=\kappa(\tau_-+\tau_+)$ and
$\alpha_2=-\kappa$. Since $0<\tau_-<\tau_+\leq\Lambda_+$, the coefficient bound holds
with $B_1:=1+\kappa\Lambda_+^2+2\kappa\Lambda_+R_0+\kappa R_0^2$.

(i) A point $x\in[\Lambda_-,\Lambda_+]$ with $D(x)\geq H$ is not in
$\mathcal J\supseteq(\tau_-,\tau_+)$, so $x\leq \tau_-$ or $x\geq \tau_+$, and
$-\Lambda_+^2\leq(x-\tau_-)(\tau_+-x)\leq0$. Hence
$1-\kappa\Lambda_+^2\leq\mathfrak g(x)\leq1$, and
$\kappa\Lambda_+^2<1$.

(ii) Let $s\in\mathcal I_0$ with $D(s)<H$. Then $s$ is an interior
point of $[\Lambda_-,\Lambda_+]$ in $\mathcal J$, so $\tau_-<s<\tau_+$. Since
$\mathcal J$ is relatively open, an endpoint that differs from
$\Lambda_-$ and $\Lambda_+$ is not in $\mathcal J$, and by continuity
$D$ equals $H$ there.

\emph{A local bound.} Let $\rho,C$ be the constants of
\Cref{lem:ad-parabola} for $(l,U)$ and $H_0=\tfrac12$, and put
$\rho_1:=\min\{\rho,1/(8dU+4)\}$. We claim that there is $p$ with
$\abs p\leq C$ such that
\begin{equation}\label{eq:ad-local}
    H\leq D(s)+ph+Ch^2\qquad\text{whenever }\abs h\leq\rho_1
    \text{ and }D((1+h)s)\geq H .
\end{equation}
If $D(s)\geq\tfrac12$, this follows from \Cref{lem:ad-parabola} applied
to $(sf,g)$. If $D(s)<\tfrac12$, then by \Cref{lem:ad-plugin}(iii)
$D((1+h)s)\leq D(s)+2dU\abs h<\tfrac34\leq H$ for
$\abs h\leq\rho_1$, so no $h$ satisfies the condition and
\eqref{eq:ad-local} holds with $p=0$.

\emph{The endpoints.} Put $\eta_1:=\min\{\varsigma_0,\rho_1\Lambda_-\}$ and
$K_1:=C/\Lambda_-^2+(1+C\Lambda_+/\Lambda_-)/\eta_1^2$. We show that,
for $x\in\{\tau_-,\tau_+\}$,
\begin{equation}\label{eq:ad-endpoint}
    H\leq D(s)+\frac ps\,(x-s)+K_1(x-s)^2 .
\end{equation}
If $\abs{x-s}<\eta_1$, then $x$ differs from $\Lambda_-$ and
$\Lambda_+$ because $s\in\mathcal I_0$ and $\eta_1\leq\varsigma_0$, so
$D(x)=H$. With $h:=(x-s)/s$ we have $(1+h)s=x$ and
$\abs h\leq\eta_1/\Lambda_-\leq\rho_1$, and \eqref{eq:ad-local} gives
\eqref{eq:ad-endpoint} because $C/s^2\leq C/\Lambda_-^2\leq K_1$. If
$\abs{x-s}\geq\eta_1$, then
$K_1(x-s)^2\geq1+C\Lambda_+/\Lambda_-\geq H-D(s)+\abs{p/s}\abs{x-s}$,
since $H\leq1$, $D(s)\geq0$, $\abs p\leq C$, $s\geq\Lambda_-$ and
$\abs{x-s}\leq\Lambda_+$.

\emph{The chord.} Multiply \eqref{eq:ad-endpoint} at $x=\tau_-$ by
$(\tau_+-s)/(\tau_+-\tau_-)$ and at $x=\tau_+$ by $(s-\tau_-)/(\tau_+-\tau_-)$, and add. The linear terms
cancel, and
$(\tau_--s)^2(\tau_+-s)+(\tau_+-s)^2(s-\tau_-)=(s-\tau_-)(\tau_+-s)(\tau_+-\tau_-)$, so
$H-D(s)\leq K_1(s-\tau_-)(\tau_+-s)$. Therefore
$\mathfrak g(s)\geq1+(\kappa/K_1)(H-D(s))$, and (ii) holds with
$\gamma:=\kappa/K_1$.
\end{proof}

Let $\mathsf T_j$ denote the Chebyshev polynomial of the first kind of
degree $j$, defined by $\mathsf T_0=1$, $\mathsf T_1(z)=z$ and
$\mathsf T_{j+2}(z)=2z\mathsf T_{j+1}(z)-\mathsf T_j(z)$.

\begin{lemma}[Chebyshev tests]\label[lemma]{lem:ad-chebyshev}
Let $j\geq0$ be an integer.
\begin{enumerate}[label=\textup{(\alph*)}]
\item $\abs{\mathsf T_j(z)}\leq1$ for $\abs z\leq1$.
\item If $0\leq x\leq1$ and $z\geq1+x$, then
$\mathsf T_j(z)^2\geq\tfrac14e^{2j\sqrt x}$.
\item Let $P_1,W$ be probability laws on a compact interval, and let
$\delta_1\geq0$ and $R_0\geq0$ with
$\abs{\int x^k\,d(P_1-W)(x)}\leq\delta_1R_0^k$ for $0\leq k\leq4j$. Let
$\mathfrak g(x)=\alpha_0+\alpha_1x+\alpha_2x^2$ and
$D_{\mathfrak g}:=\abs{\alpha_0}+\abs{\alpha_1}R_0+\abs{\alpha_2}R_0^2$. Then
\[
    \Big|\int\mathsf T_j(\mathfrak g(x))^2\,d(P_1-W)(x)\Big|
    \leq\tfrac12\,\delta_1\,(2D_{\mathfrak g}+1)^{2j}.
\]
\end{enumerate}
\end{lemma}

\begin{proof}
(a) $\mathsf T_j(\cos\theta)=\cos(j\theta)$.

(b) For real $y$, $\cosh y\leq e^{y^2/2}$, and $e^t\leq1+t+t^2$ for
$t\leq1$. With $t=x/2$,
$\cosh\sqrt x\leq e^{x/2}\leq1+x/2+x^2/4\leq1+x\leq z$. Hence
$z=\cosh y$ for some $y\geq\sqrt x$, and
$\mathsf T_j(\cosh y)=\cosh(jy)\geq\tfrac12e^{j\sqrt x}$.

(c) Let $\Lambda(q):=\int q\,d(P_1-W)$ for polynomials $q$, a linear
functional with $\Lambda(1)=0$. We show by induction on $\iota$ that
\begin{equation}\label{eq:ad-cheb-induction}
    \abs{\Lambda(x^k\,\mathsf T_\iota(\mathfrak g))}
    \leq\delta_1R_0^k(2D_{\mathfrak g}+1)^\iota
    \qquad\text{whenever }2\iota+k\leq4j .
\end{equation}
For $\iota=0$ this is the hypothesis. For every polynomial $q$,
$\abs{\Lambda(x^k\mathfrak gq)}\leq\sum_{m=0}^2\abs{\alpha_m}\abs{\Lambda(x^{k+m}q)}$.
With $q=1$ this gives the case $\iota=1$, since the right side is at
most $\delta_1R_0^kD_{\mathfrak g}$. For the step from $\iota,\iota+1$
to $\iota+2$, the recurrence and the induction hypothesis give
\[
    \abs{\Lambda(x^k\mathsf T_{\iota+2}(\mathfrak g))}
    \leq2\sum_{m=0}^2\abs{\alpha_m}\delta_1R_0^{k+m}(2D_{\mathfrak g}+1)^{\iota+1}
    +\delta_1R_0^k(2D_{\mathfrak g}+1)^\iota
    \leq\delta_1R_0^k(2D_{\mathfrak g}+1)^{\iota+2},
\]
where the hypothesis is used at the indices $(\iota+1,k+m)$ with
$2(\iota+1)+k+m\leq2(\iota+2)+k\leq4j$. Finally
$\mathsf T_j^2=\tfrac12(\mathsf T_{2j}+1)$, so
$\Lambda(\mathsf T_j(\mathfrak g)^2)=\tfrac12\Lambda(\mathsf T_{2j}(\mathfrak g))$,
and \eqref{eq:ad-cheb-induction} with $\iota=2j$ and $k=0$ gives the
claim.
\end{proof}

\begin{lemma}[Integrated penalty for infeasible scales]\label[lemma]{lem:adaptive-penalty}
There is $c>0$, depending only on $\prm_F$ and on the calibration
constants $A_*,B_*,R_*,\eta$, such that eventually, for every ordered
pair of distinct communities and every $t\in\mathcal T_n$, the function
$d_t(s)=(H_n-D_{ac}(s,t))_+$ satisfies
$\bar F\{d_t\ge x\}\le8e^{-cb\sqrt{x}}$ for $x>0$ and
\[
 \int(e^{b d_t(s)}-1)\,d\bar F(s)\le\frac{64}{c^2 b}.
\]
Moreover
$\sup\{(1-D_{ac}(s,t))_+:s\in\bar T,\ t\in\mathcal T_n,\ a\neq c\}\to0$.
\end{lemma}

\begin{proof}
\emph{Step 1: the constants.} Let
$\Lambda_-:=\min\{1,\tfrac12A_*,\tfrac12t_-\}$ and
$\Lambda_+:=\max\{B_*,t_+\}+1$, and take $\varsigma_0:=\Lambda_-$,
$l:=\Lambda_-q_{\min}$, $U:=\Lambda_+q_{\max}$ and $R_0:=R_*$ in
\Cref{lem:ad-separator}, which provides $\gamma$ and $B_1$. Then
$\bar T\subseteq\mathcal I_0=[2\Lambda_-,\Lambda_+-\Lambda_-]$ and
$[A_*,B_*]\subseteq[\Lambda_-,\Lambda_+]$, so $sq_a\in[l,U]^d$ for
$s\in\mathcal I_0$ and $tq_c\in[l,U]^d$ for $t\in\mathcal T_n$. Put
\[
    \gamma_1:=\min\{\gamma,1\},\qquad
    \varkappa:=\min\Big\{\frac14,\frac{\eta}{4\log(2B_1+1)}\Big\},\qquad
    c:=\varkappa\sqrt{\gamma_1},\qquad j:=\lfloor\varkappa b\rfloor .
\]
Take $n$ so large that $b\geq8$ and $\varkappa b\geq2$. Then
$H_n\in[\tfrac34,1]$, $4j\leq\lfloor b\rfloor$,
$2j\geq\varkappa b$ and hence $cb\leq2j\sqrt{\gamma_1}$, and
\begin{equation}\label{eq:ad-precision}
    n^{-\eta/2}(2B_1+1)^{2j}
    =\exp\{-\tfrac12\eta b+2j\log(2B_1+1)\}\leq1 .
\end{equation}

\emph{Step 2: the test.} Fix an ordered pair $(a,c)$ of distinct
communities and $t\in\mathcal T_n$, let $W_t$ be the law of
\Cref{lem:ad-witness}, and let $\mathfrak g$ be the polynomial of
\Cref{lem:ad-separator} for $f=q_a$, $g=tq_c$ and $H=H_n$, so that
$D(x)=D_{ac}(x,t)$. Put
$\Theta(s):=\mathsf T_j(\mathfrak g(s))^2\geq0$. The law $W_t$ is
carried by $\{x\in[A_*,B_*]:D_{ac}(x,t)\geq H_n\}$, where
$\abs{\mathfrak g}\leq1$ and hence $\Theta\leq1$ by
\Cref{lem:ad-chebyshev}(a). By \Cref{lem:ad-chebyshev}(c) with
$\delta_1=n^{-\eta/2}$, \Cref{lem:ad-witness} and
\eqref{eq:ad-precision},
\begin{equation}\label{eq:ad-budget}
    \int\Theta\,d\bar F\leq\int\Theta\,dW_t+\tfrac12n^{-\eta/2}(2B_1+1)^{2j}\leq2 .
\end{equation}
Let $s\in\bar T$ with $d_t(s)>0$. Then $s\in\mathcal I_0$,
$D_{ac}(s,t)<H_n$ and $d_t(s)\leq1$, so by
\Cref{lem:ad-separator}(ii)
$\mathfrak g(s)\geq1+\gamma d_t(s)\geq1+\gamma_1d_t(s)$ with
$\gamma_1d_t(s)\leq1$. \Cref{lem:ad-chebyshev}(b) and
$cb\leq2j\sqrt{\gamma_1}$ give
\begin{equation}\label{eq:ad-amplify}
    \Theta(s)\geq\tfrac14\exp\{2j\sqrt{\gamma_1d_t(s)}\}
    \geq\tfrac14\exp\{cb\sqrt{d_t(s)}\}
    \qquad(s\in\bar T,\ d_t(s)>0).
\end{equation}

\emph{Step 3: the tail.} Let $x>0$. By \eqref{eq:ad-amplify},
$\{s\in\bar T:d_t(s)\geq x\}\subseteq\{\Theta\geq\tfrac14e^{cb\sqrt x}\}$.
Since $\bar F$ is carried by $\bar T$, Markov's inequality and
\eqref{eq:ad-budget} give $\bar F\{d_t\geq x\}\leq8e^{-cb\sqrt x}$.

\emph{Step 4: the deficits vanish uniformly.} Let $\epsilon>0$. The
function $(s,t)\mapsto D_{ac}(s,t)$ is continuous on the compact set
$\bar T\times[A_*,B_*]$ by \Cref{lem:lat-D}(i), so there is
$\rho_2>0$ with
$\abs{D_{ac}(s,t)-D_{ac}(s',t)}<\epsilon/2$ whenever
$s,s'\in\bar T$, $\abs{s-s'}<\rho_2$ and $t\in[A_*,B_*]$. Every open
interval centered at a point of $\bar T$ has positive $\bar F$-mass,
and $\bar T$ is compact, so
$\varpi:=\inf_{s\in\bar T}\bar F(s-\rho_2,s+\rho_2)>0$. Indeed, the infimum is
at least the smallest mass of finitely many intervals of radius
$\rho_2/2$ that cover $\bar T$ and are centered in $\bar T$. If
$d_t(s)\geq\epsilon$ for some $s\in\bar T$ and $t\in\mathcal T_n$, then
$d_t\geq\epsilon/2$ on $\bar T\cap(s-\rho_2,s+\rho_2)$, and Step~3
gives $\varpi\leq8e^{-cb\sqrt{\epsilon/2}}$. This fails eventually.
Hence $\sup\{d_t(s):s\in\bar T,\ t\in\mathcal T_n\}\to0$ for every
pair, and the last assertion of the lemma follows because
$1-D_{ac}(s,t)\leq d_t(s)+2/b$.

\emph{Step 5: the integral.} By Step~4 we may take $n$ so large that
$d_t\leq c^2/4$ on $\bar T$ for all $t\in\mathcal T_n$ and all pairs.
For real $x\in(0,c^2/4]$ put $\omega:=\tfrac12cb\sqrt x$. Then
$bx\leq\omega$, because $\sqrt x\leq c/2$, and
$bx=4\omega^2/(c^2b)\leq(8/(c^2b))\,e^{\omega}$, because
$\omega^2\leq2e^\omega$. Since $e^y-1\leq ye^y$ for $y\geq0$,
\[
    e^{bx}-1\leq bx\,e^{bx}\leq\frac8{c^2b}\,e^{2\omega}
    =\frac8{c^2b}\,e^{cb\sqrt x}.
\]
With $x=d_t(s)$ and \eqref{eq:ad-amplify}, for every $s\in\bar T$,
$e^{bd_t(s)}-1\leq(32/(c^2b))\,\Theta(s)$, which is trivial when
$d_t(s)=0$. Integrating against $\bar F$ and using
\eqref{eq:ad-budget} gives the bound $64/(c^2b)$.
\end{proof}

\subsection{Proof of the error decomposition}\label{subsec:ad-proof}

\begin{proof}[Proof of \Cref{prop:recovery-bound}]
Let $\widehat V$ be any fit. The
constant $c$ is the one of \Cref{lem:adaptive-penalty}, and
$E^{ac}_n=E_n$ is the mesh of \eqref{eq:ad-packing}. The fit enters
Steps~1 to~5 only through $\mathcal G_n$ and through $\mathcal T_n$, about which
we use only the statements of \Cref{subsec:ad-witness,subsec:ad-boundary}. The
constants and thresholds are therefore common to all fits.

\emph{Step 1: short responses.} By \Cref{lem:int-truncation}(a) and
$\nrm{x_i}_1\leq L\abs{y_i}$, for every $\vartheta$ in the support and
every real $J\geq0$,
$\mathbb P_\vartheta(\nrm{x_i}_1>Jb)\leq\exp\{(e-1)\mathbb E_\vartheta\abs{y_i}-Jb/L\}$,
and $\mathbb E_\vartheta\abs{y_i}\leq n\bar p_\circ=B_\circ b$ for
$n\geq n_0$. We fix $J:=L((e-1)B_\circ+3)$, so that
\begin{equation}\label{eq:ad-long}
    \mathbb P_\vartheta(\nrm{x_i}_1>Jb)\leq n^{-3}\qquad(i\in[n]).
\end{equation}
Let $C_J$ and $C'_J$ be the constants of
\Cref{lem:ad-fitted-pop,lem:ad-win} for this $J$.

\emph{Step 2: a bound for sets of responses.} Fix an ordered pair of
communities $a\neq c$. Let $s\in\bar T$ and let $\mathcal Y$ be a finite
set of responses with
$P_{bsq_a}(y)\leq C'_J\max_{t\in\mathcal T_n}P_{btq_c}(y)$ for all
$y\in\mathcal Y$. We claim that, eventually,
\begin{equation}\label{eq:ad-majorant}
    \sum_{y\in\mathcal Y}P_{bsq_a}(y)\leq\mathcal A^{ac}_n(s)
    :=C_1\,b^{-1/2}\sum_{t\in E^{ac}_n}n^{-D_{ac}(s,t)},
\end{equation}
with a constant $C_1$ that does not depend on $s$, $\mathcal Y$, $n$ or
the pair. If $\mathcal T_n$ is empty, the maximum is zero, so
$\mathcal Y$ carries no mass and the claim holds with
$\mathcal A^{ac}_n=0$. Otherwise, by \Cref{lem:lat-mesh} with
$\mathcal T=\mathcal T_n$ and $\psi=q_c$, for each $y\in\mathcal Y$
there is $t\in E_n$ with
$\max_{t'\in\mathcal T_n}P_{bt'q_c}(y)\leq e^{B_*\nrm{q_c}_1/8}P_{btq_c}(y)$.
With $C_3:=C'_Je^{B_*\max_c\nrm{q_c}_1/8}\geq1$,
\[
    P_{bsq_a}(y)\leq C_3\min\{P_{bsq_a}(y),P_{btq_c}(y)\}
    \leq C_3\sum_{t\in E_n}\min\{P_{bsq_a}(y),P_{btq_c}(y)\}.
\]
By the last assertion of \Cref{lem:adaptive-penalty}, eventually
$D_{ac}(s,t)\geq\tfrac12$ for all $s\in\bar T$, $t\in\mathcal T_n$ and
all pairs. Summing over $y$ and applying \Cref{lem:lat-D}(iii) with
$H=\tfrac12$ to the profiles $sq_a$ and $tq_c$ in the box
$[\min\{A_*,t_-\}q_{\min},\max\{B_*,t_+\}q_{\max}]^d$ gives
\eqref{eq:ad-majorant}, with $C_1$ equal to $C_3$ times the constant of
that lemma.

\emph{Step 3: the decomposition \eqref{eq:recovery-decomposition}.}
Fix an assignment and a matrix $B$ satisfying \ref{L1}. For a
respondent $i$ and a community $c$, let $\mathcal W_{i,c}$ be the event
that $c\neq z_i$ and $\mathcal G_n(\sigma)$ holds for some $\sigma$ with
$\sigma(\widehat z_i)=c$. If $\mathcal G_n(\sigma)$ holds and
$\sigma\circ\widehat z\neq z$, then $\mathcal W_{i,c}$ occurs for some
$i$ and $c=\sigma(\widehat z_i)$. Hence
\begin{equation}\label{eq:ad-decomposition}
    \mathbb P_{g,z}(\mcS(\widehat z,z)^c)
    \leq\mathbb P_{g,z}(\mathcal G_n^c)
    +\mathbb P_{g,z}(\mathcal E_\vartheta^c)
    +\mathbb E_{g,z}\big\{\one_{\mathcal E_\vartheta}\sum_{i=1}^n\sum_{c=1}^K
    \mathbb P_\vartheta(\mathcal W_{i,c})\big\},
\end{equation}
and $\bbp{\mathcal E_\vartheta^c}\leq2K(d+1)/n$. Let
$\mathcal Y_{i,c}$ be the set of values $y$ with $\nrm y_1\leq Jb$
that $x_i$ takes on $\mathcal W_{i,c}$. This set is finite and is
determined by the assignment. By \Cref{lem:ad-win} with $a=z_i$,
every $y\in\mathcal Y_{i,c}$ satisfies
$P_{bsq_{z_i}}(y)\leq C'_J\max_{t\in\mathcal T_n}P_{btq_c}(y)$ for all
$s\in\bar T$. Put
$\mathcal F_n(s):=\sum_{a\neq c}\mathcal A^{ac}_n(s)$, the sum being
over all ordered pairs of distinct communities. For
$\vartheta\in\mathcal E_\vartheta$ we use \eqref{eq:ad-long}, then
\Cref{lem:od-compare} with $D=\emptyset$ and
$\phi=\vartheta_i\theta^\circ_{z_i}b=bs_iq_{z_i}$, and then
\eqref{eq:ad-majorant} for the pair $(z_i,c)$ at $s=s_i$, and obtain
\[
    \mathbb P_\vartheta(\mathcal W_{i,c})
    \leq n^{-3}+\sum_{y\in\mathcal Y_{i,c}}\mathbb P_\vartheta(x_i=y)
    \leq n^{-3}+e^{2d}\sum_{y\in\mathcal Y_{i,c}}P_{bs_iq_{z_i}}(y)
    \leq n^{-3}+e^{2d}\mathcal F_n(s_i).
\]
Here $s_i\in\bar T$ almost surely, and for $c=z_i$ the event is empty.
The function $\mathcal F_n$ is nonnegative and deterministic, and
$s_i$ has law $\bar F$. Summing over the $n$ respondents and the $K$
communities, dropping the indicator of $\mathcal E_\vartheta$, and
taking expectations,
\[
    \bbe{\one_{\mathcal E_\vartheta}\sum_{i=1}^n\sum_{c=1}^K
    \mathbb P_\vartheta(\mathcal W_{i,c})}
    \leq\frac K{n^2}+Ke^{2d}\,n\int\mathcal F_n\,d\bar F
    =\frac K{n^2}+Ke^{2d}C_1\,b^{-1/2}\sum_{a\neq c}\sum_{t\in E^{ac}_n}
    n\int n^{-D_{ac}(s,t)}\,d\bar F(s).
\]
With \eqref{eq:ad-decomposition} this is
\eqref{eq:recovery-decomposition}. It holds for all $n$ above a
threshold that depends on the assignment and on $B$ only through
\ref{L1}.

\emph{Step 4: the identity and the penalty in
\eqref{eq:recovery-penalty}.} Since $ne^{-bH_n}=e^2$, we have
$n\cdot n^{-D_{ac}(s,t)}=e^2e^{-b(D_{ac}(s,t)-H_n)}$, and for real $x$,
$e^{-bx}=e^{-bx_+}+(e^{b(-x)_+}-1)$. With $x=D_{ac}(s,t)-H_n$, for
which $(-x)_+=d_t(s)$, and after integration against $\bar F$, this is
the identity in \eqref{eq:recovery-penalty}. The bound
$\int(e^{bd_t}-1)\,d\bar F\leq64/(c^2b)$ for $t\in E^{ac}_n$ is
\Cref{lem:adaptive-penalty}, because $E^{ac}_n\subseteq\mathcal T_n$.
By \eqref{eq:ad-packing}, the terms with $e^{bd_t}-1$ therefore
contribute at most
$Ke^{2d+2}C_1\,K(K-1)\,C_F\cdot64/(c^2b)$ to
\eqref{eq:recovery-decomposition}.

    \emph{Step 5: a quantitative bound for rival scales near divergence one.}
    Fix an ordered pair $(a,c)$ and write $D(s,t)=D_{ac}(s,t)$.
    We first establish a quantitative version of the convexity argument
    in \Cref{lem:lat-D}(ii). There is $\kappa>0$, depending only on
    the tuple and the calibration constants, such that whenever
    $s\in\bar T$, $A_*\leq t_1<t_2<t_3\leq B_*$ and
    $D(s,t_i)\geq\tfrac12$ for $i=1,2,3$,
    \begin{equation}\label{eq:ad-scale-curvature}
        D(s,t_2)\leq\alpha D(s,t_1)+\beta D(s,t_3)
        -\kappa(t_2-t_1)(t_3-t_2),
    \end{equation}
    where $\alpha=(t_3-t_2)/(t_3-t_1)$ and
    $\beta=(t_2-t_1)/(t_3-t_1)$.

    To prove this, put $\phi=sq_a$ and $\psi=q_c$. For $i=1,3$,
    choose the contact-point lifts $u_i,v_i$ of
    \eqref{eq:lat-endpoint}, so that $Su_i=t_iSv_i$.
    The profiles range over a compact positive box, and
    \eqref{eq:lat-tilt-bound} shows that the coordinates of these lifts
    are bounded above and bounded away from zero uniformly.
    Set $\bar u=\alpha u_1+\beta u_3$ and
    $\bar k=\alpha t_1v_1+\beta t_3v_3$, so that $S\bar u=S\bar k$.
    The Hessian of $I_\phi$ at $u$ is
    $\operatorname{diag}(1/u_j)$. Thus, for a uniform constant $m>0$,
    the strong convexity inequalities for $I_\phi$ and $I_\psi$,
    together with \eqref{eq:lat-scaling}, give
    \begin{align*}
        I_\phi(\bar u)&\leq M_{13}
        -m\alpha\beta\nrm{u_1-u_3}_2^2,\\
        I_{t_2\psi}(\bar k)&\leq M_{13}
        -m\alpha\beta\frac{t_1t_3}{t_2}\nrm{v_1-v_3}_2^2,
    \end{align*}
    where $M_{13}=\alpha D(s,t_1)+\beta D(s,t_3)$.

    At a contact point for $(\phi,t_2\psi)$,
    \Cref{lem:contact} supplies a weight $\lambda\in(0,1)$ for which
    the convex function
    $(1-\lambda)I^S_\phi+\lambda I^S_{t_2\psi}$
    has minimum $D(s,t_2)$. Evaluation at the two mean responses gives
    \[
        D(s,t_2)\leq\lambda I_{t_2\psi}(\phi),\qquad
        D(s,t_2)\leq(1-\lambda)I_\phi(t_2\psi).
    \]
    The rates on the right are bounded above on the compact box.
    Since $D(s,t_2)\geq\tfrac12$, both weights are bounded away from zero.
    Evaluating the same convex function at $S\bar u$ and using the
    preceding strong convexity inequalities therefore gives, for
    some uniform $m_1>0$,
    \[
        D(s,t_2)\leq M_{13}-m_1\alpha\beta
        \big(\nrm{u_1-u_3}_2^2+\nrm{v_1-v_3}_2^2\big).
    \]
    Moreover, the constraints on the endpoint lifts give
    \[
        (t_3-t_1)Sv_3=S(u_3-u_1)-t_1S(v_3-v_1).
    \]
    The norm of $Sv_3$ is bounded away from zero because $S$ is nonzero
    and nonnegative and the coordinates of $v_3$ are bounded away
    from zero. It follows that
    $\nrm{u_1-u_3}_2^2+\nrm{v_1-v_3}_2^2\geq m_2(t_3-t_1)^2$
    for some uniform $m_2>0$. Since
    $\alpha\beta(t_3-t_1)^2=(t_2-t_1)(t_3-t_2)$,
    this proves \eqref{eq:ad-scale-curvature}.

    For $u\geq0$ and $s\in\bar T$, define
    \[
        \mathcal L_s(u):=\{t\in E_n:H_n-b^{-1}\leq D(s,t)\leq H_n+u\}.
    \]
    Eventually $H_n-b^{-1}\geq\tfrac12$. For any three ordered points
    $t_1<t_2<t_3$ in $\mathcal L_s(u)$,
    \eqref{eq:ad-scale-curvature} yields
    \[
        (t_2-t_1)(t_3-t_2)\leq\kappa^{-1}(u+b^{-1}).
    \]
    Consequently, if the set is nonempty, its points lie in two intervals
    adjacent to its smallest and largest elements, each of length
    $\sqrt{(u+b^{-1})/\kappa}$. Taking logarithms and applying
    \eqref{eq:ad-packing}, we obtain a constant $C_2$ such that
    \[
        b^{-1/2}\abs{\mathcal L_s(u)}
        \leq C_2\big(b^{-1/2}+\sqrt{u+b^{-1}}\big).
    \]

    The scales at which $D(s,t)<H_n-b^{-1}$ have an exponentially
    small integrated contribution. Indeed, by
    \Cref{lem:adaptive-penalty} and \eqref{eq:ad-packing},
    \[
        b^{-1/2}\sum_{t\in E_n}\bar F\{s:d_t(s)>b^{-1}\}
        \leq8C_Fe^{-c\sqrt b}.
    \]
    For the remaining scales, we use
    $e^{-bx}=\int_x^\infty be^{-bu}\,du$ for $x\geq0$.
    Integrating the preceding counting bound gives
    \begin{align}
        &b^{-1/2}\sum_{t\in E_n}\int
        e^{-b(D(s,t)-H_n)_+}\,d\bar F(s)\notag\\
        &\qquad\leq8C_Fe^{-c\sqrt b}
        +C_2\int_0^\infty be^{-bu}
        \big(b^{-1/2}+\sqrt{u+b^{-1}}\big)\,du
        =O(b^{-1/2}).\label{eq:ad-localized}
    \end{align}
    All constants are common to the finitely many community pairs and
    to all fits. This proves the quantitative bound for the localized term.

\emph{Step 6: conclusion.} We insert \eqref{eq:recovery-penalty} into
\eqref{eq:recovery-decomposition} and use the bound of Step~4 for the penalty
terms. For every fit, all $n\geq n_0$ and all cell counts and $B$ satisfying
\ref{L1},
\begin{multline}\label{eq:ad-summed}
    \mathbb P_{g,z}(\mcS(\widehat z,z)^c)\leq\mathbb P_{g,z}(\mathcal G_n^c)+\frac{2K(d+1)}n+\frac K{n^2}
    +\frac{64\,e^{2d+2}C_1C_F\,K^2(K-1)}{c^2\,b}\\
    +\frac{e^{2d+2}C_1K}{\sqrt b}\sum_{a\neq c}\sum_{t\in E^{ac}_n}
    \int e^{-b(D_{ac}(s,t)-H_n)_+}\,d\bar F(s).
\end{multline}
Here $c$ in the denominator is the constant of \Cref{lem:adaptive-penalty}. By
Step~5 the last sum, including its prefactor in \eqref{eq:ad-summed},
is $O(b^{-1/2})$ uniformly over all fits. If the fit is consistent, then
$\mathbb P_{g,z}(\mathcal G_n^c)\to0$ by \Cref{lem:adaptive-calibration}, and hence
$\mathbb P_{g,z}(\mcS(\widehat z,z)^c)\to0$. All thresholds on $n$ and all constants depend
on the assignment and on $B$ only through \ref{L1}, so the convergence is
uniform. The hypothesis $D_H\geq1$ was used in \ref{Q2}, where equality is
allowed. This proves \Cref{prop:recovery-bound}.
\end{proof}

\subsection{Conditional means and sums of indicators}\label{subsec:ad-tools}

This subsection and the next two prove \Cref{lem:adaptive-calibration}. We
first bound the deviation of single responses from their means
(\Cref{lem:ad-indicators,lem:ad-rows}) and deduce that the initial assignment
has at most $n^{1-40\delta}$ errors (\Cref{lem:ad-pilot}). We then estimate the
factorial and mixed moments within the communities (\Cref{lem:ad-true}),
transfer them to the fitted groups (\Cref{lem:ad-fitted}), and treat the anchor
moments and the window (\Cref{lem:ad-anchor}) and the inversion in Step~3
(\Cref{lem:ad-decode}). The results of the present subsection require no bound
on $D_H$.

The coordinate $x_{\ell i}=\sum_{v\in G_\ell,\,v\neq i}A_{iv}$ is, under
$\mathbb P_\vartheta$, a sum of independent indicators with
$x_{\ell i}\leq\deg_i$. For $\mu_{ji}:=\mathbb E_\vartheta y_{ji}$,
\Cref{lem:od-sums}(b) with $D=\emptyset$ gives, on $\mathcal E_\vartheta$ and
for $n\geq n_0$,
\[
    \abs{\mu_{ji}-bs_iq_{z_i,j}}\leq\epsilon_n:=\eta_n+\bar p_\circ
    =O\big(b^2/\sqrt n\big)\qquad(j\in[d]),
\]
because $\vartheta_i\theta^\circ_{ja}=s_iq_{a,j}$. The \emph{proxy} of
respondent $i$ is $w_i:=s_im_{z_i}\in V_{z_i}$. Since $x_i=Sy_i$ by
\eqref{eq:x-Sy} and $S$ has entries in $\{0,1\}$, the conditional means
$\nu_{\ell i}:=\mathbb E_\vartheta x_{\ell i}=\sum_jS_{\ell j}\mu_{ji}$
satisfy
\begin{equation}\label{eq:ad-mean}
    \abs{\nu_{\ell i}-bw_{\ell i}}\leq d\epsilon_n
    \qquad\text{on }\mathcal E_\vartheta .
\end{equation}
Eventually $d\epsilon_n\leq1$, and then $\nu_{\ell i}\leq(1+U_V)b$ on
$\mathcal E_\vartheta$. The communities
$\mathcal N_a:=\{i:z_i=a\}$ have $\abs{\mathcal N_a}\geq c_{\mathcal N}n$
for $n\geq n_0$, where
$c_{\mathcal N}:=\tfrac12\min_a\sum_j\pi_{j,a}>0$, by the last bound in
\eqref{eq:lat-standing}.

\begin{lemma}[Sums of independent indicators]\label[lemma]{lem:ad-indicators}
Let $(\xi_r)_{r\in\mathcal R}$ be independent
$\mathrm{Bernoulli}(p_r)$ variables on a finite index set, let
$\mathcal A\subseteq\mathcal R$, $N=\sum_{r\in\mathcal A}\xi_r$,
$\lambda=\sum_{r\in\mathcal A}p_r$ and $p_\circ=\max_rp_r$,
with $p_\circ:=0$ if $\mathcal R$ is empty.
\begin{enumerate}[label=\textup{(\alph*)}]
\item For $0<t\leq1$ and real $a$,
$\bbp{\abs{N-\lambda}\geq a}\leq2\exp(\lambda t^2-ta)$.
\item Let $\beta\geq1$ and $\chi\geq0$ with $\lambda\leq\chi\beta$, and
let $Y$ be a random variable with $0\leq Y\leq N+1$. For every integer
$1\leq k\leq2\beta$, $\bbe{(Y/\beta)^k}\leq(20(1+\chi))^k$. The same
bound holds when the $\xi_r$ are independent
$\mathrm{Poisson}(p_r)$ variables.
\item For every integer $k\geq1$,
$0\leq\lambda^k-\bbe{(N)_k}\leq k^2p_\circ\lambda^{k-1}$.
\item Let $e\in\mathcal R$, and let $F$ and $G$ be real functions of
$(\xi_r)_{r\in\mathcal A_1}$ and $(\xi_r)_{r\in\mathcal A_2}$ with
$\mathcal A_1\cap\mathcal A_2\subseteq\{e\}$. With
$F_v:=\bbe{F\mid\xi_e=v}$ and $G_v:=\bbe{G\mid\xi_e=v}$ for
$v\in\{0,1\}$,
$\Cov(F,G)=p_e(1-p_e)(F_1-F_0)(G_1-G_0)$.
\end{enumerate}
\end{lemma}

\begin{proof}
(a) For real $s$,
$\bbe{e^{sN}}=\prod_{r\in\mathcal A}(1+p_r(e^s-1))\leq\exp\{\lambda(e^s-1)\}$.
For $\abs s\leq1$, $e^s-1-s=\sum_{k\geq2}s^k/k!\leq(e-2)s^2\leq s^2$,
so $\bbe{e^{s(N-\lambda)}}\leq e^{\lambda s^2}$. Markov's inequality
with $s=t$ gives $\bbp{N-\lambda\geq a}\leq e^{\lambda t^2-ta}$, and
with $s=-t$ it gives the same bound for $\bbp{\lambda-N\geq a}$.

(b) For $x\geq0$ and $t>0$, maximizing $x^ke^{-tx}$ over $x$ gives
$x^k\leq(k/(et))^ke^{tx}$. Take $t:=k/(2\beta(1+\chi))\in(0,1]$. Then $k/(t\beta)=2(1+\chi)$, and since $e^t-1\leq2t$ for $t\leq1$,
\[
    \bbe{(Y/\beta)^k}\leq\Big(\frac{k}{et\beta}\Big)^k\bbe{e^{t(N+1)}}
    \leq\Big(\frac{2(1+\chi)}e\Big)^ke^t\exp\{2t\lambda\}.
\]
Here $e^t\leq e^k$ and $2t\lambda\leq2t\chi\beta=k\chi/(1+\chi)\leq k$, so the right side is at most $(2e(1+\chi))^k\leq(20(1+\chi))^k$. For Poisson
variables $\bbe{e^{tN}}=\exp\{\lambda(e^t-1)\}$, and the same
computation applies.

(c) The variable $(N)_k$ counts the ordered $k$-tuples of distinct
indices $r\in\mathcal A$ with $\xi_r=1$, so
$\bbe{(N)_k}=\sum p_{r_1}\cdots p_{r_k}$ over such tuples. The same sum
over all ordered $k$-tuples equals $\lambda^k$. A tuple with a repeated
index has $r_\iota=r_{\iota'}$ for one of the $\binom k2$ pairs of
positions, and the tuples with $r_\iota=r_{\iota'}$ contribute
$\sum_rp_r^2\,\lambda^{k-2}\leq p_\circ\lambda^{k-1}$. Hence
$0\leq\lambda^k-\bbe{(N)_k}\leq\binom k2p_\circ\lambda^{k-1}$.

(d) Given $\xi_e$, the variables $F$ and $G$ depend on disjoint sets of
independent indicators, so they are conditionally independent and
$\bbe{FG}=p_eF_1G_1+(1-p_e)F_0G_0$. Subtracting
$\bbe F\,\bbe G=(p_eF_1+(1-p_e)F_0)(p_eG_1+(1-p_e)G_0)$ gives the
formula.
\end{proof}

For $r>0$ let $O_r:=\{i:\nrm{x_i/b-w_i}>r\}$ be the set of respondents
whose normalized response is farther than $r$ from its proxy.

\begin{lemma}[Responses and their proxies]\label[lemma]{lem:ad-rows}
Put $c_V:=1/(16(1+U_V))$. Eventually, for every
$\vartheta\in\mathcal E_\vartheta$ and every
$r\in[b^{-1/4},1]$,
\[
    \mathbb E_\vartheta\abs{O_r}\leq2Ln\exp(-c_Vbr^2),
    \qquad
    \mathbb P_\vartheta\Big(\max_{i,\ell}x_{\ell i}>4(1+U_V)b\Big)\leq\frac{2L}n .
\]
\end{lemma}

\begin{proof}
Take $n$ so large that $d\epsilon_n\leq\tfrac12b^{3/4}$, hence
$d\epsilon_n\leq\tfrac12br$ and $\nu_{\ell i}\leq(1+U_V)b$. If
$i\in O_r$, some coordinate has $\abs{x_{\ell i}-bw_{\ell i}}>br$, and by
\eqref{eq:ad-mean} then $\abs{x_{\ell i}-\nu_{\ell i}}>\tfrac12br$.
\Cref{lem:ad-indicators}(a) with $a=\tfrac12br$ and
$t=r/(4(1+U_V))\leq1$ gives, for each $\ell$,
\[
    \mathbb P_\vartheta\big(\abs{x_{\ell i}-\nu_{\ell i}}\geq\tfrac12br\big)
    \leq2\exp\Big\{\frac{(1+U_V)b\,r^2}{16(1+U_V)^2}-\frac{br^2}{8(1+U_V)}\Big\}
    =2\exp(-c_Vbr^2).
\]
A union bound over $\ell$ and summation over $i$ give the first claim.
For the second, \Cref{lem:ad-indicators}(a) with $t=1$ and
$a=3(1+U_V)b$ gives
$\mathbb P_\vartheta(x_{\ell i}-\nu_{\ell i}\geq a)\leq2\exp\{-2(1+U_V)b\}\leq2n^{-2}$,
and on the complementary event $x_{\ell i}\leq4(1+U_V)b$. A union bound
over the $nL$ coordinates completes the proof.
\end{proof}

\subsection{The initial partition}\label{subsec:ad-pilot}

From here to the end of the proof of \Cref{lem:adaptive-calibration} we suppose
that $K\geq2$ and $D_H\geq1$, and use the constants \eqref{eq:ad-delta}.

\begin{lemma}[Initial assignment and tuning constants]\label[lemma]{lem:ad-pilot}
Suppose the hypotheses of \Cref{lem:adaptive-calibration}, and let the fit be
consistent in the sense of \eqref{eq:ad-fit}. There is
$\mathsf e_0\in(0,h_V/8]$ such that, for every $\mathsf e\in(0,\mathsf e_0]$, with
probability
tending to one, uniformly over assignments and connectivity
perturbations satisfying \ref{L1}, there is a permutation $\sigma$ with
the following properties.
\begin{enumerate}[label=\textup{(P\arabic*)},leftmargin=2.6em,itemsep=1pt,topsep=2pt]
\item\label{P1} $\operatorname{dist}_{\rm H}(\widehat V_a,V_{\sigma(a)})\leq\mathsf e$
for all $a$.
\item\label{P2}
$\#\{i:\sigma(\widehat z^{\,0}_i)\neq z_i\}\leq n^{1-40\delta}$.
\item\label{P3} $x_{\ell i}\leq20(1+U_V)b$ for all $i$ and $\ell$.
\item\label{P4} $\abs{\widehat M-M}\leq2\mathsf e$ and
$\delta/2\leq\widehat\delta\leq2\delta$.
\end{enumerate}
\end{lemma}

\begin{proof}
\emph{Tuning constants.} Suppose \ref{P1} holds with some $\mathsf e$.
Points of two different fitted sets are within $\mathsf e$ of points of two different
sets $V_a$, and conversely, so $\abs{\widehat h-h_V}\leq2\mathsf e$. Likewise
$\abs{\max_{a,v\in \widehat V_a}\nrm v-U_V}\leq\mathsf e$ and
$\abs{\widehat M-M}\leq2\mathsf e$. The constant $\widehat\delta$ is a
continuous function of $(\widehat h,\widehat M)$ near $(h_V,M)$, with
value $\delta>0$ there. We choose $\mathsf e_0\leq h_V/8$ so small that
$\delta/2\leq\widehat\delta\leq2\delta$ whenever \ref{P1} holds with
$\mathsf e\leq\mathsf e_0$. This gives \ref{P4}.

\emph{A deterministic implication.} Let $\sigma$ satisfy \ref{P1}
with $\mathsf e\leq h_V/8$ and let $i\notin O_{r_V}$. Put $a:=z_i$ and
$k:=\sigma^{-1}(a)$. The proxy $w_i\in V_a$ has a point of $\widehat V_k$ within
$h_V/8$, so $x_i/b$ is within $r_V+h_V/8$ of $\widehat V_k$. For $k'\neq k$, a
point of $\widehat V_{k'}$ is within $h_V/8$ of a point of $V_{\sigma(k')}$,
which is at distance at least $h_V$ from $w_i$, so $x_i/b$ is at
distance at least $h_V-r_V-h_V/8$ from $\widehat V_{k'}$. Since $r_V\leq h_V/16$, $2(r_V+h_V/8)<h_V$, so $\widehat V_k$ is the unique nearest fitted set and
$\sigma(\widehat z^{\,0}_i)=z_i$. Hence
\begin{equation}\label{eq:ad-mistakes}
    \{i:\sigma(\widehat z^{\,0}_i)\neq z_i\}\subseteq O_{r_V}
    \qquad\text{for every }\sigma\text{ satisfying \ref{P1} with }\mathsf e\leq h_V/8 .
\end{equation}

\emph{Probabilities.} By \eqref{eq:ad-delta},
$80\delta=80r_V^2/[10^5(3+2U_V)]\leq r_V^2/(16(1+U_V))=c_Vr_V^2$. By
\Cref{lem:ad-rows} with $r=r_V$ and Markov's inequality, eventually and for
$\vartheta\in\mathcal E_\vartheta$,
\[
    \mathbb P_\vartheta\big(\abs{O_{r_V}}\geq n^{1-40\delta}\big)
    \leq\frac{2Ln\cdot n^{-80\delta}}{n^{1-40\delta}}=2Ln^{-40\delta},
\]
and \ref{P3} fails with $\mathbb P_\vartheta$-probability at most
$2L/n$. Together with $\bbp{\mathcal E_\vartheta^c}\leq2K(d+1)/n$,
\eqref{eq:ad-fit} and \eqref{eq:ad-mistakes}, this proves the lemma.
The bound on $\abs{O_{r_V}}$ does not involve $\sigma$, so no conditioning
on the fitted sets is needed.
\end{proof}

\subsection{Moments and intensities}\label{subsec:ad-moments}

For a nonempty $J\subseteq[L]$ recall
$Q_{a,J}=\sum_{p\supseteq J}q_{a,p}$, the sum of the intensities of the
patterns that contain $J$. Let $\Pi(I)$ be the set of partitions of a
nonempty $I\subseteq[L]$ into nonempty blocks, and define the population
mixed moments
\begin{equation}\label{eq:ad-mixed}
    \mathfrak m_a(I):=\sum_{\pi\in\Pi(I)}M_{\abs\pi}\,b^{\abs\pi}\prod_{J\in\pi}Q_{a,J} .
\end{equation}
The next lemma identifies the product moments of a projected Poisson
vector, and compares a star of independent edges with it.

\begin{lemma}[Product moments]\label[lemma]{lem:ad-products}
Let $(\xi_v)_{v\in\mathcal R}$ be independent on a finite index set,
let $G_1,\dots,G_L\subseteq\mathcal R$,
$N_\ell:=\sum_{v\in G_\ell}\xi_v$, and for a nonempty
$J\subseteq[L]$ let $\Lambda_J:=\sum_{v\in\bigcap_{\ell\in J}G_\ell}p_v$.
\begin{enumerate}[label=\textup{(\alph*)}]
\item If $\xi_v\sim\mathrm{Poisson}(p_v)$, then for every nonempty
$I\subseteq[L]$, $\bbe{\prod_{\ell\in I}N_\ell}=\sum_{\pi\in\Pi(I)}\prod_{J\in\pi}\Lambda_J$.
\item If $\xi_v\sim\mathrm{Bernoulli}(p_v)$ with $p_v\leq p_\circ$, $p_\circ\geq0$ and
$\sum_vp_v\leq B_\circ b$, $b\geq L$, then for every nonempty
$I\subseteq[L]$ and every $t>0$,
\[
    \Big|\bbe{\prod_{\ell\in I}N_\ell}-\sum_{\pi\in\Pi(I)}\prod_{J\in\pi}\Lambda_J\Big|
    \leq2t\,p_\circ B_\circ b+\frac2t\,(20(1+B_\circ)b)^{2L}.
\]
\end{enumerate}
\end{lemma}

\begin{proof}
(a) We use induction on $\abs I$, with the empty product equal to one
for $I=\emptyset$. For a Poisson variable and a function $f$ of
polynomial growth, $\bbe{\xi_vf(\xi)}=p_v\,\bbe{f(\xi+e_v)}$, where
$e_v$ is the unit vector of the coordinate $v$. Fix $\ell_1\in I$ and
put $I':=I\setminus\{\ell_1\}$. Adding $e_v$ increases $N_\ell$ by one
if $v\in G_\ell$ and leaves it unchanged otherwise, so
\[
    \bbe{N_{\ell_1}\prod_{\ell\in I'}N_\ell}
    =\sum_{v\in G_{\ell_1}}p_v\,\bbe{\prod_{\ell\in I'}(N_\ell+\one\{v\in G_\ell\})}
    =\sum_{\mathcal A\subseteq I'}\Lambda_{\mathcal A\cup\{\ell_1\}}\,
    \bbe{\prod_{\ell\in I'\setminus\mathcal A}N_\ell}.
\]
The second equality expands the product and collects, for each
$\mathcal A\subseteq I'$, the indices $v$ that belong to $G_\ell$ for
$\ell\in\mathcal A\cup\{\ell_1\}$. By the induction hypothesis the last
expectation is the sum over the partitions of $I'\setminus\mathcal A$,
and a partition of $I$ is a block $\mathcal A\cup\{\ell_1\}$ containing
$\ell_1$ together with a partition of the remaining coordinates.

(b) Let $\xi'_v\sim\mathrm{Poisson}(p_v)$ be independent, and let
$\mathsf P$ and $\mathsf Q$ be the laws of $\xi$ and $\xi'$. For one
coordinate,
$\sum_k\abs{\mathrm{Bernoulli}(p;k)-\Poi(p;k)}=2p(1-e^{-p})\leq2p^2$,
and the $\ell^1$ distance between product laws is at most the sum of the
coordinate distances, so
$\sum_x\abs{\mathsf P(x)-\mathsf Q(x)}\leq2\sum_vp_v^2\leq2p_\circ B_\circ b$.
Let $f(x):=\prod_{\ell\in I}\sum_{v\in G_\ell}x_v$. Splitting according
to $\abs f\leq t$ or $\abs f>t$, and using
$\abs{\mathsf P-\mathsf Q}\leq\mathsf P+\mathsf Q$ and
$\abs f\leq f^2/t$ on the second set,
\[
    \Big|\sum_x(\mathsf P(x)-\mathsf Q(x))f(x)\Big|
    \leq t\sum_x\abs{\mathsf P(x)-\mathsf Q(x)}
    +\frac1t\Big(\sum_x\mathsf P(x)f(x)^2+\sum_x\mathsf Q(x)f(x)^2\Big).
\]
Since $0\leq f(x)\leq(\sum_vx_v)^{\abs I}$,
\Cref{lem:ad-indicators}(b) with $\beta=b$, $\chi=B_\circ$ and order
$2\abs I\leq2b$ bounds both second moments by
$(20(1+B_\circ)b)^{2\abs I}$. Part (a) evaluates the Poisson
expectation.
\end{proof}

\begin{lemma}[Moments within the communities]\label[lemma]{lem:ad-true}
Put $\bar H:=20(2+U_V)$. With probability tending to one, uniformly over
assignments and connectivity perturbations satisfying \ref{L1}, the
following hold for all communities $a$, coordinates $\ell$, orders
$1\leq k\leq\lfloor b\rfloor$ and nonempty $I\subseteq[L]$.
\begin{align}
    \Big|\frac1{\abs{\mathcal N_a}}\sum_{i\in\mathcal N_a}\frac{(x_{\ell i})_k}{b^k}
    -M_k\,m_{a,\ell}^k\Big|&\leq3n^{-1/8}\bar H^{k},\label{eq:ad-true-factorial}\\
    \Big|\frac1{\abs{\mathcal N_a}}\sum_{i\in\mathcal N_a}\prod_{\ell\in I}x_{\ell i}
    -\mathfrak m_a(I)\Big|&\leq2n^{-1/16}.\label{eq:ad-true-mixed}
\end{align}
\end{lemma}

\begin{proof}
We bound in turn the sampling error of the degree parameters, the bias
of the conditional expectations, and the sampling error of the graph.

\emph{Step 1: moments of the degree parameters.} Since
$0<s_i\leq t_+$, $\Var(s_i^k)\leq t_+^{2k}$. By Chebyshev's inequality
and a union bound over the $K$ communities and the orders
$0\leq k\leq\lfloor b\rfloor$, with probability at least
$1-K(b+1)n^{1/2}/(c_{\mathcal N}n)$,
\begin{equation}\label{eq:ad-degree-sample}
    \Big|\frac1{\abs{\mathcal N_a}}\sum_{i\in\mathcal N_a}s_i^k-M_k\Big|
    \leq n^{-1/4}t_+^k\qquad(a\in[K],\ 0\leq k\leq\lfloor b\rfloor).
\end{equation}

\emph{Step 2: conditional factorial moments.} Let
$\vartheta\in\mathcal E_\vartheta$ and $1\leq k\leq\lfloor b\rfloor$. By
\Cref{lem:ad-indicators}(c),
$\abs{\mathbb E_\vartheta(x_{\ell i})_k-\nu_{\ell i}^k}\leq k^2\bar p_\circ\nu_{\ell i}^{k-1}$,
and by \eqref{eq:ad-mean} and the mean value theorem,
$\abs{(\nu_{\ell i}/b)^k-w_{\ell i}^k}\leq k(d\epsilon_n/b)(1+U_V)^{k-1}$.
As $k\leq b$, eventually
\begin{equation}\label{eq:ad-factorial-bias}
    \Big|\mathbb E_\vartheta\frac{(x_{\ell i})_k}{b^k}-w_{\ell i}^k\Big|
    \leq(b\bar p_\circ+d\epsilon_n)(1+U_V)^{k-1}\leq n^{-1/8}(1+U_V)^k .
\end{equation}

\emph{Step 3: conditional mixed moments.} Let
$\vartheta\in\mathcal E_\vartheta$ and fix $i$ with $z_i=a$. Apply
\Cref{lem:ad-products}(b) to the edges $A_{iv}$, $v\neq i$, with the
query sets $G_\ell\setminus\{i\}$, $p_\circ=\bar p_\circ$ and
$t=\sqrt n$. Here
$\Lambda_J=\sum_{j:\,p_j\supseteq J}\mu_{ji}$, because a respondent
belongs to all $G_\ell$, $\ell\in J$, exactly when its pattern
contains $J$. The error is $O(b^{2L}/\sqrt n)$, so eventually
$\abs{\mathbb E_\vartheta\prod_{\ell\in I}x_{\ell i}-\sum_\pi\prod_{J\in\pi}\Lambda_J}\leq n^{-1/4}$.
By the bound on $\mu_{ji}$ preceding \eqref{eq:ad-mean},
$\abs{\Lambda_J-bs_iQ_{a,J}}\leq d\epsilon_n$, and both quantities are
at most $Cb$. A product of at most $L$ such factors changes by at most
$Ld\epsilon_n(Cb)^{L-1}$, and $\Pi(I)$ is a fixed finite set, so
eventually
\begin{equation}\label{eq:ad-mixed-bias}
    \Big|\mathbb E_\vartheta\prod_{\ell\in I}x_{\ell i}
    -\sum_{\pi\in\Pi(I)}(bs_i)^{\abs\pi}\prod_{J\in\pi}Q_{a,J}\Big|\leq n^{-1/8}.
\end{equation}

\emph{Step 4: sampling error of the graph.} Let
$\vartheta\in\mathcal E_\vartheta$, let $\mathcal N$ be a set of
respondents, and for $i\in\mathcal N$ let $f_i\geq0$ be a function of
the edges at $i$. For $j\neq i$ and $v\in\{0,1\}$ write $f_i^{(j,v)}$
for $f_i$ evaluated after the edge $\{i,j\}$ is set to $v$. Suppose
that $\mathbb E_\vartheta f_i^2\leq H_f^2$ and
$\mathbb E_\vartheta f_i^{(j,v)}\leq H_f$ for all such $i,j,v$. For
$i\neq j$ in $\mathcal N$, the variables $f_i$ and $f_j$ share only the
edge $\{i,j\}$, so by \Cref{lem:ad-indicators}(d)
$\abs{\Cov_\vartheta(f_i,f_j)}\leq4\bar p_\circ H_f^2$. Hence
$\Var_\vartheta(\abs{\mathcal N}^{-1}\sum_if_i)\leq(\abs{\mathcal N}^{-1}+4\bar p_\circ)H_f^2$,
and by Chebyshev's inequality
\begin{equation}\label{eq:ad-chebyshev}
    \mathbb P_\vartheta\Big(\Big|\frac1{\abs{\mathcal N}}\sum_{i\in\mathcal N}
    (f_i-\mathbb E_\vartheta f_i)\Big|\geq n^{-1/4}H_f\Big)
    \leq\Big(\frac1{\abs{\mathcal N}}+4\bar p_\circ\Big)n^{1/2}.
\end{equation}
We apply this with $\mathcal N=\mathcal N_a$ to two families. For
$f_i=(x_{\ell i})_k/b^k\leq(x_{\ell i}/b)^k$ with $k\leq b$,
\Cref{lem:ad-indicators}(b) with $\beta=b$ and $\chi=1+U_V$ gives
$\mathbb E_\vartheta f_i^2\leq \bar H^{2k}$, at order $2k\leq2b$. Setting one
edge changes $x_{\ell i}$ to a variable that is at most one plus the sum
of the remaining indicators, so the same lemma gives
$\mathbb E_\vartheta f_i^{(j,v)}\leq \bar H^{k}$, and we take $H_f=\bar H^{k}$. For
$f_i=\prod_{\ell\in I}x_{\ell i}/b^{\abs I}\leq(\deg_i/b)^{\abs I}$ we
take $\chi=B_\circ$ and $H_f=(20(1+B_\circ))^{\abs I}$, for $b\geq L$. A
union bound over the at most $K(Lb+2^L)$ statistics shows that, with
$\mathbb P_\vartheta$-probability at least
$1-K(Lb+2^L)((c_{\mathcal N}n)^{-1}+4\bar p_\circ)n^{1/2}$, every one of
them is within $n^{-1/4}H_f$ of its conditional mean.

\emph{Step 5: conclusion.} The exceptional probabilities of Steps~1
and~4 and $\bbp{\mathcal E_\vartheta^c}$ tend to zero. On the remaining
event, the average over $\mathcal N_a$ of $(x_{\ell i})_k/b^k$ is within
$n^{-1/4}\bar H^{k}$ of the average of its conditional means, which by
\eqref{eq:ad-factorial-bias} is within $n^{-1/8}(1+U_V)^k$ of
$m_{a,\ell}^k\abs{\mathcal N_a}^{-1}\sum_{i\in\mathcal N_a}s_i^k$,
because $w_{\ell i}=s_im_{a,\ell}$. By \eqref{eq:ad-degree-sample} the
last quantity is within $n^{-1/4}(t_+m_{a,\ell})^k\leq n^{-1/4}U_V^k$ of
$M_km_{a,\ell}^k$. The three errors sum to at most $3n^{-1/8}\bar H^{k}$, which
is \eqref{eq:ad-true-factorial}. For \eqref{eq:ad-true-mixed}, the
average of $\prod_{\ell\in I}x_{\ell i}$ is within
$n^{-1/4}(20(1+B_\circ)b)^{\abs I}\leq\tfrac12n^{-1/8}$ of the average of
its conditional means, eventually. By \eqref{eq:ad-mixed-bias} and
\eqref{eq:ad-degree-sample} for the orders $\abs\pi\leq L$, that average
is within $n^{-1/8}+\abs{\Pi(I)}n^{-1/4}(Cb)^L$ of
$\mathfrak m_a(I)$. Eventually the total is at most $2n^{-1/16}$.
\end{proof}

We transfer these estimates from the communities to the fitted groups.
For finite nonempty sets $\mathcal A,\mathcal B$ and numbers
$\abs{f_i}\leq H_f$, comparing the two sums on
$\mathcal A\cap\mathcal B$ and the two normalizations gives
\begin{equation}\label{eq:ad-exchange}
    \Big|\frac1{\abs{\mathcal B}}\sum_{i\in\mathcal B}f_i-\frac1{\abs{\mathcal A}}\sum_{i\in\mathcal A}f_i\Big|
    \leq\frac{2\,\abs{\mathcal A\,\triangle\,\mathcal B}}{\abs{\mathcal B}}\,H_f ,
\end{equation}
since the first difference is
$\abs{\mathcal B}^{-1}(\sum_{\mathcal B\setminus\mathcal A}f_i-\sum_{\mathcal A\setminus\mathcal B}f_i)
+(\abs{\mathcal B}^{-1}-\abs{\mathcal A}^{-1})\sum_{\mathcal A}f_i$
and
$\abs{\abs{\mathcal A}-\abs{\mathcal B}}\leq\abs{\mathcal A\,\triangle\,\mathcal B}$.

\begin{lemma}[Moments within the fitted groups]\label[lemma]{lem:ad-fitted}
Eventually the following holds. If a permutation $\sigma$ satisfies
\ref{P2} and \ref{P3}, and \eqref{eq:ad-true-factorial} and
\eqref{eq:ad-true-mixed} hold, then for all fitted classes $a$,
coordinates $\ell$, orders $1\leq k\leq\lfloor b\rfloor$ and nonempty
$I\subseteq[L]$,
\begin{align}
    \Big|\frac1{\abs{C_a}}\sum_{i\in C_a}
    \frac{(x_{\ell i})_k}{b^k}-M_k\,m_{\sigma(a),\ell}^k\Big|
    &\leq n^{-30\delta}\bar H^{k},\label{eq:ad-fitted-factorial}\\
    \abs{Z_{a,I}-\mathfrak m_{\sigma(a)}(I)}&\leq n^{-\delta},\label{eq:ad-fitted-mixed}\\
    \abs{\widehat m_{a,\ell}-m_{\sigma(a),\ell}}&\leq n^{-29\delta}.\label{eq:ad-fitted-mean}
\end{align}
\end{lemma}

\begin{proof}
Let $\mathcal A:=\mathcal N_{\sigma(a)}$ and
$\mathcal B:=C_a$. A respondent in
$\mathcal A\,\triangle\,\mathcal B$ has
$\sigma(\widehat z^{\,0}_i)\neq z_i$, so by \ref{P2}
$\abs{\mathcal A\,\triangle\,\mathcal B}\leq n^{1-40\delta}$, and
eventually
$\abs{\mathcal B}\geq c_{\mathcal N}n-n^{1-40\delta}\geq\tfrac12c_{\mathcal N}n$.
By \ref{P3}, $(x_{\ell i})_k/b^k\leq(20(1+U_V))^k\leq \bar H^{k}$ and
$\prod_{\ell\in I}x_{\ell i}\leq(20(1+U_V)b)^L$. By
\eqref{eq:ad-exchange}, the averages over $\mathcal B$ and $\mathcal A$
of the factorial statistic differ by at most
$(4/c_{\mathcal N})n^{-40\delta}\bar H^{k}$, and those of the product by at
most $(4/c_{\mathcal N})n^{-40\delta}(20(1+U_V)b)^L$. Adding
\eqref{eq:ad-true-factorial} and \eqref{eq:ad-true-mixed}, and using
$30\delta<1/16$, gives \eqref{eq:ad-fitted-factorial} and
\eqref{eq:ad-fitted-mixed} eventually. For $k=1$ the statistic is
$x_{\ell i}/b$ and $M_1=1$, so \eqref{eq:ad-fitted-factorial} reads
$\abs{\widehat m_{a,\ell}-m_{\sigma(a),\ell}}\leq n^{-30\delta}\bar H\leq n^{-29\delta}$
eventually.
\end{proof}

We next treat the anchor moments of Step~2 and the window $[A,B]$ of
Step~4. Let $a_0$ be the fitted class fixed in Step~2 and $\ell_0$ the
question selected there, so that
$\widehat u=\widehat m_{a_0,\ell_0}=\max_\ell\widehat m_{a_0,\ell}$.

\begin{lemma}[Anchor moments and window]\label[lemma]{lem:ad-anchor}
Put $\mathsf e_1:=\min\{1/4,\,q_{\min}/16,\,t_-q_{\min}/16\}$. Eventually the following holds. If
$\sigma$ satisfies \ref{P1} with $\mathsf e\leq\mathsf e_1$,
$\widehat\delta\leq2\delta$, and \eqref{eq:ad-fitted-factorial} and
\eqref{eq:ad-fitted-mean} hold, then
\begin{enumerate}[label=\textup{(\roman*)}]
\item $\widehat u\geq q_{\min}/2$ and $0\leq R\leq R_*$.
\item $\bar T\subseteq[A,B]\subseteq[t_-/4,4t_+]=[A_*,B_*]$.
\item $\abs{\widehat M_k-M_k}\leq n^{-4\delta}R^k\leq n^{-2\widehat\delta}R^k$
for $1\leq k\leq\lfloor b\rfloor$, and
$\abs{\widehat M_k-M_k}\leq n^{-\delta}$ for $0\leq k\leq L$.
\end{enumerate}
\end{lemma}

\begin{proof}
Take $n$ so large that $n^{-29\delta}\leq\mathsf e_1$. Write
$a_\sigma:=\sigma(a_0)$ and $u:=m_{a_\sigma,\ell_0}$.

(i) Let $\ell_*$ be a question with $s^1_{\ell_*}=1$. Then
$m_{a,\ell_*}\geq q_{a,1}\geq q_{\min}$ for every $a$, so by
\eqref{eq:ad-fitted-mean}
$\widehat u\geq\widehat m_{a_0,\ell_*}\geq q_{\min}-\mathsf e_1\geq q_{\min}/2$.
Also $\abs{u-\widehat u}\leq\mathsf e_1$, hence $u\geq q_{\min}/4$ and
$\widehat u\leq2u$. By \ref{P1},
$\abs{\max_{a,v\in \widehat V_a}\nrm v-U_V}\leq\mathsf e_1\leq\tfrac14$, so
$1+2U_V\leq\widehat M\leq3+2U_V$ and
$0\leq R\leq10^5(4+2U_V)(1+2/q_{\min})=R_*$. Moreover
$\widehat uR=10^5(1+\widehat M)(\widehat u+1)\geq10^5(2+2U_V)$. Since
$t_+u\leq U_V$ and $t_+\widehat u\leq2U_V$, this gives
\begin{equation}\label{eq:ad-radius}
    \widehat uR\geq2\bar H,\qquad\widehat uR\geq2t_+\max\{u,\widehat u\},
    \qquad\widehat uR\geq1 .
\end{equation}

(ii) The norms of the points of $V_{a_\sigma}$ range over
$[t_-\nrm{m_{a_\sigma}},t_+\nrm{m_{a_\sigma}}]$, both ends attained, and
$\nrm{m_{a_\sigma}}\geq q_{\min}$. By \ref{P1} the smallest and largest
norms on $\widehat V_{a_0}$ are within $\mathsf e_1\leq t_-\nrm{m_{a_\sigma}}/8$ of these
ends, and by \eqref{eq:ad-fitted-mean}
$\abs{\nrm{\widehat m_{a_0}}-\nrm{m_{a_\sigma}}}\leq\mathsf e_1\leq\nrm{m_{a_\sigma}}/8$.
Hence
\[
    \frac{t_-}4\leq\frac{(7/8)\,t_-}{2\,(9/8)}\leq A\leq\frac{(9/8)\,t_-}{2\,(7/8)}<t_-,
    \qquad
    t_+<\frac{2\,(7/8)\,t_+}{9/8}\leq B\leq\frac{2\,(9/8)\,t_+}{7/8}\leq4t_+ .
\]

(iii) Let $1\leq k\leq\lfloor b\rfloor$ and let $\mathsf A_k$ be the
average over $C_{a_0}$ of
$(x_{\ell_0i})_k/b^k$, so that
$\widehat M_k=\mathsf A_k/\widehat u^k$. By
\eqref{eq:ad-fitted-factorial},
$\abs{\mathsf A_k-M_ku^k}\leq n^{-30\delta}\bar H^{k}$. Since $M_k\leq t_+^k$
and
$\abs{u^k-\widehat u^k}\leq k\abs{u-\widehat u}\max\{u,\widehat u\}^{k-1}$,
\[
    \abs{\widehat M_k-M_k}
    \leq\frac{\abs{\mathsf A_k-M_ku^k}+M_k\abs{u^k-\widehat u^k}}{\widehat u^k}
    \leq n^{-30\delta}\Big(\frac{\bar H}{\widehat u}\Big)^k
    +\frac{k\abs{u-\widehat u}\,t_+}{\widehat u}
    \Big(\frac{t_+\max\{u,\widehat u\}}{\widehat u}\Big)^{k-1}.
\]
By \eqref{eq:ad-radius}, $\bar H/\widehat u\leq R$,
$t_+\max\{u,\widehat u\}/\widehat u\leq R$ and $1/\widehat u\leq R$.
With $k\leq b$ and $\abs{u-\widehat u}\leq n^{-29\delta}$ this gives
$\abs{\widehat M_k-M_k}\leq(n^{-30\delta}+t_+bn^{-29\delta})R^k\leq n^{-4\delta}R^k$
eventually, and $n^{-4\delta}\leq n^{-2\widehat\delta}$ because
$\widehat\delta\leq2\delta$. For $1\leq k\leq L\leq\lfloor b\rfloor$,
$n^{-4\delta}R^k\leq n^{-4\delta}\max\{1,R_*\}^L\leq n^{-\delta}$
eventually, and $\widehat M_0=M_0=1$.
\end{proof}

It remains to analyze Step~3, which inverts \eqref{eq:ad-mixed}. We state the inversion for one
class and omit the index $a$. Thus $q=(q_p)$ is a vector indexed by the
nonempty subsets of $[L]$, $Q_J=\sum_{p\supseteq J}q_p$, and $\mathfrak m(I)$ is defined by
\eqref{eq:ad-mixed}.

\begin{lemma}[Inversion]\label[lemma]{lem:ad-decode}
\begin{enumerate}[label=\textup{(\roman*)}]
\item If $Z_I=\mathfrak m(I)$ for all nonempty $I\subseteq[L]$ and
$\widehat M_k=M_k$ for $2\leq k\leq L$, then Step~3 returns
$r_I=bQ_I$ and $\widehat q_p=q_p$ for all $I$ and $p$.
\item Fix $q\geq0$ and the moments $M_k$. There are an integer
$\jmath\geq1$ and $b_1\geq2$, depending only on $L$, $q$ and
$(M_k)_{k\leq L}$, such that for $b\geq b_1$ and $0\leq\mathsf e\leq1$ the following holds. If
$\abs{\widehat M_k-M_k}\leq\mathsf e$ for $2\leq k\leq L$ and
$\abs{Z_I-\mathfrak m(I)}\leq\mathsf e$ for all nonempty $I\subseteq[L]$,
then $\abs{\widehat q_p-q_p}\leq\mathsf e\,b^{\jmath}$ for all patterns $p$.
\end{enumerate}
\end{lemma}

\begin{proof}
(i) By induction on $\abs I$, the blocks of a partition with at least
two blocks are proper subsets of $I$, so the recursion gives
$r_I=\mathfrak m(I)-\sum_{\abs\pi\geq2}M_{\abs\pi}b^{\abs\pi}\prod_{J\in\pi}Q_J
=M_1bQ_I=bQ_I$. The relations $bQ_I=b\sum_{p\supseteq I}\widehat q_p$,
solved in decreasing order of $\abs I$, give
$\widehat q_I=Q_I-\sum_{p\supsetneq I}\widehat q_p=q_I$.

(ii) Say that an exact quantity $x$ and its computed counterpart
$\widehat x$ are controlled with exponent $\jmath$ if
$\abs x,\abs{\widehat x}\leq b^\jmath$ and
$\abs{x-\widehat x}\leq\mathsf e\,b^\jmath$. For $b\geq2$, sums and products of
controlled pairs are controlled, with exponents
$\max\{\jmath,\jmath'\}+1$ and $\jmath+\jmath'+1$. For the product,
$\abs{xy-\widehat x\widehat y}\leq\abs x\abs{y-\widehat y}+\abs{\widehat y}\abs{x-\widehat x}\leq2\mathsf e\,b^{\jmath+\jmath'}$.
For $b$ larger than a constant depending on $q$ and the $M_k$, the
inputs $(M_k,\widehat M_k)$ and $(\mathfrak m(I),Z_I)$ are controlled
with a fixed exponent, since $\mathfrak m(I)$ is a polynomial in $b$ of
degree at most $L$ and $\mathsf e\leq1$. Step~3 applies a number of additions
and multiplications that depends only on $L$, so by (i) the pairs
$(bQ_I,r_I)$ and then $(bq_p,b\widehat q_p)$ are controlled with a fixed
exponent. Dividing by $b$ gives the claim.
\end{proof}

\begin{proof}[Proof of \Cref{lem:adaptive-calibration}]
Put
$\mathsf e:=\min\{\mathsf e_0,\mathsf e_1\}$ with $\mathsf e_0$ from
\Cref{lem:ad-pilot} and $\mathsf e_1$ from \Cref{lem:ad-anchor}. By \Cref{lem:ad-pilot,lem:ad-true}, with
probability tending to one, uniformly over assignments and connectivity
perturbations satisfying \ref{L1}, there is a permutation $\sigma$
satisfying \ref{P1}--\ref{P4} with this $\mathsf e$, and
\eqref{eq:ad-true-factorial} and \eqref{eq:ad-true-mixed} hold. We show
that eventually, on this event, $\mathcal G_n(\sigma)$ holds together
with the additional bound of the lemma.

By \Cref{lem:ad-fitted}, the estimates
\eqref{eq:ad-fitted-factorial}--\eqref{eq:ad-fitted-mean} hold. By
\ref{P4}, $\delta/2\leq\widehat\delta\leq2\delta$, so
$\widehat\delta\geq\eta$ and \Cref{lem:ad-anchor} applies. It gives
$\widehat u>0$, $0\leq R\leq R_*$, the inclusions \ref{G4} and the
moment bound \ref{G5}, hence \ref{G3}--\ref{G5}.

For \ref{G1} and \ref{G2}, fix a fitted class $a$ and apply
\Cref{lem:ad-decode}(ii) to the padded vector
$q=(q_{\sigma(a),p})_p$ with $\mathsf e=n^{-\delta}$. Its hypotheses are
\Cref{lem:ad-anchor}(iii) for $k\leq L$ and
\eqref{eq:ad-fitted-mixed}, so
$\abs{\widehat q_{a,p}-q_{\sigma(a),p}}\leq n^{-\delta}b^{\jmath}\leq n^{-\delta/4}=n^{-\eta}$
for every nonempty $p\subseteq[L]$, eventually, where $\jmath$ is the largest of the
exponents for the $K$ communities. Take $n$ so large that also
$n^{-\eta}\leq1/b$ and $q_{\min}>2/b$. If $p=p_j$ is
an occupied pattern, then
$\widehat q_{a,p}\geq q_{\sigma(a),j}-1/b>1/b$ for every $a$, so $p$ is
retained and $\widehat q_{a,p}>0$. If $p$ is not occupied,
then $q_{\sigma(a),p}=0$ and $\widehat q_{a,p}\leq1/b$ for every $a$,
so $p$ is not retained. This proves \ref{G1}, \ref{G2} and the
additional bound.
\end{proof}

\subsection{Retained centers and the mean response sets}\label{subsec:ad-cloud}

We now show that the cubes used to define the retained centers locate the mean
response sets. One event serves the pooled responses and the responses within
each group of every correct label vector. The first conclusion is used to
estimate the mean response sets for interval degree supports, and the second,
through \Cref{subsec:cl-necessity}, to estimate them from a recovered partition.
Neither requires a bound on $D_H$.

For a label vector $\zeta\in[K]^n$, recall from \Cref{subsec:cl-necessity} the
set $E_a(X,\zeta)$ of centers obtained by applying the retention rule to the
respondents with $\zeta_i=a$.

\begin{lemma}[Retained centers]\label[lemma]{lem:ad-cloud}
For every fixed $\rho>0$, with probability tending to one, uniformly over
assignments and connectivity perturbations satisfying \ref{L1}, the following
hold simultaneously.
\begin{enumerate}[label=\textup{(\roman*)}]
\item $\operatorname{dist}_{\rm H}(\widehat{\mathcal C},\mathcal V)<\rho$.
\item If $h_V>0$, then
$\operatorname{dist}_{\rm H}\big(E_a(X,\zeta),V_{\sigma(a)}\big)<\rho$ for all
$a\in[K]$, every label vector $\zeta$ and every permutation $\sigma$ of $[K]$
with $\sigma\circ\zeta=z$.
\end{enumerate}
\end{lemma}

\begin{proof}
Let $n\geq3$, so that $b_0=b$, and put
$N_n:=(\lceil(U_V+1)b\rceil+1)^L$. Let $r:=\min\{1,\rho/4\}$ if $h_V=0$ and
$r:=\min\{1,\rho/4,h_V/2\}$ if $h_V>0$. We show that both conclusions follow
from the event that
\begin{equation}\label{eq:ad-cover}
    \abs{O_{\varrho_n}}<\tau_n
    \quad\text{and}\quad
    \#\{i:\nrm{w_i-v}\leq r\}>(N_n+1)\tau_n\ \text{ for every }v\in\mathcal V ,
\end{equation}
which involves neither $\zeta$ nor $\sigma$, and then that this event has
probability tending to one.

\emph{Step 1: a deterministic inclusion.} Suppose that \eqref{eq:ad-cover}
holds and that $n$ is so large that $r+\tfrac32\varrho_n<\rho$. Let
$\mathcal A\subseteq[n]$, and let $V'\subseteq\mathcal V$ be nonempty and
compact, such that
\begin{equation}\label{eq:ad-cloud-group}
    w_i\in V'\ \text{ for every }i\in\mathcal A,
    \qquad
    \{i:\nrm{w_i-v}\leq r\}\subseteq\mathcal A\ \text{ for every }v\in V' .
\end{equation}
Let $E$ be the set of centers of the cubes that contain $x_i/b$ for at least
$\tau_n$ respondents $i\in\mathcal A$. We claim that $E$ is nonempty and that
$\operatorname{dist}_{\rm H}(E,V')<\rho$.

A cube with center in $E$ contains $x_i/b$ for at least
$\tau_n>\abs{O_{\varrho_n}}$ respondents $i\in\mathcal A$, so one of them is not
in $O_{\varrho_n}$. The center is within $\tfrac12\varrho_n$ of $x_i/b$, which is
within $\varrho_n$ of $w_i\in V'$. Every point of $E$ is therefore within
$\tfrac32\varrho_n<\rho$ of $V'$. Conversely, let $v\in V'$. By
\eqref{eq:ad-cover} and \eqref{eq:ad-cloud-group}, more than $N_n\tau_n$
respondents $i\in\mathcal A$ satisfy $\nrm{w_i-v}\leq r$ and
$i\notin O_{\varrho_n}$. Their normalized responses have coordinates in
$[0,U_V+1]$, and $(U_V+1)/\varrho_n\leq(U_V+1)b$, so they lie in at most $N_n$
cubes. One of these cubes contains more than $\tau_n$ of them. Its center
belongs to $E$ and is within
$\tfrac12\varrho_n+\varrho_n+r<\rho$ of $v$. This proves the claim.

For (i), take $\mathcal A=[n]$ and $V'=\mathcal V$. Then
\eqref{eq:ad-cloud-group} is immediate and $E=\widehat{\mathcal C}$. For (ii),
let $h_V>0$ and $\sigma\circ\zeta=z$, fix $a\in[K]$, and take
$\mathcal A=\{i:\zeta_i=a\}=\{i:z_i=\sigma(a)\}$ and $V'=V_{\sigma(a)}$. The
proxies of the respondents in $\mathcal A$ lie in $V_{\sigma(a)}$. If
$v\in V_{\sigma(a)}$ and $\nrm{w_i-v}\leq r$, then $r<h_V$ and $w_i\in V_{z_i}$
give $z_i=\sigma(a)$, so $i\in\mathcal A$. Hence \eqref{eq:ad-cloud-group}
holds and $E=E_a(X,\zeta)$. The event \eqref{eq:ad-cover} is the same for all
$a$, $\zeta$ and $\sigma$, so all conclusions hold on it simultaneously.

\emph{Step 2: few responses far from their proxies.} By \Cref{lem:ad-rows}
with $r=\varrho_n$ and Markov's inequality, eventually and for
$\vartheta\in\mathcal E_\vartheta$,
\[
    \mathbb P_\vartheta\big(\abs{O_{\varrho_n}}\geq\tau_n\big)
    \leq\frac{2Ln\,e^{-c_V\sqrt b}}{\tau_n}
    \leq2Lb^{L+2}e^{-c_V\sqrt b}\to0 ,
\]
and $\bbp{\mathcal E_\vartheta^c}\to0$.

\emph{Step 3: enough proxies near every point.} We have
$(N_n+1)\tau_n=o(n)$, since $N_n\leq((U_V+1)b+2)^L$ and
$\tau_n\leq nb^{-L-2}+1$. Cover the compact set
$\mathcal V$ by finitely many open balls of radius $r/2$ with centers
$v_\kappa=t_\kappa m_{a_\kappa}$, $t_\kappa\in\bar T$, $\kappa\in[N]$. The
set $\mathcal A_\kappa:=\{t>0:\nrm{tm_{a_\kappa}-v_\kappa}<r/2\}$ is
open and contains the support point $t_\kappa$, so
$\varpi_\kappa:=\bar F(\mathcal A_\kappa)>0$. Let $\mathsf N_\kappa$ be the
number of $i\in\mathcal N_{a_\kappa}$ with $s_i\in\mathcal A_\kappa$, a
binomial variable with $\abs{\mathcal N_{a_\kappa}}$ trials and success
probability $\varpi_\kappa$. For an integer $k\geq0$, Markov's
inequality applied to $2^{-\mathsf N_\kappa}$ gives
\[
    \bbp{\mathsf N_\kappa\leq k}\leq2^k\,\bbe{2^{-\mathsf N_\kappa}}
    =2^k(1-\varpi_\kappa/2)^{\abs{\mathcal N_{a_\kappa}}}
    \leq\exp\{k\log2-\tfrac12c_{\mathcal N}\varpi_\kappa n\},
\]
which tends to zero for $k=(N_n+1)\tau_n=o(n)$. On the event that
$\mathsf N_\kappa>(N_n+1)\tau_n$ for all $\kappa$, every
$v\in\mathcal V$ lies in some ball $\kappa$, and the respondents counted
by $\mathsf N_\kappa$ have $\nrm{w_i-v}<r$, so the second part of
\eqref{eq:ad-cover} holds. With Steps~1 and~2 this proves the lemma.
\end{proof}

\section{Proof of the growing-family converses}\label{app:thresholds}

\subsection{Statement of the growing-family converses}\label{subsec:results-growing}

We now let the parameters, the query sets, the cell counts and the degree
law vary with $n$, keeping common bounds
$0<\vartheta_-\leq\vartheta_+<\infty$ on the degree parameters. Let
$p_*:=\vartheta_+^2\max_{a,c}B_{ac}$ be the largest edge probability and
$U:=\vartheta_+\max_{a,j}\lambda^\circ_{ja}$ the largest expected count of
contacts in one pattern set, with $U:=0$ when $d=0$.

\begin{assumption}[Growth conditions]\label[assumption]{ass:growth}
Every community is occupied, the entries of $B$ and all occupied-pattern
base intensities are positive, and
\[
 \begin{aligned}
 K&=n^{o(1)}, & p_*&\leq n^{-1+o(1)},\\
 N_*&=n^{1-o(1)}, & d\log(2+U)&=o(\lgn).
 \end{aligned}
\]
\end{assumption}

With $d$ growing, the real relaxation in \Cref{def:projected} can
understate the cost of a common response, because two respondents must
give exactly the same integer vector. We therefore minimize over integer
vectors of pattern counts.

\begin{definition}[Cost of a common integer response]\label[definition]{def:integer-cost}
For positive vectors $\phi,\psi$ of pattern intensities, put
\[
 \mathsf B(\phi,\psi)=
 \inf_{\substack{k,k'\in\Z_{\geq0}^d\\ Sk=Sk'}}
 \max\{I_\phi(k),I_\psi(k')\}.
\]
Write $\mathsf B_{ac}(s,t)=\mathsf B(s\lambda^\circ_a,t\lambda^\circ_c)$
and let $\mathsf B_H$ be its infimum over
$a\ne c$ and $s,t\in T_F$, with $\mathsf B_H:=+\infty$ when there is
no such pair. Put $J=\lceil(e-1)dU+4\lgn\rceil$,
$F_h(s)=F([s-h,s+h])$, and
$W(h)=h(dU+J)/\vartheta_-$.
The effective cost $\mathsf B^{\rm eff}$ is the infimum, over the same
pairs and $h>0$, again with the value $+\infty$ when there is no pair, of
\[
 \mathsf B_{ac}(s,t)+W(h)+\log\frac{1}{\min\{F_h(s),F_h(t)\}}.
\]
\end{definition}

A small cost at $(s,t)$ helps the converse only if enough respondents of
the two communities have degree parameters near $s$ and $t$. The term
$W(h)$ is the cost of moving the degree parameter by $h$, and the
logarithm is the cost of finding respondents in the two windows. With
$\varpi_F(h)=\inf_{s\in T_F}F_h(s)$ and
$\Delta_F=\inf_{h>0}\{W(h)+\log(1/\varpi_F(h))\}$,
\begin{equation}\label{eq:mass-cost}
 \mathsf B_H\leq\mathsf B^{\rm eff}\leq\mathsf B_H+\Delta_F,
\end{equation}
by \Cref{lem:thr-mass}.

\begin{assumption}[Mass near support points]\label[assumption]{ass:mass}
$\Delta_F=o(\lgn)$.
\end{assumption}

\begin{theorem}[Growing-family converses]\label{thm:growing}
Suppose \Cref{ass:growth} holds and fix $\varepsilon>0$. Under either
of the following conditions, every sequence of randomized rules using
the counts and $K$ satisfies
\[
    \mathbb P_{\mathrm{prior}}(\mcS(\hat z,z))\longrightarrow0,
\]
where $\mathbb P_{\mathrm{prior}}$ is defined using the pattern matrix,
cell counts, connectivity matrix and degree law at each $n$.
\begin{enumerate}[label=\textup{(\alph*)},leftmargin=1.8em,itemsep=1pt,topsep=2pt]
\item $\mathsf B^{\rm eff}\leq(1-\varepsilon)\lgn$ for all large $n$.
\item \Cref{ass:mass} holds and $\mathsf B_H\leq(1-\varepsilon)\lgn$
for all large $n$.
\end{enumerate}
\end{theorem}

To see what \Cref{ass:growth} allows, suppose the largest expected count
$U$ is of order $\lgn$. Then $d\log(2+U)=o(\lgn)$ requires
$d=o(\lgn/\log\log n)$. With one disjoint query set per community, so that
$d=K$, this restricts $K$ much more than the separate condition
$K=n^{o(1)}$. \Cref{ass:mass} holds, for instance, when $F$ is a fixed law
with finite support, since then $\Delta_F$ is bounded. \Cref{thm:growing}
consists of converses only; we do not give a matching recovery result in
this regime.

To prove \Cref{thm:growing}, we use the notation
of \Cref{app:shared}, in particular the edge probabilities
$p_{iv}\leq p_*$ and the sums
$w_{ja}=\sum_{v\in H_j}\vartheta_vB_{z_va}$, and we write $b:=\lgn$ and
\[
    \rho_n:=\frac{\vartheta_+-\vartheta_-}{\mu_F}\sqrt{\frac{\lgn}{2N_*}} .
\]
For a sequence $a_n>0$ we write $a_n\leq n^{o(1)}$ if, for every
$\delta>0$, $a_n\leq n^{\delta}$ for all large $n$, and similarly for
$a_n\leq n^{-1+o(1)}$ and $a_n\geq n^{1-o(1)}$.

The proof follows the plan of the fixed-tuple converse in
\Cref{subsec:lat-lower}: we find two communities and a common response
that many respondents of each community give, and apply the exchange
bound of \Cref{lem:hits}. Two points differ. The common response is an
integer count vector whose Poisson probability is bounded directly, with
no limiting profile; and the number of respondents whose degree
parameters lie near the two chosen values is controlled through the
mass term of the effective cost.

\subsection{Windows around support points and sums of degree parameters}\label{subsec:thr-tools}

We first fix how the costs enter the proof. In this appendix the costs
of \Cref{def:integer-cost} are read as infima, and the proof uses only
terms that come close to them. For
communities $a\neq c$, degree values $s,t\in T_F$ and count vectors
$k,k'\in\Z^d_{\geq0}$ with $Sk=Sk'$, put
\[
    \beta_{ac}(s,t;k,k'):=\max\{I_{s\lambda^\circ_a}(k),I_{t\lambda^\circ_c}(k')\}\geq0 .
\]
Then $\mathsf B_H$ is the infimum of $\beta_{ac}(s,t;k,k')$ over all
such $(a,c,s,t,k,k')$, and $\mathsf B^{\rm eff}$ is the infimum of
\begin{equation}
    \label{eq:thr-values}
    \beta_{ac}(s,t;k,k')+W(h)+\log\frac1{\min\{F_h(s),F_h(t)\}}
\end{equation}
over the same $(a,c,s,t,k,k')$ and all $h>0$. Each of the three terms in
\eqref{eq:thr-values} is nonnegative, because $F_h\leq1$, and the
logarithm is finite, because $s$ and $t$ lie in the support of $F$. An
infimum that is smaller than a number $v$ has a term smaller than $v$;
this is the only property of the infima that we use.

\begin{lemma}[Windows around support points]
    \label[lemma]{lem:thr-mass}
    \begin{enumerate}[label=\textup{(\alph*)}]
        \item For every $h>0$, $\varpi_F(h)>0$.
        \item The inequalities \eqref{eq:mass-cost} hold.
    \end{enumerate}
\end{lemma}

\begin{proof}
    (a) The open intervals $(s-h/2,s+h/2)$, $s\in T_F$, cover the
    compact set $T_F$, so finitely many of them, with centers
    $s_1,\dots,s_N\in T_F$, cover it. Each $F_{h/2}(s_i)$ is positive,
    because $s_i$ is in the support of $F$. Let $s\in T_F$ and take $i$
    with $\abs{s-s_i}<h/2$. Then
    $[s-h,s+h]\supseteq[s_i-h/2,s_i+h/2]$, so $F_h(s)\geq F_{h/2}(s_i)$
    and
    \[
        \varpi_F(h)=\inf_{s\in T_F}F_h(s)\geq\min_{i\leq N}F_{h/2}(s_i)>0 .
    \]

    (b) For the left inequality, every term \eqref{eq:thr-values} is at
    least $\beta_{ac}(s,t;k,k')\geq\mathsf B_H$. For the right
    inequality, fix $(a,c,s,t,k,k')$ and $h>0$. By (a),
    $F_h(s)$ and $F_h(t)$ are at least $\varpi_F(h)>0$, so the term
    \eqref{eq:thr-values} is at most
    $\beta_{ac}(s,t;k,k')+W(h)+\log(1/\varpi_F(h))$, and therefore
    \[
        \mathsf B^{\rm eff}\leq\beta_{ac}(s,t;k,k')+W(h)+\log\frac1{\varpi_F(h)}.
    \]
    Taking the infimum over $(a,c,s,t,k,k')$, and then over $h>0$, gives
    $\mathsf B^{\rm eff}\leq\mathsf B_H+\Delta_F$.
\end{proof}

Given the degree parameters, the mean number of contacts of a respondent
of community $a$ with degree parameter $s$ in $H_j$ is $s\,w_{ja}$, up
to the respondent's own term, whereas the base profile uses
$\lambda^\circ_{ja}=\mu_F\sum_cn_{j,c}B_{ca}$. The next lemma shows that
the two agree up to a relative error.

\begin{lemma}[Sums of degree parameters over the cells]
    \label[lemma]{lem:thr-sums}
    Fix an assignment and $A_1>0$, put
    \[
        \rho:=\frac{\vartheta_+-\vartheta_-}{\mu_F}\sqrt{\frac{A_1\lgn}{2N_*}},
    \]
    and let $\mathcal E_\vartheta$ be the event that
    \[
        \Big|\sum_{v\in H_j:\,z_v=c}\vartheta_v-\mu_Fn_{j,c}\Big|\leq\rho\,\mu_Fn_{j,c}
        \qquad\text{for all }j\in\{0,\dots,d\},\ c\in[K].
    \]
    Then $\bbp{\mathcal E_\vartheta^c}\leq2K(d+1)n^{-A_1}$, and on
    $\mathcal E_\vartheta$,
    \begin{equation}
        \label{eq:thr-ratio}
        \abs{w_{ja}-\lambda^\circ_{ja}}\leq\rho\,\lambda^\circ_{ja}
        \qquad\text{for all }j\in[d],\ a\in[K].
    \end{equation}
\end{lemma}

\begin{proof}
    An empty cell satisfies its inequality trivially. An occupied cell
    $(j,c)$ has $n_{j,c}\geq N_*$ members, whose degree parameters are
    independent with mean $\mu_F$ and values in
    $[\vartheta_-,\vartheta_+]$. If $\vartheta_+=\vartheta_-$ their sum
    is deterministic and the inequality holds surely. Otherwise
    Hoeffding's inequality gives
    \[
        \bbp{\Big|\sum_{v\in H_j:\,z_v=c}\vartheta_v-\mu_Fn_{j,c}\Big|>\rho\,\mu_Fn_{j,c}}
        \leq2\exp\Big\{-\frac{2\rho^2\mu_F^2n_{j,c}}{(\vartheta_+-\vartheta_-)^2}\Big\}
        =2\exp\Big\{-A_1\lgn\,\frac{n_{j,c}}{N_*}\Big\}\leq2n^{-A_1}.
    \]
    A union bound over the at most $K(d+1)$ occupied cells gives the
    first claim. For the second, the definitions give
    \[
        w_{ja}-\lambda^\circ_{ja}
        =\sum_cB_{ca}\Big(\sum_{v\in H_j:\,z_v=c}\vartheta_v-\mu_Fn_{j,c}\Big),
    \]
    and on $\mathcal E_\vartheta$, since $B_{ca}\geq0$, the right side is
    at most $\rho\,\mu_F\sum_cn_{j,c}B_{ca}=\rho\,\lambda^\circ_{ja}$ in
    absolute value.
\end{proof}

The bound \eqref{eq:thr-ratio} is relative, so it requires no lower
bound on the base profiles. With $A_1=1$ the radius $\rho$ is the
quantity $\rho_n$ defined at the start of this appendix.

\subsection{Proof of \texorpdfstring{\Cref{thm:growing}}{Theorem E.4}}\label{prf:thm-growing}

The proof has seven steps. Step~0 records the orders of magnitude that
follow from \Cref{ass:growth}. Steps~1 and~2 choose two communities, two
degree values and a common response, and bound the Poisson probability
of this response from below on a window around each degree value.
Step~3 fixes the number of respondents to select and the number of
exchangeable pairs to find. Step~4 bounds from below the probability
that one selected respondent gives the common response in the graph.
Steps~5 and~6 apply \Cref{lem:hits} and pass to the limit. A final
paragraph reduces condition~(b) to condition~(a). If $d=0$,
every response is zero; the argument below then applies with $k=k'$ the
empty count vector, and with $d[1+\log(1+J/d)]$ read as zero.

\begin{proof}[Proof of \Cref{thm:growing}]
    We first prove the statement under condition (a) and then deduce it
    under condition (b).

    \emph{Step 0: orders of magnitude.} \Cref{ass:growth} has the
    following consequences, in which $J=\lceil(e-1)dU+4\lgn\rceil$ as in
    \Cref{def:integer-cost}:
    \begin{equation}
        \label{eq:growing-orders}
        \begin{gathered}
        d=o(\lgn),\qquad dU\leq J\leq n^{o(1)},\qquad p_*J=o(1),\\
        d\Big[1+\log\Big(1+\frac Jd\Big)\Big]=o(\lgn),\qquad
        \rho_n\,(dU+J)\leq n^{-1/2+o(1)}.
        \end{gathered}
    \end{equation}
    We verify them in turn. Since $\log(2+U)\geq\log2$, the condition
    $d\log(2+U)=o(\lgn)$ gives $d=o(\lgn)$. Each base profile entry
    satisfies
    $\lambda^\circ_{ja}=\mu_F\sum_cn_{j,c}B_{ca}\leq\mu_F\,n\max_{a,c}B_{ac}$,
    and $\mu_F\leq\vartheta_+$, so
    \[
        U=\vartheta_+\max_{a,j}\lambda^\circ_{ja}\leq n\,p_*\leq n^{o(1)}.
    \]
    For $n\geq3$ we have $\lgn\geq1$, so
    $J\leq(e-1)dU+4\lgn+1\leq(e-1)\,d\,np_*+5\lgn\leq n^{o(1)}$, and
    $J\geq(e-1)dU\geq dU$. Multiplying by $p_*\leq n^{-1+o(1)}$ gives
    $p_*J=o(1)$. For the fourth claim let $d\geq1$. Then
    \[
        1+\frac Jd\leq1+(e-1)U+\frac{5\lgn}d\leq2\,(2+U)\Big(1+\frac{5\lgn}d\Big),
    \]
    so that
    \[
        d\Big[1+\log\Big(1+\frac Jd\Big)\Big]
        \leq d\,(1+\log2)+d\log(2+U)+d\log\Big(1+\frac{5\lgn}d\Big).
    \]
    The first two terms are $o(\lgn)$. In the third, put
    $x:=5\lgn/d$, which tends to infinity; then
    $d\log(1+x)=5\lgn\cdot\log(1+x)/x=o(\lgn)$. Finally,
    $\mu_F\geq\vartheta_-$ and $N_*\geq n^{1-o(1)}$ give
    $\rho_n\leq(\vartheta_+/\vartheta_-)\sqrt{\lgn/(2N_*)}\leq n^{-1/2+o(1)}$,
    and $dU+J\leq2J\leq n^{o(1)}$.

    Now suppose that
    $\mathsf B^{\rm eff}\leq(1-\varepsilon)\,b$ for all large $n$, and
    put
    \[
        \eta:=\min\Big\{\frac\varepsilon{16},\frac1{16}\Big\},\qquad M:=n^{\eta},\qquad
        N_0:=n^{1-4\eta}.
    \]
    We use $\mathbb P_{g,z}$ for the fixed-assignment estimates and
    $\mathbb P_{\mathrm{prior}}$ for probabilities under the compatible
    prior, extending both laws to include the auxiliary set $U_0$ where
    needed. All statements below are for $n$ large; in particular
    $n\geq3$ and $p_*\leq\tfrac12$.

    \emph{Step 1: witnesses.} The effective cost is the infimum of the
    terms \eqref{eq:thr-values}. Since
    $\mathsf B^{\rm eff}\leq(1-\varepsilon)\,b<(1-\varepsilon+\eta)\,b$,
    one of these terms is smaller than $(1-\varepsilon+\eta)\,b$; the
    count vectors in it need not minimize anything. Thus there are
    communities $a\neq c$, degree values $s_0,t_0\in T_F$, a radius
    $h>0$ and count vectors $k,k'\in\Z^d_{\geq0}$ with
    $Sk=Sk'=:y$ such that
    \begin{equation}
        \label{eq:thr-choice}
        \beta+\frac{h\,(dU+J)}{\vartheta_-}+\log\frac1\varpi<(1-\varepsilon+\eta)\,b,
    \end{equation}
    where
    \[
        \beta:=\beta_{ac}(s_0,t_0;k,k')=\max\{I_{s_0\lambda^\circ_a}(k),I_{t_0\lambda^\circ_c}(k')\},\qquad
        \varpi:=\min\{F_h(s_0),F_h(t_0)\}\in(0,1].
    \]
    The three terms on the left of \eqref{eq:thr-choice} are
    nonnegative, so $\beta\leq(1-\varepsilon+\eta)\,b\leq4b$. The entries
    of $s_0\lambda^\circ_a$ are at most $U$, so \Cref{lem:poisson}(b)
    and the definition of $J$ give
    \[
        \abs k\leq I_{s_0\lambda^\circ_a}(k)+(e-1)\sum_js_0\lambda^\circ_{ja}
        \leq4b+(e-1)\,dU\leq J,
    \]
    and likewise $\abs{k'}\leq J$. Every community is occupied, so
    there are $j_a,j_c\in\{0,\dots,d\}$ with $n_{j_a,a}>0$ and
    $n_{j_c,c}>0$. For an assignment with the given cell counts, we
    write $C_a$ for the cell of $H_{j_a}$ and community $a$, and $C_c$
    for the cell of $H_{j_c}$ and community $c$. Each has at least $N_*$
    members.

    \emph{Step 2: the point mass on a window.} Let
    $s\in[\vartheta_-,\vartheta_+]$ with $\abs{s-s_0}\leq h$. From the
    definition of the rate function,
    \[
        I_{s\lambda^\circ_a}(k)-I_{s_0\lambda^\circ_a}(k)
        =(s-s_0)\sum_j\lambda^\circ_{ja}-\abs k\,\log\frac s{s_0}.
    \]
    Here $\sum_j\lambda^\circ_{ja}\leq dU/\vartheta_+$, $\abs k\leq J$
    and $\abs{\log(s/s_0)}\leq\abs{s-s_0}/\vartheta_-$, so
    \begin{equation}
        \label{eq:thr-window-rate}
        I_{s\lambda^\circ_a}(k)\leq I_{s_0\lambda^\circ_a}(k)
        +h\Big(\frac{dU}{\vartheta_+}+\frac J{\vartheta_-}\Big)
        \leq\beta+\frac{h\,(dU+J)}{\vartheta_-}.
    \end{equation}
    The lower bound of \Cref{lem:poisson}(a) and
    \Cref{lem:int-truncation}(b), with $\abs k\leq J$, give
    $\Pi_\phi(k)\geq\exp\{-I_\phi(k)-d[1+\log(1+J/d)]\}$ for every
    positive profile $\phi$. With \eqref{eq:thr-window-rate},
    \begin{equation}
        \label{eq:thr-mu0}
        \Pi_{s\lambda^\circ_a}(k)\geq\mu_0
        :=\exp\Big\{-\beta-\frac{h\,(dU+J)}{\vartheta_-}-d\Big[1+\log\Big(1+\frac Jd\Big)\Big]\Big\}
    \end{equation}
    for every $s\in[\vartheta_-,\vartheta_+]$ with $\abs{s-s_0}\leq h$.
    The same argument gives $\Pi_{t\lambda^\circ_c}(k')\geq\mu_0$ for
    every $t\in[\vartheta_-,\vartheta_+]$ with $\abs{t-t_0}\leq h$. By
    \eqref{eq:growing-orders}, $d[1+\log(1+J/d)]\leq\eta\,b$ for large
    $n$. Combining \eqref{eq:thr-mu0} with \eqref{eq:thr-choice}, and
    using $10\eta\leq\varepsilon$,
    \begin{equation}
        \label{eq:thr-witness}
        \varpi\,\mu_0\geq n^{-(1-\varepsilon+2\eta)}\geq n^{-(1-8\eta)},
        \qquad\text{that is,}\qquad N_0\,\varpi\,\mu_0\geq M^4 .
    \end{equation}

    \emph{Step 3: the two sizes.} Let
    \[
        r:=\lfloor N_0\varpi\rfloor,\qquad m:=\lfloor M\rfloor,\qquad
        \kappa:=\frac{\vartheta_+}{\vartheta_-N_*},
    \]
    and let $n$ be so large that $M\geq16+16e^3$. Here $r$ is the number
    of respondents that we select in each of the two cells, and $m$ is
    the number of respondents with response $y$ that we require in each
    cell. Since $\mu_0\leq1$, \eqref{eq:thr-witness} gives
    $N_0\varpi\geq M^4$, and then
    \begin{equation}
        \label{eq:thr-rmu}
        r\,\mu_0\geq(N_0\varpi-1)\,\mu_0\geq M^4-1\geq M^2 ;
    \end{equation}
    in particular $r\geq1$, and $r\leq N_0$ because $\varpi\leq1$. We
    define the \emph{retained mass}
    \[
        q_0:=\mu_0\,e^{-(\rho_n+p_*(1+\rho_n))\,dU}\,\big((1-r\kappa)(1-\rho_n)\big)^J\,(1-\kappa J^2),
    \]
    which Step~4 shows to be a lower bound for the probability that one
    selected respondent gives the response $y$. We claim that, for
    large $n$,
    \begin{equation}
        \label{eq:thr-retention}
        r\kappa\leq\tfrac12,\qquad\rho_n<1,\qquad\kappa J^2<1,\qquad
        r\,p_*\leq n^{-\eta},\qquad q_0\geq\tfrac14e^{-3}\mu_0,
        \qquad N_*\geq16N_0 .
    \end{equation}
    By \Cref{ass:growth} and \eqref{eq:growing-orders}, for large $n$ we
    have $N_*\geq n^{1-\eta}$, $J\leq n^{\eta}$ and
    $p_*\leq n^{-1+\eta}$. Hence $N_*\geq M^3N_0\geq16N_0$, and, using
    $r\leq N_0$ and $\eta\leq1/16$,
    \[
        r\kappa J\leq\frac{\vartheta_+}{\vartheta_-}\,n^{-2\eta},\qquad
        \kappa J^2\leq\frac{\vartheta_+}{\vartheta_-}\,n^{-(1-3\eta)},\qquad
        r\,p_*\leq n^{-3\eta}.
    \]
    Together with \eqref{eq:growing-orders}, this shows that
    $r\kappa J$, $\kappa J^2$ and $\rho_nJ$ are at most $\tfrac14$, and
    $(\rho_n+p_*(1+\rho_n))\,dU\leq\rho_nJ+2p_*J\leq3$, for large $n$.
    Since $J\geq1$, the first four claims in \eqref{eq:thr-retention}
    follow. For the fifth, the exponential factor of $q_0$ is at least
    $e^{-3}$; by Bernoulli's inequality,
    \[
        \big((1-r\kappa)(1-\rho_n)\big)^J\geq1-J\,(r\kappa+\rho_n)\geq\tfrac12 ;
    \]
    and $1-\kappa J^2\geq\tfrac12$. By \eqref{eq:thr-rmu},
    \eqref{eq:thr-retention} and $M\geq16e^3$,
    \begin{equation}
        \label{eq:thr-sizes}
        r\,q_0\geq\tfrac14e^{-3}M^2\geq4M,\qquad
        m\leq M\leq\tfrac14\,r\,q_0,\qquad m\geq\tfrac12M .
    \end{equation}

    \emph{Step 4: one selected respondent.} Fix an assignment with the
    given cell counts. Let $\mathcal E_\vartheta$
    be the event of \Cref{lem:thr-sums} with $A_1=1$, so that its radius
    is $\rho_n$, and put
    $\mathcal W_a:=[s_0-h,s_0+h]\cap[\vartheta_-,\vartheta_+]$. Fix
    $\vartheta\in\mathcal E_\vartheta$ with all entries in
    $[\vartheta_-,\vartheta_+]$, a set $W\subseteq C_a$ of $r$
    respondents with $\vartheta_v\in\mathcal W_a$ for $v\in W$, and
    $i\in W$. Write $s:=\vartheta_i$ and $\phi:=s\lambda^\circ_a$. We
    show that
    \begin{equation}
        \label{eq:thr-atom}
        \bbp{Sy^{\rm out}_i=y\mid\vartheta}\geq q_0,
    \end{equation}
    where the outside counts are taken with respect to $W$.

    \emph{The outside means.} Given $\vartheta$, the coordinates
    $y^{\rm out}_{ji}=\sum_{v\in H_j\setminus W}A_{iv}$, $j\in[d]$, are
    independent, and each is a sum of independent
    $\mathrm{Bernoulli}(p_{iv})$ variables with
    $p_{iv}=s\,\vartheta_vB_{z_va}\leq p_*\leq\tfrac12$; this is the
    argument of \Cref{lem:means}. Let
    $\mu_j:=\sum_{v\in H_j\setminus W}p_{iv}$ be their means. We claim
    that, for every $j\in[d]$,
    \begin{equation}
        \label{eq:thr-outside}
        (1-r\kappa)(1-\rho_n)\,\phi_j\leq\mu_j\leq(1+\rho_n)\,\phi_j,
        \qquad p_{iv}\leq2\kappa\mu_j\quad(v\in H_j\setminus W).
    \end{equation}
    The sum of $p_{iv}$ over all $v\in H_j$ is $s\,w_{ja}$, and by
    \eqref{eq:thr-ratio},
    $(1-\rho_n)\phi_j\leq s\,w_{ja}\leq(1+\rho_n)\phi_j$. This gives the
    upper bound on $\mu_j$. Next, let $v\in H_j$ have community
    $c':=z_v$. The cell of $H_j$ and $c'$ is occupied, so it has at
    least $N_*$ members, each with degree parameter at least
    $\vartheta_-$; hence $w_{ja}\geq B_{c'a}\vartheta_-N_*$ and
    \begin{equation}
        \label{eq:thr-single}
        p_{iv}=s\,\vartheta_vB_{c'a}\leq s\,\vartheta_+B_{c'a}
        \leq\kappa\,s\,w_{ja}\qquad(v\in H_j).
    \end{equation}
    At most $r$ members of $H_j$ belong to $W$, so removing them lowers
    the sum by at most $r\kappa\,s\,w_{ja}$, and
    $\mu_j\geq(1-r\kappa)\,s\,w_{ja}\geq(1-r\kappa)(1-\rho_n)\phi_j$.
    Finally, $r\kappa\leq\tfrac12$ gives $s\,w_{ja}\leq2\mu_j$, and
    \eqref{eq:thr-single} becomes the last claim of
    \eqref{eq:thr-outside}.

    \emph{One coordinate.} Put $f:=(1-r\kappa)(1-\rho_n)\in(0,1]$. By
    \eqref{eq:thr-outside}, $\mu_j>0$ and the largest parameter of the
    Bernoulli variables in $y^{\rm out}_{ji}$ is at most
    $\min\{p_*,2\kappa\mu_j\}$. In the bound of \Cref{lem:pb-point}(b),
    each of the two factors that involve the largest parameter decreases
    when this parameter is replaced by an upper bound. We use the bound
    $p_*$ in the first factor and $2\kappa\mu_j$ in the second, which
    remains positive because $\kappa k_j^2\leq\kappa J^2<1$, and obtain
    \[
        \bbp{y^{\rm out}_{ji}=k_j\mid\vartheta}
        \geq\Poi(\mu_j;k_j)\,e^{-\mu_jp_*}\Big(1-\frac{k_j(k_j-1)\,2\kappa\mu_j}{2\mu_j}\Big)
        \geq\Poi(\mu_j;k_j)\,e^{-p_*(1+\rho_n)\phi_j}\,(1-\kappa k_j^2).
    \]
    Moreover, by \eqref{eq:thr-outside},
    \[
        \Poi(\mu_j;k_j)=\Poi(\phi_j;k_j)\,e^{\phi_j-\mu_j}\Big(\frac{\mu_j}{\phi_j}\Big)^{k_j}
        \geq\Poi(\phi_j;k_j)\,e^{-\rho_n\phi_j}\,f^{k_j}.
    \]

    \emph{The count vector.} We multiply the last two displays over
    $j\in[d]$. Since $s\leq\vartheta_+$ we have $\sum_j\phi_j\leq dU$;
    since $f\leq1$ and $\abs k\leq J$ we have $f^{\abs k}\geq f^J$; and
    since $0\leq\kappa k_j^2\leq\kappa J^2<1$,
    $\prod_j(1-\kappa k_j^2)\geq1-\kappa\sum_jk_j^2\geq1-\kappa J^2$.
    Therefore
    \[
        \bbp{y^{\rm out}_i=k\mid\vartheta}
        \geq\Pi_\phi(k)\,e^{-(\rho_n+p_*(1+\rho_n))\,dU}\,f^J\,(1-\kappa J^2)\geq q_0,
    \]
    where the last step is \eqref{eq:thr-mu0}, which applies because
    $\abs{s-s_0}\leq h$. Since $Sk=y$, this proves \eqref{eq:thr-atom}.
    The same argument applies to the cell $C_c$, the window
    $\mathcal W_c:=[t_0-h,t_0+h]\cap[\vartheta_-,\vartheta_+]$ and the
    count vector $k'$, for which $Sk'=y$ as well; the retained mass
    $q_0$ is the same.

    \emph{Step 5: the finite bound.} We apply \Cref{lem:hits} to each
    of the cells $C_a$ and $C_c$, with the windows $\mathcal W_a$ and
    $\mathcal W_c$, the response $y$, $t:=r$, the retained mass $q_0$
    and $\mathcal E:=\mathcal E_\vartheta$. Its hypotheses are
    $p_*\leq\tfrac12$, \eqref{eq:thr-atom} and $m\leq rq_0/4$, which is
    part of \eqref{eq:thr-sizes}. \Cref{lem:thr-sums} gives
    $\bbp{\mathcal E_\vartheta^c}\leq2K(d+1)/n$, and
    $F(\mathcal W_a)=F_h(s_0)$ and $F(\mathcal W_c)=F_h(t_0)$ because
    $F$ is supported in $[\vartheta_-,\vartheta_+]$. Every community is
    nonempty and so contains an occupied cell, which gives
    $s_*\geq N_*$. The resulting bounds depend on the assignment only
    through its cell counts, and the two cells have different
    communities. Hence \eqref{eq:finite-converse} gives, for every
    randomized estimator,
    \begin{multline}
        \label{eq:thr-finite}
        \mathbb P_{\mathrm{prior}}(\mcS(\hat z,z))\leq K2^{-N_*}+\frac{4K(d+1)}n
        +\sum_{g\in\{a,c\}}\Big[\frac4{\abs{C_g}}
        +\exp\Big\{r\log2-\frac{\abs{C_g}\,F(\mathcal W_g)}8\Big\}\Big]\\
        +2\Big[\frac4{r\,q_0}+2\,r\,p_*\Big]+\frac1m .
    \end{multline}
    This bound holds at each large $n$ and keeps the dependence on $K$,
    $d$, the cell sizes, the window masses, the selection size $r$, the
    retained mass $q_0$ and $p_*$ explicit.

    \emph{Step 6: the limit.} We bound the terms of
    \eqref{eq:thr-finite} for large $n$.
    \begin{itemize}[leftmargin=1.6em,itemsep=1pt,topsep=2pt]
        \item Since $K\leq n^{o(1)}$ and $N_*\geq n^{1-o(1)}$,
        $K2^{-N_*}\leq n^{-1}$. Since $\abs{C_g}\geq N_*\geq n^{1/2}$,
        the two terms $4/\abs{C_g}$ sum to at most $8/N_*\leq8n^{-1/2}$.
        \item Since $K\leq n^{o(1)}$ and $d=o(\lgn)$, we have
        $K\leq n^{1/4}$ and $d+1\leq2n^{1/4}$, so
        $4K(d+1)/n\leq8n^{-1/2}$.
        \item Since $r\leq N_0\varpi$, $\abs{C_g}\geq N_*\geq16N_0$ and
        $F(\mathcal W_g)\geq\varpi$,
        \[
            r\log2-\frac{\abs{C_g}\,F(\mathcal W_g)}8\leq N_0\varpi-2N_0\varpi\leq-M^4\leq-M,
        \]
        so each of the two exponentials is at most $\exp\{-n^{\eta}\}$.
        \item By \eqref{eq:thr-sizes} and \eqref{eq:thr-retention},
        $4/(rq_0)\leq1/M$, $2rp_*\leq2n^{-\eta}$ and $1/m\leq2/M$, so
        the last three terms of \eqref{eq:thr-finite} sum to at most
        $2n^{-\eta}+4n^{-\eta}+2n^{-\eta}$.
    \end{itemize}
    Hence, for large $n$ and every randomized estimator,
    \begin{equation}
        \label{eq:thr-rate}
        \mathbb P_{\mathrm{prior}}(\mcS(\hat z,z))\leq n^{-1}+16\,n^{-1/2}
        +8\,n^{-\eta}+2\exp\{-n^{\eta}\},
    \end{equation}
    and the right side tends to zero. This proves the theorem under
    condition (a).

    \emph{Condition} (b). Suppose that \Cref{ass:mass} holds and
    $\mathsf B_H\leq(1-\varepsilon)\,b$ for all large $n$. We show that
    $\mathsf B^{\rm eff}\leq(1-\varepsilon/2)\,b$ for all large $n$.
    Condition (a) then holds with $\varepsilon/2$ in place of
    $\varepsilon$, and the first part of the proof applies, with
    $\eta=\min\{\varepsilon/32,1/16\}$ in \eqref{eq:thr-rate}. Let $n$
    be so large that $b\geq1$ and, by \Cref{ass:mass},
    $\Delta_F\leq(\varepsilon/4)\,b$. Since $\mathsf B_H$ is an infimum
    and $\mathsf B_H<(1-\varepsilon+\varepsilon/8)\,b$, there are
    communities $a\neq c$, degree values $s,t\in T_F$ and count vectors
    $k,k'$ with $Sk=Sk'$ and
    \[
        \beta_{ac}(s,t;k,k')<\Big(1-\varepsilon+\frac\varepsilon8\Big)b .
    \]
    Since $\Delta_F$ is an infimum over $h>0$ and
    $\Delta_F<(3\varepsilon/8)\,b$, there is $h>0$ with
    \[
        W(h)+\log\frac1{\varpi_F(h)}<\frac{3\varepsilon}8\,b .
    \]
    By \Cref{lem:thr-mass}(a), $\varpi_F(h)>0$, and
    $\min\{F_h(s),F_h(t)\}\geq\varpi_F(h)$ by the definition of
    $\varpi_F$. The term \eqref{eq:thr-values} for these
    $(a,c,s,t,k,k')$ and $h$ is therefore at most
    \[
        \beta_{ac}(s,t;k,k')+W(h)+\log\frac1{\varpi_F(h)}
        <\Big(1-\varepsilon+\frac\varepsilon8+\frac{3\varepsilon}8\Big)b
        =\Big(1-\frac\varepsilon2\Big)b,
    \]
    and $\mathsf B^{\rm eff}$, being the infimum of these terms, is at
    most $(1-\varepsilon/2)\,b$.
\end{proof}

\section{Survey comparisons and the population model}\label{app:surveys}

This appendix gives the calculations behind \Cref{ex:planted-partition,ex:overlapping-surveys}. In
both, $F$ is the point mass at $1$, so that $\mu_F=1$, $D_H$ is a minimum
over pairs of communities only, and $\theta^\circ_{ja}=\sum_c\pi_{j,c}Q_{ca}$.
We repeatedly use that, for scalars $\alpha,\beta>0$ and $u\geq0$, the
function $I_\alpha(u)+I_\beta(u)$, where
$I_\alpha(u):=\alpha-u+u\log(u/\alpha)$, is minimized at
$u=\sqrt{\alpha\beta}$, with
\begin{equation}
    \label{eq:hellinger-min}
    \min_{u\geq0}\{I_\alpha(u)+I_\beta(u)\}
    =(\sqrt\alpha-\sqrt\beta)^2.
\end{equation}
Indeed, the sum is convex in $u$ and its derivative
$\log\{u^2/(\alpha\beta)\}$ vanishes at $u=\sqrt{\alpha\beta}$.

\subsection{The planted-partition survey}\label{subsec:surveys-planted}

The query sets of \Cref{ex:planted-partition} are disjoint and nonempty,
and $L=K$, so they are the pattern sets, with $S$ the identity up to
column order and $D^S=\Dp$. The
limiting cell proportions are $\pi_{k,k}=(1-\eta)/K$ and
$\pi_{k,c}=\eta/\{K(K-1)\}$ for $c\neq k$. Summing over the cell
composition of $G_k$ and of $G_j$, $j\neq k$, gives
\[
\begin{aligned}
    \sum_c\pi_{k,c}Q_{ck}
    &=\frac{(1-\eta)a}K+\frac{\eta b}K=A,\\
    \sum_c\pi_{j,c}Q_{ck}
    &=\frac{\eta a}{K(K-1)}
    +\Big(\frac1K-\frac{\eta}{K(K-1)}\Big)b=B.
\end{aligned}
\]
By \eqref{eq:mean-response}, a
respondent of community $k$ has mean response $A\log n$ to question $k$
and $B\log n$ to every other question, to first order, so that
$\theta^\circ_k$ has entry $A$ at position $k$ and $B$ at every other
position.

For $k\neq k'$, the profiles $\theta^\circ_k$ and $\theta^\circ_{k'}$
agree except at the coordinates $k,k'$, where $A$ and $B$ are exchanged.
Since $S$ is the identity, both rate functions are evaluated at one
contact vector $u$. Taking $u_j=B$ at every other coordinate $j$ makes its
cost zero, the smallest possible. Write $v:=u_k$ and $w:=u_{k'}$. The
maximum of the two rates is at least their average, and therefore, by
\eqref{eq:hellinger-min},
\[
\begin{aligned}
    &\max\{I_A(v)+I_B(w),\,I_B(v)+I_A(w)\}\\
    &\quad\geq\tfrac12\{I_A(v)+I_B(v)\}+\tfrac12\{I_A(w)+I_B(w)\}
    \geq(\sqrt A-\sqrt B)^2 .
\end{aligned}
\]
Equality holds at $v=w=\sqrt{AB}$, where both rates equal
$(\sqrt A-\sqrt B)^2$. This value is the same for every pair
$k\neq k'$, so $D_H=(\sqrt A-\sqrt B)^2$.

To obtain the threshold in \Cref{ex:planted-partition}, take $K=2$ and
$b=1$, and put $\delta:=1-2\eta>0$. Then $2A+2B=a+1$ and
$2A-2B=(a-1)\delta$. The equation $D_H=1$ reads
$(\sqrt{2A}-\sqrt{2B})^2=2$, that is, $2\sqrt{4AB}=a-1$. Squaring and
using $16AB=(a+1)^2-(a-1)^2\delta^2$ gives
$(a+1)^2=(a-1)^2(1+\delta^2)$. Put $r:=\sqrt{1+\delta^2}$. Since $a>1$,
\[
    a=\frac{r+1}{r-1}=\Big(\frac{1+r}{\delta}\Big)^2
    =a_{\rm crit}(\eta).
\]
Moreover $D_H$ increases with $a>1$ for $0\leq\eta<1/2$, since
\[
    \frac{d}{da}(\sqrt A-\sqrt B)
    =\frac14\Big(\frac{1-\eta}{\sqrt A}-\frac{\eta}{\sqrt B}\Big)>0,
\]
which follows from
$2\{(1-\eta)^2B-\eta^2A\}=\delta\{1+(a-1)\eta(1-\eta)\}>0$. Hence
$D_H\geq1$ exactly when $a\geq a_{\rm crit}(\eta)$. At $\eta=1/2$ we have
$A=B$ and $D_H=0$.

\subsection{Three surveys of one graph law}\label{subsec:surveys-overlap}

The population has two communities and three groups $R_1,R_2,R_3$ with
\[
    (\rho_{r,a})=\frac1{48}
    \begin{pmatrix}13&3\\12&4\\4&12\end{pmatrix},
\]
where $\rho_{r,a}$ is the proportion of all respondents who belong to
$R_r$ and community $a$, with exact cell counts for $n$ a multiple of
$48$. The surveys use the same three groups, while the pattern sets
$H_j$ are those induced by the questions of a given survey. The limiting
base profiles with respect to the three groups,
$\phi_{a,r}=\sum_c\rho_{r,c}Q_{ca}$, are $\phi_1=(8.5,8,4)$ and
$\phi_2=(3.5,4,8)$. Since $K=2$ and there is one degree value,
$D_H=D^S(\theta^\circ_1,\theta^\circ_2)$ in each survey.

When the questions are disjoint, $S$ is the identity and the two contact
vectors must be equal. Bounding the maximum of the two rates from below
by their average and applying \eqref{eq:hellinger-min} in each coordinate gives
\begin{equation}
    \label{eq:hellinger-bound}
    D_H\geq\frac12\sum_j
    \Big(\sqrt{\theta^\circ_{j1}}-\sqrt{\theta^\circ_{j2}}\Big)^2.
\end{equation}
In the first survey, which asks about each group, $H_r=R_r$ and
$\theta^\circ_a=\phi_a$. Hence
\[
\begin{aligned}
    D_H\geq\tfrac12\big\{&(\sqrt{8.5}-\sqrt{3.5})^2
    +(\sqrt8-\sqrt4)^2\\
    &+(\sqrt4-\sqrt8)^2\big\}\geq1.2319 .
\end{aligned}
\]
In the second, which asks about $R_1\cup R_2$ and about $R_3$, the pattern
sets are these two query sets, the profiles are $(16.5,4)$ and $(7.5,8)$,
and
\[
    D_H\geq\tfrac12\big\{(\sqrt{16.5}-\sqrt{7.5})^2
    +(\sqrt4-\sqrt8)^2\big\}\geq1.2188 .
\]

The third survey asks about $R_1\cup R_3$ and
$R_2\cup R_3$. Each group is again a pattern set, so
$\theta^\circ_a=\phi_a$, but now $Su=(u_1+u_3,u_2+u_3)$, and
$S\phi_1=(12.5,12)$ differs from $S\phi_2=(11.5,12)$, so that $D_H>0$. The
contact vectors $(8,8,4)$ and $(4,4,8)$ both map to $(12,12)$, with rates
\[
\begin{gathered}
    I_{\phi_1}(8,8,4)=8\log(8/8.5)+0.5<0.035,\\
    I_{\phi_2}(4,4,8)=4\log(4/3.5)-0.5<0.035.
\end{gathered}
\]
Hence $0<D_H<0.035$.

The first and third surveys have the same profiles, and $\Dp(\phi_1,\phi_2)$ for these
profiles is the value of $D_H$ in the first survey. Therefore
$D^S(\phi_1,\phi_2)<\Dp(\phi_1,\phi_2)$ when $S$ is the pattern matrix of
the third, a strict loss in divergence. In the profile means, this $S$
cancels most of the difference $\phi_1-\phi_2=(5,4,-4)$, mapping it to
$(1,0)$, whereas the first survey keeps all three coordinates.

The degree law is a point mass in all three surveys, so its support is
connected and \Cref{thm:latent-degrees} decides recovery by $D_H$ alone.
It gives $\mathbb P_{g,z}(\mcS(\hat z,z)^c)\to0$ uniformly over
admissible assignments in the first two surveys. In the third, every
estimator satisfies $\mathbb P_{\mathrm{prior}}(\mcS(\hat z,z))\to0$
by \Cref{thm:latent-degrees}(a) as $n$ grows
through multiples of $48$. The contrast comes from which differences in
the contact counts the questions erase.

\subsection{Query set sizes, overlaps and proof of \texorpdfstring{\Cref{thm:asymptotic-population}}{the population theorem}}\label{subsec:proof-asymptotic-example}

The limiting query sizes and overlaps follow from \ref{L1}. In particular,
\[
    \begin{aligned}
    \frac{|G_l|}{n}&\longrightarrow
    \sum_{j:s_l^j=1}\sum_{a=1}^K\pi_{j,a},\\
    \frac{|G_l\cap G_m|}{n}&\longrightarrow
    \sum_{j:s_l^j=s_m^j=1}\sum_{a=1}^K\pi_{j,a},
    \end{aligned}
\]
where both sums range over the nonzero membership patterns.

For fixed $r,Q,F$, the marginals in \eqref{eq:conditional-query-prob} determine the mean
responses but need not determine the overlaps. For example, we can
construct $P_a$ by drawing a Gaussian vector
$W_i\mid z_i=a\sim N(0,R_a)$, where $R_a$ is a correlation matrix,
and setting
\[
    M_{il}=\one\{W_{il}\leq\Phi^{-1}(q_{la})\},
\]
where $\Phi$ is the standard normal distribution function and the
quantiles at zero and one are interpreted as infinite thresholds.
The matrices $R_a$ control the dependence among query memberships
within each community.

\begin{proof}
By independence across respondents, the counts of the membership
pattern and community pairs have a multinomial distribution with cell
probabilities $\pi_{j,a}=r_aP_a(M_i=s^j)$. In particular, each
$n_{j,a}$ has a binomial marginal distribution with parameters
$n$ and $\pi_{j,a}$. Cells of zero probability are empty almost surely.
Hoeffding's inequality and a union bound give
\[
    \mathbb P\left(
        \max_{j,a}|n_{j,a}-n\pi_{j,a}|>c_0\sqrt{n\log n}
    \right)
    \leq 2(d+1)K n^{-2c_0^2},
\]
where the maximum includes the zero membership pattern.
Since $K$ and $d$ are fixed, this upper bound tends to zero for any
fixed $c_0>0$. On the complementary event, every cell with positive
limiting mass is occupied for sufficiently large $n$, since
$n\pi_{j,a}-c_0\sqrt{n\log n}>0$. Hence the realized nonzero
membership patterns coincide with the columns of the fixed matrix
$S$, and the cell-count requirements of \ref{L1} hold.

Taking $Q_n=Q$ gives the remaining requirement of \ref{L1}.
Since $Q$ is fixed and the degree support is bounded, the edge
probabilities are valid for sufficiently large $n$. The independent
sampling of the degree parameters and the conditional graph law give
\ref{L2}. Thus the assignment satisfies \Cref{ass:latent-degrees}
with probability tending to one.

For the marginal query proportions, we have
\[
    \mathbb P(M_{il}=1)=\sum_a r_aq_{la}
    =q_l+\sum_a C_{la}=q_l.
\]
The cross-covariance is therefore
\[
    \operatorname{Cov}(M_{il},\one\{z_i=a\})
    =r_aq_{la}-q_lr_a=C_{la},
\]
where the last equality follows from \eqref{eq:conditional-query-prob}.
Summing the joint cell
probabilities over patterns containing characteristic $l$ gives
\[
    \gamma_{l,a}=\sum_{j:s_l^j=1}\pi_{j,a}
    =r_a\sum_{j:s_l^j=1}P_a(M_i=s^j)
    =r_aq_{la}.
\]
Substitution into \eqref{eq:mean-response} yields the stated matrix
of mean responses.

Finally, every assignment with the same cell counts has probability
$\prod_{j,a:\,\pi_{j,a}>0}\pi_{j,a}^{n_{j,a}}$ under the independent
sampling construction. Conditional on those counts, the assignments
are therefore uniform. The conditional distributions of the degree
parameters and graph are those of \Cref{def:settings}, which establishes
the compatible prior.
\end{proof}

\section{Calculations for the identifiability examples}\label{app:identifiability}

The two examples of \Cref{subsec:results-examples} concern condition~(J) in
\Cref{thm:latent-degrees} when degree supports have gaps. We prove that no
estimator recovers the partition in both models of \Cref{ex:obstruction},
and that the mean response sets in \Cref{ex:shared-ray} can be estimated
consistently, so that recovery holds for $D_H\geq1$.

\subsection{Identical reports above divergence one}\label{app:ident-obstruction}

In each model of \Cref{ex:obstruction} the community determines $\xi_i$, so
four cells are occupied. We give each of them limiting proportion $1/4$, set
the proportions of the remaining cells to zero, and take $Q_n=Q$. In both
models a respondent has expected response $\tfrac{15}8CW_i\lgn$ to first
order, since the average of $W_j\one\{\xi_j=0\}$ is $(1+2)(1+4)/8=15/8$. The
eight values of $W_i$ are distinct, so $D_H>0$, and by homogeneity
$D_H>1$ for a sufficiently large fixed $C$.

We first compare the counts. Of the 64 ordered pairs of values of
$(\xi_i,J_i,T_i)$ and $(\xi_j,J_j,T_j)$, 48 have at least one endpoint in
the query set, and the two models give them the same edge probability. The
other 16 have $\xi_i=\xi_j=1$, and their edge probability is four times as
large in the second model. These edges join respondents outside the query
set and enter no count. Using the same bits and the same uniform variable
for each edge in both models therefore makes their counts identical. If
all eight values of the bits occur, which has probability at least
$1-8(7/8)^n$, the two target partitions differ even after relabeling,
since two respondents who share $\xi$ and $J$ and differ in $T$ are in one
community in the first model and in different communities in the second. An
estimator given the same counts and the same randomization in both models
then errs in at least one of them, so its two error probabilities sum to
at least $1-8(7/8)^n$.

It remains to restrict to assignments that satisfy
\ref{L1}. Each occupied cell count is binomial with parameters $n$ and
$1/4$, so by Hoeffding's inequality \ref{L1} fails with probability at
most $8n^{-2}$ in each model. We condition each model separately on its
own event. This event depends only on the communities of that model, so
the degree factors remain independent of the assignment with the same
law, and the conditioning changes the law of the model by $o(1)$ in total
variation and lowers its error probability by at most $8n^{-2}$. The
conditional error is an average over admissible assignments. Hence, for
any single estimator based on the counts, the sum of its worst-case errors
over admissible assignments in the two models is at least
$1-8(7/8)^n-16n^{-2}=1-o(1)$.

The full graph separates the models. Uniformly over admissible
assignments, with probability tending to one each value of the bits is
taken by $(1+o(1))n/8$ respondents. The expected degree of $i$ given the
bits is then $(1+o(1))\tfrac{255}8CW_i\lgn$ in the first model. In the
second it is the same if $\xi_i=0$ and is larger by the factor
$(15+4\cdot240)/255=65/17$ if $\xi_i=1$. In units of
$\tfrac{255}8C\lgn$ the eight levels are therefore
\[\begin{gathered}
    1,2,4,8,16,32,64,128\quad\text{and}\\
    1,2,4,8,\tfrac{65}{17}\cdot16,\tfrac{65}{17}\cdot32,
    \tfrac{65}{17}\cdot64,\tfrac{65}{17}\cdot128 .
\end{gathered}\]
By a Chernoff bound and a union bound over respondents, for a
sufficiently large fixed $C$ all degrees are within five percent of their
levels with probability tending to one. The ratio of the largest to the
smallest degree is then below $142$ in the first model and above $440$ in
the second, so comparing it with $200$ identifies the model. Within
either model, distinct levels differ by a factor of at least two, while
each degree divided by the smallest degree is within a factor $1.11$ of
its level. Assigning each respondent to the nearest level on the
logarithmic scale gives the bits, and hence the community. This one rule,
which uses only the degrees in the full graph, therefore recovers the
partition in both models.

\subsection{Two communities on one ray}\label{app:ident-shared-ray}

For the population of \Cref{ex:shared-ray} we define a fit that uses the two
degree levels. Among the
retained centers of \Cref{subsec:counts-estimator} choose six, repetitions
allowed, minimizing the largest distance from a retained center to the nearest
chosen one. Among all divisions of the six into three pairs
$(v_a,v_a')$ with $\nrm{v_a}\leq\nrm{v_a'}$, select one minimizing
\[
    \min_{\rho\geq1}\,\max_{1\leq a\leq3}\nrm{v_a'-\rho v_a},
\]
and take $\widehat V_a:=\{v_a,v_a'\}$.

\begin{lemma}[Chosen points near labeled centers]\label[lemma]{lem:ad-medoid}
Let $f_1,\dots,f_N$ and $\mu_1,\dots,\mu_K$ be points of a normed space,
let $\zeta:[N]\to[K]$ be surjective and let $r\geq0$, with
$\nrm{f_i-\mu_{\zeta(i)}}\leq r$ for all $i$ and
$\nrm{\mu_a-\mu_c}>4r$ for $a\neq c$. Let
$(c_1,\dots,c_K)\in[N]^K$ minimize the radius
$\max_i\min_k\nrm{f_i-f_{c_k}}$. Then the minimal radius is at most
$2r$, the map $\sigma:k\mapsto\zeta(c_k)$ is a permutation of $[K]$, and
$\sigma(k)=\zeta(i)$ whenever $f_{c_k}$ is a nearest chosen point to $f_i$.
\end{lemma}

\begin{proof}
Choosing one index of each label gives radius at most $2r$, because
two points with the same label are within $2r$ of each other. Let
$f_{c_k}$ be a nearest chosen point to $f_i$, so
$\nrm{f_i-f_{c_k}}\leq2r$. Then
$\nrm{\mu_{\zeta(i)}-\mu_{\zeta(c_k)}}\leq r+2r+r=4r$, which forces
$\zeta(c_k)=\zeta(i)$. Since $\zeta$ is surjective, every label is
$\zeta(c_k)$ for some $k$, and a surjection of $[K]$ onto itself is a
permutation.
\end{proof}

To see that this fit recovers the three sets $V_a$, consider first the
six population points. A pairing with zero residual pairs points on the
same ray under a common ratio. The third community, alone on its ray,
forces this ratio to be two, and the four points on the shared ray, whose
lengths are proportional to $1,2,3,6$, can then be grouped into two such
pairs in only one way. Every other pairing has a strictly positive
residual, because the points are nonzero and the minimum over $\rho$ is
attained. For the fitted centers, \Cref{lem:ad-cloud} shows that the retained centers converge in
probability to the six points in Hausdorff distance. Once this distance
is small enough, \Cref{lem:ad-medoid}, applied with six labels, gives
exactly one chosen center near each point. The six norms are distinct, so
the order within each pair is eventually the correct one, and the
residual of each pairing is continuous at the six points. Since there are
finitely many pairings, the correct one is selected with probability
tending to one. The sets $\widehat V_a$ then converge in probability to
the sets $V_a$ in Hausdorff distance, up to a permutation of the
communities, uniformly over the assignments and perturbations in
\ref{L1}.

This fit is therefore consistent, in the sense of \Cref{def:cl-estimable}, over
the class of populations of this form, in which the constant in $Q$ may vary.
On the subclass with $D_H\geq1$, \Cref{prop:cl-upgrade} shows that the
estimator of \Cref{subsec:counts-estimator} with this fit satisfies the bound in
\Cref{thm:latent-degrees}(b) at each tuple and recovers the partition,
including at equality. By the necessity of condition~(J) in
\Cref{thm:latent-degrees}, the subclass satisfies that condition, although the
degree support has a gap.

\section{Simulation designs and results}\label{app:sim-details}

This appendix gives the details of the two simulation designs of
\Cref{sec:short-simulations}. The first examines recovery below, at and above
the threshold of \Cref{thm:latent-degrees} when the degree law is unknown to
the procedures. The second examines a numerical pilot and likelihood
refinement when two communities have proportional mean responses.
The code for reproducing the simulation results and figures, together with
the recorded simulation outputs, is provided in the \path{code/} folder of this archive.

\subsection{First design with heterogeneous degrees}
\label{subsec:sim-distinct}

The design has two communities of size $n/2$ and two queries. In the
notation of \Cref{def:patterns}, the pattern sets are $H_1$, the
respondents in the first query only, $H_2$, those in the second query
only, and $H_3$, those in both, so that
\[
    S=\begin{pmatrix}1&0&1\\0&1&1\end{pmatrix}
\]
and $H_0$ is empty. The sets $H_1$ and $H_2$ each contain $45\%$ of the
respondents, $H_1$ in the ratio $19:1$ between the first and second
communities and $H_2$ in the ratio $1:19$. The remaining $10\%$ belong
to $H_3$ and are split equally between the communities. The degree
parameters are drawn independently from a two-point law,
$\vartheta_i=0.75$ with probability $0.75$ and $\vartheta_i=1.75$
otherwise, so that $\mu_F=\mathbb{E}\vartheta_i=1$.

The connectivity matrix is
\[
    B=q\,\frac{\log n}{n}\begin{pmatrix}19&1\\1&19\end{pmatrix},
\]
so that the pair $\{i,j\}$ is an edge with probability
$\vartheta_i\vartheta_jB_{z_iz_j}$. Since $\mu_F=1$, the limiting base
profiles of \Cref{subsec:setup-divergence}, with coordinates in the
order $(H_1,H_2,H_3)$, are
\[
    \theta^\circ_1=q(\alpha,\beta,1),\qquad
    \theta^\circ_2=q(\beta,\alpha,1),
\]
with $\alpha=8.145$ and $\beta=0.855$. The mean responses
$m_1=q(\alpha+1,\beta+1)$ and
$m_2=q(\beta+1,\alpha+1)$ lie on distinct rays, which the direction
pilot uses.

We set $q$ to attain each value of $D_H$ in \eqref{eq:DH}. Here
$D^S(\theta^\circ_1,\theta^\circ_2)=q(\sqrt\alpha-\sqrt\beta)^2$. The
choice $u=u'=q(\sqrt{\alpha\beta},\sqrt{\alpha\beta},1)$ attains this
value. For the matching lower bound, note that interchanging the first
two coordinates maps $\theta^\circ_1$ to $\theta^\circ_2$ and preserves
the constraint $Su=Su'$. By convexity we may therefore take $u'$ to be
$u$ with these coordinates interchanged, and then $Su=Su'$ forces
$u_1=u_2$, so that $u'=u$. Minimizing $I_{\theta^\circ_1}(u)$ over such
$u$ gives the stated value. In particular
$D^S(\theta^\circ_1,\theta^\circ_2)=\Dp(\theta^\circ_1,\theta^\circ_2)$,
since the
minimum over $Su=Su'$ is attained with $u=u'$. The
map $(s,t)\mapsto D^S(s\theta^\circ_1,t\theta^\circ_2)$ is convex,
because $I_\phi(u)$ is jointly convex in $(\phi,u)$ and the minimum over
the linear constraint $Su=Su'$ preserves convexity. By the same
interchange of the two exclusive coordinates, the map is also symmetric
in $(s,t)$.
Replacing $s$ and $t$ by their average therefore cannot increase the
divergence, and by homogeneity the minimum over $T_F$ is attained at
$s=t=\vartheta_-$. Hence
\[
    D_H=\vartheta_-\,q\,(\sqrt\alpha-\sqrt\beta)^2,
    \qquad
    q=\frac{D_H}{\vartheta_-(\sqrt\alpha-\sqrt\beta)^2},
\]
with $\vartheta_-=0.75$ the lower support point of the degree law.

We drew 128 independent graphs at each divergence
$D_H\in\{0.65,1,1.10\}$ and each size
$n\in\{400,1{,}600,6{,}400,25{,}600\}$, with all twelve settings fixed
in advance. Because the degree
law is bounded by $1.75$, the largest within-community edge
probability $\vartheta_i\vartheta_jB_{z_iz_j}$ stays below one in
every setting, at most $0.35$ at $n=400$ and $D_H=1.10$.

\subsection{Procedures compared}
\label{subsec:sim-procedures}

Each of the three procedures receives the counts $x_i=(x_{1i},x_{2i})$ and $K=2$.

The \emph{direction pilot} divides each response by
$\max\{1,x_{1i}+x_{2i}\}$, so that a zero response stays at zero, and
applies $K$-means with $K$ centers to the resulting vectors. We used the
Euclidean $K$-means of scikit-learn with $k$-means++ seeding, eight
restarts, retention of the restart with the smallest within-group sum
of squares, and a fixed random state. This gives groups $C_1,\dots,C_K$ and their mean
raw responses $\widehat m_a\in\R^2$.

The \emph{fitted-mixture} procedure starts from the direction pilot and
reassigns every respondent by a likelihood comparison under a fitted
degree law. \Cref{app:sim-fitted} gives its three steps and settings.

The \emph{coordinate comparator} assigns respondent $i$ to one community
if $x_{2i}>x_{1i}$ and to the other otherwise, ties included. It uses only the counts,
but its form comes from the generating profiles. At any common scale $t$,
the profiles $t\theta^\circ_1$ and $t\theta^\circ_2$ have the same total
rate, and every contact vector $(x_{1i}-h,x_{2i}-h,h)$ has likelihood
ratio $(\alpha/\beta)^{x_{1i}-x_{2i}}$ between them. The shared contacts
therefore cancel, and the sign of $x_{1i}-x_{2i}$ is already the
likelihood decision between the two profiles at a common scale. The
comparator is thus a benchmark informed by the design, and a comparison
with it is a weak test of whether fitting the degree law adds
information.

\subsection{Results for the first design}
\label{subsec:sim-distinct-results}

Below one, exact recovery became rarer as $n$ grew
(\Cref{fig:short-simulations}, panel (a)). At $D_H=0.65$ the direction
pilot, the fitted mixture and the coordinate comparator recovered the
partition in 57, 54 and 50 of 128 graphs at $n=400$, in 35, 37 and 41
at $n=1{,}600$, in 21, 21 and 16 at $n=6{,}400$, and in 5, 3 and 5 at
$n=25{,}600$. Over the same range the mean number of misclassified
respondents per graph rose from at most $0.90$ to between $3.00$ and
$3.21$. The decline is monotone in $n$ for each procedure and moves in
the direction predicted by \Cref{thm:latent-degrees}(a), which concerns
the limit $n\to\infty$. The bound of part~(a) is not informative at
these sizes, since its factor $n^{-(1-D_H)/4}\lgn=n^{-0.0875}\lgn$
exceeds one and increases over the simulated range, beginning to
decrease only near $n=92{,}000$. The simulations also do not determine
the sizes at which recovery fails entirely at $D_H=0.65$.

At and above one, recovery stayed high at every size, with no visible
trend in $n$. At $D_H=1$ the direction pilot
recovered between 118 and 125 of 128 graphs across the four sizes, the
fitted mixture between 114 and 122, and the coordinate comparator
between 117 and 122. At $D_H=1.10$ every count lies between 120 and
128, and the direction pilot recovered all 128 graphs at $n=6{,}400$.
Every failure at $D_H\geq1$ misclassified one or two respondents. The
24 combinations of procedure, size and divergence contain 150 failures,
counted once for each procedure and graph, and 143 of these
misclassified exactly one.

\subsection{Second design with two degree levels}
\label{subsec:sim-shared}

The second design is an instance of \Cref{ex:shared-ray} with three
communities of size $n/3$ and query sets of size $n/6$. The connectivity
matrix is a common multiplier times the matrix of that example. Because no
respondent is in both query sets, $S$ is the identity and $D_H$ is the minimum of the Chernoff--Hellinger
divergence over pairs of communities and degree values in $\{1,2\}$. At
fixed $n=48{,}000$ we chose the multiplier to attain
$D_H=0.30,0.65,1$ and $1.25$, computing the divergence by numerical
optimization, and drew 128 graphs at each value, with seeds separate
from those of \Cref{subsec:sim-distinct}.

The pilot of this design applies the $K$-means routine of
\Cref{subsec:sim-procedures}, with $2K=6$ centers, to the square roots of
the counts and takes the mean raw counts of each of the six groups as its
center. For each of the pairings of the six centers into three pairs,
each pair is ordered by the sum of its coordinates, one ratio between the
smaller and the larger center is fitted by least squares over all pairs,
and the pairing with the smallest residual sum of squares is retained.
Both the number of centers and the pairing use the knowledge that there are
two degree levels. The refinement assigns each respondent to the pair that contains the center
under which its counts have the largest independent Poisson likelihood.

\Cref{sec:short-simulations} and panel (b) of \Cref{fig:short-simulations}
give the number of graphs recovered by each procedure. At $D_H=0.30$ both misclassified about 84 respondents
per graph on average. The pointwise intervals in the figure describe
each procedure separately, although both are applied to the same graphs.
At $D_H=0.65$ the refinement recovered seven graphs on which the pilot
failed and lost six that the pilot had recovered, and at $D_H=1$ it
gained one graph and lost one. At $D_H=1.25$, 128 successes in 128 graphs
correspond to a lower Wilson limit of about $0.97$ and should not be
read as certain recovery.

\subsection{Fitted-mixture settings}\label{app:sim-fitted}

From the groups $C_a$ and mean raw responses $\widehat m_a$ of the direction
pilot, the procedure reassigns every respondent in three steps.
\begin{enumerate}[leftmargin=1.8em,itemsep=1pt,topsep=2pt]
    \item \emph{Degree law.} For each group, let $\ell_a$ be the
    question with the larger mean $\widehat m_{a\ell_a}$. We treat the
    counts $x_{\ell_ai}$, $i\in C_a$, as draws of a Poisson variable
    with mean $s\,\widehat m_{a\ell_a}$, where $s$ has a law $W$ common
    to both groups, and fit $W$ as a discrete law on a data-dependent grid
    of 61 geometrically spaced points,
    from $0.25/\max_a\widehat m_{a\ell_a}$ to
    $\max_a\{(x^{\max}_a+2(1+x^{\max}_a)^{1/2})/\widehat m_{a\ell_a}\}$,
    where $x^{\max}_a$ is the largest count on question $\ell_a$ in $C_a$.
    We ran 200 iterations of the EM algorithm for the grid masses,
    starting from equal masses and imposing no constraint on the mean, and
    then divided the grid points by the mean of the fitted law, so that
    the estimate $\widehat W$ has mean one. The result need not maximize
    the likelihood among mean-one laws on the original grid, since the
    rescaling can change the likelihood.
    \item \emph{Pattern intensities.} Under a mixed Poisson model with
    mean-one scale, $\Var(x_\ell)-\mathbb{E}x_\ell=v\,(\mathbb{E}x_\ell)^2$ with $v$
    the variance of the scale. We estimate $v$ by weighted least squares
    over both groups and both questions,
    \[
        \widehat v=\max\Big\{0,\
        \frac{\sum_a\abs{C_a}\sum_\ell(\widehat\sigma^2_{a\ell}-\widehat m_{a\ell})\widehat m_{a\ell}^2}
             {\sum_a\abs{C_a}\sum_\ell\widehat m_{a\ell}^4}\Big\},
    \]
    where $\widehat\sigma^2_{a\ell}$ is the within-group variance. In the
    same model the covariance of the two counts equals the intensity of
    the shared pattern plus $v\,\mathbb{E}x_1\,\mathbb{E}x_2$, so we estimate the shared
    intensity by
    \[
        \widehat c_a=\min\big\{\max\{0,\ \widehat\gamma_a-\widehat v\,\widehat m_{a1}\widehat m_{a2}\},\
        \min_\ell\widehat m_{a\ell}\big\},
    \]
    with $\widehat\gamma_a$ the within-group covariance, and set the
    intensities of the patterns $(1,0)$, $(0,1)$ and $(1,1)$ to
    $\widehat\kappa_a:=(\widehat m_{a1}-\widehat c_a,\,\widehat m_{a2}-\widehat c_a,\,\widehat c_a)$. A zero intensity removes that pattern from the
    group's fitted model. The estimate $\widehat v$ enters only this
    step.
    \item \emph{Scoring.} For each respondent and group $a$ we compute the
    fitted probability of the observed response,
    \[
        \begin{aligned}
        &\sum_{s}\widehat W(s)\sum_{h=0}^{\min\{x_{1i},x_{2i}\}}
        p_{s\widehat\kappa_{a1}}(x_{1i}-h)\\
        &\qquad\times p_{s\widehat\kappa_{a2}}(x_{2i}-h)\,p_{s\widehat\kappa_{a3}}(h),
        \end{aligned}
    \]
    where $p_\lambda$ is the Poisson probability function with mean
    $\lambda$ and the outer sum runs over the grid. The inner sum runs
    over all contact vectors that give the observed response. Each
    respondent is assigned to a group with the largest probability, and
    ties go to the first group.
\end{enumerate}

The score is a marginal likelihood under one fitted law on a finite grid,
with no divergence constraint. Neither the finite grid nor the finite number
of EM iterations carries a guarantee.

\clearpage
\section{Formal verification}\label{app:lean}

\begingroup\small
Lean checks the following statements for an estimator that observes $X$ and
knows $K$. Success means that one permutation aligns all community labels.
Bounds hold uniformly over admissible states at each fixed tuple.
The converses average over the compatible prior and allow randomization.
The proof of \eqref{eq:ad-localized} groups mesh points by the sign of the
slope and bounds the remaining terms by the integrated penalty.

\begin{center}
\footnotesize
\begin{tabular}{@{}>{\raggedright}p{0.15\textwidth}>{\raggedright}p{0.34\textwidth}>{\raggedright\arraybackslash}p{0.45\textwidth}@{}}
\toprule
Result & Lean theorems & Scope of the formal statement\\
\midrule
\Cref{thm:asymptotic-population} & \lean{Adaptive.General.CellLaw.Input.probabilities}, \lean{Adaptive.General.CellLaw.Input.responses}, \lean{Adaptive.General.CellLaw.Input.raw_ready}, \lean{Adaptive.General.CellLaw.Input.raw_prior} & The joint membership draws give the stated covariance, response means and probability bound. Conditioning on cell counts gives the compatible prior.\\
\Cref{thm:latent-degrees} & \lean{Adaptive.General.exact_partition_recovery} & For $K\geq2$ and any class with common $K$ and $L$, recoverability is equivalent to $D_H\geq1$ at every tuple together with condition~(J), stated through two independent posterior draws.\\
\Cref{thm:latent-degrees,cor:connected} & \lean{Adaptive.General.connected_iff}, \lean{Adaptive.General.Full.Risk.interval_rates} & On interval supports, $D_H\geq1$ throughout the class suffices and is necessary. The estimator using the connected fit achieves $O((\lgn)^{-1/2})$ error.\\
\Cref{thm:latent-degrees}(a) & \lean{HiddenIid.Converse.polynomial_success} & If $D_H<1$, the success probability is at most $C\,n^{-(1-D_H)/4}\lgn$ for all large $n$, uniformly over admissible cell counts, connectivity perturbations and randomized estimators.\\
\Cref{thm:latent-degrees}(b) & \lean{Adaptive.General.Full.Risk.class_rates} & For each witness $e$ in (J), one fit for the class gives calibration error $O(e_n(\tau)+n^{-c})$ and recovery when $D_H\geq1$ throughout the class.\\
\Cref{prop:recovery-bound} & \lean{Adaptive.General.Full.Risk.recovery_decomposition}, \lean{Adaptive.General.Full.Risk.localized_rate} & At $D_H\geq1$ the finite decomposition and $O((\lgn)^{-1/2})$ localization bound hold uniformly over all fits, including inconsistent ones.\\
\Cref{thm:growing} & \lean{HiddenIid.GrowingInstance.effective_converse}, \lean{HiddenIid.GrowingInstance.mass_converse} & Under \Cref{ass:growth} and the conditions of parts~(a) and~(b) respectively, the success probability of every sequence of randomized estimators tends to zero, with an explicit bound uniform over estimators at every large $n$.\\
\Cref{ex:obstruction} & \lean{Aggregation.paper_obstruction}, \lean{Aggregation.obstruction_not_J} & For $c_0=1$ and all large $C$, both models have $D_H>1$. One rule based on the full graph recovers either partition, while the worst-case errors of any common rule based on the counts sum to at least $1-o(1)$. The class of the two tuples violates condition~(J) and is not recoverable.\\
\Cref{ex:shared-ray} & \lean{Adaptive.General.Shared.class_recovery}, \lean{Adaptive.General.Shared.boundary} & One rule recovers the partition at every tuple of the stated form with $D_H\geq1$. Such a tuple with $D_H=1$ exists.\\
\Cref{ex:planted-partition} & \lean{Adaptive.General.Planted.Survey.figure_one}, \lean{Adaptive.General.Planted.figure_instance} & For $K=2$, $b=1$, $a>1$ and $0\leq\eta\leq1/2$, recovery is possible if and only if $\eta<1/2$ and $a\geq a_{\rm crit}(\eta)$. A model exists for each such $(a,\eta)$.\\
\Cref{ex:overlapping-surveys,subsec:surveys-overlap} & \lean{Adaptive.General.Survey.comparison}, \lean{Adaptive.General.Revision.Survey.divergences} & With $n=48m$, the estimator recovers the partition for both disjoint designs. In the overlapping design every randomized rule has success probability tending to zero under the compatible prior.\\
\bottomrule
\end{tabular}
\end{center}

The supplement \texttt{lean-statements.pdf} lists the formal statements and
their definitions, including those for \Cref{ex:one-question} and
\Cref{prop:cl-pairs}. The proofs use Lean~4.19.0 and Mathlib, with build
commands in \path{lean/README.md}. The file \path{lean/Audit.lean} checks that
no axioms are used beyond \texttt{propext}, \texttt{Classical.choice} and
\texttt{Quot.sound}, and \path{lean/tools/verify_statements.py} checks the
statements against a certificate with SHA-256 digest
\def\LeanCertificateDigest{113171adf3c06db16cc39e8aa23285313279c9fc0482fce911c132586d9b9087}
{\footnotesize\texttt{\LeanCertificateDigest}}.

Lean also checks the arithmetic from the archived error counts of individual
graphs to the reported recovery counts (\lean{Scores.figure_two}), and
\path{lean/tools/records.py} compares the counts entered in Lean with the
archived files. The verification does not cover the historical simulation runs,
the simulation and estimation code, results cited from other work, or the
agreement of the formal statements with the text, which readers can examine in
the supplement.
\par\endgroup

\end{document}